\documentclass[11pt,letterpaper]{article}

\usepackage[utf8]{inputenc}
\usepackage[T1]{fontenc}

\usepackage[letterpaper, margin=0.925in]{geometry}

\usepackage{comment}
\usepackage[dvipsnames]{xcolor}
\usepackage{hyperref}
\usepackage{eucal}

\hypersetup{%
  colorlinks=true,
  linkbordercolor=red,
  citecolor=green!70!black,
}

\usepackage{authblk} 
\usepackage{titlesec} 

\newcommand{\bigoh}{\mathcal{O}}

\newcommand{\GSproblem}{\textsc{Geodetic Set}\xspace}

\let\originalleft\left
\let\originalright\right
\renewcommand{\left}{\mathopen{}\mathclose\bgroup\originalleft}
\renewcommand{\right}{\aftergroup\egroup\originalright}

\usepackage{hyperref}
\newcounter{tabrow}
\newcommand{\tabrow}{\refstepcounter{tabrow}}
\usepackage{amsthm, amsmath, amssymb,mathtools,cite}
\usepackage{float}

\usepackage[inline]{enumitem}

\usepackage{needspace}
\usepackage{thmtools}
\usepackage{thm-restate}

\usepackage[linesnumbered,algoruled,boxed,lined]{algorithm2e}

\usepackage{needspace}
\usepackage{graphicx}
\usepackage{cleveref} 
\usepackage{soul}

\usepackage{tikz}
\usetikzlibrary{positioning,backgrounds,patterns,calc,decorations.pathreplacing, calligraphy,matrix}

\usetikzlibrary{patterns}

\usepackage{subcaption}
\newcommand{\ctw}{\textsf{bctw}\xspace}
\newcommand{\wctw}{\textsf{wctw}\xspace}

\newcommand{\distg}[3]{d_{#1}\left(#2,#3\right)}

\newcommand{\sidon}[1]{\calS\left(#1\right)}
\newcommand{\concat}{\circ}

\newcommand{\wrt}{w.r.t.\ }
\newcommand{\resp}{resp.\ }
\newcommand{\ie}{i.e.,\ }
\newcommand{\eg}{e.g.,\ }

\newcommand{\tw}{\textsf{tw}}

\newcommand{\calA}{\mathcal{A}}
\newcommand{\calB}{\mathcal{B}}

\newcommand{\calD}{\mathcal{D}}

\newcommand{\calF}{\mathcal{F}}

\newcommand{\calH}{{\mathcal H}}

\newcommand{\calP}{\mathcal{P}}

\newcommand{\calS}{\mathcal{S}}
\newcommand{\calT}{\mathcal{T}}

\newcommand{\calX}{\mathcal{X}}

\newcommand{\Base}[1]{\textsf{base}(#1)}

\usepackage{booktabs} 
\usepackage{multirow}

\newcommand{\ttP}{\texttt{P}}
\newcommand{\ttv}{\texttt{v}}
\newcommand{\ttu}{\texttt{u}}
\newcommand{\ttw}{\texttt{w}}
\newcommand{\ttr}{\texttt{r}}
\newcommand{\ttg}{\texttt{g}}
\newcommand{\ttz}{\texttt{z}}

\newcommand{\x}{\mathcal{X}}

\makeatletter
\newcommand{\customlabel}[2]{%
\protected@write \@auxout {}{\string \newlabel {#1}{{#2}{}}}}
\makeatother

\newcommand{\defproblem}[3]{
  \vspace{1mm}
\noindent\fbox{
  \begin{minipage}{0.96\textwidth}
  \begin{tabular*}{\textwidth}{@{\extracolsep{\fill}}lr} #1 \\ \end{tabular*}
  {\bf{Input:}} #2  \\
  {\bf{Question:}} #3
  \end{minipage}
  }
  \vspace{1mm}
}

\newcommand{\defproblemout}[3]{
  \vspace{1mm}
\noindent\fbox{
  \begin{minipage}{0.96\textwidth}
  \begin{tabular*}{\textwidth}{@{\extracolsep{\fill}}lr} #1 \\ \end{tabular*}
  {\bf{Input:}} #2  \\
  {\bf{Output:}} #3
  \end{minipage}
  }
  \vspace{1mm}
}

\newcommand{\mcc}[1]{{\mbox{\textnormal{\textsf{#1}}}}\xspace}

\renewcommand{\P}{\mcc{P}}
\newcommand{\NP}{\mcc{NP}}

\newcommand{\FPT}{\mcc{FPT}}
\newcommand{\XP}{\mcc{XP}}
\newcommand{\Weft}{{\mcc{W}}}
\newcommand{\W}[1]{{\Weft}{\normalfont{[#1]}}}

\def\cqedsymbol{\ifmmode$\lrcorner$\else{\unskip\nobreak\hfil
\penalty50\hskip1em\null\nobreak\hfil$\lrcorner$
\parfillskip=0pt\finalhyphendemerits=0\endgraf}\fi}

\newtheorem{theorem}{Theorem}[section]
\newtheorem{lemma}[theorem]{Lemma}
\newtheorem{corollary}[theorem]{Corollary}
\newtheorem{observation}[theorem]{Observation}
\newtheorem{definition}[theorem]{Definition}
\newtheorem{claim}{Claim}[lemma]
\newtheorem{proposition}[theorem]{Proposition}
\newtheorem{reduction rule}[theorem]{Reduction Rule}
\newtheorem{marking-scheme}{Marking Scheme}

\usepackage[textsize=small, color=black!50, backgroundcolor=brown!50!white]{todonotes}

\NewDocumentCommand{\odtodo}{O{} m}{\todo[color=teal!30, #1]{O: #2}} 
\NewDocumentCommand{\odinfo}{O{} m}{\todo[color=teal!10, #1]{O: #2}}

\NewDocumentCommand{\mmtodo}{O{} m}{\todo[color=green!30, #1]{M: #2}} 
\NewDocumentCommand{\mminfo}{O{} m}{\todo[color=green!10, #1]{M: #2}}

\NewDocumentCommand{\fftodo}{O{} m}{\todo[color=violet!30, #1]{F: #2}} 
\NewDocumentCommand{\ffinfo}{O{} m}{\todo[color=violet!10, #1]{F: #2}}

\NewDocumentCommand{\dctodo}{O{} m}{\todo[color=cyan!30, #1]{D: #2}} 
\NewDocumentCommand{\dcinfo}{O{} m}{\todo[color=cyan!10, #1]{D: #2}}

\NewDocumentCommand{\pttodo}{O{} m}{\todo[color=purple!30, #1]{P: #2}} 
\NewDocumentCommand{\ptinfo}{O{} m}{\todo[color=purple!10, #1]{P: #2}}

\newif\ifcombchanges
\combchangesfalse
\newcommand{\combchange}[1]{\ifcombchanges\textcolor{blue}{#1}\else#1\fi}

\title{Connected tree decomposition(s): Parameterized complexity  and algorithmic applications}

\author[1]{Dibyayan Chakraborty} 
\author[2]{Oscar Defrain} 
\author[3]{Florent Foucaud} 

\author[4]{\authorcr Mathieu Mari} 

\author[1]{Sebastian Ordyniak}

\author[5]{Prafullkumar Tale} 

\affil[1]{School of Computer Science, University of Leeds, UK.}
\affil[2]{Aix-Marseille Université, CNRS, LIS, Marseille, France.}
\affil[3]{Université Clermont Auvergne, CNRS, Mines Saint-Étienne,\authorcr Clermont Auvergne INP, LIMOS, 63000 Clermont-Ferrand, France}
\affil[4]{LIRMM, Université de Montpellier, CNRS, Montpellier, France.}
\affil[5]{Indian Institute of Science Education and Research Pune, Pune, India}

\date{\vspace{-.3cm}November 2026} 

\begin{document}

\maketitle
\thispagestyle{empty}

\vspace{-.8cm}

\begin{abstract}
\sloppy \emph{Treewidth} is a graph invariant that measures how close the global structure of a graph is to that of a tree and is central to algorithmic and structural graph theory. Over the years, three main variants of treewidth  motivated by connectivity constraints have been proposed, namely $(i)$ {bag-connected treewidth} (Diestel and
Müller [\textsc{Combinatorica 2018}]), $(ii)$ {weak-connected treewidth} (Hamann and Weißauer [SIDMA 2018]), and $(iii)$ {prefix-connected treewidth} (Adler, Paul, and Thilikos [\textsc{JGT 2020}]), where the first two parameters are known to be functionally equivalent, and the last one being functionally bounded by the first two.


We advance the understanding of the fixed-parameter tractability of computing bag-connected and weak-connected treewidth. We show that computing both of these parameters is 
\W{1}-hard, when parameterized by the combined parameters optimal width, pathwidth, and feedback vertex set number (even in graphs with constant diameter). These two width parameters 
are the only known examples of treewidth variants which are \W{1}-hard to compute but can be computed optimally in \XP time.
\textcolor{black}{We design our reduction from \textsc{MultiColored Clique} using the notion of Sidon numbers, which is significantly different from known hardness reductions for other graph width parameters.} On the positive side, we propose an \FPT $4$-approximation algorithm for weak-connected treewidth parameterized by the optimal width. A result of Hamann and Weißauer [SIDMA 2018] implies that the bag-connected treewidth is efficiently $\bigoh(\ctw)$-approximable in \FPT time, where $\ctw$ is the optimal width.

We also investigate the algorithmic applicability of connected tree decompositions, showing that 
\GSproblem, an important metric-based graph covering problem, admits an \FPT algorithm \wrt bag-connected treewidth (and thus weak-connected treewidth). We design a dynamic programming based on \emph{relative distance profiles} \wrt bags of the tree decomposition.
Our algorithm generalizes two earlier algorithms from the literature, the first for parameters diameter plus treewidth, 
by Foucaud et al.~[ICALP 2024], 
and the second, for parameter treewidth on chordal graphs, 
by Chakraborty et al.~[\textsc{Info.~Comp.}~2026]. 
Our result implies that \GSproblem is \FPT \wrt treewidth plus hyperbolicity. The latter measures how close a graph is to a tree from both structural and metric perspectives. 
This grows the list of algorithmic use cases of hyperbolicity. 
In contrast, it is known that \GSproblem remains \NP-complete even on graphs with constant (prefix-connected) pathwidth (due to results of Tale [\textsc{IPEC} 2025] and Dereniowski [SIDMA 2012]) and even on interval graphs 
(Chakraborty et al.~[\textsc{Info.~Comp.}~2026]), 
which have constant hyperbolicity.

\vskip5pt\noindent{}\textbf{Keywords:} 
connected treewidth, fixed-parameter tractability, \W{1}-hardness, metric-based optimization problem, \textsc{Geodetic Set}.
\end{abstract}

\newpage
\thispagestyle{empty}
\tableofcontents
\newpage

\newcommand{\myparagraph}[1]{\paragraph{#1}}

\newpage

\pagenumbering{arabic}

\section{Introduction}

Treewidth is arguably one of the most successful and well-known graph parameters, due to its immense importance in designing efficient algorithms, and has been applied to a myriad of settings. In particular, Courcelle's theorem shows that any graph problem expressible in Monadic Second Order Logic is fixed-parameter-tractable (\FPT) for treewidth, \ie efficiently solvable on graphs of bounded treewidth. Nevertheless, treewidth has limitations and is not suitable for all problems. Thus, it is an active field of research to explore variants of treewidth that are more suited for some applications. Several natural variants arise from \emph{connectivity constraints} and have been named as ``connected treewidth'' and ``connected tree decompositions'' in the literature. Despite several important works on the topic, we lack a good understanding \textbf{(A)} of the algorithmic complexity of computing ``connected tree decompositions'', and \textbf{(B)} of how useful they are to solve optimization problems. Our goal is to provide answers to these two questions, in order to enable further usage of connected tree decompositions for algorithm design.

\paragraph{Treewidth.} The \emph{treewidth} $\tw(G)$ of a graph $G$ is a 
graph invariant that measures how close the global structure of a graph is to that of a tree. 
Treewidth, independently discovered by Bertelè and Brioschi~\cite{bertele1973non}, Halin~\cite{halin1976s}, and by Robertson and Seymour~\cite{robertson1984graph}, plays a key role in the proof of the 
Graph Minor Theorem~\cite{robertson2003graph}, and therefore is central to structural graph theory. 
Moreover, due to Courcelle's celebrated theorem~\cite{Courcelle90}, 
a large class of algorithmic problems can be solved efficiently when the treewidth of the 
input graph is small. Indeed, all algorithmic problems expressible by a constant-size formula in Monadic Second-Order Logic admit \FPT algorithms, when parameterized by the treewidth of the input graph, that is, running in time $f(\tw(G))|V(G)|^{\bigoh(1)}$, where $f\colon \mathbb{N}\rightarrow \mathbb{N}$ is computable. Many other algorithmic applications of treewidth exist: see Chapter~7 in the book~\cite{cygan2015parameterized}, and~\cite{DBLP:conf/wg/Bodlaender06} for a survey on the topic. The importance of treewidth in algorithmic graph theory is strengthened by the fact that for any graph $G$ and integer $k$, there is an algorithm running in $f(k)\cdot n^{c}$-time that outputs a tree decomposition of width at most $k$, or concludes that $\tw(G)>k$ for some constant $c$ and some computable function $f\colon \mathbb{N}\rightarrow \mathbb{N}$~\cite{robertson1995graph}. In other words, computing the treewidth of a graph is \FPT \wrt the optimal width. 
 For algorithmic applications, sometimes it is better to construct a tree decomposition whose width is a constant-factor approximation, in order to get substantially better runtimes. Optimizing $f(\cdot)$, $c$, and the approximation ratio is an active area of research~\cite{bodlaender1991better,lagergren1991finding,bodlaender1996efficient,matouvsek1991algorithms, Fomin2018tw, Korhonen2021tw}.


%


\paragraph*{Connected treewidth(s).} Motivated by the theoretical importance of treewidth and several practical applications,
researchers have  proposed strengthenings of treewidth based on  
connectivity constraints. We consider three such types of 
tree decompositions with connectivity constraints from the literature, namely, \emph{bag-connected treewidth},  
\emph{weak-connected treewidth,} and \emph{prefix-connected treewidth}.%
\footnote{Both bag-connected treewidth and prefix-connected treewidth were originally named ``connected treewidth''. Another notion, also called ``connected treewidth'', has also been studied~\cite{DBLP:conf/latin/FraigniaudN06,nisse2009connected}, but it is equivalent to treewidth.}

The \emph{bag-connected treewidth} of a graph $G$, denoted as $\ctw(G)$ and introduced by Diestel and Müller~\cite{diestel2018connected}, 
is the minimum integer $k$ such that $G$ has a tree decomposition $T$ of width 
$k$ where each bag of $T$ induces a connected subgraph of $G$. Diestel and Müller proved that the bag-connected treewidth of a graph is functionally equivalent to its treewidth and \emph{hyperbolicity},\footnote{A graph $G$ is \emph{$\delta$-hyperbolic} if for any four vertices $u, v, x, y$ of $G$
the two larger of the three distance sums $d(u, v) + d(x, y)$, $d(u, x) + d(v, y)$, $d(u, y) + d(v, x)$ differ by at most $\delta$, and the smallest $\delta\geq 0$ for
which $G$ is $\delta$-hyperbolic is called the \emph{hyperbolicity} of $G$.} combined. Hyperbolicity,   a graph invariant introduced by Gromov~\cite{gromov1987}, measures how far a graph is from a tree from a metric perspective. In other words, graphs with bounded bag-connected treewidth are exactly the ones that are close to a tree from both structural and metric perspectives.  
Jégou and Terrioux~\cite{jegou2017combining} proved that computing the bag-connected treewidth of a graph 
is an \NP-complete problem. In a series of papers, the same authors established empirically that using bag-connected tree decompositions of small width significantly improves the running time of some heuristic solvers for \emph{constraint satisfaction problems}~\cite{jegou2014tree,DBLP:conf/cp/JegouT14,jegou2017combining}. However, we are not aware of any result on the approximability or fixed-parameter tractability of computing bag-connected treewidth. Applications of bag-connected treewidth providing algorithms with provable theoretical guarantees, such as \FPT algorithms \wrt bag-connected treewidth, are  also absent from the literature (perhaps due to a lack of algorithms to compute the corresponding tree decompositions).

The \emph{weak-connected treewidth} of a graph $G$, denoted by $\wctw(G)$, is the minimum integer $k$ 
such that $G$ has a tree decomposition $T$ where each bag of $T$ is contained in a connected subgraph 
of $G$ with at most $k$ vertices. For any graph $G$, it follows that $\wctw(G)\leq \ctw(G)$.
 Hamann and Weißauer~\cite{hamann2016bounding} introduced weak-connected treewidth in the context of \emph{connected brambles}, a notion which was originally proposed by Diestel and Müller~\cite{diestel2018connected} as a candidate for a dual notion of bag-connected treewidth. Hamann and Weißauer~\cite{hamann2016bounding} proved that $\ctw(G)\leq (\wctw(G))^2$, and hence these two notions are functionally equivalent.

Adler, Paul and Thilikos~\cite{adler2021connected} formally introduced the notion of \emph{prefix-connected tree decompositions}.
A tree decomposition $T$ of a graph $G$ is \emph{prefix-connected} if $T$ has a node $r$ (the root), such that for any node $v$ of $T$, the union of the vertices in the bags on the path in $T$ between $v$ and $r$ induces a connected subgraph of $G$. The equivalent notion of \emph{visible connected search number} has also been studied~\cite{fraigniaud2008monotony,barriere2012connected}. 
Clearly, the prefix-connected treewidth is at most the bag-connected treewidth, but there are graphs with small prefix-connected treewidth but arbitrarily large bag-connected treewidth (\eg cycles)~\cite{fraigniaud2008monotony}.

The notions of \emph{bag-connected pathwidth, weak-connected pathwidth,} and \emph{prefix-connected pathwidth} are defined analogously, by imposing that the tree $T$ of the tree decomposition is a path. Note that bag-connected pathwidth and bag-connected treewidth may differ arbitrarily.

Dourisboure and Gavoille~\cite{dourisboure2007tree} introduced the related notion of \emph{treelength} of a graph $G$, which is the minimum integer $k$ such that $G$ has a tree decomposition (of unrestricted width) such that the distance (in $G$) between two vertices lying in the same bag is at most $k$. Clearly, the treelength of a graph is at most its weak-connected treewidth, and thus bag-connected treewidth, but the gap between these parameters can be arbitrarily large (\eg for cliques). Several equivalent definitions of treelength exist in the literature (see~\cite{dragan2025graphparameterscoarselyequivalent} for a recent survey). Graphs of bounded treelength have bounded hyperbolicity~\cite{DBLP:journals/algorithmica/Kosowski0NS15}. Deciding whether a graph has treelength at most~$2$ is \NP-hard~\cite{lokshtanov2010complexity} but there is a simple polynomial-time $3$-approximation algorithm for computing treelength~\cite{dourisboure2007tree}. Treelength has been successfully used as a graph parameter to design \FPT algorithms~\cite{DBLP:journals/siamdm/BelmonteFGR17}. However, optimizing both the length and the width of a tree decomposition simultaneously is not possible (even approximately), as shown in~\cite{dourisboure2007tree}, who provided a graph family where such decompositions do not even exist. Note that bag-connected tree decompositions of small width provide a solution to this obstacle, since they inherently have both bounded width and length. Moreover, as we will show, there is a natural graph problem that is hard for graphs of small treelength and that becomes tractable for graphs of small bag-connected treewidth.


\subsection*{Our contributions} 

The contributions of this paper are twofold: \textbf{(A)} we settle the fixed-parameter tractability of finding  connected tree decompositions of optimal width; and \textbf{(B)} we demonstrate the usefulness of such tree decompositions by providing the first \FPT algorithm parameterized by bag-connected treewidth for a fundamental graph optimization problem that is para \NP-hard for classic treewidth. 

\paragraph{Computing connected tree decompositions.} To achieve \textbf{(A)}, we consider the algorithmic tasks of determining the bag-connected treewidth and weak-connected treewidth of an arbitrary graph. Formally, the problems are defined as follows. 
Given a graph $G$ and an integer $k$, the objective of \textsc{Bag-connected Treewidth} (\resp \textsc{Weak-Connected Treewidth}) is to decide if there exists a bag-connected (\resp weak-connected) tree decomposition of $G$ of width at most $k$. The algorithmic tasks of \textsc{Bag-connected Pathwidth} and \textsc{Weak-Connected Pathwidth} are analogously defined. We prove the following (perhaps unexpected) result.

\begin{restatable}{theorem}{restatethmcontwwhard}
	\label{thm:con-tw-W1-hard}
	\textsc{Bag-Connected Treewidth} and \textsc{Weak-Connected Treewidth} are 
	\W{1}-hard when parameterized by the sum of the optimal width, the pathwidth, and the feedback vertex set number of the input graph, even when the input graph has diameter at most $7$.
\end{restatable}

In the above theorem, the \emph{diameter} is the largest length of a shortest path in the graph, and the \emph{feedback vertex set number} of a graph is the minimum cardinality of a set of vertices whose removal results in a forest. 


\medskip To the best of our knowledge, bag-connected treewidth and
weak-connected treewidth are the only known variants of treewidth that
can be computed in \XP time but not in \FPT time (unless \FPT=~\W{1});
the containment in \XP{} follows from a simple adaptation of the
corresponding result for treewidth using its charaterisation in
terms of the cops and robber game (details are given in \Cref{pro:bctw-XP}). 



Arnborg, Corneil and Proskurowski~\cite{arnborg1987complexity} gave the first \XP algorithm for computing a tree decomposition. 
Bodlaender and Kloks~\cite{bodlaender1991better}, and Lagergren and Arnborg~\cite{lagergren1991finding} independently, gave the first \FPT algorithm for computing treewidth. However, both these \FPT algorithms have running times double-exponential in the optimal treewidth. In fact, designing a single-exponential algorithm to compute an optimal tree decomposition is one of the most important open questions in parameterized complexity. On the other hand, optimal tree decompositions can be computed in single-exponential \FPT time when parameterized by the 
feedback vertex set number of the input graph~\cite{molter2025treewidth}. 
Theorem~\ref{thm:con-tw-W1-hard} thwarts the possibility of analogous results for bag-connected treewidth and weak-connected treewidth, unless \FPT=\W{1}. Furthermore, Kant{\'e}, Paul and Thilikos~\cite{kante2022linear} provided a linear time \FPT algorithm to compute the prefix-connected pathwidth. As a by-product of the proof of Theorem~\ref{thm:con-tw-W1-hard}, we show that an analogous algorithm is unlikely to exist for the two other considered notions of connected treewidth.

\begin{restatable}{theorem}{restatethmconpwwhard}
	\label{thm:con-pw-W1-hard}
	\textsc{Bag-connected Pathwidth} and \textsc{Weak-Connected Pathwidth} are \W{1}-hard when parameterized by the sum of the optimal width, the pathwidth, and the feedback vertex set number of the input graph, even when the input graph has diameter at most $7$. 
\end{restatable}


Despite these negative results, we show that both \textsc{Bag-connected Treewidth} and \textsc{Weak-Connected Treewidth} admit \FPT-time approximation algorithms, which can be used to design \FPT algorithms for algorithmic problems on graphs. Specifically, we prove the following. 

\begin{restatable}{theorem}{restatethmcontwapprox}
	\label{thm:con-tw-fpt-approx}
	Given a graph $G$ and an integer $k$, 
	\begin{enumerate}[noitemsep,topsep=0pt,label=(\alph*)]

		\item there is a computable function $f\colon \mathbb{N}\rightarrow \mathbb{N}$ and an $\bigoh\left(f(k)|V(G)|^2\right)$-algorithm that either outputs a
		weak-connected tree decomposition of width at most $4k+4$ or
		correctly concludes that $\wctw(G)>k$.
		\item there is an $\left(2^{\bigoh(k^2)}\cdot |V(G)|^3\right)$-algorithm that either outputs a
		bag-connected tree decomposition of width at most $2k(k-1)$ or
		correctly concludes that $\ctw(G)>k$.
	\end{enumerate}
\end{restatable}

{We note that our techniques to prove the above theorem cannot be directly used to obtain an FPT approximation algorithm for \textsc{Bag-Connected Pathwidth} or \textsc{Weak-Connected Pathwidth}. We leave this as an open problem.}

\paragraph{Algorithmic applications of connected tree decompositions.} 

While connected treewidth has been studied in several works, the only algorithmic application we are aware of is the experimental speedups observed by J{\'e}gou and Terrioux for solving CSPs~\cite{jegou2014tree,jegou2017combining}. Objective~\textbf{(B)} is further motivated by the following question of J{\'e}gou and Terrioux~\cite{jegou2014bag}: \emph{``Are there problems which are hard when the treewidth is bounded by a constant, and which are easy when the bag-connected treewidth is bounded by a constant?''}. 

Since bounded bag-connected treewidth implies that the  \emph{intervals}  between pairs of vertices (\ie the set of vertices that lie on some shortest path between the two vertices) are structured, natural candidates for the above question are metric-based graph optimization problems, where distances are involved in the problem definition. Note that it is not possible to express in Monadic Second-Order Logic whether a subset of vertices forms a shortest path between two vertices $s$ and $t$~\cite{denis2023stack}. Hence, one cannot apply Courcelle's theorem to obtain \FPT algorithms \wrt treewidth for many metric-based optimization problems, many of which indeed tend to be \W{1}-hard or para \NP-hard for treewidth~\cite{DBLP:conf/wg/ChakrabortyDFMT26,DBLP:journals/dam/KatsikarelisLP19,DBLP:journals/dam/KatsikarelisLP22,DBLP:journals/algorithmica/LiP22,tale2025geodetic,DBLP:journals/tcs/Tale25}. 

We answer the question of J{\'e}gou and Terrioux positively via the metric-based graph optimization problem \GSproblem, whose objective is to select a minimum-size set of vertices of an input graph $G$ such that any vertex of $G$ lies on some shortest path between some pair of selected vertices. \GSproblem is a natural graph covering problem, motivated by applications in network design and transportation networks~\cite{floCALDAM20}. It was introduced in 1993 by Harary et al.~\cite{harary1993geodetic}, and is part of the rich area of \emph{geodesic convexity} in graphs (see the books~\cite{BOOKaraujo2025,bookGC} on this topic). \GSproblem has remarkable algorithmic properties: it encodes the problem of enumerating minimal transversals in hypergraphs~\cite{bergougnoux2025enumerating}, one of the most important open problems in algorithmic enumeration. \GSproblem remains \NP-complete even on graphs that simultaneously have pathwidth~$17$ and feedback vertex set number~$13$~\cite{tale2025geodetic}, as well as on graphs of diameter~2~\cite{floCALDAM20}. However, it is \FPT for treewidth plus diameter~\cite{DBLP:conf/icalp/FoucaudGK0IST24}.
We demonstrate that, in contrast with general treewidth, bag-connectivity in a tree decomposition makes it possible to solve \GSproblem efficiently, yielding the following theorem.

\begin{restatable}{theorem}{restatethmmdgsfpt}
	\label{thm:md-gs-fpt}
	\textsc{Geodetic Set} admits an \FPT algorithm running in time
    \[2^{\ctw^{\bigoh(\ctw^2)}}\cdot |V(G)|^3\] where $\ctw$ is the bag-connected treewidth of the input graph $G$.
\end{restatable}


As mentioned above, \GSproblem was known to be \FPT \wrt treewidth plus diameter~\cite{DBLP:conf/icalp/FoucaudGK0IST24}, and \FPT for treewidth on chordal graphs~\cite{DBLP:journals/iandc/ChakrabortyDFGL26}. Theorem~\ref{thm:md-gs-fpt} generalizes both these results (since graphs of bounded diameter and treewidth have bounded bag-connected treewidth by~\cite{diestel2018connected},
and treewidth and bag-connected treewidth coincide on chordal graphs).

Note that Theorem~\ref{thm:md-gs-fpt} does not hold for prefix-connected treewidth. Indeed, Dereniowski proved that prefix-connected pathwidth is at most twice the pathwidth of a graph~\cite{dereniowski2012pathwidth}. Hence, the para \NP-hardness result of Tale~\cite{tale2025geodetic} for pathwidth implies that \GSproblem is \NP-complete even on graphs with prefix-connected pathwidth at most~34.


We next discuss another consequence of Theorem~\ref{thm:md-gs-fpt}.
While treewidth measures the proximity of the global structure of a graph to that of a tree, hyperbolicity (introduced by Gromov~\cite{gromov1987}) measures the similarity of a graph metric to that of a tree. The study of graph hyperbolicity is central to metric graph theory~\cite{bandelt2008metric}.

From a practical perspective, the study of $\delta$-hyperbolicity of graphs is motivated by the fact that many real-world graphs are tree-like \cite{AbuDra16,AdcSulMah13,JonLahBon08} or have small $\delta$-hyperbolicity \cite{BorCouCre+15,EdwardsKennedySanie2018,NaSa}. 
From a theoretical perspective, many interesting graph classes like  
$\alpha_i$-metric graphs \cite{dragan2024alpha}, graphs with bounded tree-length~\cite{dourisboure2007tree}, link graphs of simple polygons~\cite{chepoi2008diameters} 
have constant $\delta$-hyperbolicity. It is well-established in the literature that many algorithmic problems that are intractable in general, admit efficient algorithms for graphs of bounded hyperbolicity. Examples include \textsc{$k$-Center} \cite{ChepoiEstellon07,EdwardsKennedySanie2018}, \textsc{Weighted } \textsc{Diameter}~\cite{chepoi2008diameters},  \textsc{Minimum Eccentricity Shortest Path}~\cite{mohammed2019slimness},  etc. On the contrary, many other metric-based optimization problems, like \GSproblem, remain \NP-complete even on chordal graphs~\cite{DBLP:conf/wg/ChakrabortyDFMT26}, which have bounded hyperbolicity. As mentioned earlier, graphs with bounded treewidth and hyperbolicity have bounded bag-connected treewidth~\cite{diestel2018connected}, thus we have the following corollary of Theorem~\ref{thm:md-gs-fpt}.

\begin{corollary}
	\GSproblem admits an \FPT algorithm parameterized by the treewidth plus hyperbolicity of the input graph. 
\end{corollary}



The above corollary implies that \textsc{Geodetic Set} is fixed-parameter tractable when the input graph is close to a tree from both structural and metric perspectives. Recall that  it is not possible to obtain tractable algorithms for \textsc{Geodetic Set} by restricting exactly one of (prefix-connected) treewidth and hyperbolicity (unless \P=\NP). Hence, the above corollary adds to the active area of research in metric graph theory where the objective is to propose efficient algorithms for hyperbolic graphs~\cite{DBLP:conf/icalp/Ducoffe26,chakraborty2025additive,DBLP:journals/jcss/DraganDG25,chepoi2008diameters,ChepoiEstellon07,chepoi2017core}.

\paragraph{Concurrent work.}
In a concurrent paper~\cite{ChakrabortyOrdyniakSiebertz2026MetricExtensions}, 
a general algorithmic framework for obtaining \FPT algorithms \wrt bag-connected treewidth for many distance-related problems including \textsc{Geodetic Set} has been proposed, demonstrating even further the usefulness of bag-connected treewidth. However, the running time from~\cite{ChakrabortyOrdyniakSiebertz2026MetricExtensions} is much larger than our explicit dynamic programming algorithm that proves Theorem~\ref{thm:md-gs-fpt}. Our algorithm might also indicate the existence of an ``efficient'' algorithmic framework providing \FPT algorithms for ``natural'' distance-based problems \wrt bag-connected treewidth.

\paragraph{Organization of this paper.}  In Section~\ref{sec:overview}, we provide overviews of the proofs of our results. In Section~\ref{sec:prelim}, we introduce some general notations. In Sections~\ref{sec:w1-hardness-bag-conn-tw},~\ref{sec:fpt-approx}, and~\ref{sec:gs-fpt} we prove Theorems~\ref{thm:con-tw-W1-hard}, \ref{thm:con-tw-fpt-approx}, and~\ref{thm:md-gs-fpt}, respectively. In Section~\ref{sec:nice-tree-decomposition}, we show that graphs with with bag-connected treewidth at most $k$ admit a ``nice'' bag-connected tree decompostion of width at most $2k$.  
We conclude the paper in Section~\ref{sec:conclude}.

\section{Technical overview}\label{sec:overview}

Below, we discuss the essential aspects of our proofs. 
\subsection*{Overview of the proof of \Cref{thm:con-tw-W1-hard}}\label{sec:overview-hard}

Jégou and Terrioux~\cite{jegou2014bag} reduced the problem of computing the bag-connected treewidth of a graph to that of computing its treewidth by simply adding a universal vertex to the input graph. While this simple reduction is sufficient to establish the \NP-hardness of \textsc{Bag-Connected Treewidth}, it cannot be used to obtain parameterized hardness results because computing treewidth is fixed-parameter tractable~\cite{bodlaender1996efficient,korhonen2023improved}. We therefore present a parameter-preserving reduction from \textsc{MultiColored Clique} to \textsc{Bag-Connected Treewidth}, and 
in Section~\ref{sub-sec:putting-it-together} we explain how the same reduction can be adapted to obtain hardness results for related problems.  Given an instance
\(I=(G,(V_1,V_2,\dots,V_k))\) of \textsc{MultiColored Clique}\footnote{the sets $V_i$ form a partition of the vertex set and the problem is to decide whether $G$ has a clique with exactly one vertex from each set. }, the reduction constructs an instance \((H,t)\) of \textsc{Bag-Connected Treewidth}. Here, we only provide an informal overview of the construction of \(H\)
while the complete construction is presented in Sections~\ref{sub-sec:constr-family} and~\ref{sub-sec:reduction}.

\paragraph{Sidon sequences.}
To encode the vertices and edges of the \textsc{MultiColored Clique} instance, we use a Sidon sequence~\cite{erdos1941problem,aigner1999proofs}, that is, a sequence of integers in which the sum of every two distinct elements is unique. We fix an injection from the vertices and edges of \(G\) into a sufficiently large Sidon sequence so that, for every edge \(uv\in E(G)\), the Sidon number assigned to \(uv\) is the sum of the Sidon numbers assigned to \(u\) and \(v\). This uniqueness property allows the reduction to verify that the vertices and edges selected by the decomposition are mutually consistent. We use $\sidon{.}$ to denote the Sidon number assigned to a vertex or edge. 

In our reduction, every $V_i$  is viewed as a ``path-like structure'' whose length is proportional to the largest Sidon number assigned to the vertices of $V_i$. \combchange{Special edges, called the \emph{Sidon edges}, on this path-like structure encode the vertices of $V_i$. Their first endpoints are called the \emph{Sidon vertices} and have no spoke; their second endpoints have spokes.} In particular, the distance of a Sidon vertex from the ``leftmost'' vertex of this path-like structure is proportional to the Sidon number assigned to the corresponding vertex.
Additionally, each pair $(V_i, V_j)$ is represented by a similar path-like structure that encodes the sets of edges between the parts $V_i$ and $V_j$. 

\begin{figure}[!ht]
\centering
\begin{tikzpicture}

    \ifcombchanges
        \foreach \i in {3,6}
        {
            \fill[yellow!65] ({\i * 0.5}, 2) circle (5pt);
        }
    \fi
    \draw[black] (0, 2) -- (4.5, 2);

    \foreach \i in {0,1,2,4,5,7,8,9}
    {
        \pgfmathsetmacro{\xcoor}{\i * 0.5};
        \draw[black] (\xcoor, 0) -- (\xcoor, 2);
    }

    \tikzset{
        solid point/.style={fill=black, circle, minimum size=3pt, inner sep=0pt},
        hollow point/.style={draw=black, thick, fill=white, circle, minimum size=3pt, inner sep=0pt}
    }

    \foreach \j in {0,...,4} 
    {
        \foreach \i in {0,...,9} 
        {
            \pgfmathsetmacro{\xcoor}{\i * 0.5}
            \pgfmathsetmacro{\ycoor}{\j * 0.5}
            
            \ifnum\j=4
                
                \node[solid point] at (\xcoor, \ycoor) {};
            \else
                 
                \ifnum\i=3\relax
                \else
                    \ifnum\i=6\relax
                    \else
                        \node[hollow point] at (\xcoor, \ycoor) {};
                    \fi
                \fi
            \fi
        }
    }

    \draw (-1,0) -- (0,2);
    \draw (4.5,2) -- (5.5,0);
    \foreach \x/\y in { -0.25/1.50, -0.50/1.00, -0.75/0.50, -1.00/0.00,  4.75/1.50, 5.00/1.00, 5.25/0.50, 5.50/0.00}
    {
        \node[hollow point] at (\x, \y) {};
    }

     \draw [decorate, decoration={calligraphic brace, raise=5pt, amplitude=5pt}, thick]
        (0, 2.05) -- ( 4.5, 2.05);

     \node[above] at (2.35, 2.25) {\scriptsize $\text{base path}$};
     \node[right] at (4.5, 2) {\scriptsize $\text{rightmost vertex}$};
    \node[left] at (0, 2) {\scriptsize $\text{leftmost vertex}$};

\end{tikzpicture}
\caption{\combchange{A comb of length \(10\) and height \(4\). Solid circles and edges between them are base vertices and base edges; maximal paths of hollow circles are spokes. Some internal base vertices have no spoke.}}
\label{fig:comb}
\end{figure}
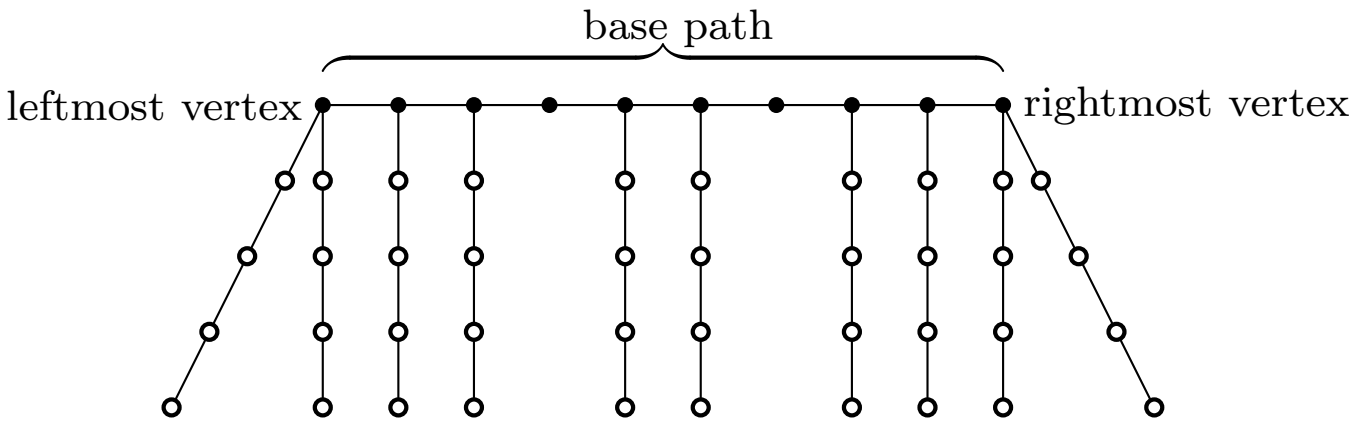

\paragraph{The basic building block and base graph class.} The path-like structures mentioned above, called \emph{combs}, are paths (called \emph{base paths}) \combchange{with private pendant paths} (called \emph{spokes}) attached to \combchange{selected vertices}, with all spokes of the same comb having the same length. 
While the base paths of the combs encode the partitions of the vertices and edges, the spokes along with other edges of the constructed graph will force any optimal bag-connected tree decomposition to traverse its base path essentially one vertex at a time. See Figure~\ref{fig:comb}. 

\begin{figure}[!ht]
	\centering
	\begin{tikzpicture}[x=1cm,y=1cm,every node/.style={font=\scriptsize},
		basev/.style={circle,fill=black,inner sep=1.15pt},
		spokev/.style={circle,draw=black!70,fill=white,inner sep=1.0pt},
		tv/.style={circle,fill=black!75,inner sep=1.15pt},
		box/.style={draw=blue!60!black!70,rounded corners=2pt,thin},
		match/.style={red!75!black,dashed,thick},
		compl/.style={teal!70!black,opacity=0.55,thin},
		modl/.style={violet!75!black,opacity=0.65,thin},
		lredge/.style={gray!65,thin}]
		
		\draw[box,thick] (1.30,6.55) rectangle (10.70,8.35);
		\node[anchor=east,font=\small] at (1.05,7.45) {$T$};
		\node[anchor=south west,blue!60!black] at (1.35,8.38) {$T=T_1\cup T_2\cup T_3$};
		
		\draw[box] (1.55,6.75) rectangle (4.55,8.10);
		\node[anchor=north west,blue!60!black] at (1.58,8.08) {$T_1$};
		\foreach \x in {2.30,3.05,3.80}{
			\node[tv] at (\x,7.35) {};
			\node[tv] at (\x+0.25,7.35) {};
			\draw[black!50,densely dashed] (\x+0.125,7.35) ellipse (0.30 and 0.16);
		}
		\draw[box] (4.75,6.75) rectangle (7.35,8.10);
		\node[anchor=north west,blue!60!black] at (4.78,8.08) {$T_2$};
		\foreach \x in {5.10,5.35,5.60} \node[tv] at (\x,7.35) {};
		\foreach \x in {6.30,6.55,6.80} \node[tv] at (\x,7.35) {};
		\node[black!45] at (5.95,7.35) {\tiny$\cdots$};
		\draw[box] (7.55,6.75) rectangle (10.45,8.10);
		\node[anchor=north west,blue!60!black] at (7.58,8.08) {$T_3$};
		\foreach \x in {8.20,8.75,9.30,9.85} \node[tv] at (\x,7.35) {};
		\foreach \a/\b in {8.20/8.75,8.75/9.30,9.30/9.85} \draw[black!70] (\a,7.35)--(\b,7.35);
		\draw[black!70] (8.20,7.35) to[bend left=28] (9.30,7.35);
		\draw[black!70] (8.75,7.35) to[bend left=28] (9.85,7.35);
		\draw[black!70] (8.20,7.35) to[bend left=36] (9.85,7.35);
		
		\draw[box,thick] (1.30,0.75) rectangle (10.70,5.95);
		\node[anchor=north west,font=\small,blue!60!black] at (1.38,1.25) {$B$};
		\foreach [count=\r] \y in {5.35,3.85,2.35}{
			\foreach \i in {0,...,8}{
				\pgfmathsetmacro\bx{2.6+0.85*\i}
				\node[basev] (b\r\i) at (\bx,\y) {};
			}
			\foreach \i [evaluate=\i as \j using int(\i+1)] in {0,...,7} \draw (b\r\i)--(b\r\j);
			\foreach \i in {0,...,8}{
                \pgfmathtruncatemacro{\omitspoke}{(\r<3) && (\i==3)}
                \ifnum\omitspoke=0
				\node[spokev] (s\r\i a) at ([yshift=-0.28cm]b\r\i) {};
				\node[spokev] (s\r\i b) at ([yshift=-0.46cm]b\r\i) {};
				\node[spokev] (s\r\i c) at ([yshift=-0.64cm]b\r\i) {};
				\draw[black!70] (b\r\i)--(s\r\i a)--(s\r\i b)--(s\r\i c);
                \fi
			}
            \ifnum\r<3
                \ifcombchanges
                    \draw[blue,thick] (b\r3)--(b\r4);
                \fi
                \node[above] at (b\r3) {\combchange{$s$}};
                \node[above] at (b\r4) {\combchange{$s^+$}};
            \fi
		}
		\foreach \r in {1,2,3}{
			\node[spokev] (el\r-a) at ([xshift=-0.20cm,yshift=-0.24cm]b\r0) {};
			\node[spokev] (el\r-b) at ([xshift=-0.36cm,yshift=-0.42cm]b\r0) {};
			\node[spokev] (el\r-c) at ([xshift=-0.52cm,yshift=-0.60cm]b\r0) {};
			\draw[black!70] (b\r0)--(el\r-a)--(el\r-b)--(el\r-c);
			\node[spokev] (er\r-a) at ([xshift=0.20cm,yshift=-0.24cm]b\r8) {};
			\node[spokev] (er\r-b) at ([xshift=0.36cm,yshift=-0.42cm]b\r8) {};
			\node[spokev] (er\r-c) at ([xshift=0.52cm,yshift=-0.60cm]b\r8) {};
			\draw[black!70] (b\r8)--(er\r-a)--(er\r-b)--(er\r-c);
		}
		\node[black!60] at (6.3,1.15)
		{$\vdots$\quad $|T_3|$ vertex-disjoint combs in total, each of height $|T|$};
		
        \foreach \side/\x in {L/0.43,R/11.57}{
            \ifcombchanges
                \fill[yellow!15,rounded corners=2pt] (\x-0.40,0.75) rectangle (\x+0.40,5.95);
            \fi
            \draw[box,thick] (\x-0.40,0.75) rectangle (\x+0.40,5.95);
            \node at (\x,5.65) {$\side$};
            \foreach \j/\y in {1/2.20,2/2.65,3/3.10,4/4.15,5/4.60,6/5.05}{
                \node[tv] (\side\j) at (\x,\y) {};
            }
            \node at (\x,3.62) {$\vdots$};
            \foreach \a/\b in {1/2,2/3,4/5,5/6}{
                \draw[black!70] (\side\a)--(\side\b);
            }
            \foreach \a/\b in {1/3,4/6}{
                \draw[black!70] (\side\a) to[bend left=35] (\side\b);
            }
            \draw[black!70] (\side1) .. controls (\x-0.36,2.85) and (\x-0.36,4.40) .. (\side6);
            \draw[black!70] (\side2) .. controls (\x+0.36,3.15) and (\x+0.36,4.10) .. (\side5);
            \draw[black!70] (\side3) to[bend left=35] (\side4);
            \node[font=\tiny,align=center,anchor=north] at (\x,1.90)
                {\combchange{clique}\\\combchange{$|T|$}\\\combchange{vertices}};
        }

        \draw[match] (0.43,5.95) -- (0.43,7.90) -- (1.30,7.90);
        \draw[match] (11.57,5.95) -- (11.57,7.90) -- (10.70,7.90);
        \node[rotate=90] at (0.16,7.05) {\combchange{perfect matching}};
        \node[rotate=90] at (11.84,7.05) {\combchange{perfect matching}};

        \foreach \r in {1,2,3}{
            \foreach \j in {1,...,6}{
                \draw[lredge] (L\j) to[bend left=8] (b\r0);
                \draw[lredge] (R\j) to[bend right=8] (b\r8);
            }
        }

		\foreach \r/\x in {6/6,4/5, 8/7}{
			\draw[black!70,thick, dotted] (\r,6.55) -- (\x,5.95);
		}
		\node at (3.85,7.85) {\tiny $2\bigl(k+4\binom{k}{2}\bigr)$};
		\node at (6.75,7.85) {\tiny $3|T_3|$};
		\node at (9.70,7.85) {\tiny $1+k+2\binom{k}{2}$};
	\end{tikzpicture}
	\caption{\combchange{Structure of \(H\), showing representative vertices and edges. The cliques \(L,R\) each have \(|T|\) vertices; red dashed lines denote their perfect matchings with \(T\), and dotted lines denote \(T\)--\(B\) edges. Modules in \(T_1\) are non-adjacent pairs with identical base-vertex neighbourhoods, joined to selected base vertices across combs. The set \(T_1\cup T_2\) is independent, \(T_3\) is a clique, and no edges join them. Labelled Sidon edges \((s,s^+)\) have no spoke at \(s\).}}
	\label{fig:base-graph}
\end{figure}
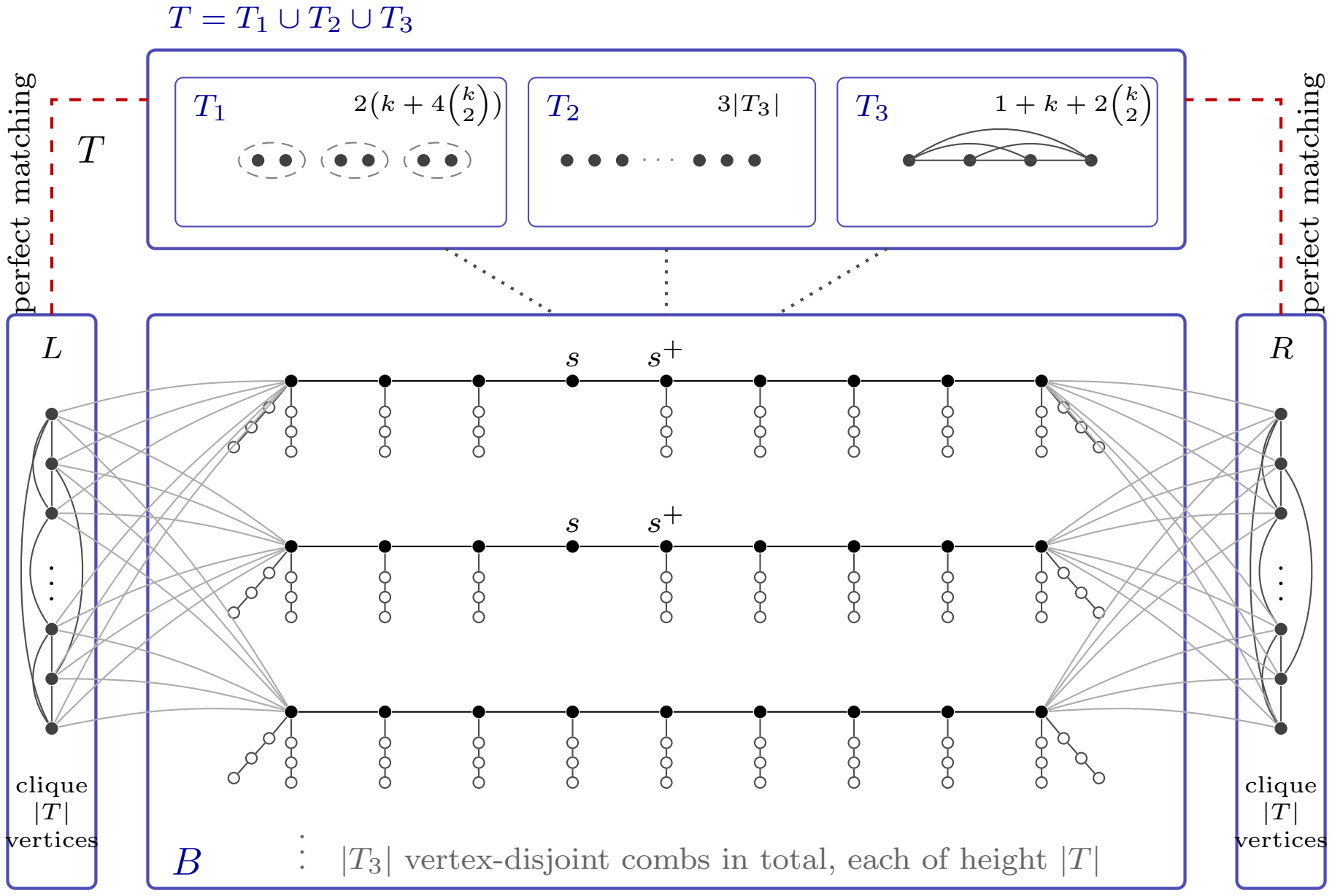

The graph constructed in the reduced instance, say $H$, will belong to a very special graph family \(\calH\) (see \Cref{def:base-family} and Figure~\ref{fig:base-graph}). All graphs in $\calH$ have feedback vertex set number $\bigoh(k^2)$, pathwidth $\bigoh(k^2)$ and a constant diameter. The vertex set of every graph in \(\calH\) is divided into the following parts:
\begin{enumerate}[label=(\roman*),noitemsep,topsep=0pt]
    \item a set \(T=T_1\cup T_2\cup T_3\), whose vertices interact with every comb and appear in almost all of the ``important'' bags of the decomposition;
    \item \combchange{two sets \(L\) and \(R\), each of cardinality \(|T|\) and inducing a clique, with a perfect matching between \(T\) and \(L\), and between \(T\) and \(R\); }
    \item a collection \(\calB\) of pairwise vertex-disjoint combs, each attached to \(L\) and \(R\) at its leftmost and rightmost base vertices, respectively; and
    \item every comb has spoke length \(|T|\), and there is a perfect matching between the vertices of any spoke and the vertices of \(T\). 
\end{enumerate}

\paragraph{A finer view of $H$.} Let $L,R, T, \calB$ be the sets containing vertices of $H$ as defined above. 
The number of combs in \(\calB\) is exactly \(|T_3|\). 
In addition to the edges already defined as part of the base graph class, there are edges between the vertices of \(T_1\) and the base paths of the various combs. 
The combs in \(\calB\) are divided into the following four types.
\begin{itemize}
    \item \(\calA = \{A_i \mid i \in [k]\}\): one comb for each color class
    \(V_i\) of \(G\). The base path \(P_i\) of \(A_i\) contains distinguished
    \combchange{Sidon edges} that encode the vertices of \(V_i\) in increasing order of
    their Sidon numbers. 
    In particular, \combchange{the first endpoint of the Sidon edge} corresponding to
    \(v^i_{n'}\in V_i\) appears at distance (roughly)
    \(4(k-1)\cdot\sidon{v^i_{n'}}\) from the leftmost vertex of \(P_i\).

    \item \(\calF = \{F_{i,j} \mid 1 \le i < j \le k\}\): one comb for each
    pair of color classes. The base path \(P_{i,j}\) similarly encodes the
    edges of \(E_{i,j}\), but in \emph{decreasing} order of their Sidon
    numbers. 
    More precisely, \combchange{the first endpoint of the Sidon edge} corresponding to
    \(e_{m'}\in E_{i,j}\) appears at distance (roughly)
    \(4\cdot (N-\sidon{e_{m'}})\) from the leftmost vertex of \(P_{i,j}\),
    where \(N\) is the largest Sidon number assigned to an edge of \(G\).

    \item \(\calD = \{D_{i,j} \mid 1 \le i < j \le k\}\): one plain comb for
    each pair of color classes.  Its purpose is to enforce
    consistency between the positions selected in \(A_i\), \(A_j\), and
    \(F_{i,j}\). Thus, \(D_{i,j}\) serves as an edge-consistency gadget for
    the edges of \(E_{i,j}\).

    \item \(K\): A special comb containing a special edge whose purpose is to ``identify'' the bag containing the vertices of a multicolor clique (provided that $I$ is a \textsc{Yes} instance). 
\end{itemize}
We shall show that $H$ has a bag-connected tree decomposition of width \(t=|T|+|T_3|\) if and only if $I$ is a \textsc{Yes} instance. Consequently, for a decomposition of width at most \(t\), every bag has just enough room to contain all vertices of \(T\), one base vertex from each comb, and one edge of some base path. Hence, every ``important'' node of the bag-connected tree decomposition is identified by the base edge it contains. In fact, such bags will induce a bag-connected path decomposition of width $t$ of the subgraph of $H$ obtained by deleting the spoke vertices. 
This limited amount of extra space allows the construction to control how the decomposition ``traverses'' the base paths of the combs.  See Figure~\ref{fig:base-graph} for an  illustration of $\calH$. 

\paragraph{Interaction between the combs.} 

We now describe the role of the vertices of \(T_1\). They are partitioned
into \emph{modules} \(\beta_i\) (for \(i\in[k]\)) and
\(\alpha_{i,j}, \alpha'_{i,j}, \beta_{i,j}, \beta'_{i,j}\) (for
\(1\le i<j\le k\)). Each module consists of a pair of false-twin vertices
that are adjacent to carefully chosen vertices on the base paths of several
combs.

As discussed above, every bag contains all vertices of \(T\),
one base vertex from each comb, and one additional vertex. The connectivity
constraints imposed by the modules of \(T_1\) force the decomposition to be
selective about which base vertex of each comb may serve as this additional
vertex. The modules ensure that  traversal of the base paths of
\(A_i\), \(A_j\), and \(F_{i,j}\) can 	`pause' only at Sidon vertices.
Consequently, the position selected on \(A_i\), corresponding to a chosen
vertex of \(V_i\), is forced to be compatible with the position selected on
\(F_{i,j}\), corresponding to a chosen edge of \(E_{i,j}\), for every pair
\(1\le i<j\le k\). 
In particular, the modules ensure that the Sidon vertex selected on
\(F_{i,j}\) actually corresponds to an edge incident to the vertices corresponding to the Sidon vertices selected on \(A_i\) and \(A_j\).


\paragraph{Equivalence between \textsc{Yes} instances and optimal bag-connected tree decompositions.}

To understand how this is achieved, consider the comb \(D_{i,j}\), whose
base path consists of (roughly) \(4N\) vertices where $N$ is the maximum of the sum of two Sidon numbers plus $1$.
The adjacencies of the modules in \(T_1\) force the bag-connected tree decomposition to
traverse the base path of \(D_{i,j}\) simultaneously with the base paths of
\(A_i\), \(A_j\), and \(F_{i,j}\).
Consequently, the traversal of \(D_{i,j}\) naturally splits into three
phases.
In the first phase, the decomposition traverses the base path of \(A_i\)
until it reaches a Sidon vertex corresponding to some vertex
\(v_i\in V_i\).
The construction ensures that every four vertices traversed on the base
path of \(A_i\) correspond to four vertices traversed on the base path of
\(D_{i,j}\). Hence, this phase traverses exactly
\(4\cdot\sidon{v_i}\) vertices of \(D_{i,j}\). 
Similarly, during the traversal of \(A_j\), the decomposition reaches a
Sidon vertex corresponding to a vertex \(v_j\in V_j\), traversing exactly
\(4\cdot\sidon{v_j}\) additional vertices of \(D_{i,j}\).
Finally, while traversing the comb \(F_{i,j}\), the decomposition reaches
the Sidon vertex corresponding to an edge \(e_{i,j}\in E_{i,j}\). During
this phase, it traverses exactly
\(4\cdot(N-\sidon{e_{i,j}})\) vertices of \(D_{i,j}\).
Consequently, the total number of vertices traversed on the base path of
\(D_{i,j}\) is
\(
4\cdot\bigl(\sidon{v_i}+\sidon{v_j}+N-\sidon{e_{i,j}}\bigr)\).

The modules of \(T_1\) further ensure that the decomposition can proceed to
the next comb of \(\calD\) only after all \(4N\) vertices of the base path
of \(D_{i,j}\) have been traversed. Therefore, the decomposition can pause
at the Sidon vertices of \(A_i\), \(A_j\), and \(F_{i,j}\) only if
\(\sidon{v_i}+\sidon{v_j}=\sidon{e_{i,j}}\).
By the property of the Sidon labeling, this equality holds if and
only if \(v_i\) and \(v_j\) are the endpoints of \(e_{i,j}\). This is the
key mechanism that ensures the vertices and edges selected by the
decomposition are consistent with a multicolored clique in \(G\). 

As by-products of our proof we obtain that \textsc{Weak-Connected Treewidth}, \textsc{Bag-Connected Pathwidth}, and \textsc{Weak-Connected Pathwidth} are \W{1}-hard.

\paragraph{Safeguards.} Finally, the construction incorporates several technical safeguards that
prevent the decomposition from ``cheating'' by traversing the base paths of
the combs in a non-linear manner. 
The adjacencies of  the leftmost
and rightmost base vertices to the vertices in \(L\) and \(R\),
respectively, and the matching across spoke vertices and \(T\) are part of these safeguards.
In addition, \(T_3\) induces a clique, and each comb is associated with a unique vertex of \(T_3\) together with three dedicated vertices of \(T_2\), all of which are made adjacent to the base path of the comb.
Consequently, every tree decomposition of \(H\) of width at most \(t\) is
forced to select exactly one vertex from each color class \(V_i\) (via the
combs \(A_i\)) and exactly one edge from each edge set \(E_{i,j}\) (via the
combs \(F_{i,j}\) and \(D_{i,j}\)). The modules of \(T_1\) ensure that
these choices are pairwise consistent across all combs. Thus, the selected
vertices and edges correspond precisely to a multicolored clique in \(G\).
We make this intuition formal in
Sections~\ref{sub-sec:forward-dir} and~\ref{sub-sec:backward-dir}.

\subsection*{Overview of the proof of \Cref{thm:con-tw-fpt-approx}}\label{sec:overview-approx}

The \FPT $(4k+4)$-approximation for weak-connected treewidth follows the
classical balanced-separator approach behind the $(4k+4)$
FPT-approximation algorithm for
treewidth~\cite[Section~7.6]{cygan2015parameterized}: a recursive
procedure maintains a small connected interface $S$ towards the not
yet decomposed part of the graph, splits $S$ in a balanced manner
using a small separator, forms the next bag from $S$ together with the
separator, and recurses into the components remaining after the
removal of the bag. Requiring the separators to be connected brings
two challenges. First, while minimum standard separators can be
computed in polynomial time, computing minimum connected separators is
NP-hard~\cite{HeggernesEtAl2015Separators};
we address this by employing the linear-time FPT-algorithm
of~\cite{marx2013finding} for each of the $2^{\mathcal{O}(k)}$
balanced partitions of the interface. Second, the classical
algorithm operates entirely within the subgraph induced by the not yet
decomposed part: the balanced separation of the interface is both
guaranteed to exist and computed inside this subgraph, which is sound
because treewidth, and with it the balanced-separator property, is
inherited by subgraphs. This inheritance fails in our setting, as
removing vertices can destroy the connectivity of a separator and
thereby increase its minimum size; in fact, the weak-connected
treewidth of a subgraph can be arbitrarily larger than that of the
whole graph. We circumvent this issue by computing connected
separators in the entire graph and by placing the vertices that serve only to
connect the separator, but lie outside the current part, into the
non-monotone bag parts (later called the $Y$-parts) of the constructed weak-connected tree decomposition.

The \FPT $2k(k-1)$-approximation for bag-connected treewidth combines three
ingredients: (1) the linear-time FPT-algorithm of
Bodlaender~\cite{DBLP:journals/siamcomp/Bodlaender96} computing a tree
decomposition of width at most $k$ if one exists; (2) the lower bound
$\ctw(G)\geq\lceil\ell(G)/2\rceil$, where $\ell(G)$ is the smallest
integer $\ell$ such that the cycles of length at most $\ell$ generate
the cycle space of $G$, which we obtain by combining the bound
of~\cite{diestel2018connected} in terms of the length of a longest
geodesic cycle with the fact that geodesic cycles generate the cycle
space~\cite{DBLP:journals/combinatorics/GeorgakopoulosS09}; and (3) an
algorithmic version of a construction of~\cite{hamann2016bounding}
that transforms a tree decomposition of width $k$ into a bag-connected
tree decomposition of width at most $k(\ell(G)-2)$ in polynomial
time. The algorithm first computes a tree decomposition of width at
most $k$, rejecting if none exists, which is sound because
$\ctw(G)\geq\tw(G)$, and then converts it into a bag-connected tree
decomposition. If the width of the obtained decomposition witnesses
that $\ell(G)>2k$, the algorithm rejects using the lower bound;
otherwise its width is at most $k(2k-2)=2k(k-1)$.

\subsection*{Overview of the proof of \Cref{thm:md-gs-fpt}}\label{sec:overview-fpt}

As mentioned above, our algorithm significantly generalizes two existing \FPT algorithms for \GSproblem: one for chordal graphs parameterized by treewidth~\cite{DBLP:journals/iandc/ChakrabortyDFGL26} and the other, for general graphs parameterized by treewidth and diameter~\cite{DBLP:conf/icalp/FoucaudGK0IST24}. The main idea is to extend the ideas from these algorithms by using \emph{relative distance profiles}, detailed below.

Using the approximation algorithm from Theorem~\ref{thm:con-tw-fpt-approx}, one can compute, in \FPT time \wrt bag-connected treewidth, an approximate bag-connected tree decomposition. We show that from any bag-connected tree decomposition, one can efficiently construct a \emph{nice} bag-connected tree decomposition, whose bags are of size at most twice the size of the original bags. Nice tree decompositions are a classic and very useful tool (based on introduce, forget and join nodes) to design dynamic programming schemes, and here also it greatly simplifies our algorithm.

Instead of working with a bag-connected tree decomposition, we use the functionally equivalent setting of a tree decomposition of given width~$w$ and length~$\ell$ (the \emph{length} of a tree decomposition is the largest distance between two vertices lying in a common bag). Note that the length of a bag-connected tree decomposition is at most its width, since any two vertices in the same bag are connected by a path inside the bag.

For a node $t$ of our nice tree decomposition $(T, (X_t)_{t \in	V(T)})$, we denote by $G_t$ the subgraph of $G$ induced by the union of the bags of $t$ and all its descendants in $T$. 

The main tool to obtain an \FPT algorithm is to use what we call a \emph{(signed) relative distance profile} of a vertex $v$ \wrt a node $t$, that is, the vector of length $|X_t|$ with values in $\{0,\ldots,\ell\}$ that encodes the \emph{relative} distances from $v$ to the vertices of $X_t$ (where the value~0 represents the vertices of $X_t$ that are closest to $v$). Additionally, we add a sign that encodes the fact that $v$ belongs to $G_t$ ($-$) or to $G-G_t$ ($+$). In the case of a tree decomposition of length~$\ell$ and width~$w$, the number of signed relative distance profiles \wrt~$t$ is at most $2(\ell+1)^{w}$. 

Consider a node $t$, a vertex $v$ of $G_t$ and two solution vertices $s_1,s_2$ that cover $v$ (\ie $v$ belongs to the \emph{interval} between $s_1$ and $s_2$, that is, the union of shortest $s_1$--$s_2$ paths). There are three situations that our algorithm needs to handle: (1) $s_1\in G_t$ and $s_2\in G-G_t$; (2) both $s_1,s_2$ are in $G_t$; (3) both $s_1,s_2$ are in $G-G_t$.

In the bottom-up dynamic programming scheme, for each node $t$, we define \emph{states} for $t$. Each state represents one possible way that the computed geodetic set interacts with $X_t$. Such a state is defined as a set of \emph{traces} of intervals, each of which is a triple $(\alpha,I,\beta)$ where $\alpha,\beta$ symbolize solution vertices whose interval intersects $X_t$ exactly on $I$ (a subset of $X_t$). Elements $\alpha$ and $\beta$ are either vertices of $X_t$, or signed relative distance profiles \wrt~$t$. The crucial observation is that knowing the signed relative profiles of solution vertices is enough to determine whether $I$ is indeed a valid interval-trace with endpoints $\alpha,\beta$ (provided there is no shortcut outside $X_t$---but since the algorithm propagates the states step-by-step during the process, such a shortcut would lead to the state being eventually discarded). 

A \emph{partial solution} for a given state for node $t$, is a set of vertices of $G_t$ (the solution vertices already computed by the algorithm) together with a set of positive relative distance profiles (symbolizing the solution vertices in $G-G_t$ that the algorithm will need to select in order to satisfy the state), whose intervals match the constraints of the state. We moreover require that all vertices in $G_t$ are covered by the union of the intervals between pairs in such a partial solution.

Using these definitions, the dynamic programming scheme inductively computes, for a given state, the minimum number of vertices of $G_t$ in a partial solution corresponding to that state. By the properties of tree decompositions, we show that a state that is not discarded during the process, will eventually lead to a geodetic set of $G$.

Since the number of states for a node only depends on $w$ and $\ell$ and all computations can be performed in polynomial time in $n$, the running time follows.

We observe that our algorithm generalizes that of~\cite{DBLP:conf/icalp/FoucaudGK0IST24}, which shows that \GSproblem is \FPT for diameter plus treewidth (note that the length of any tree decomposition is at most the diameter, thus our setting is more general than the one in~\cite{DBLP:conf/icalp/FoucaudGK0IST24}), which is based on \emph{exact} distance profiles rather than relative ones.


\section{Preliminaries}
\label{sec:prelim}


For a positive integer $q$, we denote {the} set $\{1, 2, \dots, q\}$ by $[q]$. A graph $G$ has vertex set $V(G)$ and edge set $E(G)$. 
For an induced subgraph $H$ of a graph $G$, and a set $X\subseteq V(G)$, $H+X$ (resp.\ $H-X$) is the subgraph of $G$ induced by $V(H)\cup X$ (resp. $V(H)\setminus X$). 
For a graph $G$ and a set $X\subseteq V(G)$, the graph $G[X]$ is the subgraph of $G$ induced by the vertices in $X$.
A set of vertices $S$ is a \emph{clique} if $G[S]$ is a complete graph. A set of vertices $S$ is an \emph{independent set} if no two vertices in $S$ are adjacent.

For a path $P$ and two vertices $x,y\in V(P)$, the $(x,y)$-subpath of
$P$ is the subpath of $P$ between $x$ and $y$. A set $S$ of vertices
of $G$ is a \emph{feedback vertex set} if $G-S$ is a forest. The
minimum cardinality of a feedback vertex set of a graph $G$ is its
\emph{feedback vertex set number}. A subset $E'\subseteq E(G)$ is a
\emph{matching} if no two edges in $E'$ have a common vertex.

A \emph{tree decomposition} of a graph $G$ is a pair $(T, (X_t)_{t \in
	V(T)})$, 
    where $T$ is a rooted tree and $(X_t)_{t \in
	V(T)}$ is a family of subsets of $V(G)$ associating one subset
$X_t$, called \emph{bag}, to every $t \in V(T)$ such that:
\begin{itemize}
	\item[(i)] the set of nodes of $T$ containing a given vertex of $G$
	forms a nonempty connected subtree of $T$, and 
	\item[(ii)] any two
	adjacent vertices of $G$ appear together in a common node of $T$.
\end{itemize}
The \emph{width} of $T$ is the maximum cardinality of a bag minus one. The \emph{treewidth} of $G$, denoted as $\tw(G)$, is the minimum integer $k$ such that $G$ has a tree decomposition of width $k$. 

A tree decomposition $T$ of a graph $G$ is \emph{bag-connected} if for each node $v$ of $T$, the set $X_v$ induces a connected subgraph of $G$. The \emph{bag-connected treewidth} of $G$, denoted as $\ctw(G)$, is the minimum integer $k$ such that $G$ has a bag-connected tree decomposition of width $k$. 

A \emph{weak-connected tree decomposition} of a graph $G$ is a tuple $(T,X,Y)$  where $(T,X)$ is a tree decomposition of $G$, and $Y=\{Y_v\colon v\in V(T)\}$ is a collection of subsets of $V(G)$ such that for each node $v\in V(T)$, $X_v\subseteq Y_v$ and $Y_v$ induces a connected subgraph of $G$. The \emph{width} of $T$ is $\max\{|Y_v|-1\colon v\in V(T)\}$. The \emph{weak-connected treewidth} of $G$, denoted as $\wctw(G)$, is the minimum integer $k$ such that $G$ has a weak-connected tree decomposition of width $k$.

The \emph{length} of a tree decomposition of a graph $G$ is the largest distance (in $G$) between two vertices in the same bag. Clearly, the length of a bag-connected tree decomposition is at most its width.

For a node $t$ of a tree decomposition $(T, (X_t)_{t \in V(T)})$, we denote by $G_t$ the subgraph of $G$ induced by the union of the bags of $t$ and all its descendants in $T$. 

The following result now shows that \textsc{Bag-Connected Treewidth}
is in \XP{} using a simple adaptation of the corresponding algorithm
for treewidth based on the cops and robber game.
\begin{proposition}\label{pro:bctw-XP}
  \textsc{Bag-Connected Treewidth} parameterized by the width is in \XP{}.
\end{proposition}
\begin{proof}
  Our \XP algorithm for \textsc{Bag-Connected Treewidth} follows from classic techniques to compute tree decompositions in \XP time, see~\cite{arnborg1987complexity}. Here we refer to the (folklore) XP-algorithm (for computing treewidth) that builds the configuration graph
  of all possible cops and robber positions and on which a two player
  finite game can then be played to either find a winning strategy for
  the cop or the robber player. In particular, the configuration graph
  contains two types of vertices: (1) The one owned by the cop-player (\ie where the cop-player makes
  his next move) that are annotated by a position $X$ for the cop-player,
  \ie a $k$-sized subset of the vertex set and the current position for the
  robber player, \ie a component $C$ of $G-X$ (here $G$ is the input graph). (2) The one owned by the robber-player (\ie where the robber-player makes
  his next move) that are annotated by two consequitive positions $X$
  and $X'$ of the cop-player and the current position for the
  robber player, \ie a component $C$ of $G-X$.
  Moreover, there is an arc from a cop-position $(X,C)$ to any robber
  position $(X,X',C)$ (such that the move from $X$ to $X'$ is monotone
  for the cop-player given that the robber is in $C$, \ie $X\cap X'$
  contains the guards of $C$) and there is an arc from a robber-position $(X,X',C)$ to any cop
  position $(X',C')$ (such that the robber can move into $C'$ from $C$
  if the cop moves from $X$ to $X'$). Now the configuration graph has at
  most XP many vertices and the finite-two player game on the graph can
  be decided in polynomial-time (in terms of the size of the
  configuration graph). Furthermore, the cop-player has a winning
  strategy on the configuration graph if and only if there is a tree decomposition
  of width at most $k$. Finally, this algorithm can be easily adapted to
  the case of bag-connected treewidth by restricting the configuration
  graph to cop-positions $X$ (and $X'$) such that $G[X]$ is connected.
\end{proof}

\section{Intractability of computing optimal connected tree decompositions}
\label{sec:w1-hardness-bag-conn-tw}

\newcommand{\hlm}[1]{%
	\colorbox{yellow!60}{$\displaystyle #1$}}
	
In this section, first we focus on proving  
that \textsc{Bag-Connected Treewidth} is \W{1}-hard 
when parameterized by the maximum size
of the allowed bag in the decomposition.
Later, we adapt this reduction to the other variants.   
We present a parameterized reduction from
\textsc{MultiColored Clique}, which is \W{1}-hard when parameterized
by the solution size \(k\); see, e.g., \cite[Chapter 13]{cygan2015parameterized}.

\medskip

\defproblem{\textsc{MultiColored Clique}}{A graph $G$ and a partition $(V_1, V_2, \dots, V_k)$  of $V(G)$. }{Does there exist a clique in $G$ containing one vertex from $V_i$ for every $i \in [k]$?}

It is safe to assume that
\((i)\) each part \(V_i\) induces an independent set in \(G\);
\((ii)\)
every part contains exactly \(n\) vertices, and the number of edges between any two distinct parts is exactly \(m\), for some integers \(n\) and \(m\); 
\((iii)\)
\(k \geq 2\) and \(n >> 8 + 5k + 14 \binom{k}{2}\); and $(iv)$ for each $i\in [k]$, $V_i=\{v^1_i,v^2_i,\ldots v^n_i\}$.  For each $1\leq i<j\leq k$, the set $E_{i,j}$ is the set of edges incident to vertices of $V_i$ and $V_j$. 
The standard reduction from \textsc{Clique}
to \textsc{MultiColored Clique} ensures
the first two properties. 
If $(iii)$ does not hold, then 
there is a straightforward \FPT\ algorithm.

\paragraph{Organisation of the proof.} To describe the reduction,  we introduce a family of base graphs, denoted by \(\calH\),
which we describe in Section~\ref{sub-sec:constr-family}. 
Using this family, we present the reduction in Section~\ref{sub-sec:reduction}. 
In Section~\ref{sub-sec:forward-dir}, we establish the forward direction of the reduction. 
To prove the converse, we first develop several structural properties of base graphs in \(\calH\) and use these properties to establish the backward direction of the reduction
in Section~\ref{sub-sec:backward-dir}.
Finally, in Section~\ref{sub-sec:putting-it-together}, we combine all of the preceding results to complete the proof of the theorem.

\subsection{Construction of a basic graph class}
\label{sub-sec:constr-family}

We start with the definition of \emph{comb graphs}
which are the building structures for our
base graphs.
Let \(a,b\ge 1\) be integers. Let \(P=(v_1,v_2,\ldots,v_a)\) be a path on \(a\) vertices. \combchange{Let \(I\subseteq [a]\) with \(\{1,a\}\subseteq I\).} For each
\combchange{\(i\in I\cup\{0,a+1\}\)}, let \(P_i\) be a path on \(b\) vertices, and let \(u_i\) be an endpoint of \(P_i\).
The \emph{comb graph} $C$ is obtained 
from the disjoint union of
\combchange{\(P\) and the paths \(P_i\) for \(i\in I\cup\{0,a+1\}\)} by adding the edges \(v_1u_0\), \(v_au_{a+1}\), and \(v_i u_i\) for every \combchange{\(i \in I\)}. 
The \emph{length} and \emph{height} of the comb are
\(a\) and \(b\), respectively.
The path \(P\) is called base path of the comb $C$, define $\Base{C}=P$,
and the vertices and edges of \(P\) are called the \emph{base vertices}
and \emph{base edges} of the comb, respectively. 
The paths
\combchange{\(P_i\), for \(i\in I\cup\{0,a+1\}\),} are called the \emph{spokes} of the comb, and
their vertices are called the \emph{spoke vertices}.
\combchange{An internal base vertex may have no spoke.} 
We refer to
\(v_1\) and \(v_a\) as the \emph{leftmost} and \emph{rightmost} vertices of the comb, respectively.
See Figure~\ref{fig:comb} for an illustration. 
We now specify the base graph class.
See Figure~\ref{fig:base-graph} for an illustration.
\begin{definition}[Basic Graph Class]
\label{def:base-family}
A graph \(H\) belongs to \(\calH\) if its vertex set admits a partition
into four sets \(L\), \(R\), \(T\), and \(B\) satisfying the following
properties.

\begin{enumerate}

\item \label{def:base-family-T}
The set \(T\) admits a partition into \(T_1\), \(T_2\), and \(T_3\)
such that: 
\(T_1\cup T_2\) is an independent set;
\(T_3\) is a clique;
there is no edge between \(T_1 \cup T_2\) and \(T_3\); and
\(|T_2|=3|T_3|\).

\item \label{def:base-family-LR}
\combchange{Both \(L\) and \(R\) consist of \(|T|\) vertices that induce a clique.
The edges between \(T\) and \(L\), and between \(T\) and \(R\), form a perfect matching in each case.}

\item \label{def:base-family-B}
The graph \(H[B]\) consists of \(|T_3|\) vertex-disjoint combs
\(C_1,C_2,\ldots,C_{|T_3|}\), each of height \(|T|\). 
(The combs may have different lengths.)
For every \(i\in \left[|T_3|\right]\), the comb \(C_i\) satisfies the following
properties.

\begin{enumerate}
    \item The leftmost vertex of \(C_i\) is adjacent to \combchange{every vertex} of
    \(L\), and the rightmost vertex of \(C_i\) is adjacent to \combchange{every vertex}
    of \(R\).
    
    \item There exist distinct vertices
    \(c_i^1,c_i^2,c_i^3\in T_2\) and a vertex
    \(c_i^4\in T_3\) such that every base vertex of \(C_i\) is adjacent
    to \(c_i^1,c_i^2,c_i^3\), and \(c_i^4\).

    \item For every spoke \(P\) of \(C_i\), the edges between
    \(V(P)\) and \(T\) form a perfect matching in \(H\).

\end{enumerate}

\item Every vertex of
\(T_1\) is adjacent to at least one base vertex of some comb in \(B\). 
\item \label{def:base-family-tuples}
Apart from the edges specified above, \(H\) may contain additional
edges only between \(T_1\) and \(B\). 

\end{enumerate}
\end{definition}


\subsection{Reduction}
\label{sub-sec:reduction}

Given an instance \((G,(V_1,V_2,\dots,V_k))\) of \textsc{MultiColored Clique}, we construct in polynomial time an instance \((H,t)\) of \textsc{Bag-Connected Treewidth} such that \combchange{\(t\in \mathcal{O}(k^2)\)}.
Furthermore, the constructed graph \(H\) belongs to the base graph class \(\calH\) defined in Definition~\ref{def:base-family}.

\combchange{We begin by introducing} three sets of vertices \(T_1\), \(T_2\), and \(T_3\) with
\[
|T_1| = 2\left(k + 4\binom{k}{2}\right), \qquad
|T_2| = 3\left(1 + k + 2\binom{k}{2}\right), \qquad
|T_3| = 1 + k + 2\binom{k}{2}.
\]
Let \(T = T_1 \cup T_2 \cup T_3\).
As per  Definition~\ref{def:base-family}~(\ref{def:base-family-T}), we add edges so that \(T_3\) induces a clique in \(H\).
Throughout the remainder of the construction, \(T_1 \cup T_2\) remains an independent set, and no edges are added between \(T_1 \cup T_2\) and \(T_3\).

\combchange{Next, we introduce two sets \(L\) and \(R\), each consisting of \(|T|\) vertices that induce a clique, as required by Definition~\ref{def:base-family}~(\ref{def:base-family-LR}).
We add a perfect matching between \(T\) and \(L\), and a perfect matching between \(T\) and \(R\).}

It remains to describe the combs required by Definition~\ref{def:base-family}~(\ref{def:base-family-B}) and the additional edges
in accordance with Definition~\ref{def:base-family}~(\ref{def:base-family-tuples}).
For clarity, we split the construction
into two parts, viz., adding combs to \(H\) and
then adding edges across combs and the rest of the graph.


\subsubsection{Adding combs to \(H\)}
As required by Definition~\ref{def:base-family}~(\ref{def:base-family-B}),
the reduction adds \(|T_3|\) vertex-disjoint combs each of height \(|T|\).
These combs can be divided into the following
four types.
\begin{itemize}
  \item \(k\) many vertex-set-encoding combs which are denoted by \(\calA\),
  \item \(\binom{k}{2}\) many edge-sets-encoding combs denoted by \(\calF\),
  \item \(\binom{k}{2}\) many edge-selection
  combs denoted by \(\calD\), and
  \item one comb for a technical reason
  which is denoted by \(K\).
\end{itemize}


\medskip
For this part of the reduction, we use a \emph{Sidon sequence} of natural numbers, that is, a sequence of natural numbers in which the sum of every two distinct elements is unique.
To the best of our knowledge, Ganian et al.~\cite{DBLP:journals/algorithmica/GanianKO21} were the first to use Sidon sequences in a parameterized reduction.
A Sidon sequence of size $|V(G)|$ and with maximum element at most  
$8|V(G)|^2$, can be constructed in polynomial time~\cite{erdos1941problem,aigner1999proofs}. 
In the following, we assume that such a Sidon sequence of length $|V(G)|$ is given.
We denote by $\sidon{v}$ the Sidon number assigned to a vertex $v\in V(G)$ according to a bijection satisfying
\[
\sidon{v^1_1}<\cdots<\sidon{v^1_n}
<\sidon{v^2_1}<\cdots<\sidon{v^2_n}
<\cdots<
\sidon{v^k_1}<\cdots<\sidon{v^k_n}.
\]
Observe that the vertices are ordered according to the partition classes
$V_1,V_2,\ldots,V_k$. 
This ordering will play a crucial role in the indexing used throughout the reduction.
Consequently, whenever we refer to a pair of indices $(i,j)$ with $i,j\in[k]$, we implicitly assume that $i<j$ unless stated otherwise.

With a slight abuse of notation, we extend the mapping $\sidon{\cdot}$ from $V(G)$ to $E(G)$ as follows.
For an edge $e=uv\in E(G)$, define
\(\sidon{e}=\sidon{u}+\sidon{v}\).
Note that $\sidon{e}$ need not belong to the underlying Sidon sequence.
For every $1\le i<j\le k$, we assume, after renaming the edges if necessary, that the edges between the vertices of $V_i$ and $V_j$ are ordered as 
$e_1,e_2,\ldots,e_m$ so that
\(\sidon{e_1}>\sidon{e_2}>\ldots>\sidon{e_m}\). Finally, define

$$N=\sidon{v^k_n} + \sidon{v^k_{n-1}} + 1.$$

We define some additional terms before starting the description
of each type of comb.
The \emph{concatenation} $P_1\concat P_2$ of two vertex disjoint paths $P_1$ and $P_2$, 
is the path obtained from the disjoint union of $P_1$ and
$P_2$ after adding an edge between the last endpoint 
of $P_1$ and the first endpoint of $P_2$. 
\begin{definition}[Half-unit, Unit, Blocks, Segments]~
	\begin{itemize}[nolistsep]
		\item A \emph{half-unit} is a path on two vertices. 
		A \emph{unit} is a path obtained by concatenating two half-units. 
		\item A \emph{block} is a path obtained by concatenating $s$ units for some positive integer \(s\). 
		If \(s = k - 1\), then we say it is a \emph{standard block}.
		\item A \emph{segment} is a path obtained by 
		concatenating $s$ blocks for some positive integer \(s\).
	\end{itemize}
\end{definition}

\begin{figure}[!htb]
    \centering
    \includegraphics[scale=1.35]{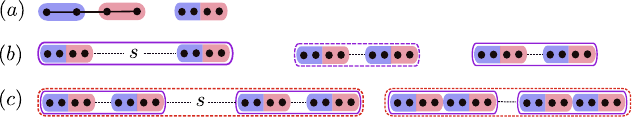}
    \caption{\combchange{\((a)\) A unit, its two coloured half-units, and its schematic form. \((b)\) A block of \(s\) units: dotted borders mark normal blocks, solid borders standard blocks. \((c)\) A segment of \(s\) blocks and its schematic form.}}
    \label{fig:unit-block}
\end{figure}

See Figure~\ref{fig:unit-block} for an illustration
of the above definition.

\begin{figure}[!htb]
  \centering
	\input{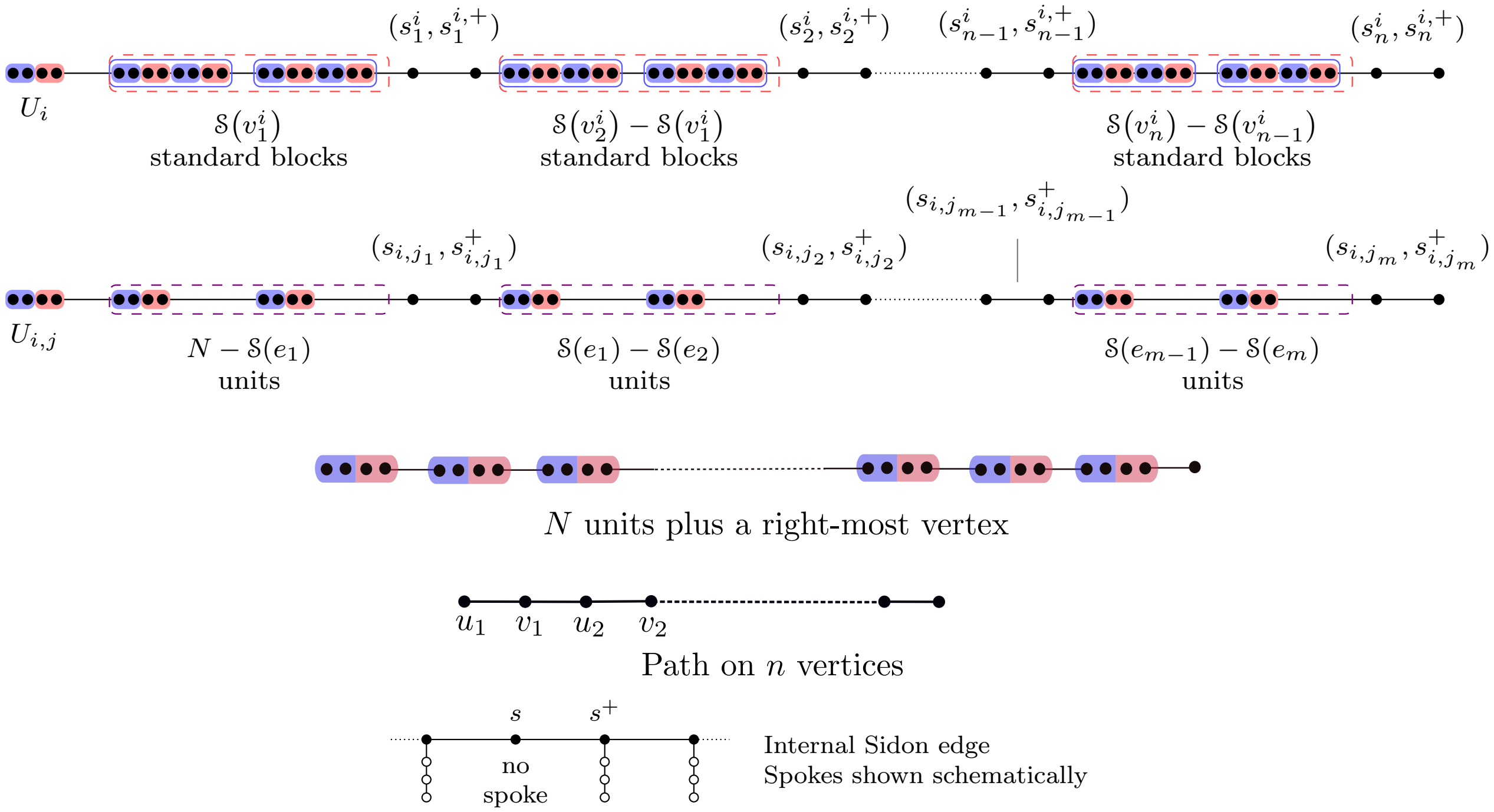}
  	\caption{\combchange{Bases of combs in \(\calA,\calF,\calD\), and \(K\), from top to bottom. Sidon edges \((s,s^+)\) are ordered left to right; the detail shows no spoke at \(s\) and a spoke at \(s^+\).}}\label{fig:base-vcomb}
\end{figure}

We are now in a position to describe the four types of combs.
See Figure~\ref{fig:base-vcomb} for an illustration
of base paths of these combs.

\paragraph{Vertex-Sets-Encoding Combs (denoted by $\calA$).}\label{para:A_i} 
As mentioned before, for every part \(V_i\) of \(V(G)\), where \(i\in [k]\), we construct a comb \(A_i\).
Recall that \(V_i=\{v^i_1,v^i_2,\ldots,v^i_n\}\).
\combchange{We introduce pairwise vertex-disjoint edges
\(s^i_{j}s^{i,+}_{j}\), for \(j\in[n]\), called the \emph{Sidon edges}.
Their endpoints are ordered from left to right as \(s^i_{j},s^{i,+}_{j}\).
We retain the term \emph{Sidon vertices} for their first endpoints
\(\{s^i_1,s^i_2,\ldots,s^i_n\}\).} 
For each \(j\in[n]\), let \(S^i_{j}\) denote a path obtained by concatenation of 
\(\sidon{v^i_{j}}-\sidon{v^i_{j-1}}\) many standard blocks, where each standard block 
consists of \((k-1)\) units.
By convention, \(\sidon{v^i_0} = 0\).
Let \(U_i\) be a unit.

The base path of this comb is defined as
\[
P_i =
U_i \concat S^i_1 \concat \combchange{(s^i_{1},s^{i,+}_{1})}
\concat S^i_2 \concat \combchange{(s^i_{2},s^{i,+}_{2})}
\concat \cdots
\concat \combchange{(s^i_{n-1},s^{i,+}_{n-1})}
\concat S^i_n \concat \combchange{(s^i_{n},s^{i,+}_{n})}.
\]
We refer to the unit \(U_i\) as the \emph{padding unit} of \(A_i\).
Observe that, for every \(j\in[n]\), the vertex \(s^i_{j}\) appears on \(P_i\) at distance 
\(4+\combchange{2(j-1)}+4(k-1)\cdot \sidon{v^i_{j}}\)
from the first vertex of \(P_i\). Hence, the positions of the Sidon vertices along \(P_i\) encode the vertices of \(V_i\).
\combchange{The second endpoint \(s^{i,+}_{j}\) is one position farther along \(P_i\).
In total, \(P_i\) contains \(4+2n+4(k-1)\cdot\sidon{v^i_n}\) vertices.}
Add \combchange{\(|V(P_i)|-n+2\)} paths, each on \(|T|\) many vertices,
to \(P_i\) to construct the comb \(A_i\) as specified
in the definition of comb graphs.
\combchange{Attach no spoke to any \(s^i_{j}\), one spoke to every other internal base vertex,
and two spokes to each endpoint of \(P_i\).
In particular, \(s^{i,+}_n\) is the rightmost vertex of \(A_i\).} 
For every spoke of \(A_i\), add edges between its
vertices and \(T\) to form some perfect matching in \(H\). 
Finally, let \( \calA=\{A_i \mid i\in[k]\}\)
denote the collection of all such combs.

\paragraph{Edge-Sets-Encoding Combs (denoted by $\calF$).}
For every \(1\leq i<j\leq k\), 
we construct a comb \(F_{i, j}\) to encode the edge set \(E_{i,j}\).
Recall that \(E_{i, j}\) contains \(m\) edges
\(e_1,e_2,\ldots,e_m\)
such that \(\sidon{e_1}>\sidon{e_2}>\cdots>\sidon{e_m}\).
\combchange{We introduce pairwise vertex-disjoint edges
\(s_{{i,j}_{\ell}}s^+_{{i,j}_{\ell}}\), for \(\ell\in[m]\), called the \emph{Sidon edges}.
Their endpoints are ordered from left to right as \(s_{{i,j}_{\ell}},s^+_{{i,j}_{\ell}}\).
We retain the term \emph{Sidon vertices} for their first endpoints
\(\{s_{{i,j}_1},s_{{i,j}_2},\ldots,s_{{i,j}_m}\}\).} 
For each \(\ell \in [m]\), let \(S^{i,j}_{\ell}\) denote the path equal to the concatenation of
\(\sidon{e_{\ell-1}}-\sidon{e_{\ell}}\)
units if \(\ell>1\), and otherwise the concatenation of
\(N-\sidon{e_1}\) units. 
We highlight that unlike the combs in 
\(\calA\), we use concatenation of units
here instead of standard blocks.
Let \(U_{i,j}\) be a unit.
The base path of the comb is the path
\[
P_{i,j}=
U_{i,j}
\concat S^{i,j}_1 \concat \combchange{\left(s_{{i,j}_1},s^+_{{i,j}_1}\right)}
\concat S^{i,j}_2 \concat \combchange{\left(s_{{i,j}_2},s^+_{{i,j}_2}\right)}
\concat \dotsb
\concat \combchange{\left(s_{{i,j}_{m-1}},s^+_{{i,j}_{m-1}}\right)}
\concat S^{i,j}_m \concat \combchange{\left(s_{{i,j}_m},s^+_{{i,j}_m}\right)}.
\]
We refer to the unit \(U_{i,j}\) as the \emph{padding unit} of \(F_{i,j}\). Observe that, for every \(\ell\in[m]\), the vertex \(s_{{i,j}_{\ell}}\) appears on \(P_{i,j}\) at distance \(4+\combchange{2(\ell - 1)}+4\cdot(N-\sidon{e_{\ell}})
\)
from the first vertex of \(P_{i,j}\). 
Hence, the positions of the Sidon vertices along \(P_{i,j}\) encode the edges of \(E_{i,j}\).
\combchange{The second endpoint \(s^+_{{i,j}_{\ell}}\) is one position farther along \(P_{i,j}\).
In total, \(P_{i,j}\) contains \(4+2m+4(N-\sidon{e_m})\) vertices.}
Add \combchange{\(|V(P_{i,j})|-m+2\)} paths, each on \(|T|\)
many vertices, to \(P_{i,j}\) to construct the comb \(F_{i,j}\) as specified in the definition of comb graphs.
\combchange{Attach no spoke to any \(s_{{i,j}_{\ell}}\), one spoke to every other internal base vertex,
and two spokes to each endpoint of \(P_{i,j}\).
In particular, \(s^+_{{i,j}_m}\) is the rightmost vertex of \(F_{i,j}\).} 
For every spoke of \(F_{i,j}\), add edges between its vertices and \(T\) to form a perfect matching in \(H\).
Finally, let \(\calF=\{F_{i,j}\mid 1\leq i<j\leq k\}\)
denote the collection of all such combs.

  \paragraph{Edge-Selection Combs (denoted by $\calD$).}\label{para:D-ij}
  For every \(1\leq i<j\leq k\), we add a comb 
  \(D_{i,j}\) of length \(4N+1\) and height \(|T|\). 
  For every spoke of \(D_{i,j}\), 
  add edges between its vertices and \(T\) to form a perfect matching in \(H\).
  Let \(\calD=\{D_{i,j}\mid 1\leq i<j\leq k\}\)
  denote the collection of all such combs.
  
  The comb \(D_{i,j}\) ensures that exactly one edge from \(E_{i,j}\) is selected as part of a multicolored clique in \(G\). 
  Unlike the combs in \(\calF\), the comb \(D_{i,j}\) does not encode edges of \(E_{i,j}\), and hence its construction is independent of the Sidon numbers.

  \paragraph{Finisher comb (denoted by \(K\)).}\label{para-finisher} 
  Add a comb \(K\) of length \(n\) and height \(|T|\). 
  For every spoke of \(K\), add edges between its vertices and \(T\) to form a perfect matching in \(H\).  
  
  As mentioned before, \(K\) does not encode any information from the input instance and is included for technical reasons.
  \combchange{For the combs in \(\calD\) and the comb \(K\), every internal base vertex has one spoke and each endpoint has two spokes.}

\medskip
This completes our description of the various types of combs. 
Let \(\calB=\calA\cup\calF\cup\calD\cup{K}\)
denote the collection of all combs introduced in this phase.

\subsubsection{Adding edges across combs and the rest
of the graph}

We start this subsection with an operation that is applied uniformly to every comb in \(\calB\).
Recall that \(\Base{C}\) denotes the base path of a comb \(C\). 
For every comb \(C\in\calB\), designate three distinct vertices of \(T_2\) as \(c_C^1,\ c_C^2,\ c_C^3\),
and one vertex of \(T_3\) as \(c_C^4\).
Add all edges between the vertices of \(\Base{C}\) and the set
\(\{c_C^1,c_C^2,c_C^3,c_C^4\}\). 
Observe that this assignment is well defined. 
Indeed, the number of combs in \(\calB\) is exactly \(|T_3|\), and \(|T_2|=3|T_3|\). 
Consequently, each comb can be assigned a unique vertex of \(T_3\) and three unique vertices of \(T_2\).
Finally, make the leftmost vertex (respectively, rightmost vertex) of \(\Base{C}\) adjacent to \combchange{every vertex} of \(L\) (respectively, \(R\)).

In the remaining part, we add edges between \(T_1\) and \(B\), ensuring that every vertex of \(T_1\) is adjacent to at least one vertex of a base path in some comb in \(B\), as required by Definition~\ref{def:base-family}~(\ref{def:base-family-tuples}).

To this end, we define a \emph{module} as a set of two non-adjacent vertices \combchange{in \(T_1\) having identical neighborhoods among the base vertices of the combs}.
Rather than describing the individual vertices, we describe the modules in \(T_1\), since all vertices within a module \combchange{have the same adjacencies to the base vertices of the combs}.
We introduce the following modules to \(T_1\):
\begin{itemize}
  \item for every \(i \in [k]\), we introduce a module $\beta_i$, and
  \item for every pair of indices $1 \leq i < j \leq k$, we introduce four modules: $\alpha_{i,j}$, ${\alpha'_{i,j}}$, $\beta_{i,j}$, and ${\beta'_{i,j}}$.
\end{itemize}

\medskip
We now specify the adjacencies of these modules with each type of combs.
Also see Table~\ref{tab:t1-beta-adjacencies1} and Table~\ref{tab:t1-beta-adjacencies2} for the summary of these adjacencies.

\begin{table}[!htb]
\centering
\small
\setcounter{tabrow}{0}
\renewcommand{\arraystretch}{1.12}
\begin{tabular}{p{0.05\linewidth}  p{0.05\linewidth} p{0.08\linewidth}  p{0.65\linewidth}}
\toprule
 Nr & & \textbf{Comb} & \textbf{Adjacent Vertices / Sets} \\
\midrule
  (1)\tabrow\label{row:beta-i-sidon} & \(\beta_{i}\) & $\mathcal{A}$ & \combchange{All first endpoints $S_i$ of the Sidon edges of $A_i$.}  \\
  (2)\tabrow\label{row:beta-i-A-1} & \(\beta_{i}\) &  $\mathcal{A}$ & If $i < k$ then the first vertex of $A_{i+1}$. \\
  (3)\tabrow\label{row:beta-i-A-2} & \(\beta_{i}\) & $\mathcal{F}$ & If $i = k$ then the first vertex of $F_{1,2}$.  \\
  (4)\tabrow\label{row:beta-i-K} & \(\beta_{i}\) & $K$ & All vertices in $\Base{K} \setminus (U^1 \cup U^2)$. \\
\midrule

  (5)\tabrow\label{row:beta-ij-sidon} & $\beta_{i,j}$ & $\mathcal{F}$ & \combchange{All first endpoints $S_{i,j}$ of the Sidon edges of $F_{i,j}$.}   \\
  (6)\tabrow\label{row:beta-ij-F1} & $\beta_{i,j}$ & $\mathcal{F}$ & For all $j \le k-1$, the first vertex of $F_{i, j+1}$. \\
  (7)\tabrow\label{row:beta-ij-F2} & $\beta_{i,j}$ & $\mathcal{F}$ & If $i \le k-2$ and $j = k$, then the first vertex of $F_{i+1,i+2}$. \\
  (8)\tabrow\label{row:beta-ij-K1} & $\beta_{i,j}$ & $K$ & If $(i, j) = (k-1, k)$ then the first half-unit $U^1$ of $K$.\\
  (9)\tabrow\label{row:beta-ij-K2} & $\beta_{i,j}$ & $K$ & All vertices in $\Base{K} \setminus (U^1 \cup U^2)$. \\
\midrule

  (10) \tabrow\label{row:betap-ij-F1} & $\beta'_{i,j}$ & $\mathcal{F}$ & For all $j \le k-1$, the first vertex of $F_{i, j+1}$.\\
  (11) \tabrow\label{row:betap-ij-F2} & $\beta'_{i,j}$ & $\mathcal{F}$ & If $i \le k-2$ and $j = k$, then the first vertex of $F_{i+1,i+2}$ \\
  (12) \tabrow\label{row:betap-ij-D} & $\beta'_{i,j}$ & $\mathcal{D}$ & The rightmost vertex of $D_{i,j}$.\\
  (13) \tabrow\label{row:betap-ij-K1} & $\beta'_{i,j}$ & $K$ & If $(i, j) = (k-1, k)$ then the first half-unit $U^1$ of $K$. \\
  (14) \tabrow\label{row:betap-ij-K2} & $\beta'_{i,j}$ & $K$ & All vertices in $\Base{K} \setminus (U^1 \cup U^2)$. \\
\bottomrule
\end{tabular}
\caption{\combchange{Base-vertex neighbours of the modules \(\beta_i\) (\(i\in[k]\)) and \(\beta_{i,j},\beta'_{i,j}\) (\(1\le i<j\le k\)) in \(T_1\). The sets \(S_i,S_{i,j}\) contain first Sidon endpoints, which have no spokes; second endpoints have no neighbours in these modules.}}
\label{tab:t1-beta-adjacencies1}
\end{table}

\begin{table}[!htb]
\centering
\small
\setcounter{tabrow}{0}
\renewcommand{\arraystretch}{1.12}
\setlength{\tabcolsep}{4pt}
\begin{tabular}{p{0.05\linewidth} p{0.05\linewidth} p{0.08\linewidth}  p{0.75\linewidth}}
\toprule
 & & \textbf{Comb} & \textbf{Adjacent Vertices / Sets} \\
\midrule

  (1)\tabrow{\label{row:alpha-A1}} & $\alpha_{i,j}$ & $\mathcal{A}$ & For all \(i < j\), the first half-unit $U^1$ of the $i^{th}$ unit of all the standard blocks in $A_j$. \\
  (2)\tabrow{\label{row:alpha-A2}} & $\alpha_{i,j}$ & $\mathcal{A}$ & For all \(i < j\), the first half-unit $U^1$ of the $(j - 1)^{th}$ unit of all the standard blocks in $A_i$.  \\
  (3)\tabrow{\label{row:alpha-F}} & $\alpha_{i,j}$ & $\mathcal{F}$ & The first half-unit $U^1$ of all standard units in $F_{i,j}$ (excluding the padding unit). \\
  (4)\tabrow{\label{row:alpha-D1}} & $\alpha_{i,j}$ & $\mathcal{D}$ & The first half-unit $U^1$ of all $N$ units in $D_{i,j}$. \\
  (5)\tabrow{\label{row:alpha-D2}} & $\alpha_{i,j}$ & $\mathcal{D}$ & The rightmost vertex of $D_{i,j}$. \\
\midrule

  (6)\tabrow{\label{row:alphap-A1}} & $\alpha'_{i,j}$ & $\mathcal{A}$ & For all \(i < j\), the first half-unit $U^1_i$ of the padding unit of $A_i$. \\
  (7)\tabrow{\label{row:alphap-A2}} & $\alpha'_{i,j}$ & $\mathcal{A}$ & For all \(i < j\), the second vertex \(v_j\) and the second half-unit $U^2_j$ of the padding unit of $A_j$. \\
  (8)\tabrow{\label{row:alphap-A3}} & $\alpha'_{i,j}$ & $\mathcal{A}$ & For all \(i < j\), the second vertex \(v_i\) and the second half-unit $U^2_i$ of the padding unit of $A_i$. \\
  (9)\tabrow{\label{row:alphap-A4}} & $\alpha'_{i,j}$& $\mathcal{A}$ & For all \(i < \ell\) and \(j \neq \ell\), all the base vertices of \(A_{\ell}\) except \combchange{the endpoints \(S_{\ell}\cup S_{\ell}^+\) of the Sidon edges} and the leftmost vertex \(u_{\ell}\). \\
  (10)\tabrow{\label{row:alphap-A5}} & $\alpha'_{i,j}$ & $\mathcal{A}$ & For all \(\ell \in [k-1]\) with \(\ell \neq j-1\), the first half-unit $U^1$ of the $\ell$-th unit of every standard block of $A_i$. \\
  (11)\tabrow{\label{row:alphap-A6}} & $\alpha'_{i,j}$ & $\mathcal{A}$ & The second half-unit $U^2$ of every unit (all \(\ell \in [k-1]\)) of every standard block of $A_i$. \\
  (12)\tabrow{\label{row:alphap-A7}} & $\alpha'_{i,j}$ & $\mathcal{A}$ & For all \(\ell \in [k-1]\) with \(\ell \neq i\), the first half-unit $U^1$ of the $\ell$-th unit of every standard block of $A_j$. \\
  (13)\tabrow{\label{row:alphap-A8}} & $\alpha'_{i,j}$ & $\mathcal{A}$ & The second half-unit $U^2$ of every unit (all \(\ell \in [k-1]\)) of every standard block of $A_j$. \\
  (14)\tabrow{\label{row:alphap-F1}} & $\alpha'_{i,j}$& $\mathcal{F}$ & For all \combchange{\(1\le i'<j'\le k\) with \((i',j')\le_{\mathrm{lex}}(i,j)\)}, the padding unit $U_{i',j'} \setminus \{u\}$ of $F_{i',j'}$, here \(u\) is the first vertex of \(U_{i',j'}\).\\
  (15)\tabrow{\label{row:alphap-F2}} & $\alpha'_{i,j}$ & $\mathcal{F}$ & \combchange{First endpoints $S_{i,j}$ of the Sidon edges of $F_{i,j}$.} \\
  (16)\tabrow{\label{row:alphap-F3}} & $\alpha'_{i,j}$ & $\mathcal{F}$ & The second half-unit $U^2$ of all units in $F_{i,j}$ (excluding the padding unit). \\
  (17)\tabrow{\label{row:alphap-F4}} & $\alpha'_{i,j}$ & $\mathcal{F}$ & For all \combchange{\(1\le i'<j'\le k\) with \((i',j')<_{\mathrm{lex}}(i,j)\)}, both half-units $U^1$ and $U^2$ of all units (excluding padding) in $F_{i',j'}$.\\
  (18)\tabrow{\label{row:alphap-D1}} & $\alpha'_{i,j}$ & $\mathcal{D}$ & The second half-unit $U^2$ of all $N$ units in $D_{i,j}$. \\
  (19)\tabrow{\label{row:alphap-D2}} & $\alpha'_{i,j}$ & $\mathcal{D}$ & \combchange{The rightmost vertex of $D_{i,j}$ is not adjacent to this module.} \\
  \combchange{(20)}\tabrow{\label{row:alphap-A-sidon-second}} & $\alpha'_{i,j}$ & $\mathcal{A}$ & \combchange{For all $\ell\in[k]$ with $i\le\ell$, all second endpoints $S_\ell^+$ of the Sidon edges of $A_\ell$.} \\
  \combchange{(21)}\tabrow{\label{row:alphap-F-sidon-second}} & $\alpha'_{i,j}$ & $\mathcal{F}$ & \combchange{For all $a<b$ with $(a,b)\le_{\mathrm{lex}}(i,j)$, all second endpoints $S_{a,b}^+$ of the Sidon edges of $F_{a,b}$.} \\
  \combchange{(22)}\tabrow{\label{row:alphap-K}} & $\alpha'_{i,j}$ & $K$ & \combchange{All vertices in $\Base{K}\setminus(U^1\cup U^2)$.} \\
\bottomrule
\end{tabular}
\caption{\combchange{Base-vertex neighbours of \(\alpha_{i,j},\alpha'_{i,j}\) in \(T_1\), for \(1\le i<j\le k\). The sets \(S_i,S_{i,j}\) and \(S_i^+,S_{i,j}^+\) denote first and second Sidon endpoints, respectively; Rows~\ref{row:alphap-A-sidon-second} and~\ref{row:alphap-F-sidon-second} give the latter's neighbours. The order \(\le_{\mathrm{lex}}\) is lexicographic.}}
\label{tab:t1-beta-adjacencies2}
\end{table}

\begin{figure}[!htb]
\centering
\begingroup
\renewcommand{\arraystretch}{1.05}
\begin{tikzpicture}[x=1cm,y=1cm,every node/.style={font=\scriptsize},
    vtx/.style={circle,fill=black,minimum size=3pt,inner sep=0pt}]
\node[font=\small\bfseries] at (1.5,0.9) {Padding unit};
\node[font=\small\bfseries] at (8.6,0.9) {Standard block};
\begin{scope}[yshift=0cm]
\node[anchor=east,font=\small] at (-0.55,-0.2) {$A_1$};
\fill[red!15,rounded corners=2pt] (-0.08,-0.08) rectangle (1.08,0.08);
\fill[green!15,rounded corners=2pt] (1.92,-0.08) rectangle (3.08,0.08);
\draw (0,0)--(3,0);
\node[anchor=south,font=\tiny] at (0.5,0.13) {first half-unit};
\node[anchor=south,font=\tiny] at (2.5,0.13) {second half-unit};
\foreach \x in {0,1,2,3} \node[vtx] at (\x,0) {};
\node[anchor=north,inner sep=1pt,font=\tiny] (pad10) at (0.5,-0.42) {$\begin{bmatrix}\alpha'_{1,2} \\ \alpha'_{1,3} \\ \alpha'_{1,4}\end{bmatrix}$};
\draw[gray!65,densely dashed] (0,-0.07)--(pad10.north);
\draw[gray!65,densely dashed] (1,-0.07)--(pad10.north);
\node[anchor=north,inner sep=1pt,font=\tiny] (pad11) at (2.5,-0.42) {$\begin{bmatrix}\alpha'_{1,2} \\ \alpha'_{1,3} \\ \alpha'_{1,4}\end{bmatrix}$};
\draw[gray!65,densely dashed] (2,-0.07)--(pad11.north);
\draw[gray!65,densely dashed] (3,-0.07)--(pad11.north);
\draw (4.8,0)--(12.4,0);
\fill[red!15,rounded corners=2pt] (4.72,-0.08) rectangle (6.88,0.08);
\node[anchor=south,font=\tiny] at (5.80,0.13) {first unit};
\node[vtx] at (4.80,0) {};
\node[vtx] at (5.40,0) {};
\node[vtx] at (6.20,0) {};
\node[vtx] at (6.80,0) {};
\node[anchor=north,inner sep=1pt,font=\tiny] (std100) at (5.10,-0.42) {$\begin{bmatrix}\hlm{\alpha_{1,2}} \\ \alpha'_{1,3} \\ \alpha'_{1,4}\end{bmatrix}$};
\draw[gray!65,densely dashed] (4.80,-0.07)--(std100.north);
\draw[gray!65,densely dashed] (5.40,-0.07)--(std100.north);
\node[anchor=north,inner sep=1pt,font=\tiny] (std101) at (6.50,-0.42) {$\begin{bmatrix}\alpha'_{1,2} \\ \alpha'_{1,3} \\ \alpha'_{1,4}\end{bmatrix}$};
\draw[gray!65,densely dashed] (6.20,-0.07)--(std101.north);
\draw[gray!65,densely dashed] (6.80,-0.07)--(std101.north);
\fill[green!15,rounded corners=2pt] (7.52,-0.08) rectangle (9.68,0.08);
\node[anchor=south,font=\tiny] at (8.60,0.13) {second unit};
\node[vtx] at (7.60,0) {};
\node[vtx] at (8.20,0) {};
\node[vtx] at (9.00,0) {};
\node[vtx] at (9.60,0) {};
\node[anchor=north,inner sep=1pt,font=\tiny] (std110) at (7.90,-0.42) {$\begin{bmatrix}\alpha'_{1,2} \\ \hlm{\alpha_{1,3}} \\ \alpha'_{1,4}\end{bmatrix}$};
\draw[gray!65,densely dashed] (7.60,-0.07)--(std110.north);
\draw[gray!65,densely dashed] (8.20,-0.07)--(std110.north);
\node[anchor=north,inner sep=1pt,font=\tiny] (std111) at (9.30,-0.42) {$\begin{bmatrix}\alpha'_{1,2} \\ \alpha'_{1,3} \\ \alpha'_{1,4}\end{bmatrix}$};
\draw[gray!65,densely dashed] (9.00,-0.07)--(std111.north);
\draw[gray!65,densely dashed] (9.60,-0.07)--(std111.north);
\fill[blue!15,rounded corners=2pt] (10.32,-0.08) rectangle (12.48,0.08);
\node[anchor=south,font=\tiny] at (11.40,0.13) {third unit};
\node[vtx] at (10.40,0) {};
\node[vtx] at (11.00,0) {};
\node[vtx] at (11.80,0) {};
\node[vtx] at (12.40,0) {};
\node[anchor=north,inner sep=1pt,font=\tiny] (std120) at (10.70,-0.42) {$\begin{bmatrix}\alpha'_{1,2} \\ \alpha'_{1,3} \\ \hlm{\alpha_{1,4} }\end{bmatrix}$};
\draw[gray!65,densely dashed] (10.40,-0.07)--(std120.north);
\draw[gray!65,densely dashed] (11.00,-0.07)--(std120.north);
\node[anchor=north,inner sep=1pt,font=\tiny] (std121) at (12.10,-0.42) {$\begin{bmatrix}\alpha'_{1,2} \\ \alpha'_{1,3} \\ \alpha'_{1,4}\end{bmatrix}$};
\draw[gray!65,densely dashed] (11.80,-0.07)--(std121.north);
\draw[gray!65,densely dashed] (12.40,-0.07)--(std121.north);
\end{scope}
\begin{scope}[yshift=-2cm]
\node[anchor=east,font=\small] at (-0.55,-0.2) {$A_2$};
\fill[red!15,rounded corners=2pt] (-0.08,-0.08) rectangle (1.08,0.08);
\fill[green!15,rounded corners=2pt] (1.92,-0.08) rectangle (3.08,0.08);
\draw (0,0)--(3,0);
\node[anchor=south,font=\tiny] at (0.5,0.13) {first half-unit};
\node[anchor=south,font=\tiny] at (2.5,0.13) {second half-unit};
\foreach \x in {0,1,2,3} \node[vtx] at (\x,0) {};
\node[anchor=north,inner sep=1pt,font=\tiny] (pad20) at (0,-0.42) {$\begin{bmatrix}\beta_1 \\ \alpha'_{2,3} \\ \alpha'_{2,4}\end{bmatrix}$};
\draw[gray!65,densely dashed] (0,-0.07)--(pad20.north);
\node[anchor=north,inner sep=1pt,font=\tiny] (pad21) at (2,-0.42) {$\begin{bmatrix}\alpha'_{1,2} \\ \alpha'_{1,3} \\ \alpha'_{1,4} \\ \alpha'_{2,3} \\ \alpha'_{2,4}\end{bmatrix}$};
\draw[gray!65,densely dashed] (1,-0.07)--(pad21.north);
\draw[gray!65,densely dashed] (2,-0.07)--(pad21.north);
\draw[gray!65,densely dashed] (3,-0.07)--(pad21.north);
\draw (4.8,0)--(12.4,0);
\fill[red!15,rounded corners=2pt] (4.72,-0.08) rectangle (6.88,0.08);
\node[anchor=south,font=\tiny] at (5.80,0.13) {first unit};
\node[vtx] at (4.80,0) {};
\node[vtx] at (5.40,0) {};
\node[vtx] at (6.20,0) {};
\node[vtx] at (6.80,0) {};
\node[anchor=north,inner sep=1pt,font=\tiny] (std200) at (5.10,-0.42) {$\begin{bmatrix}\hlm{\alpha_{1,2}} \\ \alpha'_{1,3}\\ \alpha'_{1,4} \\ \alpha'_{2,3} \\ \alpha'_{2,4}\end{bmatrix}$};
\draw[gray!65,densely dashed] (4.80,-0.07)--(std200.north);
\draw[gray!65,densely dashed] (5.40,-0.07)--(std200.north);
\node[anchor=north,inner sep=1pt,font=\tiny] (std201) at (6.50,-0.42) {$\begin{bmatrix}\alpha'_{1,2} \\ \alpha'_{1,3}\\ \alpha'_{1,4} \\ \alpha'_{2,3} \\ \alpha'_{2,4}\end{bmatrix}$};
\draw[gray!65,densely dashed] (6.20,-0.07)--(std201.north);
\draw[gray!65,densely dashed] (6.80,-0.07)--(std201.north);
\fill[green!15,rounded corners=2pt] (7.52,-0.08) rectangle (9.68,0.08);
\node[anchor=south,font=\tiny] at (8.60,0.13) {second unit};
\node[vtx] at (7.60,0) {};
\node[vtx] at (8.20,0) {};
\node[vtx] at (9.00,0) {};
\node[vtx] at (9.60,0) {};
\node[anchor=north,inner sep=1pt,font=\tiny] (std210) at (7.90,-0.42) {$\begin{bmatrix}\alpha'_{1,2} \\ \alpha'_{1,3}\\ \alpha'_{1,4} \\ \hlm{\alpha_{2,3}} \\ \alpha'_{2,4}\end{bmatrix}$};
\draw[gray!65,densely dashed] (7.60,-0.07)--(std210.north);
\draw[gray!65,densely dashed] (8.20,-0.07)--(std210.north);
\node[anchor=north,inner sep=1pt,font=\tiny] (std211) at (9.30,-0.42) {$\begin{bmatrix}\alpha'_{1,2} \\ \alpha'_{1,3}\\ \alpha'_{1,4} \\ \alpha'_{2,3} \\ \alpha'_{2,4}\end{bmatrix}$};
\draw[gray!65,densely dashed] (9.00,-0.07)--(std211.north);
\draw[gray!65,densely dashed] (9.60,-0.07)--(std211.north);
\fill[blue!15,rounded corners=2pt] (10.32,-0.08) rectangle (12.48,0.08);
\node[anchor=south,font=\tiny] at (11.40,0.13) {third unit};
\node[vtx] at (10.40,0) {};
\node[vtx] at (11.00,0) {};
\node[vtx] at (11.80,0) {};
\node[vtx] at (12.40,0) {};
\node[anchor=north,inner sep=1pt,font=\tiny] (std220) at (10.70,-0.42) {$\begin{bmatrix}\alpha'_{1,2} \\ \alpha'_{1,3}\\ \alpha'_{1,4} \\ \alpha'_{2,3} \\ \hlm{\alpha_{2,4} }\end{bmatrix}$};
\draw[gray!65,densely dashed] (10.40,-0.07)--(std220.north);
\draw[gray!65,densely dashed] (11.00,-0.07)--(std220.north);
\node[anchor=north,inner sep=1pt,font=\tiny] (std221) at (12.10,-0.42) {$\begin{bmatrix}\alpha'_{1,2} \\ \alpha'_{1,3}\\ \alpha'_{1,4} \\ \alpha'_{2,3} \\ \alpha'_{2,4}\end{bmatrix}$};
\draw[gray!65,densely dashed] (11.80,-0.07)--(std221.north);
\draw[gray!65,densely dashed] (12.40,-0.07)--(std221.north);
\end{scope}
\begin{scope}[yshift=-4.5cm]
\node[anchor=east,font=\small] at (-0.55,-0.2) {$A_3$};
\fill[red!15,rounded corners=2pt] (-0.08,-0.08) rectangle (1.08,0.08);
\fill[green!15,rounded corners=2pt] (1.92,-0.08) rectangle (3.08,0.08);
\draw (0,0)--(3,0);
\node[anchor=south,font=\tiny] at (0.5,0.13) {first half-unit};
\node[anchor=south,font=\tiny] at (2.5,0.13) {second half-unit};
\foreach \x in {0,1,2,3} \node[vtx] at (\x,0) {};
\node[anchor=north,inner sep=1pt,font=\tiny] (pad30) at (0,-0.42) {$\begin{bmatrix}\beta_2 \\ \alpha'_{3,4}\end{bmatrix}$};
\draw[gray!65,densely dashed] (0,-0.07)--(pad30.north);
\node[anchor=north,inner sep=1pt,font=\tiny] (pad31) at (2,-0.42) {$\begin{bmatrix}\alpha'_{1,2} \\ \alpha'_{1,3} \\ \alpha'_{1,4} \\ \alpha'_{2,3} \\ \alpha'_{2,4} \\ \alpha'_{3,4}\end{bmatrix}$};
\draw[gray!65,densely dashed] (1,-0.07)--(pad31.north);
\draw[gray!65,densely dashed] (2,-0.07)--(pad31.north);
\draw[gray!65,densely dashed] (3,-0.07)--(pad31.north);
\draw (4.8,0)--(12.4,0);
\fill[red!15,rounded corners=2pt] (4.72,-0.08) rectangle (6.88,0.08);
\node[anchor=south,font=\tiny] at (5.80,0.13) {first unit};
\node[vtx] at (4.80,0) {};
\node[vtx] at (5.40,0) {};
\node[vtx] at (6.20,0) {};
\node[vtx] at (6.80,0) {};
\node[anchor=north,inner sep=1pt,font=\tiny] (std300) at (5.10,-0.42) {$\begin{bmatrix}\alpha'_{1,2} \\ \hlm{\alpha_{1,3}} \\ \alpha'_{1,4}\\ \alpha'_{2,3} \\ \alpha'_{2,4} \\ \alpha'_{3,4}\end{bmatrix}$};
\draw[gray!65,densely dashed] (4.80,-0.07)--(std300.north);
\draw[gray!65,densely dashed] (5.40,-0.07)--(std300.north);
\node[anchor=north,inner sep=1pt,font=\tiny] (std301) at (6.50,-0.42) {$\begin{bmatrix}\alpha'_{1,2} \\ \alpha'_{1,3} \\ \alpha'_{1,4} \\ \alpha'_{2,3} \\ \alpha'_{2,4} \\ \alpha'_{3,4}\end{bmatrix}$};
\draw[gray!65,densely dashed] (6.20,-0.07)--(std301.north);
\draw[gray!65,densely dashed] (6.80,-0.07)--(std301.north);
\fill[green!15,rounded corners=2pt] (7.52,-0.08) rectangle (9.68,0.08);
\node[anchor=south,font=\tiny] at (8.60,0.13) {second unit};
\node[vtx] at (7.60,0) {};
\node[vtx] at (8.20,0) {};
\node[vtx] at (9.00,0) {};
\node[vtx] at (9.60,0) {};
\node[anchor=north,inner sep=1pt,font=\tiny] (std310) at (7.90,-0.42) {$\begin{bmatrix}\alpha'_{1,2} \\ \alpha'_{1,3} \\ \alpha'_{1,4}\\ \hlm{\alpha_{2,3}} \\ \alpha'_{2,4} \\ \alpha'_{3,4}\end{bmatrix}$};
\draw[gray!65,densely dashed] (7.60,-0.07)--(std310.north);
\draw[gray!65,densely dashed] (8.20,-0.07)--(std310.north);
\node[anchor=north,inner sep=1pt,font=\tiny] (std311) at (9.30,-0.42) {$\begin{bmatrix}\alpha'_{1,2} \\ \alpha'_{1,3} \\ \alpha'_{1,4} \\ \alpha'_{2,3} \\ \alpha'_{2,4} \\ \alpha'_{3,4}\end{bmatrix}$};
\draw[gray!65,densely dashed] (9.00,-0.07)--(std311.north);
\draw[gray!65,densely dashed] (9.60,-0.07)--(std311.north);
\fill[blue!15,rounded corners=2pt] (10.32,-0.08) rectangle (12.48,0.08);
\node[anchor=south,font=\tiny] at (11.40,0.13) {third unit};
\node[vtx] at (10.40,0) {};
\node[vtx] at (11.00,0) {};
\node[vtx] at (11.80,0) {};
\node[vtx] at (12.40,0) {};
\node[anchor=north,inner sep=1pt,font=\tiny] (std320) at (10.70,-0.42) {$\begin{bmatrix}\alpha'_{1,2} \\ \alpha'_{1,3} \\ \alpha'_{1,4}\\ \alpha'_{2,3} \\ \alpha'_{2,4} \\ \hlm{\alpha_{3,4}}\end{bmatrix}$};
\draw[gray!65,densely dashed] (10.40,-0.07)--(std320.north);
\draw[gray!65,densely dashed] (11.00,-0.07)--(std320.north);
\node[anchor=north,inner sep=1pt,font=\tiny] (std321) at (12.10,-0.42) {$\begin{bmatrix}\alpha'_{1,2} \\ \alpha'_{1,3} \\ \alpha'_{1,4} \\ \alpha'_{2,3} \\ \alpha'_{2,4} \\ \alpha'_{3,4}\end{bmatrix}$};
\draw[gray!65,densely dashed] (11.80,-0.07)--(std321.north);
\draw[gray!65,densely dashed] (12.40,-0.07)--(std321.north);
\end{scope}
\begin{scope}[yshift=-7.45cm]
\node[anchor=east,font=\small] at (-0.55,-0.2) {$A_4$};
\fill[red!15,rounded corners=2pt] (-0.08,-0.08) rectangle (1.08,0.08);
\fill[green!15,rounded corners=2pt] (1.92,-0.08) rectangle (3.08,0.08);
\draw (0,0)--(3,0);
\node[anchor=south,font=\tiny] at (0.5,0.13) {first half-unit};
\node[anchor=south,font=\tiny] at (2.5,0.13) {second half-unit};
\foreach \x in {0,1,2,3} \node[vtx] at (\x,0) {};
\node[anchor=north,inner sep=1pt,font=\tiny] (pad40) at (0,-0.42) {$\begin{bmatrix}\beta_3\end{bmatrix}$};
\draw[gray!65,densely dashed] (0,-0.07)--(pad40.north);
\node[anchor=north,inner sep=1pt,font=\tiny] (pad41) at (2,-0.42) {$\begin{bmatrix}\alpha'_{1,2} \\ \alpha'_{1,3} \\ \alpha'_{1,4} \\ \alpha'_{2,3} \\ \alpha'_{2,4} \\ \alpha'_{3,4}\end{bmatrix}$};
\draw[gray!65,densely dashed] (1,-0.07)--(pad41.north);
\draw[gray!65,densely dashed] (2,-0.07)--(pad41.north);
\draw[gray!65,densely dashed] (3,-0.07)--(pad41.north);
\draw (4.8,0)--(12.4,0);
\fill[red!15,rounded corners=2pt] (4.72,-0.08) rectangle (6.88,0.08);
\node[anchor=south,font=\tiny] at (5.80,0.13) {first unit};
\node[vtx] at (4.80,0) {};
\node[vtx] at (5.40,0) {};
\node[vtx] at (6.20,0) {};
\node[vtx] at (6.80,0) {};
\node[anchor=north,inner sep=1pt,font=\tiny] (std400) at (5.10,-0.42) {$\begin{bmatrix}\alpha'_{1,2} \\ \alpha'_{1,3} \\ \hlm{\alpha_{1,4}}\\ \alpha'_{2,3} \\ \alpha'_{2,4} \\ \alpha'_{3,4}\end{bmatrix}$};
\draw[gray!65,densely dashed] (4.80,-0.07)--(std400.north);
\draw[gray!65,densely dashed] (5.40,-0.07)--(std400.north);
\node[anchor=north,inner sep=1pt,font=\tiny] (std401) at (6.50,-0.42) {$\begin{bmatrix}\alpha'_{1,2} \\ \alpha'_{1,3} \\ \alpha'_{1,4} \\ \alpha'_{2,3} \\ \alpha'_{2,4} \\ \alpha'_{3,4}\end{bmatrix}$};
\draw[gray!65,densely dashed] (6.20,-0.07)--(std401.north);
\draw[gray!65,densely dashed] (6.80,-0.07)--(std401.north);
\fill[green!15,rounded corners=2pt] (7.52,-0.08) rectangle (9.68,0.08);
\node[anchor=south,font=\tiny] at (8.60,0.13) {second unit};
\node[vtx] at (7.60,0) {};
\node[vtx] at (8.20,0) {};
\node[vtx] at (9.00,0) {};
\node[vtx] at (9.60,0) {};
\node[anchor=north,inner sep=1pt,font=\tiny] (std410) at (7.90,-0.42) {$\begin{bmatrix}\alpha'_{1,2} \\ \alpha'_{1,3} \\ \alpha'_{1,4}\\ \alpha'_{2,3} \\ \hlm{\alpha_{2,4}} \\ \alpha'_{3,4}\end{bmatrix}$};
\draw[gray!65,densely dashed] (7.60,-0.07)--(std410.north);
\draw[gray!65,densely dashed] (8.20,-0.07)--(std410.north);
\node[anchor=north,inner sep=1pt,font=\tiny] (std411) at (9.30,-0.42) {$\begin{bmatrix}\alpha'_{1,2} \\ \alpha'_{1,3} \\ \alpha'_{1,4} \\ \alpha'_{2,3} \\ \alpha'_{2,4} \\ \alpha'_{3,4}\end{bmatrix}$};
\draw[gray!65,densely dashed] (9.00,-0.07)--(std411.north);
\draw[gray!65,densely dashed] (9.60,-0.07)--(std411.north);
\fill[blue!15,rounded corners=2pt] (10.32,-0.08) rectangle (12.48,0.08);
\node[anchor=south,font=\tiny] at (11.40,0.13) {third unit};
\node[vtx] at (10.40,0) {};
\node[vtx] at (11.00,0) {};
\node[vtx] at (11.80,0) {};
\node[vtx] at (12.40,0) {};
\node[anchor=north,inner sep=1pt,font=\tiny] (std420) at (10.70,-0.42) {$\begin{bmatrix}\alpha'_{1,2} \\ \alpha'_{1,3} \\ \alpha'_{1,4}\\ \alpha'_{2,3} \\ \alpha'_{2,4} \\ \hlm{\alpha_{3,4} }\end{bmatrix}$};
\draw[gray!65,densely dashed] (10.40,-0.07)--(std420.north);
\draw[gray!65,densely dashed] (11.00,-0.07)--(std420.north);
\node[anchor=north,inner sep=1pt,font=\tiny] (std421) at (12.10,-0.42) {$\begin{bmatrix}\alpha'_{1,2} \\ \alpha'_{1,3} \\ \alpha'_{1,4} \\ \alpha'_{2,3} \\ \alpha'_{2,4} \\ \alpha'_{3,4}\end{bmatrix}$};
\draw[gray!65,densely dashed] (11.80,-0.07)--(std421.north);
\draw[gray!65,densely dashed] (12.40,-0.07)--(std421.north);
\end{scope}
\end{tikzpicture}
\endgroup
\caption{\combchange{Modules complete to padding-unit vertices (left) and standard-block vertices (right) of \(A_1,\ldots,A_4\), for \(k=4\). Dashed lines link vertices to shared lists; yellow marks unprimed \(\alpha\)-modules.}}
\label{fig:modules-A}
\end{figure}
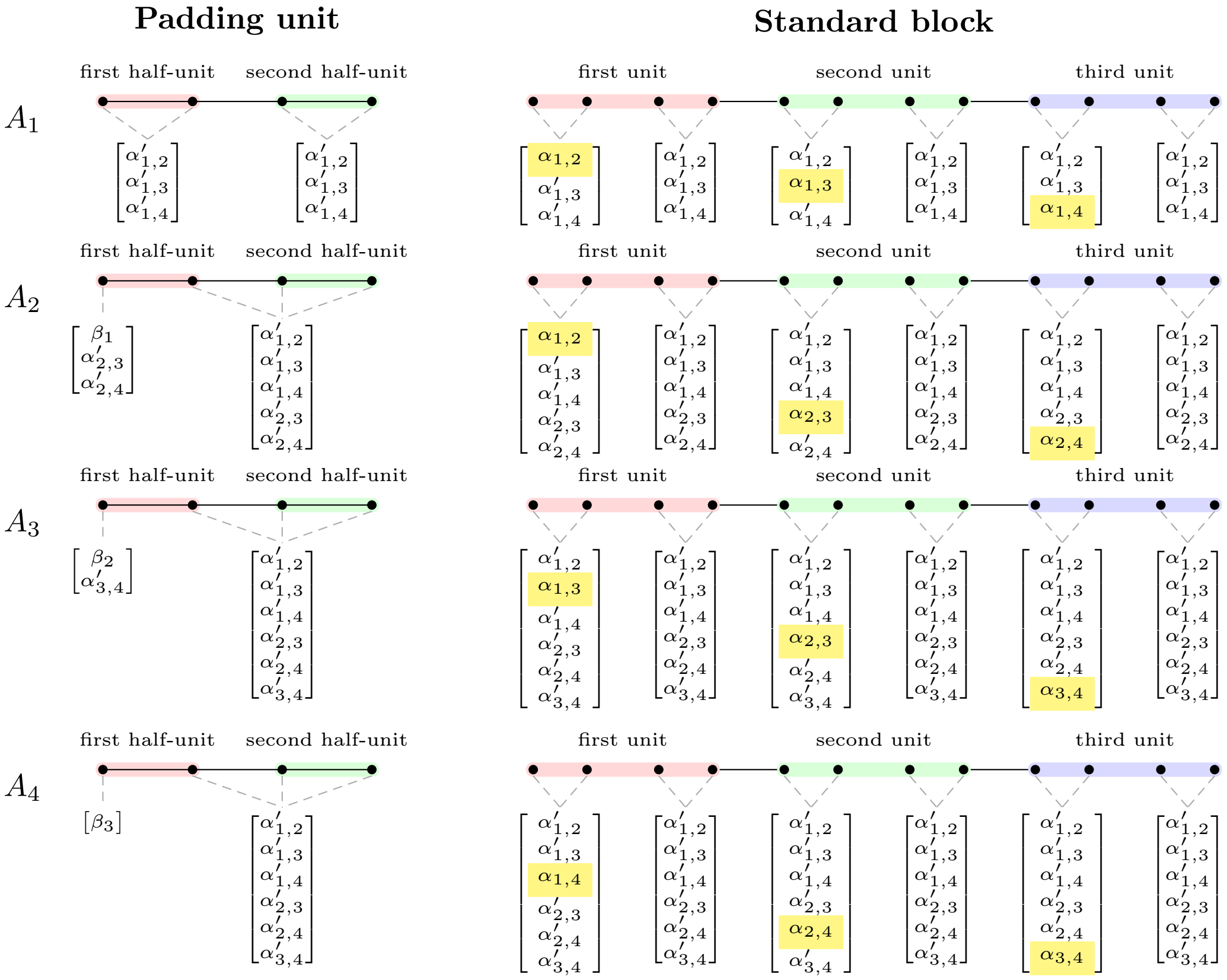

\paragraph{Modules for combs in $\calA$.}\label{para:tok-A-i}
Recall that for $i\in [k]$, the comb \(A_i\) in \(\calA\) consists of padding unit \(U_i\), \combchange{Sidon edges} corresponding to vertices in part \(V_i\),
and segments separating these \combchange{Sidon edges}.
\combchange{We denote the sets of their first and second endpoints by \(S_i\) and \(S_i^+\), respectively.} 
We add the following edges.
\begin{enumerate}[label=\textbf{(\roman*)},ref=\textbf{(\roman*)}]
    \item \label{item:module-a-sidon} \combchange{\emph{Sidon Edges:}} Make every vertex in $S_i$ complete to the module $\beta_i$.
    \combchange{Make every vertex in $S_i^+$ complete to each module $\alpha'_{a,b}$ with $1\le a<b\le k$ and $a\le i$. These are the only neighbours in $T_1$ of the respective endpoints.} 
    We say a vertex is complete to a set of vertices if it is adjacent with every vertex in the set. 
    
    \item \label{item:module-a-padding} \emph{Padding Unit:} Consider the padding unit $U_i$ of $A_i$, with $U^1_i = \{u_i, v_i\}$ as its first half-unit and $U^2_i$ as its second half-unit. 
    Let $u_i$ be the leftmost vertex of $A_i$, which makes $v_i$ the second base vertex from the left.
    \begin{enumerate}
        \item If $i > 1$, make $u_i$ complete to the module $\beta_{i-1}$.         \item \label{item-item:module-a-padding-2} Make $U^1_i$ complete to the module ${\alpha'_{i,j}}$ for every $i < j$.
        
        \item \label{item-item:module-a-padding-3} Make $\{v_i\} \cup U^2_i$ complete to the 
        modules \combchange{$\alpha'_{i', i}$ for every $i'<i$, and ${\alpha'_{i,j}}$ for every $i<j$}. 
    \end{enumerate}
    
    \combchange{See the left column of Figure~\ref{fig:modules-A}.}

    \item \label{item:module-a-blocks} \emph{General rule for Base vertices of $A_i$.} 
    \begin{enumerate}
    \item \label{item-item:module-a-blocks-0} For $i' < i$ and $j \neq i$, make all base vertices  of $A_i$, except for \combchange{the endpoints $S_i\cup S_i^+$ of the Sidon edges} and the leftmost vertex $u_i$, complete to the module ${\alpha'_{i',j}}$ whenever \(i' < j\).
    \end{enumerate}
    Consider a standard block, say $Z$, of $A_i$.
    Recall that a standard block contains \((k-1)\) units.
    Let $U$ be the $\ell$-th unit of $Z$ for some \(\ell \in [k-1]\).
    Suppose its half-units are $U^1$ and $U^2$.
    \begin{enumerate}[resume]
       \item \label{item-item:module-a-blocks-1} If \(\ell < i\), make \(U^1\) complete to
       the module \(\alpha_{\ell, i}\), to \(\{\alpha'_{i', i} \mid i' < i \text{ and } i' \neq \ell\}\),
       and to \(\{\alpha'_{i, j} \mid i < j\}\).
       
       \item \label{item-item:module-a-blocks-2} If \(i \le \ell\), make \(U^1\) complete to
       the module \(\alpha_{i, \ell + 1}\), to \(\{\alpha'_{i, j} \mid i < j \text{ and } j \neq \ell + 1\}\),
       and to \(\{\alpha'_{i', i} \mid i' < i\}\).

        \item \label{item-item:module-a-blocks-3} Make $U^2$ complete to the \combchange{modules ${\alpha'_{i',i}}$ for every $i'<i$, and \(\alpha'_{i,j}\) for every $i<j$}. See the right column of Figure~\ref{fig:modules-A}.
    \end{enumerate}
    
\end{enumerate}

\paragraph{Modules for combs in $\calF$.}\label{para:tok-F-ij}
Recall that \(\calF\) contains comb
\(F_{i,j}\) for every \(1 \le i < j \le k\).
Each comb \(F_{i,j}\) consists of padding unit \(U_{i,j}\), \combchange{Sidon edges} corresponding to
edges in \(E_{i,j}\),
and multiple units separating these \combchange{Sidon edges}.
\combchange{We denote the sets of their first and second endpoints by \(S_{i,j}\) and \(S_{i,j}^+\), respectively.} 
For each comb, we add the following edges.
\begin{enumerate}[label=\textbf{(\roman*)},ref=\textbf{(\roman*)},resume]
    \item \label{item:module-f-sidon} \combchange{\emph{Sidon Edges:}}
    Make every vertex in $S_{i,j}$ complete to the modules $\beta_{i,j}$ and $\alpha'_{i,j}$.
    \combchange{Make every vertex in $S_{i,j}^+$ complete to each module $\alpha'_{a,b}$ with $1\le a<b\le k$ and $(i,j)\le_{\mathrm{lex}}(a,b)$.
    Here, $(i,j)\le_{\mathrm{lex}}(a,b)$ means that $i<a$, or $i=a$ and $j\le b$.
    These are the only neighbours in $T_1$ of the respective endpoints.} 
        
    \item \label{item:module-f-padding} \emph{Padding Unit:} Let $U_{i,j}$ be the padding unit of $F_{i,j}$ and $u$ be its first vertex. 
    Here, the first vertex of the padding unit
    and the rest of the padding unit have different adjacencies. 
    \begin{enumerate}
        \item \label{item-item:module-f-padding-1} If \((i, j) = (1, 2)\), make the leftmost vertex of $F_{1,2}$ complete to the module $\beta_k$\footnote{We highlight the use of index \(k\).\label{footnote:index-k}}.
    \end{enumerate}
    \combchange{For the next two rules, we assume that \((i,j)\neq(1,2)\).}
    \begin{enumerate}[resume]
        \item \label{item-item:module-f-padding-2} If \(i + 1 = j\), make the leftmost vertex complete
        to the modules $\beta_{i - 1, k}$ and ${\beta'_{i - 1, k}}$\footref{footnote:index-k}.
        \item \label{item-item:module-f-padding-2b} If \(i + 1 < j\), make the leftmost vertex complete
        to the modules $\beta_{i, j-1}$ and ${\beta'_{i, j-1}}$\footnote{For this and the previous point, it would be helpful to think that the predecessor of \((i, j)\) is \((i, j - 1)\) whenever \(i + 1 < j\)
        but the predecessor of \((i, i+1)\) is \((i - 1, k)\).}.
        \item \label{item-item:module-f-padding-3} \combchange{For every \(1\le i<j\le k\), including \((i,j)=(1,2)\), make $U_{i,j} \setminus \{u\}$ complete to the module ${\alpha'_{i',j'}}$ for every $1\le i'<j'\le k$ such that $(i,j)\le_{\mathrm{lex}}(i',j')$.}    
    \end{enumerate}

    \item \label{item:module-f-others} \emph{Other Units:} Let $U$ be any unit of $F_{i,j}$ other than the padding unit, with first half $U^1$ and second half $U^2$. 
        \begin{enumerate}
            \item \label{item-item:module-f-others-1} Make $U^1$ complete to the module $\alpha_{i,j}$ and $U^2$ complete to the module ${\alpha'_{i,j}}$.
            \item \label{item-item:module-f-others-2} Make both $U^1$ and $U^2$ complete to the module ${\alpha'_{i',j'}}$ for every 
            \combchange{\(1\le i'<j'\le k\) such that \((i,j)<_{\mathrm{lex}}(i',j')\)}.
        \end{enumerate}
\end{enumerate}

See Figure~\ref{fig:modules-F}.

\newcommand{\Fcomb}[6]{%
\begin{tikzpicture}[x=1cm,y=1cm,
    every node/.style={font=\tiny,inner sep=1pt},
    vtx/.style={circle,fill=black,inner sep=1.1pt},
    sid/.style={circle,draw,fill=white,inner sep=2.3pt}]
    \fill[red!20,rounded corners=3pt] (-0.12,-0.11) rectangle (1.77,0.11);
    \fill[green!25,rounded corners=3pt] (2.53,-0.11) rectangle (4.77,0.11);
    \node[anchor=south] at (0.825,0.13) {padding unit};
    \node[anchor=south] at (3.65,0.13) {A unit};
    \draw (0,0)--(4.65,0);
    \draw[densely dotted] (4.65,0)--(5.6,0);
    \ifcombchanges\draw[blue,thick] (5.6,0)--(6.7,0);\else\draw (5.6,0)--(6.7,0);\fi
    \node[anchor=south] at (5.6,0.15) {\combchange{$s$}};
    \node[anchor=south] at (6.7,0.15) {\combchange{$s^+$}};
    \foreach \x in {0,0.55,1.1,1.65,2.65,3.2,4.1,4.65}
        \node[vtx] at (\x,0) {};
    \node[sid] at (5.6,0) {}; \node[vtx] at (5.6,0) {};
    \node[vtx] at (6.7,0) {};
    \node[anchor=north] at (0,-0.27) {$\begin{bmatrix}#1\end{bmatrix}$};
    \node[anchor=north] (padding) at (1.1,-0.27) {$\begin{bmatrix}#2\end{bmatrix}$};
    \node[anchor=north] (first) at (2.925,-0.27) {$\begin{bmatrix}#3\end{bmatrix}$};
    \node[anchor=north] (second) at (4.375,-0.27) {$\begin{bmatrix}#4\end{bmatrix}$};
    \node[anchor=north] at (5.6,-0.27) {$\begin{bmatrix}#5\end{bmatrix}$};
    \node[anchor=north] at (6.7,-0.27) {\combchange{$\begin{bmatrix}#6\end{bmatrix}$}};
    \foreach \x in {0.55,1.1,1.65}
        \draw[gray!65,densely dashed] (\x,-0.08)--(padding.north);
    \foreach \x in {2.65,3.2}
        \draw[gray!65,densely dashed] (\x,-0.08)--(first.north);
    \foreach \x in {4.1,4.65}
        \draw[gray!65,densely dashed] (\x,-0.08)--(second.north);
\end{tikzpicture}}

\newsavebox{\Fcombrowbox}
\newcommand{\Fcombpanel}[1]{%
    \vbox to \dimexpr\ht\Fcombrowbox+\dp\Fcombrowbox\relax{%
        \hbox to \linewidth{\hfil#1\hfil}\vfil}}

\begin{figure}[!htb]
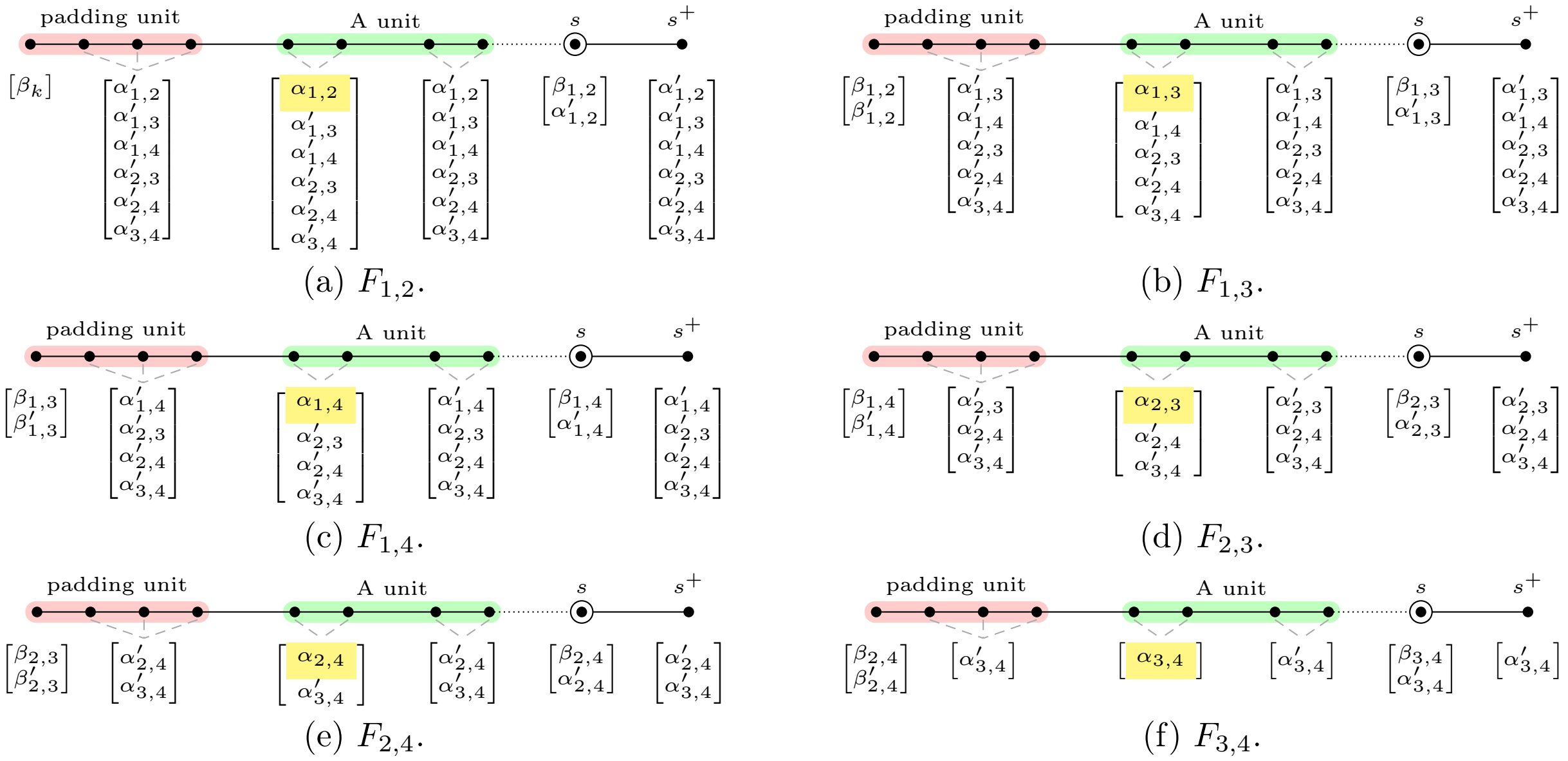

\centering
\captionsetup{skip=5pt}
\captionsetup[subfigure]{skip=2pt}
\sbox{\Fcombrowbox}{%
\Fcomb{\beta_{k}}%
	{\alpha'_{1,2}\\ \alpha'_{1,3}\\ \alpha'_{1,4}\\ \alpha'_{2,3}\\ \alpha'_{2,4}\\ \alpha'_{3,4}}%
	{\hlm{\alpha_{1,2}}\\ \alpha'_{1,3}\\ \alpha'_{1,4}\\ \alpha'_{2,3}\\ \alpha'_{2,4}\\ \alpha'_{3,4}}%
	{\alpha'_{1,2}\\ \alpha'_{1,3}\\ \alpha'_{1,4}\\ \alpha'_{2,3}\\ \alpha'_{2,4}\\ \alpha'_{3,4}}%
	{\beta_{1,2}\\ \alpha'_{1,2}}%
	{\alpha'_{1,2}\\ \alpha'_{1,3}\\ \alpha'_{1,4}\\ \alpha'_{2,3}\\ \alpha'_{2,4}\\ \alpha'_{3,4}}}
\begin{subfigure}[t]{0.49\textwidth}\vspace{0pt}\centering
	\Fcombpanel{\usebox{\Fcombrowbox}}
	\caption{\combchange{$F_{1,2}$.}}
\end{subfigure}\hfill
\begin{subfigure}[t]{0.49\textwidth}\vspace{0pt}\centering
	\Fcombpanel{%
\Fcomb{\beta_{1,2}\\ \beta'_{1,2}}%
	{\alpha'_{1,3}\\ \alpha'_{1,4}\\ \alpha'_{2,3}\\ \alpha'_{2,4}\\ \alpha'_{3,4}}%
	{\hlm{\alpha_{1,3}}\\ \alpha'_{1,4}\\ \alpha'_{2,3}\\ \alpha'_{2,4}\\ \alpha'_{3,4}}%
	{\alpha'_{1,3}\\ \alpha'_{1,4}\\ \alpha'_{2,3}\\ \alpha'_{2,4}\\ \alpha'_{3,4}}%
	{\beta_{1,3}\\ \alpha'_{1,3}}%
	{\alpha'_{1,3}\\ \alpha'_{1,4}\\ \alpha'_{2,3}\\ \alpha'_{2,4}\\ \alpha'_{3,4}}}
	\caption{\combchange{$F_{1,3}$.}}
\end{subfigure}\par\vspace{2pt}
\sbox{\Fcombrowbox}{%
\Fcomb{\beta_{1,3}\\ \beta'_{1,3}}%
	{\alpha'_{1,4}\\ \combchange{\alpha'_{2,3}}\\ \alpha'_{2,4}\\ \alpha'_{3,4}}%
	{\hlm{\alpha_{1,4}}\\ \combchange{\alpha'_{2,3}}\\ \alpha'_{2,4}\\ \alpha'_{3,4}}%
	{\alpha'_{1,4}\\ \combchange{\alpha'_{2,3}}\\ \alpha'_{2,4}\\ \alpha'_{3,4}}%
	{\beta_{1,4}\\ \alpha'_{1,4}}%
	{\alpha'_{1,4}\\ \alpha'_{2,3}\\ \alpha'_{2,4}\\ \alpha'_{3,4}}}
\begin{subfigure}[t]{0.49\textwidth}\vspace{0pt}\centering
	\Fcombpanel{\usebox{\Fcombrowbox}}
	\caption{\combchange{$F_{1,4}$.}}
\end{subfigure}\hfill
\begin{subfigure}[t]{0.49\textwidth}\vspace{0pt}\centering
	\Fcombpanel{%
\Fcomb{\beta_{1,4}\\ \beta'_{1,4}}%
	{\alpha'_{2,3}\\ \alpha'_{2,4}\\ \alpha'_{3,4}}%
	{\hlm{\alpha_{2,3}}\\ \alpha'_{2,4}\\ \alpha'_{3,4}}%
	{\alpha'_{2,3}\\ \alpha'_{2,4}\\ \alpha'_{3,4}}%
	{\beta_{2,3}\\ \alpha'_{2,3}}%
	{\alpha'_{2,3}\\ \alpha'_{2,4}\\ \alpha'_{3,4}}}
	\caption{\combchange{$F_{2,3}$.}}
\end{subfigure}\par\vspace{2pt}
\sbox{\Fcombrowbox}{%
\Fcomb{\beta_{2,3}\\ \beta'_{2,3}}%
	{\alpha'_{2,4}\\ \alpha'_{3,4}}%
	{\hlm{\alpha_{2,4}}\\ \alpha'_{3,4}}%
	{\alpha'_{2,4}\\ \alpha'_{3,4}}%
	{\beta_{2,4}\\ \alpha'_{2,4}}%
	{\alpha'_{2,4}\\ \alpha'_{3,4}}}
\begin{subfigure}[t]{0.49\textwidth}\vspace{0pt}\centering
	\Fcombpanel{\usebox{\Fcombrowbox}}
	\caption{\combchange{$F_{2,4}$.}}
\end{subfigure}\hfill
\begin{subfigure}[t]{0.49\textwidth}\vspace{0pt}\centering
	\Fcombpanel{%
\Fcomb{\beta_{2,4}\\ \beta'_{2,4}}%
	{\alpha'_{3,4}}%
	{\hlm{\alpha_{3,4}}}%
	{\alpha'_{3,4}}%
	{\beta_{3,4}\\ \alpha'_{3,4}}%
	{\alpha'_{3,4}}}
	\caption{\combchange{$F_{3,4}$.}}
\end{subfigure}
\caption{\combchange{Modules complete to base vertices in \(\calF\), for \(k=4\). Dashed lines link vertices to shared lists; dotted lines denote paths with multiple vertices. The final Sidon edge \((s,s^+)\) has no spoke at double-circled \(s\) and a spoke at \(s^+\); their module lists are separate.}}
\label{fig:modules-F}
\end{figure}

\paragraph{Modules adjacent to combs in $\mathcal{D}$.}\label{para:tok-D-ij} 
  For every $1 \le i < j \le k$, 
  the length of comb \(D_{i,j}\) is
  \(4N + 1\). 
  More formally, \(\Base{D_{i,j}}\) is made up
  of \(N\) units and a vertex.
  We consider the rightmost vertex to be the
  vertex which is not part of any unit.
  We add the following edges.
  \begin{enumerate}[label=\textbf{(\roman*)},ref=\textbf{(\roman*)},resume]
    \item \label{item:module-d-unit} For each of these \(N\) units, say $U$, of $\Base{D_{i,j}}$, let $U^1$ and $U^2$ be the first and second half-unit of 
    $U$. 
    Make $U^1$ complete to $\alpha_{i,j}$ and $U^2$ complete to ${\alpha'_{i,j}}$.
    \item \label{item:module-d-right} Make the {rightmost} vertex of $D_{i,j}$ complete to \combchange{$\alpha_{i,j}$ and ${\beta'_{i,j}}$}.
  \end{enumerate}

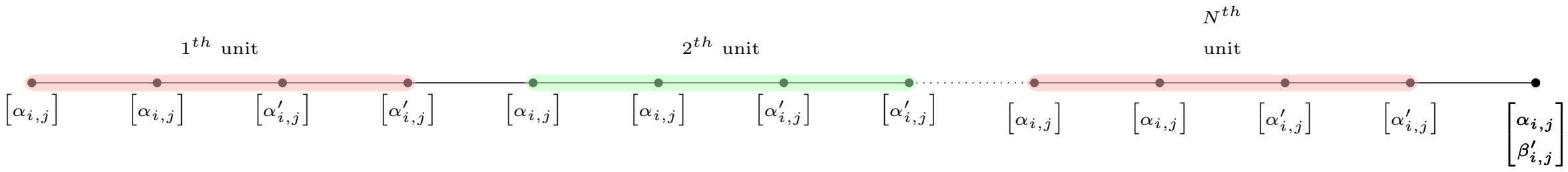
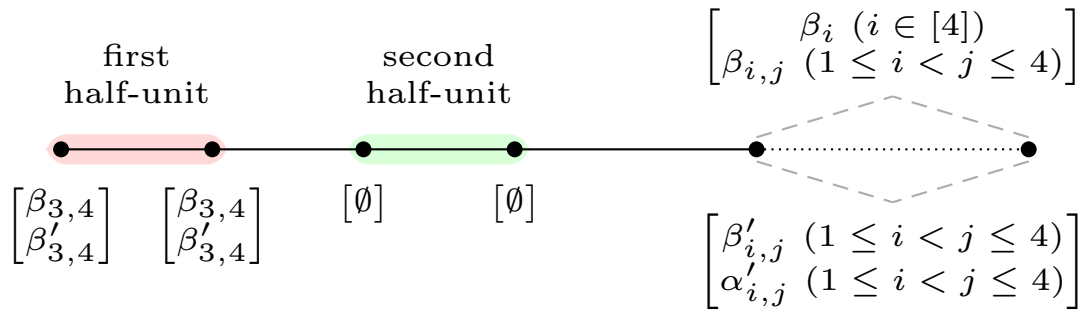
\begin{figure}[!htb]
\centering
\captionsetup[subfigure]{skip=2pt}
\begin{subfigure}{\textwidth}
\centering
\scalebox{0.83}{
  		\begin{tikzpicture}
  			\renewcommand{\arraystretch}{1.5}
  			\draw (0,0) -- (10.5,0); \draw[dotted] (10.5,0) -- (12,0); \draw (12,0) -- (18,0);
  			
  			\foreach [count=\set] \x/\y/\i/\j in {0/1.5/3/4.5, 6/7.5/9/10.5, 12/13.5/15/16.5}
  			{
  				
  				\node[fill=black, circle, minimum size=3pt, inner sep=0pt] at  (\x,0) {};
  				\node[fill=black, circle, minimum size=3pt, inner sep=0pt] at  (\y,0) {};
  				\node[fill=black, circle, minimum size=3pt, inner sep=0pt] at  (\i,0) {};
  				\node[fill=black, circle, minimum size=3pt, inner sep=0pt] at  (\j,0) {};

  				\ifnum\set=3				
  				
  				\fill [red!30, opacity=0.5, rounded corners] (\j+0.1,0.1) rectangle (\x-0.1,-0.1);

  				\node [above] at (\j/2+\x/2, 0.1) {\tiny \begin{tabular}{c}
  						$N^{th}$ \\ unit
  				\end{tabular}};
  				
  				\node[below] at (\x,-0.1) { \tiny $\begin{bmatrix} 
  						\alpha_{i,j} 
  					\end{bmatrix}$};
  				\node[below] at (\y,-0.1) { \tiny $\begin{bmatrix} 
  						\alpha_{i,j} 
  					\end{bmatrix}$};
  				\node[below] at (\i,-0.1) { \tiny $\begin{bmatrix} 
  						\alpha'_{i,j} 
  					\end{bmatrix}$};
  				
  				\node[below] at (\j,-0.1) { \tiny $\begin{bmatrix} 
  						\alpha'_{i,j}
  					\end{bmatrix}$};
  				

  				\else
  				
  				\node [above] at (\j/2+\x/2, 0.1) {\tiny \begin{tabular}{c}
  						$\set^{th}$ unit
  				\end{tabular}};
  				
  				\node[below] at (\x,0) { \tiny $\begin{bmatrix} 
  						\alpha_{i,j} 
  					\end{bmatrix}$};
  				\node[below] at (\y,0) { \tiny $\begin{bmatrix} 
  						\alpha_{i,j}
  					\end{bmatrix}$};
  				\node[below] at (\i,0) { \tiny $\begin{bmatrix} 
  						\alpha'_{i,j} 
  					\end{bmatrix}$};
  				
  				\node[below] at (\j,0) { \tiny $\begin{bmatrix} 
  						\alpha'_{i,j}
  					\end{bmatrix}$};
  				
  				\ifodd\set
  				
  				\fill [red!30, opacity=0.5, rounded corners] (\j+0.1,0.1) rectangle (\x-0.1,-0.1);

  				\else
  				
  				\fill [green!30, opacity=0.5, rounded corners] (\j+0.1,0.1) rectangle (\x-0.1,-0.1);

  				\fi
  				\fi
  				
  				\node[fill=black, circle, minimum size=3pt, inner sep=0pt] at  (18,0) {};
  				\node[below] at (18,-0.1) { \tiny $\begin{bmatrix} 
  						\combchange{\alpha_{i,j}} \\ \combchange{\beta'_{i,j}} 
  					\end{bmatrix}$};
  			}
  	\end{tikzpicture}}
\caption{\combchange{\(D_{i,j}\).}}\label{fig:token-D_i}
\end{subfigure}
\par\smallskip
\begin{subfigure}{\textwidth}
\centering
\begin{tikzpicture}
    \fill[red!30,opacity=0.5,rounded corners] (-0.1,-0.1) rectangle (1.1,0.1);
    \node[above] at (0.5,0.1) {\tiny\begin{tabular}{c}first\\half-unit\end{tabular}};
    \fill[green!30,opacity=0.5,rounded corners] (1.9,-0.1) rectangle (3.1,0.1);
    \node[above] at (2.5,0.1) {\tiny\begin{tabular}{c}second\\half-unit\end{tabular}};

    \draw (0,0)--(4.6,0);
    \draw[densely dotted] (4.6,0)--(6.4,0);
    \foreach \i in {0,1,2,3,4.6,6.4}
        \node[fill=black,circle,minimum size=3pt,inner sep=0pt] at (\i,0) {};

    \foreach \i in {0,1}
        \node[below] at (\i,-0.1) {\tiny$\begin{bmatrix}
            \beta_{3,4}\\\beta'_{3,4}
        \end{bmatrix}$};
    \foreach \i in {2,3}
        \node[below] at (\i,-0.1) {\tiny$\begin{bmatrix}\emptyset\end{bmatrix}$};

    \node[above,inner sep=2pt] (upper) at (5.5,0.35) {\tiny$\begin{bmatrix}
        \beta_i\ (i\in[4])\\
        \beta_{i,j}\ (1\le i<j\le4)
    \end{bmatrix}$};
    \node[below,inner sep=2pt] (lower) at (5.5,-0.35) {\tiny$\begin{bmatrix}
        \beta'_{i,j}\ (1\le i<j\le4)\\
        \combchange{\alpha'_{i,j}\ (1\le i<j\le4)}
    \end{bmatrix}$};
    \foreach \i in {4.6,6.4}{
        \draw[gray!65,densely dashed] (\i,0.08)--(upper.south);
        \draw[gray!65,densely dashed] (\i,-0.08)--(lower.north);
    }
\end{tikzpicture}
\caption{\combchange{\(K\), for \(k=4\).}}\label{fig:finisher-modules}
\end{subfigure}
\caption{\combchange{Modules complete to base vertices of \(D_{i,j}\) and \(K\). Lists apply to the vertices above them; both shared lists in (b) apply to both rightmost vertices. Dotted lines denote paths with multiple vertices.}}
\label{fig:modules-D-K}
\end{figure}

  \combchange{See Figure~\ref{fig:modules-D-K}(\subref{fig:token-D_i}).}

\paragraph{Modules adjacent to comb \(K\).}\label{para-fin-tok}
Recall that \(K\) is a comb with length \(n\).
Starting from left, suppose the first four vertices
on the base of \(K\) are \(u_1, v_1, u_2, v_2\), respectively.
Suppose they constitute half-units \(U^1 = \{u_1, v_1\}\)
and \(U^2 = \{u_2, v_2\}\).
\begin{enumerate}[label=\textbf{(\roman*)},ref=\textbf{(\roman*)},resume]
  \item \label{item:module-K-u1} Make $U^1$ complete to $\beta_{k-1,k}$ and ${\beta'_{k-1,k}}$\footref{footnote:index-k}.
  \item \label{item:module-K-rest} Make every vertex in $\Base{K} \setminus (U^1 \cup U^2)$, complete to \combchange{the modules \(\beta_i\) for every \(i\in[k]\), and \(\beta_{i,j}, {\beta'_{i,j}}, {\alpha'_{i,j}}\) for every \(1\le i<j\le k\)}.
\end{enumerate}
Note that the vertices of $U^2$ are only adjacent to the vertices in \(T_2\) and 
\(T_3\) and not adjacent to 
any vertex in \(T_1\). \combchange{See Figure~\ref{fig:modules-D-K}(\subref{fig:finisher-modules})} for an illustration of the modules complete to the base vertices of $K$ when $k=4$.

\medskip

This concludes the construction of graph \(H\).
The reduction sets \(t = |T| + |T_3|\) and returns \((H, t)\) as a reduced instance.

\subsection{Forward direction}
\label{sub-sec:forward-dir}
In this subsection, we prove that if there is a multicolored clique in \(G\),
then \(H\) admits a bag-connected tree decomposition of width  
\(|T|+|T_3|\), that is, \(|T|\) plus the number of combs in \(\mathcal{B}\).
For clarity, we divide the proof into two parts.
In Section~\ref{subsubsec:path-decom-H}, we show that the graph, say \(H_1\), obtained from \(H\) by deleting all spoke vertices admits a bag-connected path decomposition of width
\(|T|+|T_3|\).
Then, in Section~\ref{subsubsec:tree-decom-H}, we extend this bag-connected path decomposition of \(H_1\) to a bag-connected tree decomposition of \(H\) of the same width.

\subsubsection{Bag-connected path decomposition of \(H_1\)}
\label{subsubsec:path-decom-H}

We begin by recalling the structure of \(H_1\).
The vertex set of \(H_1\) can be partitioned into four sets \(L\), \(R\), \(T\), and \(B\); see Figure~\ref{fig:base-graph}.
Since all spoke vertices have been removed, the set \(B\) contains only base vertices.
The natural arrangement of vertices within each comb induces a linear ordering on the base vertices and base edges of every 
comb \(C \in \mathcal{B}\).
For two vertices $u,v$ of \(C\), we say that 
\(u\) is \emph{to the left of} \(v\) if 
\(u\) lies on the subpath of the base path between \(v\) and the 
\emph{leftmost vertex} of 
\(C\), i.e., the unique vertex of \(C\) adjacent to both vertices of \(L\).
We define the rightmost vertex of a comb in a similar way.
Consider a base edge \(uv\) such that \(u\) is 
left of \(v\). 
We say edge \(uv\) is \emph{to the left of} 
 vertex \(w\) if either \(v =  w\) or
\(v\) is to the left of \(w\).
We say edge \(uv\) is \emph{to the left of edge} \(u'v'\)
if \(u\) is left of \(v\), \(u'\) is left of \(v'\) and
either \(v = u'\) or \(v\) is left of \(u'\).

We first define the skeleton of the desired path decomposition.
Let \(B_L\) and \(B_R\), respectively, consist of the collection of
leftmost and rightmost vertices of every comb in \(\mathcal{B}\).

\begin{definition}[Skeleton of path decomposition and Edge Exploration]\label{def:path-decomp-H1}
\combchange{Let \(\ell=|T|\), and write \(T=\{t_1,\ldots,t_{\ell}\}\),
\(L=\{l_1,\ldots,l_{\ell}\}\), and \(R=\{r_1,\ldots,r_{\ell}\}\),
where \(t_il_i\) and \(t_ir_i\) are the matching edges for every \(i\in[\ell]\).
For every \(i\in[\ell]\), define
\[
Y_i = B_L\cup\{t_1,\ldots,t_i\}\cup\{l_i,\ldots,l_{\ell}\},\qquad
Z_i = B_R\cup\{r_1,\ldots,r_i\}\cup\{t_i,\ldots,t_{\ell}\}.
\]}
We construct a bag-connected path decomposition of \(H_1\) of the form
\combchange{\[
\langle L\cup B_L,\ Y_1,\ldots,Y_{\ell},\ B_L\cup T,\ X_1,\ldots,X_q,\ B_R\cup T,\ Z_1,\ldots,Z_{\ell},\ R\cup B_R\rangle,
\]}
which satisfies the following properties.
\begin{itemize}
    \item For every \(p \in [q]\), bag \(X_p\) contains the set \(T\) and has size exactly
    \(|T|+|T_3|+1\).

    \item For every \(p \in [q]\), there exists a comb \(C \in \mathcal{B}\) such that
    \(X_p\) contains both endpoints of a base edge of \(C\) and 
    for every other comb \(C' \in \mathcal{B}\setminus\{C\}\), it contains exactly one base vertex of \(C'\).

    \item For every \(p \in [q-1]\), consecutive bags \(X_p\) and \(X_{p+1}\) are related as follows.
    Let \(w_pw'_p\) and \(w_{p+1}w'_{p+1}\) be the base edges whose endpoints are contained in \(X_p\) and \(X_{p+1}\), respectively, as guaranteed by the previous property.
    Assume that \(w_p\) and \(w_{p+1}\) are to the left of \(w'_p\) and \(w'_{p+1}\), respectively.
    Then, \(X_{p+1}\) is obtained by removing \(w_p\) and
    adding \(w'_{p+1}\).
    Formally, \(w_{p+1} \in X_p\) and \(X_{p+1}=(X_p\setminus\{w_p\})\cup\{w'_{p+1}\}\).

    We say that the bags \(X_{p}\) and \(X_{p+1}\) \emph{explore} edges 
    \(w_pw'_p\) and \(w_{p+1}w'_{p+1}\), respectively.
\end{itemize}
\combchange{The bags \(Y_i\) and \(Z_i\) have size \(t+1\), and each contains
both endpoints of the corresponding matching edge. The four bags
\(L\cup B_L\), \(B_L\cup T\), \(B_R\cup T\), and \(R\cup B_R\)
have size \(t\). We call the bags preceding \(X_1\) or following \(X_q\) the \emph{terminal bags}.}
\end{definition}

With slight abuse of notation, we also say that bags
\(X_{p}\) and \(X_{p+1}\) explore vertices \(w'_{p}\) and \(w'_{p+1}\),
respectively.
We highlight that the above formulation allows \(w'_p=w_{p+1}\).
In this case, both \(X_p\) and \(X_{p+1}\) explore base edges of the same comb.

It is easy to verify that the cardinality
of sets \(L \cup B_L\), \(R \cup B_R\), \(B_L \cup T\), and \(B_R \cup T\) is at most \(|T| + |T_3|\).
Moreover, bags \(L \cup B_L\) and \(R \cup B_R\) cover all the edges incident on $L$ and $R$, respectively.
Recall that we say edge \(uv\) is \emph{covered} by a bag if
both \(u\) and \(v\) are present in the bag.
As we have specified the skeleton of the bag-connected path-decomposition,
instead of explicitly mentioning the vertices in each bag, it is sufficient to specify
a linear ordering (denoted by \(\sigma\)) in which the base edges are explored.
The strategy for the remaining section is as follows:
We first specify a way in which the linear ordering \(\sigma\)
explores all the base edges of the combs in \(\calB\).
Given the ordering \(\sigma\), it is natural to construct
a path decomposition mentioned in Definition~\ref{def:path-decomp-H1}.
The non-trivial part will be to show that this is indeed a bag-connected
path decomposition of \(H_1\).

Recall the construction of base paths in \(\calA\) and \(\calF\).
The base edges of the combs can be partitioned into the following 
\combchange{four types:}
\((i)\) edges completely contained in a padding unit,
\combchange{\((ii)\) edges belonging to a left-extended non-padding unit,
\((iii)\) edges immediately preceding the first endpoint of a Sidon edge, and
\((iv)\) Sidon edges.
To handle the second case, we introduce the notion of} 
\emph{left-extended unit} for non-padding units in \(\calA\) and \(\calF\).
\begin{definition}[Left-Extended Unit in \(\calA\) and \(\calF\)]
    \label{def:left-entended-unit}
    For a non-padding unit \(U = x_1x_2x_3x_4\) in the comb \(C\) in 
    \(\calA\) or \(\calF\),
    we say  the subpath \(x_0x_1x_2x_3x_4\) of $\Base{C}$ is a \emph{left-extended unit} in $C$.
\end{definition}
\combchange{The vertex \(x_0\) may be the second endpoint of a Sidon edge.}

Recall that any comb in \(\calD\) consists of 
\(N\) units and a rightmost vertex. The following definition
captures all the base edges for a comb in \(\calD\).  

\begin{definition}[Right-Extended Unit in \(\calD\)]
    \label{def:right-entended-unit}
    For a unit \(U = y_1y_2y_3y_4\) in the comb \(C\) in \(\calD\),
    we say the subpath \(y_1y_2y_3y_4y_5\) of $\Base{C}$ is a \emph{right-extended unit}
    in \(C\).
\end{definition}
 
We say a left-extended or right-extended unit is \emph{unexplored} by \(\sigma\)
if none of its edges are explored. 

\medskip
We now describe the ordering \(\sigma\) of the base edges.
See Figure~\ref{fig:sigma-edge-exploration}
for schematic representation.
For each \(i \in [k]\), let \(s_i\) denote \combchange{the first endpoint of the Sidon edge of \(A_i\)} corresponding to the vertex of \(V_i\) that belongs to the multicolored clique.
Similarly, for every pair \(1 \leq i < j \leq k\), let \(s_{i,j}\) denote \combchange{the first endpoint of the Sidon edge of \(F_{i,j}\)} corresponding to the clique edge \(e^{i,j}\).
We call these vertices \emph{Selected-Sidon} (\emph{Sel-Sidon} for a
short version) vertices.
\combchange{Let \(s_i^+\) and \(s_{i,j}^+\) denote the corresponding second endpoints.
The pre-Sel-Sidon phases stop at \(s_i\) and \(s_{i,j}\), respectively;
the selected Sidon edges remain unexplored until the post-Sel-Sidon phases.}

\usetikzlibrary{arrows.meta, positioning, calc}
\begin{figure}[!htb]
    \centering
\begin{tikzpicture}[
    process/.style={rectangle,draw=blue!60!black,fill=blue!5!white,
        thick,text width=5cm,minimum height=1.25cm,align=center,
        rounded corners=4pt,font=\sffamily\small},
    order/.style={-{Stealth[scale=1.2]},green!50!black,thick},
    interleaved/.style={red!70!black,thick,dashed},
    note/.style={font=\sffamily\footnotesize,align=center}]
\node[process] (a) at (0,0) {(a) Pre-Sel-Sidon edge exploration of $A_i$\\[1pt]
    \combchange{\footnotesize Stop at the selected first endpoints}};
\node[process] (b) at (8,0) {(b) Pre-Sel-Sidon edge exploration of $F_{i,j}$\\[1pt]
    \combchange{\footnotesize Stop at the selected first endpoints}};
\node[process] (c) at (0,-2.15) {(c) Exploration of edges in $\mathcal{D}$\\[1pt]
    \combchange{\footnotesize Interleaved with (a) and (b)}};
\node[process] (d) at (8,-2.15) {(d) Exploration of edges in $K$};
\node[process] (e) at (8,-4.3) {(e) Post-Sel-Sidon edge exploration of $A_i$\\[1pt]
    \combchange{\footnotesize Begin with the selected Sidon edges}};
\node[process] (f) at (0,-4.3) {(f) Post-Sel-Sidon edge exploration of $F_{i,j}$\\[1pt]
    \combchange{\footnotesize Begin with the selected Sidon edges}};
\draw[order] (a.east)--(b.west);
\draw[order] (b.south)--(d.north);
\draw[order] (d.south)--(e.north);
\draw[order] (e.west)--(f.east);
\draw[interleaved] (a.south)--node[note,right] {interleaved\\exploration}(c.north);
\draw[interleaved] (c.north east)--node[note,above] {interleaved\\exploration}(b.south west);
\end{tikzpicture}
\caption{\combchange{Exploration by \(\sigma\): solid arrows give the order (a), (b), (d), (e), (f); dashed lines interleave (c) with (a) and (b), completing (c) by the end of (b).}}
\label{fig:sigma-edge-exploration}
\end{figure}
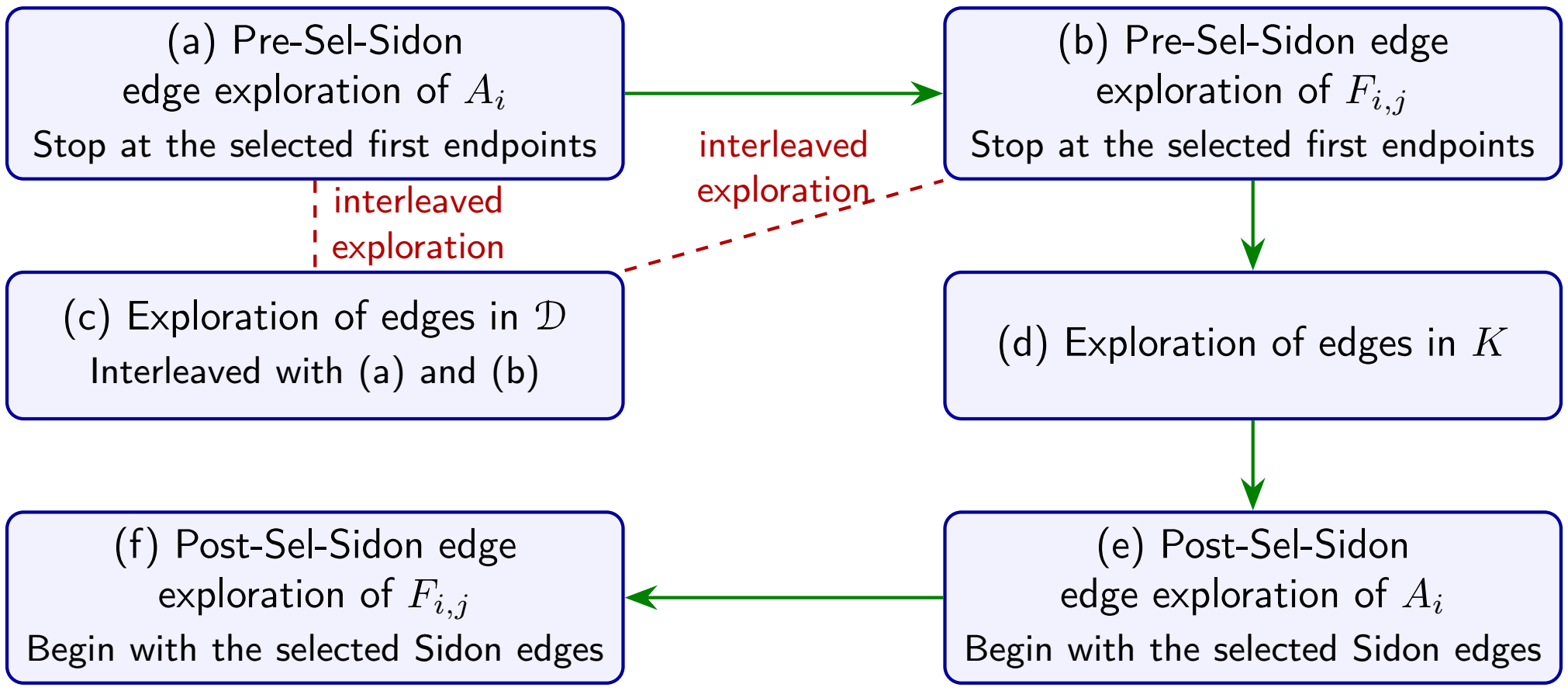

\paragraph{Phase-($a$)} The ordering \(\sigma\) begins by exploring the base edges of the vertex-encoding combs in \(\mathcal{A}\).
The exploration of the combs in \(\mathcal{A}\) is divided into two phases:
the \emph{pre-Sel-Sidon vertex phase}, and
the \emph{post-Sel-Sidon vertex phase}. 
During the pre-Sel-Sidon vertex phase, \(\sigma\) explores all base edges
that are left of \(s_i\) in \(A_i\).
It processes the combs \(A_i\) in \(\calA\) in the ordering of increasing 
index values of \(i\) and base edges within each comb from left to right.
To process every \(A_i\), it starts with appending all the base edges 
that are completely in the padding unit to \(\sigma\).

For every left-extended unit explored in $A_i$,
\combchange{\(\sigma\) explores exactly one right-extended unit in the corresponding comb in \(\calD\).
More precisely, for the \(h\)-th unit of each standard block, where \(h\in[k-1]\),
the corresponding comb is \(D_{h,i}\) if \(h<i\), and \(D_{i,h+1}\) if \(h\ge i\).}
Suppose \(x_0x_1x_2x_3x_4\) \combchange{is} the first unexplored left-extended unit of \(A_i\)
and \(y_1y_2y_3y_4y_5\) \combchange{is the first unexplored right-extended unit of the corresponding comb}.
The sequence explores these units as follows.
\begin{itemize}
    \item \(\sigma \leftarrow \sigma \circ \langle \boldsymbol{y_1y_2},
        \boldsymbol{y_2y_3}, x_0x_1, \boldsymbol{y_3y_4},
        x_1x_2, x_2x_3, \boldsymbol{y_4y_5}, x_3x_4 \rangle\)
\end{itemize}
\combchange{For every non-selected Sidon edge \(ss^+\) encountered before \(s_i\),
the sequence appends the base edges \(us\) and \(ss^+\), in this order,
where \(u\) immediately precedes \(s\), and then continues with the next left-extended unit.}
The sequence stops exploring base edges in \(A_i\)
after it adds base edge \(us_i\) which is left of the selected Sidon
vertex \(s_i\) in \(A_i\). \combchange{In particular, \(s_is_i^+\) is not explored in this phase.}
Once it completes the pre-Sel-Sidon vertex phase of edges in \(A_i\), 
it moves to explore base edges in \(A_{i+1}\) for \(i < k\).
If \(i = k\) then this phase ends when this process has been completed for every comb in \(\mathcal{A}\).

\paragraph{Phase-($b$)} 
As before, the exploration of \(\mathcal{F}\) is divided into a pre-Sel-Sidon phase and a post-Sel-Sidon phase. 
During the pre-Sel-Sidon phase, \(\sigma\) explores all base edges of \(F_{i,j}\) that lie to the left of \(s_{i,j}\). 
It processes the combs \(F_{i,j}\) in \(\calF\) in the increasing lexicographical
ordering of pair of indices \((i, j)\) where \(i < j\).
Within each \(F_{i,j}\), it processes base edges from left to right.
To process every \(F_{i,j}\), it starts with appending all the base edges 
that are completely in the padding unit to \(\sigma\).
For every left-extended unit explored in $F_{i,j}$, \(\sigma\) explores 
exactly one right-extended unit in the single comb $D_{i,j}$ as follows:
Suppose $U=x_0x_1x_2x_3x_4$ is the first unexplored left-extended unit of $F_{i,j}$ and $D=y_1y_2y_3y_4y_5$ is the first unexplored right-extended unit of $D_{i,j}$.
\begin{itemize}
    \item $\sigma \leftarrow \sigma\concat \langle \boldsymbol{y_1y_2}, \boldsymbol{y_2y_3}, x_0x_1, \boldsymbol{y_3y_4}, x_1x_2, x_2x_3, \boldsymbol{y_4y_5}, x_3x_4 \rangle$. 
\end{itemize}
\combchange{For every non-selected Sidon edge \(ss^+\) encountered before \(s_{i,j}\),
the sequence appends \(us\) and \(ss^+\), in this order, where \(u\) immediately precedes \(s\),
and then continues with the next left-extended unit.}
The sequence finally appends the base edge \(us_{i,j}\) which is left of
the selected Sidon vertex \(s_{i,j}\). \combchange{It stops at \(s_{i,j}\), leaving \(s_{i,j}s_{i,j}^+\) unexplored.}
Once it completes \combchange{the pre-Sel-Sidon exploration of} \(F_{i,j}\),
it proceeds to \(F_{i,j+1}\) \combchange{if \(j<k\), or to \(F_{i+1,i+2}\) if \(j=k\) and \(i<k-1\)}.
This phase is complete when \(\sigma\) \combchange{reaches the selected first endpoint \(s_{k-1,k}\) of \(F_{k-1,k}\)}.

\paragraph{Phase-($c$)} \combchange{This phase consists of the explorations of right-extended units in \(\calD\)
interleaved with Phase-($a$) and Phase-($b$). It appends no additional edges after Phase-($b$).}
In Lemma~\ref{lemma:all-calD-explored} we argue that 
while completing Phase-($a$) and Phase-($b$), $\sigma$ has explored
all the base edges in comb \(D_{i,j}\) in \(\calD\) 
for all \(1 \le i < j \le k\).

\paragraph{Phase-($d$)} The sequence \(\sigma\) explores the base edges of the comb \(K\) \combchange{after Phase-($b$) is complete}.
The base edges in \(K\) are explored consecutively, one after another from left to right. 

\paragraph{Phase-($e$) and Phase-($f$)} Once the final base edge of \(K\) has been explored, \(\sigma\) proceeds to the post-Sel-Sidon portions of the combs in \(\mathcal{A}\) and \(\mathcal{F}\). 
Formally, for increasing order of index \(i\) from \(1\) to \(k\),
it appends all remaining base edges in \(A_i\) from left to right,
\combchange{beginning with \(s_is_i^+\)}.
\combchange{After processing every comb in \(\calA\),} in the lexographical increasing order of pair of indices \((i,j)\),
it appends all the remaining base edges in \(F_{i,j}\) from left to right,
\combchange{beginning with \(s_{i,j}s_{i,j}^+\). No further exploration of \(\calD\) is needed in these phases.}

\medskip
This completes the description of the sequence \(\sigma\).

\medskip
We first show that the sequence \(\sigma\) explores every base edge in \(\calD\).

\begin{lemma}\label{lemma:all-calD-explored}
    For \(1 \le i <  j \le k\),
    by the time \(\sigma\) explores all the edges left of the selected Sidon vertices in \(A_i\), \(A_j\), and \(F_{i,j}\), it has explored every base edge in comb \(D_{i,j}\) in \(\calD\).
    Hence, the subsequent bags \(X_p\) contain the rightmost
    vertex of comb \(D_{i,j}\).  
\end{lemma}
\begin{proof}
\combchange{Fix \(1\le i<j\le k\), and let \(v_i\in V_i\) and \(v_j\in V_j\)
be the vertices of the multicolored clique, with \(e^{i,j}=v_iv_j\).}
By construction, the base path of every edge-selection comb \(D_{i,j}\) consists of exactly \(N\) units followed by a rightmost endpoint.
\combchange{The corresponding \(N\) right-extended units partition its \(4N\) base edges into sets of four edges each.
Every paired exploration requests the first unexplored right-extended unit of \(D_{i,j}\).}

\combchange{These requests arise in three parts of the exploration.}
First, while exploring the base edges of \(A_i\) to reach the selected Sidon vertex corresponding to \(v_i\),
\combchange{one right-extended unit of \(D_{i,j}\) is requested for each standard block of \(A_i\).
Indeed, precisely the \((j-1)\)-st unit of each standard block is paired with \(D_{i,j}\).
The numbers of standard blocks in the segments preceding the selected Sidon vertex telescope to \(\sidon{v_i}\).
Hence, this part of the exploration requests precisely \(\sidon{v_i}\) right-extended units of \(D_{i,j}\).}
Second, while exploring \(A_j\) to reach the selected Sidon vertex corresponding to \(v_j\),
\combchange{precisely the \(i\)-th unit of each standard block is paired with \(D_{i,j}\).
By the same telescoping argument, this requests exactly \(\sidon{v_j}\) right-extended units of \(D_{i,j}\).}
Finally, while exploring the edge comb \(F_{i,j}\) to reach the
selected Sidon vertex corresponding to the edge \combchange{\(e^{i,j}\)},
\combchange{every non-padding unit is paired with \(D_{i,j}\).
The numbers of units in the preceding segments telescope to \(N-\sidon{e^{i,j}}\),
which is therefore the number of right-extended units requested in this part.}

\combchange{No other comb requests an exploration of \(D_{i,j}\).
Moreover, padding edges, edges entering first Sidon endpoints, and Sidon edges themselves
request no paired exploration. Thus, the additional second endpoints do not change these counts;
the pre-Sel-Sidon explorations stop at the selected first endpoints.}

Consequently, the total number of \combchange{right-extended units of \(D_{i,j}\) requested throughout the process} equals
\combchange{\(\sidon{v_i}+\sidon{v_j}+\bigl(N-\sidon{e^{i,j}}\bigr)\)}.
Since \(v_i\) and \(v_j\) are the endpoints of \combchange{\(e^{i,j}\)},
\combchange{by the definition of the Sidon number assigned to an edge}, we have
\combchange{\(\sidon{v_i}+\sidon{v_j}=\sidon{e^{i,j}}\)}.
Hence, the above expression evaluates to \(N\).

\combchange{We now verify that every requested exploration is well defined.
Before the \(h\)-th request, where \(h\in[N]\), the first \(h-1\) right-extended units
have been explored, so the \(h\)-th right-extended unit is still available.
By induction, every request can be carried out. Once all \(N\) requests have been completed,
every base edge of \(D_{i,j}\) has been explored, including the edge entering its rightmost vertex.
All these requests are completed by the time \(\sigma\) reaches the selected Sidon vertices
in \(A_i\), \(A_j\), and \(F_{i,j}\), proving the first statement.}

\combchange{No subsequent phase explores an edge of \(D_{i,j}\).
Consequently, its rightmost vertex remains in every subsequent exploration bag \(X_p\),}
by Definition~\ref{def:path-decomp-H1}.
\end{proof}

The above claim, together with Phases~\((a)\)--\((f)\), completes the construction of the ordering \(\sigma\).
\combchange{Every base edge is explored exactly once, and the base edges of each comb are explored from left to right.}
Using \(\sigma\), we obtain the path decomposition of \(H_1\) described in Definition~\ref{def:path-decomp-H1}.
It is easy to verify the three defining properties of a path decomposition.

\((i)\) \emph{Vertex coverage:} Every vertex of \(H_1\) appears in at least one bag.
\combchange{The terminal bags contain all vertices of \(L\), \(R\), and \(T\), and every base vertex appears during the exploration.}

\((ii)\) \emph{Edge coverage:} By construction, the first and last bags cover
\combchange{the edges within \(L\) and \(R\), and the edges between \(L\) and \(B_L\), and between \(R\) and \(B_R\), respectively.
For every \(i\in[\ell]\), bag \(Y_i\) covers the matching edge \(l_it_i\), and bag \(Z_i\) covers the matching edge \(t_ir_i\).
The bag \(B_L\cup T\) covers every edge within \(T\).
Furthermore, \(T\) is contained in \(B_L\cup T\), every exploration bag \(X_p\), and \(B_R\cup T\),
so every edge between \(T\) and a base vertex is covered.}
Every remaining edge lies on a comb and is covered precisely when it is explored.

\((iii)\) \emph{Vertex connectivity:}
\combchange{For every \(i\in[\ell]\), the bags containing \(l_i\) form the subpath from \(L\cup B_L\) through \(Y_i\).
The bags containing \(t_i\) form the subpath from \(Y_i\) through \(Z_i\), and those containing \(r_i\) form the subpath from \(Z_i\) through \(R\cup B_R\).}
Finally, consider a vertex \(v\) on a comb.
\combchange{If \(v\) is internal, it appears from the bag exploring its incoming base edge through the bag exploring its outgoing base edge, inclusive.
A leftmost vertex appears from the first bag through the bag exploring its outgoing base edge;
a rightmost vertex appears from the bag exploring its incoming base edge through the last bag.}
Since \(v\) is never reintroduced afterwards, the bags containing \(v\) form a contiguous subpath.

\combchange{The bags \(Y_i\), \(Z_i\), and \(X_p\) have size \(t+1\), and the four boundary bags
\(L\cup B_L\), \(B_L\cup T\), \(B_R\cup T\), and \(R\cup B_R\) have size \(t\).
Hence, the width of this path decomposition is at most \(t\).}

We now show that the above path decomposition is in fact a
bag-connected path decomposition of \(H_1\).

\paragraph{\combchange{Connectivity of the terminal bags.}}
It is straightforward to verify that both the first and the last bags
are connected. Moreover, the graph induced by each terminal bag can be partitioned into a clique, and a set of vertices which is adjacent to at least one vertex of the clique. Hence, the graph induced by the terminal bags are connected. 

\paragraph{\combchange{Connectivity of the exploration bags.}}
Consider an arbitrary bag \(X_p\), where \(p \in [q]\).
Recall that \(X_p\) contains the sets \(T_1 \cup T_2 \cup T_3\), together
with one base vertex from every comb in \(\calB\) except one, for which it
contains the endpoints of a base edge.
By construction, for every comb \(C \in \calB\), there exist three
vertices \(c_C^1,c_C^2,c_C^3 \in T_2\) and one vertex
\(c_C^4 \in T_3\) that are adjacent to every base vertex of \(C\).
Furthermore, the vertices of \(T_3\) induce a clique.
Consequently, for every bag \(X_p\), the set
\(X_p \cap (B \cup T_2 \cup T_3)\) induces a connected subgraph of \(H_1\).
It therefore suffices to prove that every vertex in
\(X_p \cap T_1\) is connected to
\(X_p \cap B\).
Recall that there are no edges between
\(T_1\) and \(T_2 \cup T_3\).

The set \(T_1\) consists of the following modules.
For every \(i \in [k]\), \combchange{there is a module} \(\beta_i\).
For every pair \(1 \le i < j \le k\), \combchange{there are four modules:
\(\beta_{i,j}\), \(\beta'_{i,j}\), \(\alpha_{i,j}\), and \(\alpha'_{i,j}\)}. 
To argue about the bag-connected path decomposition,
it would be sufficient to show that, for every bag \(X_p\) \combchange{and every module \(\gamma\) in \(T_1\),
there is a vertex in \(X_p\cap B\) that is complete to \(\gamma\)}.
However, in the following two lemmas, we  prove
stronger statements that will help us while constructing 
bag-connected tree decomposition of \(H\) from the bag-connected 
path decomposition of \(H_1\) in Section~\ref{subsubsec:tree-decom-H}.
Towards that, we first define the notion of shadow vertex of a bag.

\begin{definition}[Partial Order and Shadow Vertex]
    \label{def:shadow-vertex}
    Suppose \(\sigma=\langle e_1,e_2,\ldots,e_q\rangle\) is the ordering of all base edges.
    For every \(p \in [q]\), define \(\sigma_p :=\langle e_1,e_2,\ldots,e_p\rangle\).
    Recall that \(e_p = w_pw'_p\), where \(w_p\) is to the left of \(w_p'\), is the unique base edge whose both endpoints are in \(X_p\).  
    Then, \(w_p\) is the \emph{shadow vertex} of 
    \(X_p\).
\end{definition}


    
\begin{lemma}
\label{lemma:T1-connected-B-beta}
For every module \combchange{\(\gamma \in \{\beta_i \mid i\in[k]\}\cup\{\beta_{i,j},\beta'_{i,j} \mid 1 \le i < j \le k\}\)}
and every \(p \in [q]\), \combchange{the set \(X_p\cap B\)} contains a non-shadow vertex that is complete to \(\gamma\).
\end{lemma}

\begin{proof}
\combchange{Recall that \(X_p\setminus\{w_p\}\) contains the leftmost base
vertex of every unexplored comb and the rightmost base vertex of every
completed comb. The selected first Sidon endpoints \(s_i,s_{i,j}\) are
non-shadow vertices from their introduction until their Sidon edges are
explored in Phases~\((e)\), \((f)\), respectively.
Phase~\((c)\) is interleaved with Phases~\((a)\) and~\((b)\), and is
included in the arguments below.}

\medskip

\emph{Case~(1) Modules \(\beta_i\):}
\combchange{Before \(s_i\) is introduced, the comb \(A_{i+1}\), or
\(F_{1,2}\) when \(i=k\), is unexplored, and its leftmost vertex is
complete to \(\beta_i\) (Table~\ref{tab:t1-beta-adjacencies1},
Rows~\ref{row:beta-i-A-1} and~\ref{row:beta-i-A-2}).
From its introduction through Phase~\((d)\), we use \(s_i\), which is
complete to \(\beta_i\) (Row~\ref{row:beta-i-sidon}).
During Phases~\((e)\) and~\((f)\), we use the rightmost vertex of \(K\),
which is complete to \(\beta_i\) (Row~\ref{row:beta-i-K}) and is retained
from the end of Phase~\((d)\). Each chosen vertex is non-shadow by
the opening observation.}

\medskip

\emph{Case~(2) Modules \(\beta_{i, j}\):}
\combchange{Before \(s_{i,j}\) is introduced, the lexicographically next
comb in \(\calF\), or \(K\) when \((i,j)=(k-1,k)\), is unexplored.
Its leftmost vertex is complete to \(\beta_{i,j}\)
(Table~\ref{tab:t1-beta-adjacencies1},
Rows~\ref{row:beta-ij-F1}, \ref{row:beta-ij-F2}, and~\ref{row:beta-ij-K1}).
From its introduction through Phase~\((e)\), we use \(s_{i,j}\), which
is complete to \(\beta_{i,j}\) (Row~\ref{row:beta-ij-sidon}).
During Phase~\((f)\), we use the retained rightmost vertex of \(K\),
which is complete to \(\beta_{i,j}\) (Row~\ref{row:beta-ij-K2}).
Again, each chosen vertex is non-shadow.}

\medskip

\emph{Case~(3) Modules \(\beta'_{i, j}\):}
\combchange{Before \(s_{i,j}\) is introduced, the same leftmost vertex
as in Case~(2) is complete to \(\beta'_{i,j}\)
(Table~\ref{tab:t1-beta-adjacencies1},
Rows~\ref{row:betap-ij-F1}, \ref{row:betap-ij-F2}, and~\ref{row:betap-ij-K1}).
By the time \(s_{i,j}\) is introduced in Phase~\((b)\), all edges left
of the selected Sidon vertices in \(A_i,A_j,F_{i,j}\) have been explored:
those in \(A_i,A_j\) were explored in Phase~\((a)\).
Lemma~\ref{lemma:all-calD-explored} therefore ensures that the rightmost
vertex of \(D_{i,j}\) is already present in this bag.
It is complete to \(\beta'_{i,j}\) (Row~\ref{row:betap-ij-D}), remains
in every subsequent bag, and is never a shadow vertex.}
\end{proof}

\begin{figure}[!htb]
\centering
\begin{tikzpicture}[x=1cm,y=1cm,font=\small,
    original/.style={draw,rounded corners,fill=blue!5,minimum width=1.65cm,minimum height=.65cm},
    branchbag/.style={draw,rounded corners,fill=brown!5,minimum width=6.4cm,minimum height=.72cm},
    backbone/.style={blue!70!black,line width=1.4pt},
    branch/.style={brown!80!black,line width=1.2pt}]
\node at (3.4,.8) {\textbf{Case (a): attachment at \(X_p\)}};
\node at (10.8,.8) {\textbf{Case (b): attachment at \(X_{p+1}\)}};
\node[original] (ap) at (1.8,0) {\(X_p\)};
\node[original] (an) at (5,0) {\(X_{p+1}\)};
\node[original] (bp) at (9.2,0) {\(X_p\)};
\node[original] (bn) at (12.4,0) {\(X_{p+1}\)};
\draw[backbone] (.3,0)--(ap.west);
\draw[backbone] (ap.east)--(an.west);
\draw[backbone] (an.east)--(6.5,0);
\draw[backbone] (7.7,0)--(bp.west);
\draw[backbone] (bp.east)--(bn.west);
\draw[backbone] (bn.east)--(13.9,0);
\node[branchbag,align=center] (ai) at (3.4,-1.15) {\(C_a\cup\{v_P\}\)\\[-1pt]{\scriptsize intermediate bag: covers \(zv_P\)}};
\node[branchbag,align=center] (bi) at (10.8,-1.15) {\(C_b\cup\{v_P\}\)\\[-1pt]{\scriptsize intermediate bag: covers \(zv_P\)}};
\node[branchbag] (ar) at (3.4,-2.35) {\((C_a\setminus\{z\})\cup\{v_P,u\}\)};
\node[branchbag] (br) at (10.8,-2.35) {\((C_b\setminus\{z\})\cup\{v_P,u\}\)};
\draw[branch] (ap.south)--(ai.north);
\draw[branch] (bn.south)--(bi.north);
\draw[branch] (ai.south)--(ar.north) node[midway,right,font=\scriptsize] {remove \(z\), add \(u\)};
\draw[branch] (bi.south)--(br.north) node[midway,right,font=\scriptsize] {remove \(z\), add \(u\)};
\foreach \x/\n in {3.4/ar,10.8/br}{
    \draw[branch] (\n.south)--(\x-.8,-3.15);
    \draw[branch] (\n.south)--(\x+.8,-3.15);
    \node at (\x-.8,-3.32) {\(\vdots\)};
    \node at (\x+.8,-3.32) {\(\vdots\)};
}
\node at (3.4,-3.85) {\(C_a=X_p\setminus\{w_p\}\)};
\node at (10.8,-3.85) {\(C_b=X_{p+1}\setminus\{w_{p+1}\}\)};
\end{tikzpicture}
\caption{\combchange{Spoke attachment in Lemma~\ref{lem:bag-prop}: Cases~\((a)\) (left) and~\((b)\) (right). Blue is the decomposition of \(H_1\); brown attaches \(P\) at \(w'_p\). The intermediate bag covers \(zv_P\); the next roots the enlarged spoke decomposition at \(f_P=v_Pu\). Branches are the two sides in Observation~\ref{obs:path-tree-decomp}, possibly with one empty. Other attachments are omitted.}}
\label{fig:path-decom-to-tree-decom}
\end{figure}
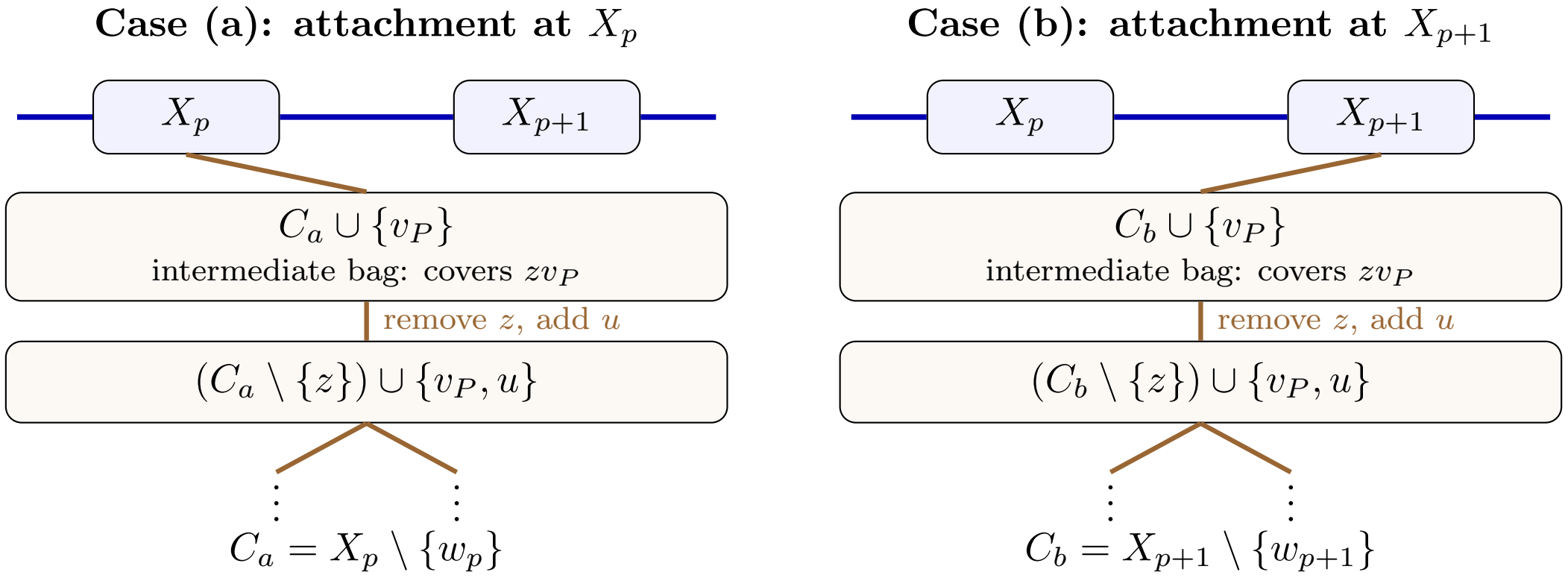

The previous lemmas provide one of the two key ingredients for extending 
the path decomposition of \(H_1\) into a tree decomposition of \(H\).
Informally, they show that the \emph{shadow vertex} of a bag can be
removed without disconnecting the relevant modules.
To explain this more formally, consider two consecutive bags
\(X_p\) and \(X_{p+1}\), which explore the edges \(w_pw'_p\) and \(w_pw'_{p+1}\), respectively, and whose shadow vertices are \(w_p\) and \(w_{p+1}\).
Suppose we wish to explore the spoke vertices of the spoke which is
adjacent to \(w'_p\).
Starting from \(X_p\), we first remove its shadow vertex \(w_p\), and
then introduce the required spoke vertices.
Lemma~\ref{lemma:T1-connected-B-beta} guarantees that removing \(w_p\)
does not disconnect any module of type \(\beta_i\), \(\beta_{i,j}\), or \(\beta'_{i,j}\) from the remainder of the bag. 
See Figure~\ref{fig:path-decom-to-tree-decom}.

The situation is slightly more intricate for the modules
\(\alpha_{i,j}\) and \(\alpha'_{i,j}\).
Lemma~\ref{lemma:T1-connected-B-alpha} shows that, after removing the
shadow vertex, these modules also remain connected in a suitable branch
of the decomposition. More precisely, either the bag \(X_p\) itself can
serve as the branching point for exploring the vertices in 
the spoke adjacent to \(w'_p\), or the branching occurs at 
the next bag \(X_{p+1}\). 
In the latter case, the tree decomposition splits into two branches, which are
used to explore the vertices in spoke adjacent to \(w'_p\) and
\(w'_{p+1}\), respectively.


\begin{samepage}
\begin{lemma}
\label{lemma:T1-connected-B-alpha}
\combchange{For every \(p\in[q]\) and every module
\(\gamma\in\{\alpha_{i,j},\alpha'_{i,j}\mid 1\le i<j\le k\}\),
the set \(X_p\cap B\) contains a vertex that is complete to \(\gamma\).
Moreover, whenever the vertex \(w'_p\) has a spoke, one of the following statements holds simultaneously for all these modules:}
\begin{enumerate}[noitemsep,topsep=0pt,label=(\alph*)]
    \item
    \label{item:T1-connected-B-alpha1}
    \combchange{For every such module \(\gamma\), bag \(X_p\) contains a non-shadow base vertex that is complete to \(\gamma\).}

    \item
    \label{item:T1-connected-B-alpha2}
    \combchange{\(p<q\), \(w'_p\neq w_{p+1}\), and, for every such module \(\gamma\),
    both \(X_p\cap B\) and \((X_{p+1}\setminus\{w_{p+1}\})\cap B\) contain a vertex that is complete to \(\gamma\).}
\end{enumerate}
\end{lemma}
\end{samepage}
\begin{proof}
\combchange{Fix \(1\le i<j\le k\). Whenever \(D_{i,j}\) is not being
explored, its current vertex is the first vertex of the next unexplored
unit or its rightmost vertex, and is non-shadow and complete to
\(\alpha_{i,j}\) (Table~\ref{tab:t1-beta-adjacencies2},
Rows~\ref{row:alpha-D1} and~\ref{row:alpha-D2}).
All row references below are to this table.
We first find vertices complete to \(\alpha_{i,j},\alpha'_{i,j}\),
and then verify a common choice of alternative for all pairs.}

\combchange{Consider Phase~\((a)\), and let \(A_\ell\) be the comb
currently being processed, including its interleaved explorations in
\(\calD\) and the bag introducing \(s_\ell\).}
\begin{enumerate}
    \item \emph{When \(\ell<i\):}
    \combchange{The combs \(A_i,D_{i,j}\) are unexplored. Their leftmost
    vertices are non-shadow and complete to \(\alpha'_{i,j}\) and
    \(\alpha_{i,j}\), respectively
    (Rows~\ref{row:alphap-A1} and~\ref{row:alpha-D1}).}

    \item \emph{When \(\ell=i\) or \(\ell=j\):}
    \combchange{For each padding edge, its non-shadow endpoint is
    complete to \(\alpha'_{i,j}\)
    (Rows~\ref{row:alphap-A1}, \ref{row:alphap-A3} for \(A_i\), and
    Row~\ref{row:alphap-A2} for \(A_j\)); the current vertex of
    \(D_{i,j}\) supplies \(\alpha_{i,j}\).}

    \combchange{For an incoming edge \(us\) at a first Sidon endpoint,
    the preceding unit has been completed. The current vertex of
    \(D_{i,j}\) supplies \(\alpha_{i,j}\), and \(u=w_p\) is complete
    to \(\alpha'_{i,j}\)
    (Rows~\ref{row:alphap-A6}, \ref{row:alphap-A8}).
    The full bag therefore contains the required vertices; since
    \(w'_p=s\) has no spoke, neither shadow-deletion alternative is required.}

    \combchange{For a Sidon edge \(ss^+\), use the unchanged current
    vertex of \(D_{i,j}\) and the non-shadow vertex \(s^+\), respectively
    (Row~\ref{row:alphap-A-sidon-second}).}

    \combchange{Now consider a left-extended unit
    \(U=x_0x_1x_2x_3x_4\), together with its paired right-extended unit.
    The vertex \(x_0\) lies in a preceding second half-unit or padding
    unit, or is a second Sidon endpoint; in each case it is complete
    to \(\alpha'_{i,j}\).
    If the paired comb is not \(D_{i,j}\), then \(x_1,\ldots,x_4\)
    are also complete to \(\alpha'_{i,j}\)
    (Rows~\ref{row:alphap-A5}, \ref{row:alphap-A6} for \(A_i\), and
    Rows~\ref{row:alphap-A7}, \ref{row:alphap-A8} for \(A_j\)).
    At every step, a non-shadow vertex of \(U\) remains in the bag,
    while the current vertex of \(D_{i,j}\) supplies \(\alpha_{i,j}\).}

    \combchange{Otherwise, \(U\) is the \((j-1)\)-st unit of its
    standard block in \(A_i\), or the \(i\)-th in \(A_j\).
    Write its paired unit as \(D=y_1y_2y_3y_4y_5\).
    Then \(x_1,x_2,y_1,y_2,y_5\) are complete to \(\alpha_{i,j}\),
    and \(x_0,x_3,x_4,y_3,y_4\) to \(\alpha'_{i,j}\)
    (Rows~\ref{row:alpha-A1}, \ref{row:alpha-A2},
    \ref{row:alpha-D1}, \ref{row:alpha-D2},
    \ref{row:alphap-A6}, \ref{row:alphap-A8}, and~\ref{row:alphap-D1}).
    Here \(y_5\) is either the first vertex of the next unit or the
    rightmost vertex of \(D_{i,j}\), covered by Row~\ref{row:alpha-D2}.
    The following table checks all eight steps, read down each half;
    the third and fourth columns of each half give vertices complete
    to the respective modules.
    Except at steps~2 and~6, both listed vertices are non-shadow.
    The same check will apply to units of \(F_{i,j}\) in Phase~\((b)\).}

    \par\smallskip
    {\centering
    \combchange{\small
    \setlength{\tabcolsep}{4pt}
    \begin{tabular}{@{}c c c c l@{\hspace{1.5em}}c c c c l@{}}
    \toprule
    Step & Edge & \(\alpha_{i,j}\) & \(\alpha'_{i,j}\) & Bag &
    Step & Edge & \(\alpha_{i,j}\) & \(\alpha'_{i,j}\) & Bag \\
    \cmidrule(r){1-5}\cmidrule(l){6-10}
    1 & \(y_1y_2\) & \(y_2\) & \(x_0\) & current bag &
    5 & \(x_1x_2\) & \(x_2\) & \(y_4\) & current bag \\
    \textbf{2} & \(y_2y_3\) & \(y_2=w_p\) & \(y_3\) & \textbf{next bag: (b)} &
    \textbf{6} & \(x_2x_3\) & \(x_2=w_p\) & \(x_3\) & \textbf{next bag: (b)} \\
    3 & \(x_0x_1\) & \(x_1\) & \(y_3\) & current bag &
    7 & \(y_4y_5\) & \(y_5\) & \(x_3\) & current bag \\
    4 & \(y_3y_4\) & \(x_1\) & \(y_4\) & current bag &
    8 & \(x_3x_4\) & \(y_5\) & \(x_4\) & current bag \\
    \bottomrule
    \end{tabular}}\par}
    \smallskip

    \combchange{\emph{Use of statement~\ref{item:T1-connected-B-alpha2}.}
    At steps~2 and~6, deleting the current shadow removes the listed
    vertex complete to \(\alpha_{i,j}\). In the next bag with its shadow
    deleted, the pairs \((x_1,y_3)\) and \((y_5,x_3)\), respectively,
    are complete to \(\alpha_{i,j},\alpha'_{i,j}\).
    Moreover, \(w'_p=y_3\neq x_0=w_{p+1}\) at step~2, and
    \(w'_p=x_3\neq y_4=w_{p+1}\) at step~6.
    Thus \(p<q\), and the vertex whose spoke is to be attached is retained.
    These are precisely the two steps using
    statement~\ref{item:T1-connected-B-alpha2}; see Figure~\ref{fig:alpha-next-bag}.}

    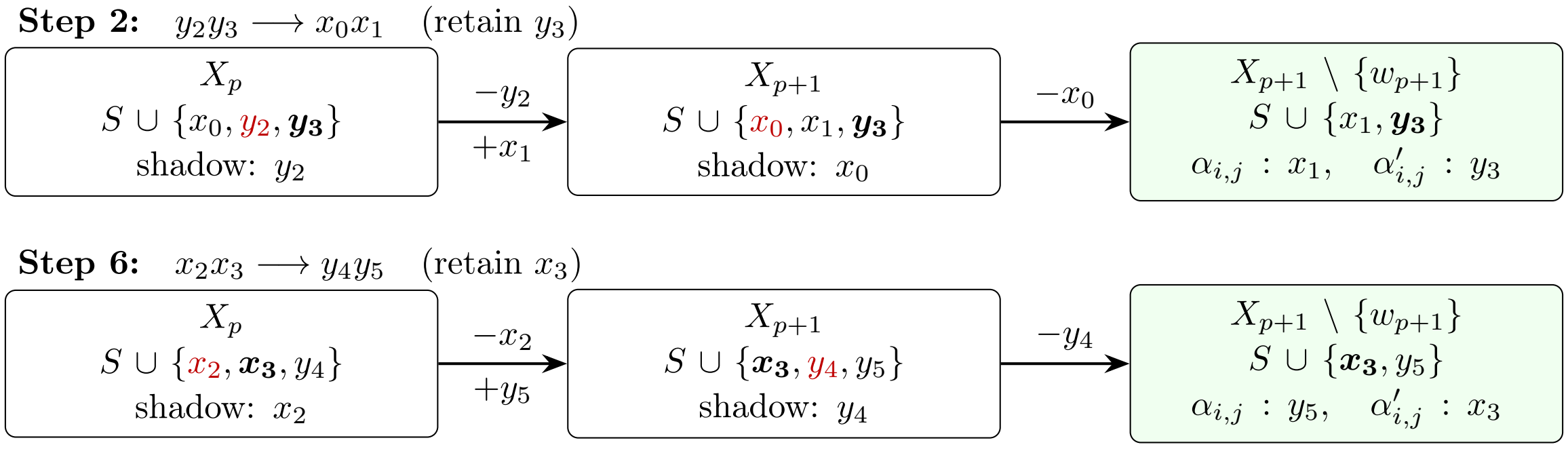
\begin{figure}[!htb]
    \centering
    \resizebox{0.9\linewidth}{!}{%
    \begin{tikzpicture}[
        bag/.style={draw,rounded corners=3pt,align=center,text width=4.1cm,minimum height=1.2cm,inner sep=4pt,font=\small},
        note/.style={align=center,font=\small},
        go/.style={-{Stealth[scale=1.1]},thick}]
    \node[note,anchor=west] at (-2.2,1.0) {\textbf{Step 2:}\quad $y_2y_3\longrightarrow x_0x_1$\quad (retain $y_3$)};
    \node[bag] (a) at (0,0) {$X_p$\\[1pt]$S\cup\{x_0,\textcolor{red!75!black}{y_2},\boldsymbol{y_3}\}$\\[1pt]shadow: $y_2$};
    \node[bag] (b) at (5.7,0) {$X_{p+1}$\\[1pt]$S\cup\{\textcolor{red!75!black}{x_0},x_1,\boldsymbol{y_3}\}$\\[1pt]shadow: $x_0$};
    \node[bag,fill=green!6] (c) at (11.4,0) {$X_{p+1}\setminus\{w_{p+1}\}$\\[1pt]$S\cup\{x_1,\boldsymbol{y_3}\}$\\[1pt]$\alpha_{i,j}:x_1,\quad\alpha'_{i,j}:y_3$};
    \draw[go] (a)--node[note,above] {$-y_2$} node[note,below] {$+x_1$}(b);
    \draw[go] (b)--node[note,above] {$-x_0$}(c);
    \node[note,anchor=west] at (-2.2,-1.45) {\textbf{Step 6:}\quad $x_2x_3\longrightarrow y_4y_5$\quad (retain $x_3$)};
    \node[bag] (d) at (0,-2.45) {$X_p$\\[1pt]$S\cup\{\textcolor{red!75!black}{x_2},\boldsymbol{x_3},y_4\}$\\[1pt]shadow: $x_2$};
    \node[bag] (e) at (5.7,-2.45) {$X_{p+1}$\\[1pt]$S\cup\{\boldsymbol{x_3},\textcolor{red!75!black}{y_4},y_5\}$\\[1pt]shadow: $y_4$};
    \node[bag,fill=green!6] (f) at (11.4,-2.45) {$X_{p+1}\setminus\{w_{p+1}\}$\\[1pt]$S\cup\{\boldsymbol{x_3},y_5\}$\\[1pt]$\alpha_{i,j}:y_5,\quad\alpha'_{i,j}:x_3$};
    \draw[go] (d)--node[note,above] {$-x_2$} node[note,below] {$+y_5$}(e);
    \draw[go] (e)--node[note,above] {$-y_4$}(f);
    \end{tikzpicture}}
    \caption{\combchange{The two uses of Lemma~\ref{lemma:T1-connected-B-alpha}\ref{item:T1-connected-B-alpha2}. The set \(S\) contains \(T\) and unchanged base vertices outside the two explored combs. Red marks shadows; bold marks retained vertices for spoke attachment. The last column identifies vertices complete to \(\alpha_{i,j},\alpha'_{i,j}\) after deleting the next shadow; the proof checks the other modules.}}
    \label{fig:alpha-next-bag}
    \end{figure}

    \item \emph{When \(i<\ell\) and \(\ell\neq j\):}
    \combchange{This includes both \(i<\ell<j\) and \(j<\ell\).
    The comb \(D_{i,j}\) is not being explored.
    Every base vertex of \(A_\ell\), except its leftmost vertex and
    first Sidon endpoints, is complete to \(\alpha'_{i,j}\)
    (Rows~\ref{row:alphap-A4}, \ref{row:alphap-A-sidon-second}).
    For padding and Sidon edges, use the non-shadow endpoint.
    During a paired-unit exploration, use a retained non-shadow vertex
    of \(A_\ell\); its initial vertex \(x_0\) is an ordinary nonleftmost
    vertex or a second Sidon endpoint.
    For an incoming edge \(us\), use \(u\) in the full bag;
    the arriving vertex \(s\) has no spoke.}
\end{enumerate}

\combchange{Next consider Phase~\((b)\), with \(F_{a,b}\) currently
being processed, including its interleaved explorations of \(D_{a,b}\)
and the bag introducing \(s_{a,b}\).}

\combchange{If \((a,b)<_{\mathrm{lex}}(i,j)\), the current vertex of
\(D_{i,j}\) supplies \(\alpha_{i,j}\).
Every padding vertex other than the leftmost one, every vertex of a
non-padding unit, and every second Sidon endpoint of \(F_{a,b}\) is
complete to \(\alpha'_{i,j}\)
(Rows~\ref{row:alphap-F1}, \ref{row:alphap-F4},
\ref{row:alphap-F-sidon-second}).
As in the preceding case, use the non-shadow endpoint of a padding
or Sidon edge, a retained non-shadow vertex during a paired-unit
exploration, and \(u\) in the full bag for an incoming edge \(us\).}

\combchange{If \((a,b)=(i,j)\), every non-padding unit is paired with
\(D_{i,j}\), and the eight-step table applies
(Rows~\ref{row:alpha-F}, \ref{row:alphap-F3},
\ref{row:alpha-D1}, \ref{row:alpha-D2}, \ref{row:alphap-D1}).
The initial vertex \(x_0\) has the required adjacency to
\(\alpha'_{i,j}\) by Rows~\ref{row:alphap-F1}, \ref{row:alphap-F3},
and~\ref{row:alphap-F-sidon-second}.
For padding, incoming, and Sidon edges, the current vertex of
\(D_{i,j}\) supplies \(\alpha_{i,j}\).
For \(\alpha'_{i,j}\), use the non-shadow endpoint of a padding edge,
the first endpoint \(s\) of an incoming edge \(us\), and the second
endpoint \(s^+\) of a Sidon edge \(ss^+\), respectively
(Rows~\ref{row:alphap-F1}, \ref{row:alphap-F2},
\ref{row:alphap-F-sidon-second}).}

\combchange{If \((i,j)<_{\mathrm{lex}}(a,b)\), the selected first
endpoint \(s_{i,j}\) is retained and non-shadow, and is complete to
\(\alpha'_{i,j}\) (Row~\ref{row:alphap-F2}).
By Lemma~\ref{lemma:all-calD-explored}, the rightmost vertex of
\(D_{i,j}\) is also retained and supplies \(\alpha_{i,j}\)
(Row~\ref{row:alpha-D2}).}

\combchange{We now verify the common choice of alternative in
Phases~\((a)\) and~\((b)\).
During a paired-unit exploration of \(D_{a,b}\), every other pair
\((i,j)\neq(a,b)\) has non-shadow vertices complete to its two modules
throughout all eight steps, including the following bags at steps~3
and~7. For \((a,b)\), the table therefore gives
statement~\ref{item:T1-connected-B-alpha2} simultaneously for all
modules at steps~2 and~6, and
statement~\ref{item:T1-connected-B-alpha1} at the other six steps.
Padding and Sidon edges satisfy
statement~\ref{item:T1-connected-B-alpha1} for all modules.
At incoming first Sidon endpoints, every module has a vertex complete
to it in the full bag; these endpoints have no spokes.
Phase~\((c)\) consists of the interleaved explorations already checked.}

\combchange{Finally, during Phases~\((d)\)--\((f)\), the retained
rightmost vertex of \(D_{i,j}\) supplies \(\alpha_{i,j}\).
For \(\alpha'_{i,j}\), use the selected first endpoint \(s_{i,j}\)
during Phase~\((d)\), and the rightmost vertex of \(K\), introduced
by the end of that phase, during Phases~\((e)\) and~\((f)\)
(Rows~\ref{row:alphap-F2}, \ref{row:alphap-K}).
These vertices are non-shadow, so
statement~\ref{item:T1-connected-B-alpha1} holds for all modules,
including at \(X_q\).}
\end{proof}

Lemma~\ref{lemma:T1-connected-B-beta} and
Lemma~\ref{lemma:T1-connected-B-alpha}, together with the discussion
following Lemma~\ref{lemma:all-calD-explored}, imply that the path
decomposition of \(H_1\) constructed from the ordering \(\sigma\), as
defined in Definition~\ref{def:path-decomp-H1}, is indeed a
bag-connected path decomposition of \(H_1\).

\subsubsection{Bag-connected tree decomposition
of \(H\)}
\label{subsubsec:tree-decom-H}

In this section, we show how to extend the bag-connected path
decomposition of \(H_1\) to a bag-connected tree decomposition of \(H\).
Recall that \(H_1\) is obtained from \(H\) by deleting all spoke
vertices.
Moreover, for every comb in \(\calB\) its height is \(|T|\), 
and there is a perfect matching between every comb and vertices
in \(T\) in \(H\).
Our approach is to first construct tree decompositions of the spokes and
then attach them to the bag-connected path decomposition of \(H_1\)
obtained in the previous subsection.
The main challenge is to ensure that every bag in the resulting tree
decomposition induces a connected subgraph of \(H\).
The following simple observation can be proved easily.
\begin{observation}
\label{obs:path-tree-decomp}
Let \(P\) be a path and let \(uv \in E(P)\).
Then \(P\) admits a rooted tree decomposition of width \(1\) whose 
root bag is \(\{u,v\}\).
\end{observation}

\begin{lemma}
\label{lem:bag-prop}
\combchange{Consider a bag \(X_p\) that explores the edge \(w_pw'_p\)
and whose shadow vertex is \(w_p\).
For every \(p \in [q]\) such that \(w'_p\) has a spoke, at least one of the following holds.}
\begin{enumerate}[topsep=0pt,noitemsep,label=(\alph*)]
    \item \(H[X_p \setminus \{w_p\}]\) is connected.
    \item \combchange{\(p<q\),} \(w'_p \neq w_{p+1}\), and both \(H[X_p]\) and
    \(H[X_{p+1}\setminus\{w_{p+1}\}]\) are connected\combchange{, where
    \(X_{p+1}\) explores the edge \(w_{p+1}w'_{p+1}\) and has shadow vertex \(w_{p+1}\)}.
\end{enumerate}
\end{lemma}

\begin{proof}
\combchange{Fix \(p\in[q]\) such that \(w'_p\) has a spoke.
For every exploration bag \(X_r\), deleting its shadow vertex leaves
at least one base vertex of every comb. Hence, the remaining base
vertices together with \(T_2\cup T_3\) induce a connected subgraph,
since \(T_3\) is a clique and the private vertices of each comb are
adjacent to all its base vertices.
It therefore suffices that every module of \(T_1\) has a base vertex
complete to it in the corresponding set.}

\combchange{By Lemma~\ref{lemma:T1-connected-B-beta}, the modules
\(\beta_i,\beta_{i,j},\beta'_{i,j}\) have such vertices in
\(X_p\setminus\{w_p\}\), and hence in \(X_p\), as well as in
\(X_{p+1}\setminus\{w_{p+1}\}\) when \(p<q\).
Since \(w'_p\) has a spoke, one of the two alternatives in
Lemma~\ref{lemma:T1-connected-B-alpha} holds simultaneously for all
modules \(\alpha_{i,j},\alpha'_{i,j}\).
Its statements~\ref{item:T1-connected-B-alpha1} and~\ref{item:T1-connected-B-alpha2}
therefore give Statements~\((a)\) and~\((b)\), respectively, of the present lemma.}
\end{proof}

\combchange{Fix a module \(\gamma_0=\{z,z'\}\subseteq T_1\).
Whenever \(C\) contains \(T\) and only base vertices outside \(T\),
the vertices \(z,z'\) have identical neighbourhoods in \(H[C]\).
Thus, if \(H[C]\) is connected, so is \(H[C\setminus\{z\}]\):
any path using \(z\) can be replaced by a walk using \(z'\).}

\combchange{Let \(P\) be a spoke attached to a base vertex \(v\), and
let \(v_P\) be its vertex matched to \(z\).
Choose an edge \(f_P=v_Pu\) and a tree decomposition \(\calT_P\) of
\(P\) with a bag for each edge, rooted at \(\{v_P,u\}\), as in
Observation~\ref{obs:path-tree-decomp}.
For a bag \(X\) of \(\calX\), choose a set \(C\subseteq X\) containing
\(T\cup\{v\}\) and only base vertices outside \(T\), with \(H[C]\)
connected, as specified below.
Add \(C\setminus\{z\}\) to every bag of \(\calT_P\), and attach its
root to \(X\) through a new intermediate bag \(C\cup\{v_P\}\).
The first three bags are therefore
\[
X,\qquad C\cup\{v_P\},\qquad
(C\setminus\{z\})\cup\{v_P,u\}.
\]
The intermediate bag covers \(zv_P\).
Repeat this procedure for every spoke, retaining all original bags;
see Figure~\ref{fig:path-decom-to-tree-decom}.}

\begin{itemize}
    \item \emph{Spoke attached to the leftmost or rightmost vertex of a comb.}
    \combchange{Choose \(X=C=T\cup B_L\) or \(X=C=T\cup B_R\),
    respectively; these terminal bags are connected.
    Attach a separate copy for each of the two spokes at every endpoint.}

    \item \emph{Spoke attached to an internal base vertex.}
    \combchange{Let \(p\) be the unique index with \(v=w'_p\).
    Since \(v\) has a spoke, Lemma~\ref{lem:bag-prop} applies.
    In Case~\((a)\), choose \(X=X_p\) and \(C=X_p\setminus\{w_p\}\);
    in Case~\((b)\), choose \(X=X_{p+1}\) and
    \(C=X_{p+1}\setminus\{w_{p+1}\}\).
    In the latter case, \(p<q\) and \(v=w'_p\neq w_{p+1}\), so
    \(v\) remains in \(C\); in both cases \(H[C]\) is connected.
    First Sidon endpoints have no spokes and require no attachment.}
\end{itemize}

\combchange{The set \(C\setminus\{z\}\) induces a connected subgraph
by the opening observation, and the intermediate bag is connected
via \(zv_P\).
Every enlarged bag has the form \((C\setminus\{z\})\cup\{a,b\}\)
for an edge \(ab\) of \(P\).
The perfect matching between \(P\) and \(T\) matches at least one
of \(a,b\) to \(T\setminus\{z\}\); together with \(ab\), this
connects the whole bag.}
\combchange{It is easy to very the resulting decomposition is indeed a tree decomposition and have width at most $t$.}

\subsection{Backward direction}
\label{sub-sec:backward-dir}

Our objective for this subsection is to prove that 
if graph \(H\) admits a bag-connected tree decomposition of width
\(|T| + |T_3|\), then \(G\) contains a multicolored clique.
\combchange{We prove the stronger statement that} if \(H\) admits even a weak-connected tree
decomposition of width \(|T| + |T_3|\), then \(G\) contains a
multicolored clique.
Recall that a weak-connected tree decomposition of graph $H$ is a 
tuple $(\calT,X,Y)$  where $(\calT,X)$ is a tree decomposition of $H$, 
and $Y=\{Y_{\texttt{v}} \mid \texttt{v} \in V(\calT)\}$ is a 
collection of subsets of $V(H)$ such that for each node 
$\texttt{v} \in V(\calT)$\footnote{We use monospace font (i.e. \(\backslash texttt \{\cdot\}\)) to denote nodes and paths in \(\calT\).}, 
$X_{\texttt{v}} \subseteq Y_{\texttt{v}}$ and $Y_{\texttt{v}}$ 
induces a connected subgraph of $H$.
Moreover, we define the width of the decomposition as  
$\max\{|Y_{\texttt{v}}| - 1 \mid {\texttt{v}} \in V(\calT)\}$. 

We start with some simple properties of a given weak-connected tree decomposition 
$(\calT,X,Y)$ of \(H\) which has width \combchange{at most \(t=|T|+|T_3|\)}.

\begin{lemma}
    \label{lemma:T-in-a-bag}
Let \((\calT,X, Y)\) be a weak-connected tree decomposition of \(H\) of width at most
\(|T|+|T_3|\).
Then there exists a node \(\ttv\in V(\calT)\) such that
\(T\subseteq X_\ttv\). 
\end{lemma}

\begin{proof}
\combchange{Recall that the finisher comb \(K\) has \(n\) base vertices,
one spoke at each internal base vertex, and two spokes at each endpoint.
Thus, \(K\) contains \(n+2\) spokes.
Moreover, each of the \(n\) second Sidon endpoints \(s^{1,+}_j\) of
\(A_1\) has a spoke. Choosing one spoke at each of these endpoints,
together with all the spokes of \(K\), gives \(2n+2\) pairwise
vertex-disjoint spokes. By the cardinalities in the construction,
\[
t=|T|+|T_3|=5+7k+18\binom{k}{2}.
\]
The standing assumption on \(n\) implies
\(n\ge 8+5k+14\binom{k}{2}\), and hence \(2n+2>t+1\).
Therefore, deleting any set of at most \(t+1\) vertices leaves at
least one of these spokes intact.}
Recall that every spoke is connected, and \(T\) has a perfect matching into
every spoke.
\combchange{For any two distinct vertices \(t_1,t_2\in T\) and any set
\(S\subseteq V(H)\setminus\{t_1,t_2\}\) of size at most \(t+1\),
an intact spoke contains a neighbor of each of \(t_1\) and \(t_2\).
Thus, \(t_1\) and \(t_2\) remain connected in \(H-S\).
In other words, no set of at most \(t+1\) vertices disjoint from
\(\{t_1,t_2\}\) separates \(t_1\) from \(t_2\).}

Assume, for contradiction, that no bag of \(\calT\) contains all
vertices of \(T\).
Let \(X_\ttu\) denote a bag of \(\calT\) that contains a maximum
number of vertices in \(T\).
As \(X_\ttu\) does not contain the entire set \(T\), there exists a vertex
\(t_1 \in T \setminus X_\ttu\).
Let \(\ttw \in V(\calT)\) be the node closest
to \(\ttu\) in \(\calT\) such that bag
\(X_\ttw\) contains \(t_1\).
Note that such a node exists and is unique for fixed \(t_1\)\combchange{,
since the nodes whose bags contain \(t_1\) induce a nonempty subtree}.
By the maximality of \(X_\ttu\), there must exist a vertex
\(t_2 \in T \cap X_\ttu\) which is not present in \(X_\ttw\).
\combchange{Every path from \(\ttu\) to a node whose bag contains
\(t_1\) passes through \(\ttw\). If such a bag also contained \(t_2\),
then, since \(t_2\in X_\ttu\), the connectedness property of tree
decompositions would imply \(t_2\in X_\ttw\), a contradiction.
Hence, no bag contains both \(t_1\) and \(t_2\).}

Let \(\calT_1\) and \(\calT_2\) denote the subtrees of \(\calT\) induced by the
nodes whose bags contain \(t_1\) and \(t_2\), respectively.
Since \(\calT_1\) and \(\calT_2\) are disjoint connected subtrees, any edge \(\ttu_1\ttw_1 \in E(\calT)\) on the path between \(\calT_1\) and \(\calT_2\) separates them.
By the separator property of tree decompositions,
the intersection \(X_{\ttu_1} \cap X_{\ttw_1}\)
separates \(t_1\) and \(t_2\) in \(H\).
\combchange{Neither \(t_1\) nor \(t_2\) belongs to this intersection,
since the edge lies between their occurrence subtrees.}
However, because the width of the decomposition is at most \(|T| + |T_3|\),
\combchange{and \(X_{\ttv}\subseteq Y_{\ttv}\) for every node \(\ttv\),}
we have \(|X_{\ttu_1} \cap X_{\ttw_1}| \le |T| + |T_3| + 1\).
This contradicts our earlier deduction that no set of at most
\(|T| + |T_3| + 1\) vertices \combchange{disjoint from \(\{t_1,t_2\}\)}
can separate \combchange{\(t_1\) from \(t_2\)}.

Hence, our assumption is wrong, and some bag of \(\calT\) must contain every vertex of \(T\).
\end{proof}

Consider the set of all nodes of \(\calT\) whose bags contain the set
\(T\). \combchange{By Lemma~\ref{lemma:T-in-a-bag}, this set is nonempty.}
By the connectedness property of tree decompositions, these nodes
induce a subtree of \(\calT\). We show that this subtree contains a path
\(\ttP\) satisfying the following properties.
Recall that \(B_L\) and \(B_R\) denote the sets of all leftmost and
rightmost vertices, respectively, of the combs in \(\calB\).

\begin{definition}[Special Path of \(\calT\)] 
    \label{def:special-path}
A path \(\ttP\) satisfying the following properties is called the
\emph{special path} of \(\calT\).
\begin{enumerate}[label=(\Roman*),itemsep=0pt]
    \item\label{it:end-2}
    Every bag corresponding to a node of \(\ttP\) contains the set \(T\).
    Moreover, the bags corresponding to the two end-nodes of \(\ttP\)
    contain the sets \(T \cup B_L\) and \(T \cup B_R\), respectively.

    \item\label{it:base-v}\label{it:base-v-adjacent-2}
    For every node \(\ttu\) of \(\ttP\), the bag \(X_{\ttu}\) contains at
    least one vertex from the base path of each comb in \(\calB\).
    If \(X_{\ttu}\) contains two base vertices of some comb, 
    then these two vertices are adjacent\combchange{, or the subpath between
    them consists of two edges whose internal vertex is the first endpoint
    of a Sidon edge}.

    \item\label{it:cov-3}\label{it:ordering-4}
    For every comb \(C \in \calB\), every base edge of \(C\)
    \combchange{whose two endpoints have spokes} is contained
    in the bag of some node of \(\ttP\).
    Furthermore, suppose \(e_1\) and \(e_2\) are two \combchange{such} base edges of \(C\)
    such that \(e_1\) lies to the left of \(e_2\).
    Let \(\ttu_1\) and \(\ttu_2\) be \combchange{any} nodes of \(\ttP\) whose bags contain 
    endpoints of \(e_1\) and \(e_2\), respectively. 
    Then \(\ttu_1\) lies on the subpath of
    \(\ttP\) from the end-node whose bag contains \(T \cup B_L\) to
    the node \(\ttu_2\).
\end{enumerate}
\end{definition}

In the next lemma, we prove that such a special path indeed exists.

\begin{lemma}\label{lem:tight-tree-decomp}
Let \((\calT,X,Y)\) be a weak-connected tree decomposition of
\(H\) of width \combchange{at most} \(|T|+|T_3|\).
Then \(\calT\) contains a special path \(\ttP\) mentioned in
Definition~\ref{def:special-path}.
\end{lemma}

\begin{proof}
We first establish the existence of two nodes whose corresponding bags
contain \(T \cup B_L\) and \(T \cup B_R\), respectively.
These two nodes will serve as the end-points of the desired path.
To this end, we first show that no bag containing \(T\) can contain
\combchange{all of \(L\) or all of \(R\)}.

By \Cref{lemma:T-in-a-bag}, there exists a node \(\ttr\) of \(\calT\)
such that \(T\subseteq X_{\ttr}\).
Root \(\calT\) at \(\ttr\).
We first prove the following useful claim.

\begin{claim}
\label{lemma:T-bag-comb-vertex}
Let \(\texttt{v}\) be a node of \(\calT\)
such that \(T \subseteq X_{\ttv}\).
Then, \(Y_{\ttv}\) contains a base vertex of every comb in \(\calB\).
\end{claim}
\noindent \emph{Proof of Claim:}
We begin with the following observations, which follow directly from
\combchange{the construction and} Definition~\ref{def:base-family}.
Recall that \(\calB\) consists of \(|T_3|\) many combs.
For every comb \(C_i\), there exist three distinct vertices
\(c_i^1,c_i^2,c_i^3 \in T_2 \subseteq T\) that are adjacent to every
base vertex of \(C_i\).
\combchange{These triples are pairwise disjoint for distinct combs.
Every vertex of \(L\), \(R\), or a spoke has exactly one neighbor in
\(T\), by the corresponding perfect matching. Also, vertices of
\(T_2\) have no neighbors in \(T\).}
Furthermore, any common neighbor of two vertices among
\(c_i^1,c_i^2,c_i^3\) is necessarily a base vertex of \(C_i\).

Suppose, for the sake of contradiction, that there are
\(t' \ge 1\) combs whose base vertices are \emph{not} in
\(Y_\ttv\).
Fix such a comb \(C_i\).
Since \(T \subseteq X_\ttv\), we have
\(c_i^1,c_i^2,c_i^3 \in Y_\ttv\).
As \(Y_\ttv\) induces a connected subgraph of \(H\), these three vertices
must lie in the same connected component of \(H[Y_\ttv]\).
Because no base vertex of \(C_i\) belongs to \(Y_\ttv\), none of the
vertices \(c_i^1,c_i^2,c_i^3\) has a common neighbor in \(Y_\ttv\).
Consequently, each of the three vertices must be connected to the rest
of \(H[Y_\ttv]\) through a distinct neighbor.
Thus, \(Y_\ttv\) contains at least three additional vertices associated
with \(C_i\).
\combchange{The three additional vertices are not base vertices of any
comb, since the only base neighbors of the private triple of \(C_i\)
lie in \(C_i\). Moreover, all \(3t'\) additional vertices are distinct,
since each non-base vertex outside \(T\) has at most one neighbor in
\(T_2\). For each of the remaining \(|T_3|-t'\) combs,
\(Y_\ttv\) contains at least one base vertex.}
Therefore,
\(|Y_\ttv| \ge |T| + (|T_3|-t') + 3t' = |T| + |T_3| + 2t'\).
However, \(|Y_\ttv|\le |T|+|T_3|+1\), as the decomposition has width \combchange{at most} \(|T|+|T_3|\).
Hence, \(2t' \le 1\), i.e., \(Y_\ttv\) contains a base vertex from every comb in \(\calB\).
\hfill \(\diamond\)

\medskip

By \Cref{lemma:T-bag-comb-vertex}, the bag \(Y_{\ttr}\) contains at least
one base vertex from every comb in \(\calB\).
Since \(\calB\) contains \(|T_3|\) combs, we obtain
\(|Y_{\ttr}|\ge |T|+|T_3|\).
As the width of \(\calT\) is \combchange{at most} \(|T|+|T_3|\),
\combchange{every set \(Y_{\ttv}\), and hence every bag \(X_{\ttv}\),}
has size at most \(|T|+|T_3|+1\).
Hence, apart from the vertices of \(T\) and one base vertex from each comb,
\(Y_{\ttr}\) can contain at most one additional vertex.
\combchange{Since \(|L|=|R|=|T|>1\), neither \(L\) nor \(R\) can be
contained in \(Y_{\ttr}\), and hence neither is contained in \(X_{\ttr}\).
The same argument applies at every node whose \(X\)-bag contains \(T\).}

\combchange{Since \(L\) induces a clique of \(H\), there is a node \(\ttv_1\) such that
\(L\subseteq X_{\ttv_1}\).}
As observed above, \(X_{\ttv_1}\) cannot contain \(T\); in particular
\(\ttv_1\neq\ttr\).
Let \(\ttv_2\) be the closest ancestor of \(\ttv_1\) satisfying
\(T\subseteq X_{\ttv_2}\).
By the argument above applied to \(\ttv_2\) in place of \(\ttr\),
\(L\not\subseteq Y_{\ttv_2}\), and again \(\ttv_2\neq\ttv_1\)
(since \(\ttv_1\)'s bag contains \(L\)).
Fix a vertex \(\ell\in L\setminus Y_{\ttv_2}\).
We claim that \(T\cup B_L\subseteq X_{\ttv_2}\).

Assume, for contradiction, that there exists a comb
\(C\in\calB\) whose leftmost vertex \(w\) does not belong to
\(X_{\ttv_2}\).
The vertex \(w\) is incident with two spokes
\(Q_1,Q_2\), which are vertex-disjoint from one another, from \(T\) and from the base 
vertices of every comb in \(\calB\). 
Fix representatives \(u_C\in\Base{C}\cap Y_{\ttv_2}\) for
every comb, as given by \Cref{lemma:T-bag-comb-vertex} applied to
\(\ttv_2\) (valid since \(T\subseteq X_{\ttv_2}\)). 
As argued after the claim, \(Y_{\ttv_2}\setminus(T\cup\{u_C:C\in\calB\})\) has size at
most \(1\); since \(X_{\ttv_2}\subseteq Y_{\ttv_2}\), the same bound
holds for \(X_{\ttv_2}\). 
As \(V(Q_1)\) and \(V(Q_2)\) are disjoint from \(T\cup\{u_C:C\in\calB\}\) and from each other, 
\(X_{\ttv_2}\) can meet \(V(Q_1)\cup V(Q_2)\) in at most one vertex, so at least one of the two
spokes, say \(Q\), satisfies \(V(Q)\cap X_{\ttv_2}=\emptyset\).

Let \(\ttv_2'\) be the neighbour of \(\ttv_2\) in \(\calT\) lying on the
path toward \(\ttv_1\).
By minimality of \(\ttv_2\), we have
\(T\not\subseteq X_{\ttv_2'}\).
Fix \(t_0\in T\setminus X_{\ttv_2'}\).

By the connectivity property of tree decomposition,
\combchange{\(t_0 \notin X_\ttu\)} for every \(\ttu\) in the component of \(\calT-\ttv_2\) containing \(\ttv_2'\),
\combchange{since \(t_0\in X_{\ttv_2}\) but \(t_0\notin X_{\ttv_2'}\)}.
By assumption \(w\notin X_{\ttv_2}\), and \(\ell\notin Y_{\ttv_2}\).
Since \(\ell w\) is an edge of \(H\), some bag of \(\calT\) contains both \(\ell\)
and \(w\).
\combchange{Since \(\ell\in X_{\ttv_1}\) and \(\ell\notin X_{\ttv_2}\),
all nodes whose bags contain \(\ell\) lie in the component of
\(\calT-\ttv_2\) containing \(\ttv_2'\). Thus, the common bag of
\(\ell\) and \(w\) lies in that component.}
Now \(Q\cup\{w\}\) is a connected subgraph of \(H\) disjoint from
\(X_{\ttv_2}\) as \(w\notin X_{\ttv_2}\) by assumption.
\combchange{The nodes whose \(X\)-bags meet a connected subgraph induce
a connected subtree. Consequently, all occurrences of vertices of
\(V(Q)\cup\{w\}\) lie in the same component of \(\calT-\ttv_2\),
namely the one containing \(\ttv_2'\).}
Since \(Q\) is a spoke, \(T\) has a perfect matching into \(Q\); let
\(q_0\in Q\) be the vertex matched with \(t_0\), so \(t_0q_0\in E(H)\).
\combchange{A bag covering the edge \(t_0q_0\) must therefore lie in
this component. Hence, \(t_0\in X_\ttu\) for some node \(\ttu\) in
this component, contradicting the preceding exclusion of \(t_0\).}
Hence, the leftmost vertex of every comb in
\(\calB\) lies in \(X_{\ttv_2}\). As \(T\subseteq X_{\ttv_2}\), we
conclude \(T\cup B_L\subseteq X_{\ttv_2}\).
By a symmetric argument (exchanging the roles of \(L\) and \(R\), and
of \(\ttv_1,\ttv_2\) with analogous nodes \(\ttu_1,\ttu_2\)), there
exists a node \(\ttu_2\) satisfying \(T\cup B_R\subseteq X_{\ttu_2}\).
Let \(\ttP\) denote the unique path in \(\calT\) joining
\(\ttv_2\) and \(\ttu_2\).
\combchange{Since each vertex of \(T\) belongs to both endpoint bags,
the connectedness property of tree decompositions implies that it
belongs to every bag on \(\ttP\).}
Thus, Property~\ref{it:end-2} holds.

\medskip

\combchange{Fix a comb \(C\in\calB\). Its base path is connected, so
the nodes whose \(X\)-bags meet this base path induce a connected
subtree. By Property~\ref{it:end-2}, this subtree contains both
end-nodes of \(\ttP\), and hence all of \(\ttP\).
Thus, every \(X\)-bag on \(\ttP\) contains a base vertex of \(C\),
proving the first part of Property~\ref{it:base-v}.}
Let \(\ttu\in V(\ttP)\), and suppose that
\(X_\ttu\) contains two base vertices
\(x,y\) of a comb \(C\in\calB\).
Since every bag on \(\ttP\) contains \(T\),
and \(X_\ttu\) contains at least one base vertex from every comb,
the width bound implies
\(X_\ttu = T \cup \{x,y\} \cup \{\,z_{C'}:C'\in\calB,\ C'\neq C\,\}\),
where \(z_{C'}\) is a base vertex of \(C'\).
\combchange{In particular, \(|X_\ttu|=|T|+|T_3|+1\), so
\(X_\ttu=Y_\ttu\) and this bag contains no spoke vertex.}
Assume \combchange{that \(x\) and \(y\) are not adjacent, with \(x\)
to the left of \(y\). Suppose that a base vertex strictly between
them has a spoke.}
Let \(H'\) be the connected component of
\(H-X_\ttu\) containing a base vertex lying strictly between
\(x\) and \(y\) on the base path of \(C\).
\combchange{Since \(T\subseteq X_\ttu\), this component consists of
the base vertices strictly between \(x\) and \(y\) and their spokes.}
Then \(H'\) contains a spoke of \(C\), and
\(T\cup\{x,y\}\subseteq \delta(H')\).
\combchange{Here, \(\delta(H')\) denotes the set of vertices outside
\(H'\) with a neighbor in \(H'\).}
We use the following simple observation:
If \(\ttu'\in V(\calT)\) and \(H'\) is a connected component of
\(H-X_{\ttu'}\), then there exists a bag containing
\(\delta(H')\) together with at least one vertex of \(H'\).
\combchange{Indeed, the nodes whose bags meet \(H'\) induce a connected
subtree avoiding \(\ttu'\). Let \(\ttw\) be its closest node to
\(\ttu'\). Every vertex of \(\delta(H')\) belongs to \(X_{\ttu'}\)
and to a bag covering an edge into \(H'\). The path between these
nodes passes through \(\ttw\), so \(\delta(H')\subseteq X_{\ttw}\).
By its choice, \(X_{\ttw}\) also meets \(H'\).}
Hence, there exists a node \(\ttu'\) whose bag contains
\(T\cup\{x,y\}\) together with a vertex of \(H'\).
By \Cref{lemma:T-bag-comb-vertex},
\combchange{\(Y_{\ttu'}\)} also contains a base vertex from every comb other than \(C\).
\combchange{These vertices are distinct from \(x,y\) and from the
vertex of \(H'\), since \(H'\) contains vertices only of \(C\).
Therefore,
\[
|Y_{\ttu'}|\ge |T|+2+1+(|T_3|-1)=|T|+|T_3|+2,
\]
contradicting the width bound. Thus, no base vertex strictly between
\(x\) and \(y\) has a spoke. The only base vertices without spokes
are the first Sidon endpoints, and no two such vertices are
consecutive on a base path. Consequently, exactly one base vertex
lies strictly between \(x\) and \(y\), and it is the first endpoint
of a Sidon edge. This proves the second part of
Property~\ref{it:base-v-adjacent-2}.}

We now prove the first part of Property~\ref{it:cov-3}.
Suppose, for the sake of contradiction, that some base edge \(xy\) of a
comb \(C\in\calB\), \combchange{whose endpoints both have spokes,}
is not contained in the bag of any node of \(\ttP\).
Assume that \(x\) lies to the left of \(y\) on the base path of \(C\).
Let \(Q\) denote the base path of \(C\), and let \(n_1\) and \(r_1\)
be its leftmost and rightmost vertices, respectively.

Let \(Q_1\) be the subpath of \(Q\) from \(n_1\) to \combchange{\(x\)}, and
\(Q_2\) the subpath from \combchange{\(y\)} to \(r_1\).
\combchange{These two subpaths are vertex-disjoint.}
Let \(\ttu\) be a node of \(\calT\) whose bag contains the edge \(xy\),
and let \(\ttv\) be the unique node of \(\ttP\) closest to \(\ttu\) in
\(\calT\).
Since every path from \(\ttu\) to either end-point of \(\ttP\) passes
through \(\ttv\), \combchange{and the nodes whose bags meet either
connected subpath \(Q_1\) or \(Q_2\) induce a subtree,}
\(X_{\ttv}\) contains at least one vertex of \(Q_1\) and at
least one vertex of \(Q_2\).
Thus, \(X_{\ttv}\) contains two base vertices of the comb \(C\).
\combchange{Let these vertices be \(a\in V(Q_1)\) and
\(b\in V(Q_2)\). By Property~\ref{it:base-v-adjacent-2}, they are
adjacent or separated by a single first Sidon endpoint.
In the latter case, the two-edge subpath from \(a\) to \(b\) crosses
\(xy\), so its internal vertex is either \(x\) or \(y\).
This is impossible, since both \(x\) and \(y\) have spokes.
Thus, \(a\) and \(b\) are adjacent.}
However, the only adjacent pair with one vertex in \(Q_1\) and the other
in \(Q_2\) is \(\{x,y\}\).
Hence, \(X_{\ttv}\) contains both \(x\) and \(y\), contradicting our
assumption that no bag corresponding to a node of \(\ttP\) contains the
edge \(xy\).
Therefore, every base edge \combchange{whose endpoints both have spokes}
of every comb in \(\calB\) is contained in the
bag of some node of \(\ttP\), proving the first part of
Property~\ref{it:cov-3}.

We next prove the second part of Property~\ref{it:cov-3}.
Let \(C\in\calB\) be a comb, and let
\(e_1=x_1y_1\) and \(e_2=x_2y_2\) be two base edges of \(C\)
\combchange{whose endpoints all have spokes,} such that
\(e_1\) lies to the left of \(e_2\).
Let \(\ttu_1\) and \(\ttu_2\) be \combchange{any} nodes of \(\ttP\) whose corresponding
bags contain \(e_1\) and \(e_2\), respectively.
\combchange{These nodes are distinct, since a bag containing two
distinct base edges of \(C\) would contain at least three base
vertices of \(C\), contrary to the width bound.}
Suppose, for the sake of contradiction, that \(\ttu_2\) lies on the
subpath of \(\ttP\) from the end-point whose bag contains
\(T\cup B_L\) to \(\ttu_1\).
By \combchange{the first part of Property~\ref{it:base-v} and the width bound},
the bag \(X_{\ttu_2}\) contains exactly the two base vertices \(x_2\) and \(y_2\) of \(C\). Hence,
\(X_{\ttu_2}=T\cup\{x_2,y_2\}\cup S\),
where \(S\) contains no vertex of \(C\).
In particular, \(X_{\ttu_2}\) contains no vertex of the subpath of the
base path of \(C\) from its leftmost vertex \(n_1\) to \(x_1\).
However, \combchange{the nodes whose bags meet this connected subpath
induce a subtree containing both \(\ttu_1\) and the end-node whose
bag contains \(T\cup B_L\). This subtree therefore contains
\(\ttu_2\), so \(X_{\ttu_2}\) must meet the subpath, a contradiction.}
Therefore, \(\ttu_1\) must lie on the subpath of \(\ttP\) from the
end-point whose bag contains \(T\cup B_L\) to \(\ttu_2\).
This proves the second part of Property~\ref{it:cov-3}.
\end{proof}

We recall the schematic illustration in Figure~\ref{fig:sigma-edge-exploration}.
In the subsequent lemmas, we \combchange{use the width bound to recover,
along the special path of a weak-connected tree decomposition, the
selection and ordering constraints used in the edge-exploration phases.
We begin by identifying a node corresponding to the exploration of
the second half-unit of \(K\) in Phase~\((d)\) of the forward construction.}

\begin{definition}[Critical Node and Critical Subpath]
    \combchange{Let \(e_K\) denote the edge in the second half-unit
    \(U^2\) of \(K\), between its third and fourth base vertices.
    Both endpoints of \(e_K\) have spokes, so
    Property~\ref{it:cov-3} of Definition~\ref{def:special-path}
    guarantees a node of \(\ttP\) whose bag contains both endpoints.
    Let \(\ttg\) be the first such node when traversing \(\ttP\) from
    the end-node whose bag contains \(T\cup B_L\).}
    We call \(\ttg\) the \emph{critical node} of the weak-connected tree decomposition \((\calT, X, Y)\).
    The subpath of \(\ttP\) \combchange{from the end-node whose bag contains
    \(T\cup B_L\) to \(\ttg\), including both endpoints,}
    is called the \emph{critical subpath} and is denoted by \(\ttP_0\).
\end{definition}

\combchange{By Properties~\ref{it:end-2} and~\ref{it:base-v} of
Definition~\ref{def:special-path}, the bag \(X_\ttg\) contains \(T\),
both endpoints of \(e_K\), and at least one base vertex of every
other comb. Since \(X_\ttg\subseteq Y_\ttg\) and
\(|Y_\ttg|\le |T|+|T_3|+1\), it follows that
\[
X_\ttg=Y_\ttg,\qquad |X_\ttg|=|T|+|T_3|+1.
\]
Thus, apart from \(T\), the bag \(X_\ttg\) contains precisely the two
endpoints of \(e_K\) and one base vertex of every other comb.}

In \Cref{lem:multi-clique}, we prove that \combchange{the bag \(X_{\ttg}\)
contains a first Sidon endpoint of \(A_i\) for every \(i\in[k]\),
and a first Sidon endpoint of \(F_{i,j}\) for every \(1\le i<j\le k\)},
capturing the completion of Phases~\((a)\) and~\((b)\).
To account for \combchange{the interleaved steps of} Phase~\((c)\), we further show in the same lemma that
\(X_{\ttg}\) contains the rightmost vertex of \combchange{\(D_{i,j}\)
for every \(1\le i<j\le k\)}.
Next, in \Cref{lem:edge-clique}, we prove that the base vertices of the
combs in \(\calA\) and \(\calF\) contained in \(X_{\ttg}\) correspond
precisely to the Sidon vertices representing the vertices and
edges of a multicolored clique in \(G\).
In \Cref{obs-1}, we \combchange{relate the critical subpath to the
left-to-right order of the base vertices on each comb}.
We start with the key ingredient in these arguments
which is the connection between base comb vertices and modules established in
\Cref{lem:all-module}.

\begin{lemma}\label{lem:all-module}
    Consider a node \(\ttv\) of \(\ttP_0\) \combchange{whose bag contains both endpoints of
    a base edge of a comb in \(\calB\). Such a node is called a \emph{full node}.}
    Then, \combchange{\(|X_\ttv| = |Y_\ttv| = |T| + |T_3| + 1\)}, and \combchange{for every module
    \[
    \gamma \in \{\beta_i \mid i\in[k]\}\cup
    \{\beta_{i,j},\beta'_{i,j},\alpha_{i,j},\alpha'_{i,j}
    \mid 1\le i<j\le k\},
    \]
    the bag \(X_\ttv\) contains a base vertex that is complete to \(\gamma\).}
\end{lemma}
\begin{proof}
    To see the first part, recall that
    by Property~\ref{it:end-2}, \(X_\ttv\) contains \(T\).
    Moreover, by Property~\ref{it:base-v}, \(X_\ttv\) contains at least one vertex from the base path of every comb in \(\calB\).
    Hence, \(|X_\ttv|\ge |T|+|T_3|\).
    Moreover, it contains an additional vertex, which is the second endpoint of the base edge of the comb whose both endpoints are contained in \(X_\ttv\).
    Since \(X_\ttv\subseteq Y_\ttv\) and the decomposition has width
    \combchange{at most} \(|T|+|T_3|\), it follows that \(|X_\ttv|=|Y_\ttv|=|T|+|T_3|+1\).
    \combchange{Thus, \(X_\ttv=Y_\ttv\), and this bag consists of \(T\), the two endpoints of the base edge, and exactly one base vertex of every other comb.
    In particular, it contains no spoke vertices or vertices of \(L\cup R\).}

Suppose, for contradiction, that there exists a module
\combchange{\(\gamma\) in the stated family}
such that \(X_\ttv\) contains no \combchange{base} vertex that is complete to \(\gamma\).
By Property~\ref{it:end-2}, \(X_\ttv\) contains \(T\), and hence all vertices of \(\gamma\).
\combchange{Since the two vertices of \(\gamma\) have identical neighborhoods among the base vertices of the combs, no base vertex in \(X_\ttv\) is adjacent to either vertex of \(\gamma\).
Moreover, \(\gamma\subseteq T_1\), and vertices of \(T_1\) have no neighbors in \(T\).
As every vertex of \(X_\ttv\setminus T\) is a base vertex, both vertices of \(\gamma\) are isolated in \(H[X_\ttv]\).
This contradicts the connectivity of \(H[Y_\ttv]\), since \(X_\ttv=Y_\ttv\).}
\end{proof}

For two nodes \(\ttu_1,\ttu_2\) of \(\ttP\), we say that \(\ttu_1\) is
\emph{left of} \(\ttu_2\) if \(\ttu_1\) lies on the path from the end-node
of \(\ttP\) whose bag contains \(T\cup B_L\) to \(\ttu_2\).

\begin{lemma}\label{obs-1}
    For a comb \(C\in\calB\), let \(w\) be its \combchange{leftmost} base vertex contained in \(X_\ttg\).
    Suppose \(v \neq w\) is a base vertex of \(C\) that \combchange{has a spoke and} is non-adjacent to
    \(w\).
    Then, there exists a node \(\ttz\in V(\ttP_0)\) such that \(v\in X_\ttz\) if and only if \(v\) lies to the left of \(w\) in \(C\).
\end{lemma}
\begin{proof}
\combchange{As observed after the definition of the critical node, \(X_\ttg\) contains exactly one base vertex of \(C\) if \(C\neq K\), and precisely the two endpoints of \(e_K\) if \(C=K\).
Thus, in the latter case, \(w\) is the left endpoint of \(e_K\).
We use the following consequence of the tree decomposition axioms: for every connected subgraph \(Q\) of \(H\), the nodes whose bags meet \(V(Q)\) induce a connected subtree of \(\calT\).
Indeed, the nodes whose bags contain a fixed vertex induce a subtree, and the subtrees corresponding to adjacent vertices intersect in a bag containing their edge.}

\combchange{We first observe that \(v\) occurs in a bag on \(\ttP\).
If \(v\) is an endpoint of the base path of \(C\), this follows from Property~\ref{it:end-2} of Definition~\ref{def:special-path}.
Otherwise, since \(v\) has a spoke, the construction ensures that it has a base neighbor that also has a spoke: consecutive Sidon edges are separated by units, and all base vertices other than the first Sidon endpoints have spokes.
Property~\ref{it:cov-3} therefore guarantees a bag on \(\ttP\) containing \(v\).}

We first prove the forward direction.
Suppose there exists a node \(\ttz\in V(\ttP_0)\) such that
\(v\in X_\ttz\).
We show that \(v\) lies to the left of \(w\).
Assume, for contradiction, that \(w\) lies to the left of \(v\).
\combchange{Let \(Q\) be the base subpath of \(C\) from \(v\) to its rightmost vertex.
Then \(V(Q)\cap X_\ttg=\emptyset\).
For \(C\neq K\), this follows because \(w\) is the only base vertex of \(C\) in \(X_\ttg\).
For \(C=K\), the non-adjacency of \(v\) and \(w\) implies that \(v\) lies strictly to the right of both endpoints of \(e_K\).
Consequently, the nodes whose bags meet \(V(Q)\) induce a connected subtree avoiding \(\ttg\).
By Property~\ref{it:end-2}, this subtree contains the end-node of \(\ttP\) whose bag contains \(T\cup B_R\).
It also contains \(\ttz\), since \(v\in V(Q)\cap X_\ttz\).
However, the path between these two nodes contains \(\ttg\), a contradiction.}
This contradiction proves that \(v\) lies to the left of \(w\).

For the reverse direction, suppose \(v\) lies to the left of \(w\).
\combchange{Let \(Q\) be the base subpath of \(C\) from its leftmost vertex to \(v\).
Since \(w\) is the leftmost base vertex of \(C\) contained in \(X_\ttg\), we have \(V(Q)\cap X_\ttg=\emptyset\).
Thus, the nodes whose bags meet \(V(Q)\) induce a connected subtree avoiding \(\ttg\).
By Property~\ref{it:end-2}, this subtree contains the end-node of \(\ttP\) whose bag contains \(T\cup B_L\).
As shown above, some node \(\ttz\) of \(\ttP\) satisfies \(v\in X_\ttz\).
This node belongs to the same subtree, so the path from the left end-node to \(\ttz\) avoids \(\ttg\).
Hence, \(\ttz\) lies strictly to the left of \(\ttg\), and therefore \(\ttz\in V(\ttP_0)\), completing the proof.}
\end{proof}

\begin{lemma}\label{lem:multi-clique}
    \combchange{The bag \(X_{\ttg}\) contains a Sidon vertex of \(A_i\) for every \(i\in[k]\), and a Sidon vertex of \(F_{i,j}\) and the rightmost vertex of \(D_{i,j}\) for every \(1\le i<j\le k\).
    Here, a Sidon vertex is the first endpoint of a Sidon edge.}
\end{lemma}
\begin{proof}
\combchange{By definition, \(X_{\ttg}\) contains both endpoints of \(e_K\),
so \(\ttg\) is a full node.
Properties~\ref{it:end-2} and~\ref{it:base-v} of
Definition~\ref{def:special-path} and the width bound imply that these
are its only base vertices of \(K\), and that it contains exactly one
base vertex of every other comb.
By Lemma~\ref{lem:all-module}, the bag \(X_{\ttg}\) contains a base
vertex complete to each of the modules \(\beta_i,\beta_{i,j},\beta'_{i,j}\).}

\combchange{We start with \(F_{k-1,k}\).
The two base vertices of \(K\) in \(X_{\ttg}\) belong to its second
half-unit, so neither is complete to any of these modules, by
Table~\ref{tab:t1-beta-adjacencies1}.
In particular, the alternatives in the first half-unit \(U^1\) of
\(K\) are absent. Thus, the vertices complete to
\(\beta_{k-1,k}\) and \(\beta'_{k-1,k}\) must be a Sidon vertex of
\(F_{k-1,k}\) and the rightmost vertex of \(D_{k-1,k}\), respectively.}

\combchange{Proceed backwards through the pairs in lexicographic order.
Suppose that the next comb \(F_{a,b}\) after \(F_{i,j}\) already has
a Sidon vertex in \(X_{\ttg}\). Its first vertex is then absent,
since the bag contains exactly one base vertex of \(F_{a,b}\).
By Table~\ref{tab:t1-beta-adjacencies1}, the base vertices supplied by
Lemma~\ref{lem:all-module} for \(\beta_{i,j}\) and \(\beta'_{i,j}\)
must therefore be a Sidon vertex of \(F_{i,j}\) and the rightmost
vertex of \(D_{i,j}\), respectively.
This proves the conclusion for all combs in \(\calF\) and \(\calD\).}

\combchange{In particular, the first vertex of \(F_{1,2}\) is absent
from \(X_{\ttg}\), so Lemma~\ref{lem:all-module} and
Table~\ref{tab:t1-beta-adjacencies1}, applied to \(\beta_k\), force
a Sidon vertex of \(A_k\).
Now proceed backwards through \(A_k,A_{k-1},\ldots,A_1\).
If \(X_{\ttg}\) contains a Sidon vertex of \(A_{i+1}\), its first
vertex is absent, and the same argument with \(\beta_i\) forces a
Sidon vertex of \(A_i\).}
Hence, for every \(1\le i<j\le k\), the bag \(X_{\ttg}\) contains \combchange{a}
Sidon vertex of \(F_{i,j}\), the rightmost vertex of \(D_{i,j}\), and, for
every \(i\in[k]\), \combchange{a} Sidon vertex of \(A_i\).
\end{proof}

\begin{lemma}\label{lem:edge-clique}
Suppose \(X_\ttg\) contains the three Sidon vertices
\(s^i_{n_1}\in V(A_i)\),
\(s^j_{n_2}\in V(A_j)\), and
\(s^{i,j}_{m_3}\in V(F_{i,j})\),
where \(1\le i<j\le k\),
\(n_1,n_2\in[n]\), and
\(m_3\in[m]\).
\combchange{These vertices are the first endpoints of the corresponding Sidon edges.}
Then \(v^i_{n_1}\) and \(v^j_{n_2}\) are the endpoints of the edge
\(e_{m_3}\in E_{i,j}\).
\end{lemma}

\begin{proof}
{\ifcombchanges\color{blue}\fi
Let \(d_R\) be the rightmost vertex of \(D_{i,j}\).
By \Cref{lem:multi-clique}, \(d_R\in X_\ttg\).
\par}

Let
\(f_1,\ldots,f_N\)
be the base edges of \(D_{i,j}\) whose endpoints are complete to
\(\alpha_{i,j}\), and let
\(f'_1,\ldots,f'_N\)
be the base edges whose endpoints are complete to
\(\alpha'_{i,j}\).
Assume \(f_1\prec_{D_{i,j}} f'_1\prec_{D_{i,j}} f_2\prec_{D_{i,j}} f'_2\prec_{D_{i,j}}\cdots
\prec_{D_{i,j}} f_N\prec_{D_{i,j}} f'_N\).
Here, \(f \preceq_{D_{i,j}} f'\) denotes that the edge \(f\) is to the left
of edge \(f'\) on the base of \(D_{i,j}\).

{\ifcombchanges\color{blue}\fi
We orient \(\ttP\) from its end-node whose bag contains \(T\cup B_L\),
and write \(\ttu<\ttv\) when \(\ttu\) precedes \(\ttv\).
By Definition~\ref{def:special-path} and the width bound, a bag containing
both endpoints of a base edge has exactly one base vertex of every
other comb. In particular, \(X_\ttg\) contains only the two endpoints
of \(e_K\) from \(K\) and one base vertex of every other comb.
Lemma~\ref{obs-1} excludes all vertices of \(K\) after its fourth vertex
from bags on \(\ttP_0\): they have spokes and are non-adjacent to its
third vertex, the leftmost vertex of \(K\) in \(X_\ttg\).
We shall also use the fact that bags meeting a base subpath occur
consecutively along \(\ttP\). Indeed, the nodes containing each vertex
form a connected set, and these sets intersect for consecutive vertices
in a bag containing their edge.

By Property~\ref{it:cov-3} of Definition~\ref{def:special-path}, every
base edge whose two endpoints have spokes is contained in a bag on
\(\ttP\). This applies to every half-unit edge used below.
If its left endpoint lies before, and is non-adjacent to, the selected
vertex of its comb in \(X_\ttg\), Lemma~\ref{obs-1} places that endpoint
in a bag before \(\ttg\). No bag containing the endpoint can lie after
\(\ttg\), since it would then also belong to \(X_\ttg\).
Thus every covering node of this edge precedes \(\ttg\).
Choose covering nodes \(\ttz_\ell,\ttz'_\ell\) for \(f_\ell,f'_\ell\).
Their left endpoints satisfy these conditions with selected vertex \(d_R\),
so Property~\ref{it:ordering-4} gives
\[
\ttz_1<\ttz'_1<\cdots<\ttz_N<\ttz'_N<\ttg.
\]

We observe the following module constraints.
Order the encoding combs as \(A_1,\ldots,A_k\), followed by \(\calF\)
in lexicographic order. Consider a full node of \(\ttP_0\) whose bag
meets a non-padding half-unit \(U\) of an encoding comb \(C\), and
contains either both endpoints of \(U\) or a base edge of \(D_{i,j}\).
Thus, every other encoding comb has exactly one base vertex in the bag.
By Lemma~\ref{lem:all-module} and Table~\ref{tab:t1-beta-adjacencies1},
the \(\beta\)-module of \(C\) forces the first vertex of the next
encoding comb, and repetition forces the first vertices of all later
combs; the last alternative lies in \(U^1\) of \(K\).
Similarly, the module of the preceding comb forces its first Sidon
endpoint, and repetition forces first Sidon endpoints in all earlier
combs. Here \(\beta_k\) gives the transition from \(A_k\) to \(F_{1,2}\).
Consequently, if \(C\in\{A_i,A_j,F_{i,j}\}\) and \(U\) is a first
half-unit complete to \(\alpha_{i,j}\), the only possible base vertices
in the bag complete to \(\alpha'_{i,j}\) lie in second half-units of
\(D_{i,j}\), by Table~\ref{tab:t1-beta-adjacencies2}.
If \(U\) is instead the following second half-unit, any base vertex
in the bag complete to \(\alpha_{i,j}\) must belong to \(D_{i,j}\).
In both cases, Lemma~\ref{lem:all-module} guarantees such a vertex.
The forced first and first Sidon vertices in the other encoding combs,
and the first four vertices of \(K\), provide no alternative in the
respective module.

Let \(\mathcal E\) consist of the first half-unit edges complete to
\(\alpha_{i,j}\) lying before the selected Sidon vertices in
\(A_i,A_j,F_{i,j}\). Each preceding standard block of \(A_i\) or \(A_j\), and each
preceding standard unit of \(F_{i,j}\), contributes one such edge, so the construction gives
\[
M:=|\mathcal E|=
\sidon{v^i_{n_1}}+\sidon{v^j_{n_2}}+N-\sidon{e_{m_3}}.
\]
We first show \(N\le M\). By Lemma~\ref{lem:all-module}, the bag
\(X_{\ttz'_\ell}\) contains a base vertex \(w_\ell\) complete to
\(\alpha_{i,j}\). Its two vertices of \(D_{i,j}\) are the endpoints
of \(f'_\ell\), neither of which is adjacent to \(\alpha_{i,j}\).
Hence \(w_\ell\) belongs to a first half-unit edge \(h_\ell\) of
\(A_i,A_j\), or \(F_{i,j}\), complete to \(\alpha_{i,j}\).
It has a spoke and is non-adjacent to the selected Sidon vertex of its
comb, so Lemma~\ref{obs-1} gives \(h_\ell\in\mathcal E\).
If \(h_p=h_q\) for \(p<q\), the bag \(X_{\ttz_q}\) meets this same
edge, since \(\ttz'_p<\ttz_q<\ttz'_q\).
The first module constraint then forces a vertex of a second half-unit
of \(D_{i,j}\), although this bag already contains both endpoints of
\(f_q\) and no other base vertex of \(D_{i,j}\), a contradiction.
Thus \(h_1,\ldots,h_N\) are distinct and \(N\le M\).

For the reverse inequality, choose a covering node \(\ttu_h\) for each
\(h\in\mathcal E\). Its left endpoint has a spoke and is non-adjacent
to the selected Sidon vertex, so \(\ttu_h<\ttg\) by the preceding argument.
These nodes are distinct by the width bound.
The first module constraint forces the unique base vertex of \(D_{i,j}\)
in \(X_{\ttu_h}\) to be an endpoint of some \(f'_{\ell(h)}\).
We show that \(h\mapsto\ell(h)\) is injective.

Consider distinct \(h,h'\in\mathcal E\), with \(\ttu_h<\ttu_{h'}\),
and let \(C\) contain \(h\). Let \(\bar h\) be the second half-unit
edge immediately following \(h\), and choose a covering node \(\ttv_h\).
Its left endpoint also has a spoke and lies before, and is non-adjacent
to, the selected Sidon vertex. Hence \(\ttv_h<\ttg\), and
Property~\ref{it:ordering-4} gives \(\ttu_h<\ttv_h\).
If \(h'\) belongs to \(C\), the same property gives
\(\ttv_h<\ttu_{h'}\).
Otherwise, the module constraints force the unique base vertex of
\(C\) in \(X_{\ttu_{h'}}\) to be its first vertex or a first Sidon
endpoint. It cannot lie before \(h\): the base prefix ending there
meets the left endpoint bag of \(\ttP\) and \(X_{\ttu_{h'}}\), but
not the intervening bag \(X_{\ttu_h}\), a contradiction.
It is therefore a first Sidon endpoint after the unit containing \(h\).
The base prefix ending at the right endpoint of \(\bar h\) meets the
left endpoint bag and \(X_{\ttv_h}\), but not \(X_{\ttu_{h'}}\).
Thus \(\ttv_h<\ttu_{h'}\) also in this case.

If \(\ell(h)=\ell(h')\), the bag \(X_{\ttv_h}\) meets the edge
\(f'_{\ell(h)}\), since \(\ttu_h<\ttv_h<\ttu_{h'}\).
It contains both endpoints of \(\bar h\), so this endpoint of
\(f'_{\ell(h)}\) is its only base vertex of \(D_{i,j}\).
The second module constraint, however, requires a base vertex of
\(D_{i,j}\) complete to \(\alpha_{i,j}\), and neither endpoint of
\(f'_{\ell(h)}\) is complete to that module.
This contradiction proves injectivity, and hence \(M\le N\).
\par}

\combchange{Combining the two inequalities, we obtain
\[
N=M=\sidon{v^i_{n_1}}+\sidon{v^j_{n_2}}+N-\sidon{e_{m_3}},
\]
which implies}
\(\sidon{e_{m_3}} = \sidon{v^i_{n_1}}+\sidon{v^j_{n_2}}\).
By the property of the Sidon numbers, \(v^i_{n_1}\) and \(v^j_{n_2}\) are precisely the endpoints of \(e_{m_3}\), which concludes the proof.
\end{proof}

Using the above lemmas, we conclude that \(G\) contains a multicolored clique.
By \Cref{lem:multi-clique}, for every \(i\in[k]\), the bag \(X_{\ttg}\) contains a Sidon vertex of \(A_i\), and for every \(1\le i<j\le k\), it contains a Sidon vertex of \(F_{i,j}\).
For each \(i\in[k]\), let \(v^i_{\ell_i}\) be the vertex of \(G\) corresponding to the Sidon vertex of \(A_i\) contained in \(X_{\ttg}\).
Now consider any pair \(1\le i<j\le k\).
Applying \Cref{lem:edge-clique} to the Sidon vertices of \(A_i\), \(A_j\), and \(F_{i,j}\) contained in \(X_{\ttg}\), we obtain that
\(v^i_{\ell_i}\) and \(v^j_{\ell_j}\) are adjacent in \(G\).
Hence every pair of vertices in
\(\{v^i_{\ell_i}\mid i\in[k]\}\)
is adjacent, implying that this set forms a multicolored clique in \(G\).

\subsection{Putting all together and other consequences}
\label{sub-sec:putting-it-together}

In this section, we prove Theorem~\ref{thm:con-tw-W1-hard}.
We restate the theorem here for reader's convenience.

\restatethmcontwwhard*

\begin{proof}
Recall that the graph \(H\) constructed in the reduction admits a partition
\(V(H)=L\cup R\cup T\cup B\) as in Definition~\ref{def:base-family},
where \(B\) is further partitioned into the collection of combs \(\calB\).
Moreover, \(|T|=\mathcal{O}(k^2)\) and \combchange{\(|L|=|R|=|T|\)}.
\combchange{Set \(C=L\cup R\cup T\), so \(|C|=3|T|=\mathcal{O}(k^2)\).
Deleting \(C\) leaves the disjoint union of the combs in \(H[B]\), and hence the sum of the pathwidth and the cardinality of the minimum feedback vertex set of \(H\) is \(\mathcal{O}(|C|)\).
Consequently, for either connected treewidth variant, the sum of the optimal width, the pathwidth, and the feedback vertex set number is  \(\mathcal{O}(k^2)\).}

We next bound the diameter of \(H\).
The vertices of \(T_2\) ensure that the distance between any two base vertices on the same base path is at most two.
Since \(T_3\) is a clique, any two base vertices belonging to different combs are at distance at most three.
Furthermore, every vertex of \(T\) is adjacent to a base vertex of some comb, and therefore any two vertices of \(T\) are at distance at most five.
\combchange{Every vertex of \(L\cup R\) is adjacent to a vertex of \(T\) by the matchings, every spoke vertex is adjacent to a vertex of \(T\) by its matching, and every base vertex is adjacent to its assigned vertices of \(T_2\) and \(T_3\).
Thus, every vertex of \(L\cup B\cup R\) is within distance one of a vertex of \(T\).}
Consequently, the diameter of \(H\) is at most seven.

\combchange{The forward and backward directions show that the constructed instance \((H,t)\) is a yes-instance of \textsc{Bag-Connected Treewidth} if and only if the input graph has a multicolored clique.
This proves the theorem for \textsc{Bag-Connected Treewidth}}

The same reduction yields the corresponding result for
\textsc{Weak-Connected Treewidth}.
Indeed, every bag-connected tree decomposition is also a weak-connected tree decomposition.
Conversely, the backward direction of the reduction uses only the properties guaranteed by a weak-connected tree decomposition, while the forward direction supplies a bag-connected decomposition.
Hence, the reduction remains valid for \textsc{Weak-Connected Treewidth}, proving the second part of the theorem.
\end{proof}

We conclude this section by observing that the reduction from \textsc{MultiColored Clique} to \textsc{Bag-Connected Treewidth} can be adapted to prove Theorem~\ref{thm:con-pw-W1-hard}.
\combchange{Recall that \(H_1\) is obtained from \(H\) by deleting all spoke vertices.
We first establish the following normalization lemma.}

\begin{lemma}[Normalization]\label{lem:path-normalization}
\combchange{If \(H_1\) admits a weak-connected path decomposition of width at most
\(t=|T|+|\calB|\), then \(H_1-(L\cup R)\) admits a weak-connected path decomposition
of width at most \(t\) whose underlying path satisfies the properties of
Definition~\ref{def:special-path}.}
\end{lemma}
\begin{proof}
\combchange{Let \((\calP,X,Y)\) be a weak-connected path decomposition of \(H_1\)
of width at most \(t\). Since \(L,R\) are cliques and \(2|T|>t+1\),
we may orient \(\calP\) so that \(a<b\), where \(a\) is the last node
whose bag contains \(L\) and \(b\) the first whose bag contains \(R\).
For \(z\in T\), denote its matched vertices by \(z_L\in L,z_R\in R\).
Every bag between \(a,b\) meets each of the pairwise vertex-disjoint paths
\((z_L,z,z_R)\).
The cliques \(L\cup\{u\}\), \(R\cup\{v\}\), for each comb's leftmost
and rightmost base vertices \(u,v\), ensure that it also meets every base path.
Hence
\[
|X_p\cap(L\cup T\cup R)|\ge |T|,
\qquad |X_p\cap B|\ge |\calB| \quad (p\in[a,b]).
\]}

\combchange{Since $(\calP, X,Y)$ is a path decomposition of with $t$, every base vertex occurs in \([a,b]\).}
\combchange{For \(p\in[a,b]\), set
\[
\widehat X_p=T\cup(X_p\cap B),\qquad
\widehat Y_p=T\cup(Y_p\cap B).
\]
Thus, \((\widehat X_p)_{p\in[a,b]}\) is a path decomposition of
\(H_1-(L\cup R)\), with \(\widehat X_p\subseteq\widehat Y_p\) and
\(|\widehat Y_p|\le |Y_p|\le t+1\).}

\combchange{We next show that \(H_1[\widehat Y_p]\) is connected.
The vertices in \(T_2\cup T_3\cup(Y_p\cap B)\) induce a connected subgraph,
since \(T_3\) is a clique and \(Y_p\cap B\) meets every base path.
Recall from the verification of connectivity of the terminal bags that
every vertex of \(T\) has a neighbour in \(B_L\) and in \(B_R\).
If \(z\in T\setminus X_p\), its occurrence interval lies entirely before
or after \(p\); using a neighbour in \(B_R\) or \(B_L\), respectively,
the interval property forces a base neighbour of \(z\) into \(X_p\).
Now suppose that a module \(\gamma=\{z,z'\}\subseteq T_1\) has no vertex
complete to it in \(Y_p\cap B\).
Its two vertices have identical base-vertex neighbourhoods, so the preceding
observation implies \(z,z'\in X_p\).
As \(H_1[Y_p]\) is connected and vertices of \(T_1\) have no neighbours in \(T\),
\(Y_p\) must contain a matched vertex from \(L\cup R\) for each of \(z,z'\).
Thus, \(Y_p\) meets each of \((z_L,z,z_R)\) and \((z'_L,z',z'_R)\)
in at least two vertices, and each of the other such paths in at least one.
Together with its base vertices, this gives
\(|Y_p|\ge |T|+2+|\calB|=t+2\), a contradiction.
Hence every module has a base vertex complete to it in \(\widehat Y_p\),
proving connectivity.}

\combchange{Property~\ref{it:end-2} of Definition~\ref{def:special-path}
and the first part of Property~\ref{it:base-v} hold by construction.
The width bound allows at most two vertices of any base path in a bag. The fact that $(\hat{X}_p)$ is a path decomposition of width at most $t$ now implies  Property~\ref{it:base-v} and Property~\ref{it:cov-3}.}
\end{proof}

\restatethmconpwwhard*
\begin{proof}
\combchange{Use the instance \((H_1,t)\), where \(H_1\) is obtained from \(H\)
by deleting all spoke vertices and
\(t=|T|+|T_3|=|T|+|\calB|=\mathcal{O}(k^2)\).
In Section~\ref{sub-sec:forward-dir}, we constructed a bag-connected path
decomposition of \(H_1\) of width at most \(t\) whenever \(G\) has a
multicolored clique.}

\combchange{Conversely, suppose \(H_1\) admits a weak-connected path decomposition
of width at most \(t\).
Apply Lemma~\ref{lem:path-normalization} and choose the critical node and
critical subpath in the proof of Theorem~\ref{thm:con-tw-W1-hard}.
The proofs of Lemmas~\ref{lem:all-module}--\ref{lem:edge-clique} use only
the properties of Definition~\ref{def:special-path}, the width bound,
and the adjacencies between \(T\) and the base vertices.
They therefore apply to the normalized decomposition and show that
\(G\) contains a multicolored clique.
Since every bag-connected path decomposition is also weak-connected,
this proves correctness of the reduction for both variants.}
\end{proof}

\section{FPT approximation algorithm for connected treewidth(s)} \label{sec:fpt-approx}

The aim of this section is a proof of
Theorem~\ref{thm:con-tw-fpt-approx}, i.e.:
\restatethmcontwapprox*

We will start by showing Part (a) of
Theorem~\ref{thm:con-tw-fpt-approx}, i.e., a $4k+4$ \FPT approximation
algorithm for computing the weak-connected treewidth of a graph.
The idea behind the algorithm closely follows the well-known
$4k+4$ \FPT approximation algorithm for standard treewidth that is
based on balanced separations and which can, e.g., be found
in\cite[Section 7.6]{cygan2015parameterized}. There is, however, one
major difference compared to the algorithm for standard
treewidth. That is, instead of separators, we now require connected
separators, which by itself brings two challenges. First, unlike
standard separators, which can be computed in polynomial-time,
computing connected separators is \NP-complete. Second, unlike their
disconnected counterparts, connected separators can become larger after
removing vertices from a graph (since those might be crucial to
connect the separator). This is an issue because the original
algorithm for treewidth makes crucial use of this fact.
We get around the first
issue by using a known \FPT algorithm~\cite[Theorem 3.7]{marx2013finding}
for finding connected separators and we get around the second issue by
using the fact that the $Y$ sets in a weak-connected tree
decomposition $(T,X,Y)$ do not necessarily satisfy
monotonicity. 

\newcommand{\consep}{\mu^C}
For a graph $G$, and subsets $S,T\subseteq V(G)$,
an \emph{$(S,T)$-separator} is a subset $X\subseteq V(G)$ such that
$S\setminus X$ and $T\setminus X$ lie in distinct components of
$G-X$. Furthermore, an $(S,T)$-separator $X$ is \emph{connected} in
$G$ if $G[X]$ is connected. The minimum cardinality of a connected
$(S,T)$-separator is denoted as $\consep_G(S,T)$. A pair of vertex subsets
$(A,B)$ is a separation in graph $G$ if $A \cup B = V (G)$ and there
is no edge between $A \setminus B$ and $B \setminus A$. Moreover,
$(A\cap B)$ is \emph{connected} if so is $G[A\cap B]$. The separator
of this separation is $A \cap B$, and the order of separation $(A,B)$
is equal to $|A \cap B|$.


The following result allows us 	to compute connected separations.

\begin{lemma}[{\cite[Theorem 3.7]{marx2013finding}}]\label{lem:con-S-T-separator}
  There is a linear-time \FPT algorithm that
  given a graph $G$, two disjoint vertex subsets $S,T\subseteq V(G)$,
  and an integer (parameter) $k$, decides if there is a connected
  $(S,T)$-separator of cardinality at most $k$.
\end{lemma}

The crucial ingredient of the \FPT approximation algorithm for
computing standard treewidth is the fact that every vertex subset can
be separated into two roughly equally-sized parts by a small balanced
separator. The following corollary is the connected analogue
of this result and follows in exactly the same manner (see, e.g., the proof of
\cite[Corollary 7.21]{cygan2015parameterized}).

\begin{corollary}\label{cor:wctwapprpart}
  Let $G$ be a graph of weak-connected treewidth at most $k$ and let
  $S \subseteq V (G)$ be a vertex subset with $|S| = 3k + 4$. Then
  there exists a partition $\{S_A, S_B\}$ of $S$ such that $k + 2 \leq
  |S_A|, |S_B| \leq 2k + 2$ and $\consep_G(S_A, S_B) \leq k + 1$.
\end{corollary}

The following lemma now allows us to compute a balanced connected
separation if one exists.
\begin{lemma}\label{lem:wctw-comp-sep}
  There is a linear-time \FPT algorithm that given a graph
  $G$, an integer (parameter) $k$, and a vertex subset $S \subseteq V(G)$ with
  $|S| = 3k + 4$, finds a partition $\{S_A, S_B\}$ of $S$ such that $k + 2 \leq
  |S_A|, |S_B| \leq 2k + 2$ together with a
  connected $(S_A,S_B)$-separator of size at most $k+1$ if such a
  partition exists and otherwise correctly outputs no. 
\end{lemma}
\begin{proof}
  We start by iterating through $2^{3k+4}$ partitions of $S$ into the
  two sides such that $k + 2 \leq
  |S_A|, |S_B| \leq 2k + 2$. For each partition $\{S_A,S_B\}$, we then apply
  Lemma~\ref{lem:con-S-T-separator} to find a connected
  $(S_A,S_B)$-separator, say $X$, of size at most $k+1$. If such a separator does
  not exist, for any of the considered partitions, we correctly
  output no. Otherwise, we output the first partition $\{S_A,S_B\}$
  for which such a separator $X$ has been found together with $S$.

  The total runtime of the procedure is therefore
  $2^{3k+4}$ times the runtime of the linear-time \FPT algorithm given
  in Lemma~\ref{lem:con-S-T-separator}, which concludes the proof of
  the lemma. 
\end{proof}

\newcommand{\highl}[1]{#1}

We are now ready to prove Part (a) of Theorem~\ref{thm:con-tw-fpt-approx}.
\begin{proof}[Proof of Part (a) of Theorem~\ref{thm:con-tw-fpt-approx}]
  The proof of the lemma is now very similar to the proof
  of~\cite[Lemma 7.18]{cygan2015parameterized} with some subtle but
  important differences. 
  
  We assume that the input graph $G$ is connected, as otherwise
  we can apply the algorithm to each connected component of $G$
  separately, and connect the obtained \highl{weak-connected} tree decompositions
  arbitrarily. Furthermore, we assume that $G$ has at most $kn$ edges,
  since otherwise we can immediately conclude that $\text{tw}(G) > k$
  and \highl{therefore also $\wctw(G)>k$}. Let $m = |E(G)|$.
  
  We present a recursive procedure $\texttt{decompose}(W, S)$
  \highl{for $S, W \subseteq V(G)$}, which tries to decompose the subgraph
  $G[W]$ in such a way that the set $S$ is contained in \highl{(the union
  $X_r\cup Y_r$ of) some bag of}  the
  decomposition. The procedure will work under the assumption that the
  following invariants are satisfied:
  
  \begin{itemize}
  \item[(i)] $|S| \le 3k + 4$ and $W\setminus S\neq \emptyset$,
  \item[(ii)] \highl{$G[W]$, $G[W\setminus S]$, $G[W\cup S]$, and $G[S]$ are
      connected;}
  \item[(iii)] \highl{$N_G(W \setminus S)=S\cap W$, where for a subset $X$ of vertices, $N_G(X)$ is the open neighborhood of $X$, i.e., the set of vertices that are not in $X$ and that are adjacent to some vertex in $X$.  In other
      words, every vertex of $S\cap W$ is adjacent to some vertex of
      $W \setminus S$, and
      the
    vertices of $W \setminus S$ do not have neighbors outside $W$.}
  \end{itemize}

  These invariants exactly express the properties that we want to
  maintain during the algorithm: at each point we process some
  connected subgraph of $G$, which communicates with the rest of $G$
  only via a small interface \highl{$S\cap W$ and $G[S]$ is connected.}
  \highl{Let $W \subseteq V(G)$. We say that $(T,X,Y)$ is a partial
  weak-connected tree decomposition of $(G,W)$
  if $(T,X)$ is a tree decomposition of $G[W]$, $(\bigcup_{t \in
    V(T)}Y_t)\subseteq  V(G)$, $X_t\subseteq Y_t$, and $G[Y_t]$ is connected for
  every $t \in V(T)$.}

The output of procedure
  $\texttt{decompose}(W, S)$ is a rooted \highl{partial weak-connected} tree decomposition
  \highl{$\mathcal{T}_{W,S}=(T,X,Y)$ of $(G,W)$} with width at most
    $4k+4$ such that $S\cap W \subseteq X_r$ (and $S \subseteq Y_r$), where $r$ is the root of
  $\mathcal{T}_{W,S}$. The whole algorithm then boils down to calling
  $\texttt{decompose}(V(G), \emptyset)$; note that the invariants in
  this call are satisfied since we assumed $G$ to be connected.
  
  We now explain how procedure $\texttt{decompose}(W, S)$ is
  implemented. The first step is to construct a set $\hat{S}$ with the
  following properties:
  \highl{
  \begin{itemize}
  \item[(a)] $S \subseteq \hat{S}\subseteq V(G)$ and $(\hat{S}\setminus S)\cap
    W\neq \emptyset$, 
  \item[(b)] $|\hat{S}| \le 4k +5$;
  \item[(c)] every connected component of $G[W \setminus \hat{S}]$
    is adjacent to at most $3k + 4$ vertices of $\hat{S}$ (notice that these vertices actually lie in 
    $\hat{S}\cap W$),
  \item[(d)] $G[\hat{S}]$ is connected.
  \end{itemize}
}

  Intuitively, the set $\hat{S}\cap W$ ($\hat{S}\setminus W)$ is going to form \highl{the
    $X$-part ($Y$-part)} of the root bag of the
  constructed decomposition. Property (b) is needed to ensure small
  width, and property (c) will be essential for maintaining invariant
  (i) when we recurse into connected components of $G[W \setminus
  \hat{S}]$. 
  So far it is not clear why we require \highl{that $\hat{S}$ contains at
  least one more vertex from $W$ than $S$}. This property will be very helpful
  when estimating the running time of the algorithm. In particular,
  this will allow us to show that the number of nodes in the
  constructed tree decomposition is at most $n$.

  The construction of $\hat{S}$ is very simple if $|S|< 3k+4$. We
  just pick a vertex $u \in W\setminus S$ \highl{such that $G[S\cup \{u\}]$
  is connected and put $\hat{S}=S\cup \{u\}$. Note that such a
  vertex $u$ always exists because $S$ satisfies $W\setminus S\neq
  \emptyset$ (property (i)) and because $G[S]$ and $G[W\cup S]$ is connected (property (ii)).}
  It is straightforward to verify that $\hat{S}$ satisfies properties \highl{(a)--(d)}. 

  \highl{Otherwise, we can now assume that $|S| = 3k + 4$ and $W\setminus
  S\neq \emptyset$. If $\text{wctw}(G) \le k$, then
  by Corollary~\ref{cor:wctwapprpart}, there exists a partition
  $\{S_A, S_B\}$ of $S$ such that $k + 2 \le |S_A|, |S_B| \le 2k + 2$ and
  $\consep_{G}(S_A, S_B)$, the minimum size of a connected separator separating
  $S_A$ and $S_B$ in $G$, is at most $k + 1$.} The algorithm iterates
  through all the $2^{3k+4}$ partitions of $S$ into two parts, \highl{and
  applies Lemma~\ref{lem:con-S-T-separator} to verify that the minimum order of
  a connected separation of $G$ separating the sides does not exceed $k +
  1$}. If no partition satisfying the properties expected from $\{S_A,
  S_B\}$ has been found, then \highl{by Corollary~\ref{cor:wctwapprpart} we can safely conclude that
  $\text{wctw}(G) > k$} and the whole
  algorithm can be terminated.
  
  Assume then that a partition $\{S_A, S_B\}$ of $S$ satisfying the required
  properties has been obtained. This means that there exists some
  \highl{connected} separation $(A, B)$ in $G$ that has order at most $k + 1$ and
  separates $S_A$ from $S_B$. 
  \highl{Moreover, this separation
    was computed during the application of Lemma~\ref{lem:con-S-T-separator}, when
    the partition $\{S_A, S_B\}$ was considered.
  }

  \highl{
  We distinguish two cases, i.e., depending on whether or not $(A\cap
  B)\cap (W\setminus S)=\emptyset$. If $(A\cap B)\cap (W\setminus S)=\emptyset$, then because
  $G[W\setminus S]$ is connected (property (ii)) and because
  $N_G(W\setminus S)=S\cap W$ (property (iii)), it holds that either $S\cap W\subseteq
  S_A\subseteq A$ or $S\cap W\subseteq S_B\subseteq B$. Assume without loss of generality that
  $S\cap W\subseteq S_A$ and therefore $S_B\cap (S\cap
  W)=\emptyset$. Consider the set $S'=(S\setminus S_B)\cup (A\cap
  B)$. Note that because $(A\cap B)\cap (W\setminus S)=\emptyset$, we have that
  $S'\cap W=S\cap W$. We claim that $S'$ satisfies properties (i)--(iii) and moreover
  $|S'|<|S|=3k+4$. Because $S'\cap W=S\cap W$ and $W\setminus S\neq
  \emptyset$, we have that $S'$ satisfies $W\setminus S'\neq
  \emptyset$. Furthermore, because $|S_B|\geq k+2>k+1\geq |A\cap B|$,
  we have that $|S'|<|S|=3k+4$, which also shows that $S'$ satisfies
  property (i). Towards showing property (ii), it suffices to show
  that $G[S']$ is connected, which follows because $G[S]$ and
  $G[A\cap B]$ are connected. Finally, $S'$ satisfies property (iii)
  because $S'\cap W=S\cap W$ and because $S$ satisfies property (iii).
  Therefore, by setting $S=S'$, we are now back in the case that
  $|S|<3k+4$ and we can deal with it as described above.
}

\highl{It remains to consider the case that $(A\cap
  B)\cap (W\setminus S)\neq \emptyset$. In this case, we set $\hat{S} =S\cup (A \cap
  B)$. Clearly $|\hat{S}| \le |S| + |A \cap B| \le 3k + 4 + k + 1 = 4k +
  5$, so property (b) is satisfied. Moreover, because $(A\cap B)\cap
  (W\setminus S)\neq \emptyset$ also property (a) is satisfied.}
  For property (c), let $D$ be the
  vertex set of a connected component of $G[W \setminus \hat{S}]$.

      
      
      
      
      

  Since $D$ is connected in $G[W]$ and disjoint from $A \cap B$, it
  follows that $D \subseteq A \setminus B$ or $D \subseteq B \setminus
  A$. Assume the former; the proof for the second case is
  symmetric. Then the vertices of $\hat{S}$ that are adjacent to $D$ can be
  only contained in $(A \setminus B) \cap S$ or in $A \cap
  B$ \highl{(indeed $(A\cap B)\cap W)$ due to property (iii))}. However, we have that:
  
  \[
    |(A \setminus B) \cap S| + |A \cap B| \le |S_A| + |A \cap B| \le (2k + 2) + (k + 1) = 3k + 3,
  \]
  so property (c) indeed holds.
  
  Towards showing property (d), first note that $G[S]$ (because of
  property (ii)) and $G[A\cap
  B]$ are connected. Therefore, every component of $G[S\setminus
  (A\cap B)]$ has a neighbor in $A\cap B$, which because $G[A\cap B]$
  is connected implies that $G[\hat{S}]$ is connected.

  \sloppy Once the set $\hat{S}$ is constructed, procedure $\texttt{decompose}(W,
  S)$ can be completed easily. Let $D_1, D_2, \dots, D_p$ be the
  vertex sets of connected components of $G[W \setminus \hat{S}]$
  (possibly $p=0$). For
  each $i = 1, 2, \dots, p$, we call recursively
  procedure \highl{$\texttt{decompose}(N_G[D_i], S_A \cup (A\cap B))$
  if $N_G(D_i) \subseteq S_A\cup (A\cap B)$ and
  $\texttt{decompose}(N_G[D_i], S_B \cup (A\cap B))$}, otherwise.
\highl{Satisfaction of the invariants (i)--(iii) for these calls can now be
seen as follows. We have already shown
invariant (i), i.e., $|S_A \cup (A\cap B)|,|S_B \cup (A\cap B)|\leq
3k+4$. Invariant (ii) follows because $G[S_A\cup (A\cap B)]$,
$G[S_B\cup (A\cap B)]$, $G[D_i]$, and $G[N_G[D_i]]$ are
connected. Invariant (iii) follows because $N_G(D_i)=(S_A \cup (A\cap
B))\cap N_G[D_i]$ or $N_G(D_i)=(S_B \cup (A\cap B))\cap N_G[D_i]$.}

\sloppy Let $\mathcal{T}_i$ be the partial weak-connected tree
decomposition obtained from the call $\texttt{decompose}(N_G[D_i],
S_A \cup (A\cap B))$ respectively the call $\texttt{decompose}(N_G[D_i],
S_B \cup (A\cap B))$, and let $r_i$ be its root; recall that $X_{r_i}$
contains $N_G(D_i)$.

  We now obtain a rooted \highl{partial weak-connected tree decomposition
  $\mathcal{T}_{W,S}$ of $(G,W)$ as follows}: create a root $r$ with
  bag \highl{$X_r = \hat{S}\cap W$ and $Y_r=\hat{S}\setminus W$}, and for every $i = 1, 2, \dots, p$ attach
  $\mathcal{T}_i$ below $r$ using edge $\{r,r_i\}$. From the
  construction it easily follows that $\mathcal{T}_{W,S}$ is a \highl{partial
  weak-connected tree decomposition of $(G,W)$. Note that $G[X_r\cup
  Y_r]=G[S \cup (A\cap B)]=G[\hat{S}]$ is connected because of property (d)}. Moreover, it has width
  at most $4k + 4$, since \highl{$|\hat{S}| \le 4k + 5$} (property (b)) and
  every \highl{partial weak-connected tree decomposition} $\mathcal{T}_i$ has
  width at most $4k + 4$. Finally, we have that \highl{$X_r = \hat{S}\cap W
  \supseteq S\cap W$}. Hence $\mathcal{T}_{W,S}$ has all the required
  properties and can be output as the result of $\texttt{decompose}(W,
  S)$. Note that $p = 0$ represents the base case; in this situation
  the partial weak-connected tree decomposition $\mathcal{T}_{W,S}$ of
  $(G,W)$
  is a single node $r$ with bags $X_r = \hat{S}\cap W$ and
  $Y_r=\hat{S}\setminus W$.


  This concludes the description of the algorithm, and we are left
  with estimating its running time. For every call of
  $\texttt{decompose}(W, S)$ when $|S| = 3k + 4$, we \highl{apply
  Lemma~\ref{lem:wctw-comp-sep} to obtain the partition of $S$
  together with a connected separator in linear \FPT time}.

All the other operations performed in $\texttt{decompose}(W,
  S)$, like partitioning \highl{$G[W \setminus \hat{S}]$} into
  connected components or joining the decompositions obtained in the
  recursive calls, can be easily implemented in $\mathcal{O}(n + m) =
  \mathcal{O}(kn)$ time. In total, operations performed in procedure
  $\texttt{decompose}(W, S)$ (excluding subcalls) \highl{therefore take linear \FPT time}.

  Hence, it remains to prove an upper bound on how many times
  procedure $\texttt{decompose}(W, S)$ is called. Observe that each
  call of $\texttt{decompose}(W, S)$ creates exactly one new node of
  the output \highl{partial weak-connected tree decomposition of
    $(G,W)$} (the root bag with $X_r = \hat{S}\cap W$ and $Y_r=\hat{S}\setminus W$), so
  equivalently we can bound the total number of nodes constructed by
  the algorithm. This is precisely the point where we will use property
  (a) of the set $\hat{S}$ computed in each call.

  Let $\mathcal{T}$ be the \highl{final weak-connected tree decomposition of $G$} output by
  the algorithm. For each call $\texttt{decompose}(W, S)$, we have
  that the set \highl{$\hat{S}\cap W$}, which is the $X$-part of the bag at the root of the returned
  decomposition $\mathcal{T}_{W,S}$, contains at least one vertex $u$
  that does not belong to $S$. Consequently, the root of
  $\mathcal{T}_{W,S}$ is the unique top-most node of $\mathcal{T}$
  whose bag contains $u$. Since for every call $\texttt{decompose}(W,
  S)$ we can find such a vertex $u$, and these vertices are pairwise
  different, we infer that the total number of constructed nodes does
  not exceed the total number of vertices in the graph, which is
  $n$. Therefore, procedure $\texttt{decompose}(W, S)$ is called at
  most $n$ times, and the whole algorithm therefore runs in
  \highl{quadratic \FPT time}.
\end{proof}

We will now show Part (b) of
Theorem~\ref{thm:con-tw-fpt-approx}, i.e., a $2k(k-1)$ \FPT approximation
algorithm for computing the bag-connected treewidth of a graph.
Our algorithm has three main ingredients: (1) an \FPT algorithm to
compute the treewidth of a graph, (2) a lower bound for the
bag-connected treewidth of a graph in terms of $\ell$, i.e., the
smallest natural number $\ell$ such that
the cycles of length at most $\ell$ generate the cycle space of $G$, and (3) a
polynomial-time algorithm that given a tree decomposition of a graph
of width $k$ computes a bag-connected tree decomposition of width at
most $k(\ell(G)-2)$.

The following lemma is well-known and provides ingredient (1).

\begin{lemma}[\cite{DBLP:journals/siamcomp/Bodlaender96}]\label{lem:tw-const}
  There is a linear-time \FPT algorithm that given a graph $G$, and an 
  integer (parameter) $k$ either constructs a tree decomposition of
  width at most $k$ or concludes that $\tw(G)>k$.
\end{lemma}


The following lemma, which follows from~\cite[Lemma
  7.1]{diestel2018connected} together with \cite[Proposition
  1.1]{DBLP:journals/combinatorics/GeorgakopoulosS09} provides
  ingredient (2).
\begin{lemma}\label{lem:ctw-ell}
  $\ctw(G)\geq \lceil \ell(G)/2\rceil$ for every graph $G$.
\end{lemma}
\begin{proof}
  Let $G$ be a graph and $H$ be a subgraph of $G$. We say that $H$ is
  \emph{geodesic} if $d_H(x,y)=d_G(x,y)$ for every two vertices $x,y \in
  V(H)$, where $d_H(x,y)$ and $d_G(x,y)$ are the distances between $x,y$ in $H$ and
  $G$, respectively. We denote by $g(G)$ the length of a longest
  geodesic cycle in $G$. Because of~\cite[Lemma
  7.1]{diestel2018connected}, it holds that $\ctw(G)\geq \lceil g(G)/2\rceil$.
  Moreover, since the set of all geodesic cycles generates the cycle
space of $G$ (see, e.g., \cite[Proposition
  1.1]{DBLP:journals/combinatorics/GeorgakopoulosS09}), we obtain that
  $\ell(G)\leq g(G)$ and therefore
  $\ctw(G)\geq \lceil \ell(G)/2\rceil$.
\end{proof}

Finally the following lemma, which follows directly from the proof of
\cite[Theorem 2]{hamann2016bounding}, provides ingredient (3).
\begin{lemma}[{\cite[Theorem 2]{hamann2016bounding}}]\label{lem:ctw-const-from-tw}
  There is a polynomial-time algorithm that given a graph $G$ together
  with a tree decomposition of $G$ of width at most $k$ constructs a
  bag-connected tree decomposition of $G$ of width at most $k(\ell(G)-2)$.
\end{lemma}
\begin{proof}
  The proof of the lemma uses the construction provided in
  \cite[Theorem 2]{hamann2016bounding} and here we only argue that the
  construction can be achieved in polynomial-time.
  
  Let $\mathcal{T}=(T,X)$ be the provided tree decomposition of $G$ of
  width at most $k$. The construction first uses
  \cite{DBLP:conf/latin/FraigniaudN06} to
  obtain a stable tree decomposition $\mathcal{T'}=(T',X')$ of $G$
  width at most $k$ in time $\bigoh(|V(G)|^3k)$. Note that a tree
  decomposition $(T^*,X^*)$ is \emph{stable} if $G[\bigcup_{t \in
    T^*_{t_1}}X_t]$ and $G[\bigcup_{t \in
    T^*_{t_2}}X_t]$ are connected for every edge $t_1t_2$ of $T$. It then goes through the nodes $t$ of $T'$ from
  top to bottom (using a node ordering of $T'$ such that each node precedes its
  descendants in $T'$), and connects each bag $X_t$ by adding
  $t$-admissible paths, i.e., a shortest path in $G$ that connects two components of $G[X_t']$ and lies entirely in
  $X_{T_t'}'$ for some $t \in V(T')$. They show that in this way one adds
  at most the number of components of $G[X_t']$ $t$-admissible paths
  for every node $t \in V(T')$. Therefore, the total runtime of the
  second step is at most
  $\bigoh(|V(T')|k(|V(G)|+|E(G)|))=\bigoh(k^2|V(G)|^2)$ and the
  total runtime of the algorithm is therefore at most $\bigoh(k^2|V(G)|^3)$. 
\end{proof}
We are now ready to provide a proof of Part (b) of
Theorem~\ref{thm:con-tw-fpt-approx}.
\begin{proof}[Proof of Part (b) of Theorem~\ref{thm:con-tw-fpt-approx}]
    
  The algorithm first employs Lemma~\ref{lem:tw-const} to find a tree decomposition
  of $G$ of width at most $k$ if one exists in \FPT time parameterized
  by $k$. If such a tree decomposition does not exist, the algorithm
  correctly outputs no (this is correct because $\ctw(G)\geq
  \tw(G)$). Otherwise, let $\mathcal{T}$ be the obtained tree
  decomposition of $G$ of width at most $k$ and let $\mathcal{T}^+$ be
  the bag-connected tree decomposition obtained from $\mathcal{T}$ using
  Lemma~\ref{lem:ctw-const-from-tw} having width at most
  $k(\ell(G)-2)$. Let $w$ be the width of $\mathcal{T}^+$.
  The algorithm now checks whether $\lceil (w/k+2)/2\rceil>k$. If this
  is the case, then $k<\lceil \ell(G)/2 \rceil\leq \ctw(G)$ (using Lemma~\ref{lem:ctw-ell})
  and the algorithm correctly rejects. Otherwise, the algorithm outputs $\mathcal{T}^+$, which
  is correct because $k(\ell(G)-2)\leq k(2k-2)=2k(k-1)$.
\end{proof}


\newcommand{\abs}[1]{|#1|} 
\newcommand{\ent}[1]{\lfloor #1 \rfloor} 
\newcommand{\ind}[1]{\mathbf{1}_{\{#1\}}} 
\newcommand{\ter}{ter} 
\newcommand{\T}[1]{T(#1)}
\newcommand{\I}[1]{ I_{#1}=(X_{i_{#1}}, S_{I_{#1}}, \int {I_{#1}},\ext {I_{#1}},\paire {I_{#1})}}
\newcommand{\Part}[1]{ I_{#1}^p=(x_{#1}, \int {I_{#1}^p},\ext {I_{#1}^p},\paire {I_{#1}^p)}}
\newcommand{\A}[1]{A(#1)}
\newcommand{\D}[1]{\vec{D(#1)}}
\newcommand{\p}[1]{p(#1)}
\newcommand{\Up}[1]{Up(#1)}
\newcommand{\Down}[1]{Down(#1)}
\newcommand{\Ac}[1]{Acc(#1)}
\newcommand{\Aug}[1]{Aug(\vec{#1})}
\newcommand{\Red}[1]{Red(\vec{#1})}
\newcommand{\val}[1]{val_#1}
\renewcommand{\int}[1]{D_{int}{{(#1)}}}
\newcommand{\ext}[1]{D_{ext}{{(#1)}}}
\newcommand{\paire}[1]{D_{pair}{{(#1)}}}
\newcommand{\R}[1]{R{{(#1)}}}
\newcommand{\Rint}[1]{R_{int}{{(#1)}}}
\newcommand{\Rext}[1]{R_{ext}{{(#1)}}}
\newcommand{\Rpaire}[1]{R_{pair}{{(#1)}}}
\newcommand{\dimx}[1]{\dim(#1)}
\newcommand{\ensvec}{V_x}
\newcommand{\ddeux}[2]{d_{\leq #2}(#1)}
\newcommand{\distvec}[2]{\vec{\mathbf{{d_{#1}}(#2)}}}

\renewcommand{\vec}{\mathbf}

\section{Nice bag-connected tree decompositions}\label{sec:algo}\label{sec:nice-tree-decomposition}



Nice tree decompositions, introduced by Kloks~\cite{Kloks94}, are a classic and very useful tool to design treewidth-based dynamic programming schemes. It is well known that any tree decomposition of a graph $G$ can be converted to a nice tree decomposition of the same width. We recall the definition (see for example Chapter~7 in the book~\cite{cygan2015parameterized}). 

\begin{definition}
	A \emph{nice tree decomposition} of a graph $G$ is a tree decomposition $(T, (X_t)_{t \in	V(T)})$ such that each internal node of $T$ has one or two children, with the following properties.
	\begin{itemize}[noitemsep]
				
		\item Each node of $T$ belongs to one of the following types: \emph{introduce}, \emph{forget}, \emph{join} or \emph{leaf}.
		
		\item A \emph{join node} $t$ has two children $t_1$ and $t_2$ such that $X_t = X_{t_1} = X_{t_2}$.
		
		\item An \emph{introduce node} $t$ has one child $t'$ such that $X_t \setminus \{x\} = X_{t'}$, where $x \in X_t$.
		
		\item A \emph{forget node} $t$ has one child $t'$ such that $X_t  = X_{t'} \setminus \{x\}$, where $x \in X_{t'}$.
		
		\item A \emph{leaf node} $t$ is a leaf of $T$ with $X_t=\emptyset$.
		
		\item The tree $T$ is rooted at a node $r$ called \emph{root node} with $X_r = \emptyset$.
		
	\end{itemize}
\end{definition}

We next prove that a nice tree decomposition can be obtained for bag-connected treewidth as well, without a too large increase in the maximum bag size.




\begin{lemma}\label{lemma:niceBagConnectedTreeDecomposition}
	If a graph $G$ has a bag-connected tree decomposition of width at most~$k$ containing $N$ nodes, for some integer $k\geq 1$, then $G$ has a nice bag-connected tree decomposition of width at most~$2k$ containing at most $\bigoh(kN)$ nodes, that can be computed in time $\bigoh(nm)$ where $n$ and $m$ are the number of vertices and edges of $G$.
\end{lemma}

\begin{proof}
	Let $(T, (X_t)_{t\in V(T)})$ be a bag-connected tree decomposition of $G$ rooted at an arbitrary node $r$ and of width at most $k$. First, for each leaf $v$ of $T$, introduce a node $v'$ with $X_{v'}=\emptyset$ and make it a child of $v$ in $T$. Then, introduce a node $r'$ with $X_r=\emptyset$ and make it the parent of $r$. Then, for each node $v$ and children $v_1,v_2$ such that $X_v\not= X_{v_1}$, introduce a new node $v'$ with $X_{v'}=X_{v}$; make $v'$ a child of $v$; and make $T_{v_1}$ the subtree of $v'$. Now we reduce the degree of the nodes of the resulting tree in the standard way: for each node $v\not= r'$ with parent $u$ and children $v_1,v_2,v_3$, introduce a new node $v'$ with $X_{v'}=X_v$, make $v'$ a child of $u$ and parent of $v$; and make $T_{v_3}$ a subtree of $v'$. By repeating the above process, we obtain a bag-connected tree decomposition $T'$ where any node has at most two children, and, moreover, if a node $v$ in $T'$ has two children $v_1$ and $v_2$, then $X_v=X_{v_1}=X_{v_2}$. 
	
	Now, for each node $v$ of $T'$ and its parent $u$ such that $|X_u\setminus X_v|\geq 2$, or $|X_u\setminus X_u|=1$ and $|X_u\triangle X_v|\geq 2$, do the following.  Let $Y=X_v\cap X_u$. As $G[X_u]$ is connected, there is a vertex $w\in X_u\setminus X_v$ which is adjacent to at least one vertex of $Y$. Add a new (\emph{introduce}) node $z$ with $X_z=X_v\cup \{w\}$, and update $T'$ by making $z$ the parent of $v$ and a child of $u$. Since $G[X_u]$ is connected, $G[X_z]$ is also connected. Perform the above steps repeatedly on $T'$. 
	Note that the resulting tree satisfies $|X_u\setminus X_v|\leq 1$ for any node $v$ with $u$ as the parent. Moreover, if $|X_u\setminus X_v|=1$ then $v$ is the only child of $u$ and $X_v\subseteq X_u$.
	
	Observe that once the above step cannot be applied, the width of $T'$ is at most twice that of $T$. Moreover, for any node $v$ and its parent $u$, $G[X_u\cap X_v]$ is connected. Now we can add the \emph{forget} nodes. Suppose there exists a node $v$ and its parent $u$ in $T'$ with $|X_v\setminus X_u|\geq 2$. Let $Y=X_u\cap X_v$ 
	Observe that $Y=X_u$ and therefore $G[Y]$ is connected.  Since $X_v$ is connected, there exists a vertex $w$ of $X_v$ that has the maximum distance from $Y$ in $G[X_v]$. Formally, $w\in X_v$ such that  
	$\distg{G[X_v]}{Y}{w}=\max\{\distg{G[X_v]}{Y}{w'} : w'\in X_v\}$. 
	Add a (\emph{forget}) node $z$ such that $X_z=X_v\setminus \{w\}$, and update $T'$ by making $z$ the parent of $v$ and a child of $u$. 
	
	We claim that $G[X_z]$ is connected. Indeed, for any two vertices  $w_1,w_2\in X_z$, $\distg{G[X_v]}{Y}{w_1} \leq \distg{G[X_v]}{Y}{w}$ and $\distg{G[X_v]}{Y}{w_2} \leq \distg{G[X_v]}{Y}{w}$. Hence, there exist paths $P_1$ and $P_2$ such that for $i\in \{1,2\}$, $P_i$ contains $w_i$ and a vertex of $Y$. Moreover, for $i\in \{1,2\}$, $P_i$ does not contain $w$. Since $G[Y]=G[X_u]$ is connected, and $w\notin Y$, $w_1$ and $w_2$ lie in the same connected component in $G[X_v\setminus \{w\}]=G[X_z]$. 
	
	
	Hence $G[X_z]$ is connected. It can be verified that, after applying the above steps repeatedly whenever possible, the resulting $(T',(X_t)_{t \in	V(T')})$ is a nice bag-connected tree decomposition of $G$ rooted at $r'$ and having width at most $2k$. Moreover, for each node of $T$ at most $2k$ new nodes are created. Hence, the total number of nodes in the modified tree decomposition is $O(kN)$. The modiefied tree decompostion can be obtained by applying BFS on the graph induced by the vertices on each node of $T$, and therefore the running time for creating the modified tree decomposition is $O(nm)$. 
\end{proof}



\newcommand{\intt}{\mathsf{Int}}
\newcommand{\extt}{\mathsf{Ext}}

\newcommand{\sfP}{\mathsf{P}}
\newcommand{\sfQ}{\mathsf{Q}}
\newcommand{\sfR}{\mathsf{R}}
\newcommand{\sfS}{\mathsf{S}}
\newcommand{\sfB}{\mathsf{B}}

\newcommand{\calR}{\mathcal{R}}

\newcommand{\prof}{{\mathsf{prof}}}

\newcommand{\proj}{\textsf{proj}}

\newcommand{\RDC}{\textsf{RDC}}
\newcommand{\RDP}{\textsf{RDP}}

\newcommand{\bfa}{\mathbf{a}}
\newcommand{\bfb}{\mathbf{b}}
\newcommand{\bfp}{\mathbf{p}}
\newcommand{\bfq}{\mathbf{q}}
\newcommand{\bfv}{\mathbf{v}}
\newcommand{\bfx}{\mathbf{x}}
\newcommand{\bfy}{\mathbf{y}}

\newcommand{\side}[1]{{s(#1)}}
\newcommand{\opp}{{\mathsf{opp}}}
\newcommand{\ord}{{\mathsf{ord}}}

\newcommand{\dd}{\mathsf{d}}

\section{Algorithmic application: \GSproblem}\label{sec:gs-fpt}

We provide evidence of the usefulness of bag-connected treewidth, by proving Theorem~\ref{thm:md-gs-fpt} using a dynamic programming scheme based on \emph{relative distance profiles}.
We refer to Section~\ref{sec:overview} for an overview of the algorithm.

\subsection{Problem definition}

Let us recall the \GSproblem problem, introduced in~\cite{harary1993geodetic}.

\defproblemout{\GSproblem}{A graph $G$.}{A minimum-size geodetic set of $G$, that is, a set $S$ of vertices of $G$ such that for any vertex $v$ of $G$, there exist two vertices $x,y$ in $S$ such that $v$ lies on some shortest path between $x$ and $y$.}

\medskip

The \emph{interval} $I(x,y)$ between two vertices $x,y$ is defined as the set of vertices $v$ lying on some shortest path between $x$ and $y$.
Note that equivalently, a geodetic set can be defined as a set of vertices $S$ such that $V(G)=\bigcup_{x,y\in S} I(x,y)$.
We now prove Theorem~\ref{thm:md-gs-fpt}, restated below.

\restatethmmdgsfpt*

\subsection{Objects of the dynamic programming}

In the remainder of this section, we will work with an input graph $G$ and a nice tree decomposition $(T, (X_t)_{t \in V(T)})$ of $G$ of width~$w$ and length~$\ell$, as defined in Section~\ref{sec:nice-tree-decomposition}. (We will then see that both $w$ and $\ell$ can be bounded by a function of the bag-connected treewidth.) 
We assume that $G$ is connected, that its vertices are labeled from $1$ to $n=|V(G)|$, and that all distances in $G$ have been precomputed.

If $t$ is a node of $T$, by $G_t$ we mean the graph induced by all the vertices that appear in some bag of the subtree of $T$ rooted at $t$.
We denote by $\intt_t=V(G_t)\setminus X_t$ and $\extt_t=V(G)\setminus V(G_t)$ the sets of \emph{interior} and \emph{exterior} vertices \wrt $t$, respectively.
Note that the bag $X_t$ separates $\intt_t$ from $\extt_t$.
Moreover, since $G$ is connected, we may assume that the nodes $t$ of $T$ that are neither a leaf or the root have non-empty bag $X_t$.

\paragraph{Signed relative distance profiles.}
Let $t$ be a node of $T$ such that $X_t\neq\emptyset$, and list its vertices as $x_1,\ldots,x_q$ in increasing order of their label.
For $a\notin X_t$, its \emph{signed relative distance profile} (or \emph{profile} for short) \emph{\wrt $t$} is
\[
	\prof_t(a)=(s,d_1,\ldots,d_q)
\]
where $d_i=d(a,x_i)-d(a,X_t)$, and where $s=-$ if $a\in \intt_t$ and $s=+$ if $a\in \extt_t$.
Note that $d_i\in \{0,\ldots,\ell\}$ for all $1\leq i\leq q$.
Consequently, there are at most $2(\ell+1)^q$ profiles \wrt $t$.

We define
\[
	\RDP(t)=\{\prof_t(a):a\in V(G)\setminus X_t\},
\]
and denote by $\RDP^+(t)$ and $\RDP^-(t)$ its subsets of positive and negative profiles, respectively.
If $\bfa=(s,d_1,\dots,d_q)$ is a distance profile, by $\opp(\bfa)$ we mean the profile obtained by reversing the sign, i.e., $(s',d_1,\dots,d_q)$ where $s'\in \{+,-\}\setminus \{s\}$.
We assume that the coordinates of our profiles start from index $0$.
Hence, if $\bfa$ is a distance profile, $\bfa[0]$ denotes its sign.
Moreover, for convenience, if $x=x_i$ is an element of $X_t$, we may note $\bfa[x]$ instead of $\bfa[i]$.

The \emph{relative distance class} associated to a profile $\bfa$ is
\[
	V_t(\bfa)=\{a\notin X_t : \prof_t(a)=\bfa\}.
\]

For two relative distance profiles $\bfa,\bfb\in \RDP(t)$, we define
\[
	M_t(\bfa,\bfb)
	=\min_{x\in X_t}(\bfa[x]+\bfb[x]).
\]
Note that for any vertices $a,b$ of respective profiles $\bfa,\bfb$ such that $I(a,b)\cap X_t\neq\emptyset$, the vertices $x\in X_t$ minimizing $\bfa[x]+\bfb[x]$ are precisely those belonging to some shortest $a$--$b$ path.

For a positive relative distance profile $\bfa\in\RDP^+(t)$, we extend the coordinate notation to every vertex $v\in V(G_t)\setminus X_t$ by setting
\[
	\bfa[v]
	=\min_{x\in X_t}(\bfa[x]+d(x,v)).
\]
Note that since $X_t$ separates $\intt_t$ and $\extt_t$, every vertex $a$ represented by $\bfa$ satisfies $\bfa[v]=d(a,v)-d(a,X_t)$ for every $v\in V(G_t)$.
In particular, this value is independent of the chosen representative.

Finally, for a node $t$ such that $X_t=\emptyset$, we define no distance profile and put $\RDP(t)=\RDP^+(t)=\RDP^-(t)=\emptyset$.

\paragraph{Traces of intervals on bags and subtrees.}

\begin{figure}
	\centering
	\includegraphics[scale=1.1]{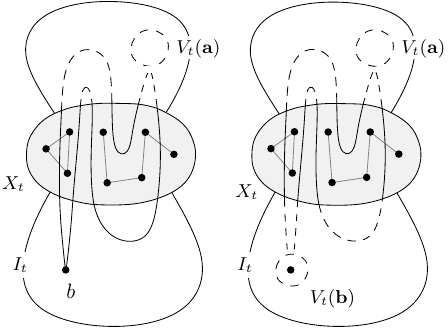}
	\caption{A subtree-interval (left) with implicit endpoint $\bfa$ represented by its relative distance class, and explicit endpoint $b$, and its bag projection (right) which yields a bag-interval.
	Dashed connections through the exterior are not part of the interval.}
	\label{fig:DP:intervals}
\end{figure}

We extend the notion of interval to allow signed relative distance profiles in place of vertices, in the contexts of a subtree and of a bag of the tree decomposition.
See Figure \ref{fig:DP:intervals} for an illustration of these notions.

Let us first focus on a bag $X_t$ of the decomposition.
For two vertices $a,b\in X_t$, we call \emph{bag-interval} the set
\[
	B_t(a,b)=I(a,b)\cap X_t.
\]
For a profile $\bfa\in \RDP(t)$ and a vertex $b\in X_t$, we define
\[
	B_t(\bfa,b) = \{x\in X_t : \bfa[x]+d(x,b)=\bfa[b]\}.
\]
For two relative distance profiles $\bfa,\bfb\in \RDP(t)$, we define
\[
	B_t(\bfa,\bfb)
	=\{v\in X_t: \bfa[v]+\bfb[v]=M_t(\bfa,\bfb)\}.
\]

Let us now focus on the graph $G_t$ induced by the subtree of the decomposition rooted at $t$.
For two vertices $a,b\in V(G_t)$, we call \emph{subtree-interval} the set
\[
	S_t(a,b)=I(a,b)\cap V(G_t).
\]
For a positive relative distance profile $\bfa\in\RDP^+(t)$ and a vertex $b\in V(G_t)$, we define
\[
	S_t(\bfa,b)
	=\{v\in V(G_t):
	\bfa[v]+d(v,b)=\bfa[b]\}.
\]
For two positive relative distance profiles $\bfa,\bfb\in\RDP^+(t)$, we define
\[
	S_t(\bfa,\bfb)
	=\{v\in V(G_t):
	\bfa[v]+\bfb[v]=M_t(\bfa,\bfb)\}.
\]

Note that in the definitions above, the endpoint of an interval is part of the interval if it is an actual vertex, and is not part of the interval when it is a profile.
Also, intersecting subtree-intervals with the bag gives the corresponding bag-intervals, that is, $S_t(\bfa,\bfb)\cap X_t=B_t(\bfa,\bfb)$ and whenever $b\in X_t$, $S_t(\bfa,b)\cap X_t=B_t(\bfa,b)$.

In the following, we use the symmetric notations $B_t(a,\bfb)=B_t(\bfb,a)$ and $S_t(a,\bfb)=S_t(\bfb,a)$ whenever the endpoints belong to the domains specified above.
Moreover, we shall call \emph{mixed interval} (\resp vertex, profile interval) an interval involving both a vertex and a profile (\resp two vertices, two profiles).

\begin{lemma}\label{lem:bag-interval-realization}
	Let $t$ be a node with $X_t\neq\emptyset$.
	For every $a\in V(G)\setminus X_t$ and $b\in X_t$, we have
	\[
		I(a,b)\cap X_t=B_t(\prof_t(a),b).
	\]
	For distinct $a,b\in V(G)\setminus X_t$, $I(a,b)\cap X_t\neq \emptyset$ if and only if
	\[
		d(a,b)=d(a,X_t)+d(b,X_t)+M_t(\prof_t(a),\prof_t(b)),
	\]
	and whenever this equality holds, we have $I(a,b)\cap X_t=B_t(\prof_t(a),\prof_t(b))$.
	In particular, these conclusions hold whenever $a\in \intt_t$ and $b\in \extt_t$.
	Moreover, for every $a\in V(G_t)$, every $\bfp\in\RDP^+(t)$, and every $b\in V_t(\bfp)$, we have $S_t(a,\bfp)=I(a,b)\cap V(G_t)$.
\end{lemma}

\begin{proof}
	For $a\notin X_t$ and $u\in X_t$, the profile definition gives $d(a,u)=d(a,X_t)+\prof_t(a)[u]$.
	If $b\in X_t$, substituting this identity into $d(a,u)+d(u,b)=d(a,b)$ gives the first assertion.
	If both $a$ and $b$ lie outside the bag, then
	\[
		\min_{u\in X_t}(d(a,u)+d(u,b))
		=d(a,X_t)+d(b,X_t)+M_t(\prof_t(a),\prof_t(b)).
	\]
	By the triangle inequality, the left-hand side is at least $d(a,b)$, with equality exactly when $I(a,b)$ meets $X_t$.
	In that case, the vertices $u$ minimizing the left-hand side are precisely the bag vertices on shortest $a$--$b$ paths, proving the claimed bag-interval identity.
	If $a\in \intt_t$ and $b\in \extt_t$, the separator property ensures that their interval meets $X_t$.
	Finally, for $b\in V_t(\bfp)$ with $\bfp$ positive, the identity $\bfp[v]=d(b,v)-d(b,X_t)$ holds for every $v\in V(G_t)$.
	Substituting it into the definition of $S_t(a,\bfp)$ proves the last assertion.
\end{proof}

Note that the definitions of bag- and subtree-intervals only involve distances profiles and distances in $X_t$ and $G_t$.
We derive the following.

\begin{observation}\label{obs:bag-subtree-intervals-poly}
	Every bag-interval and subtree-interval \wrt $t$ can be computed in $O(w^2)$ and $O(n^2)$ times given its endpoints and distances profiles.
\end{observation}

A \emph{trace \wrt $t$} is a tuple $\sfR=(\alpha,I,\beta)$ with $\alpha,\beta\in X_t\cup\RDP(t)$ such that $I=B_t(\alpha,\beta)\neq\emptyset$, i.e., it consists of a non-empty bag-interval with the explicit information of its endpoints.
We additionally require $\alpha\neq\beta$ whenever both endpoints belong to $X_t$, excluding the trivial trace $(a,\{a\},a)$, since selected bag vertices will also be stored as part of a state.
However, the equality of the two endpoints is allowed when they are profiles, as two distinct vertices may have the same profile.
As a notational convention, we use Greek letters for these endpoints, since they may be vertices or profiles.
Note that when an endpoint is a profile, the trace does not specify its vertex representative.
In particular, a trace whose endpoints are profiles need not be realizable by actual vertices.
The requirements on selected representatives, including their distinctness and whether their interval realizes the claimed bag-interval, will be specified in the definition of realizability, in the next paragraphs.

By Observation~\ref{obs:bag-subtree-intervals-poly}, one can check in polynomial time whether a tuple $\sfR=(\alpha,I,\beta)$ is a trace by checking its endpoint conditions and computing the corresponding bag-interval.

Finally, note that the endpoints $\alpha$ and $\beta$ play symmetric roles.
We nevertheless write traces as tuples $(\alpha,I,\beta)$ rather than pairs $(\{\alpha,\beta\},I)$ for notational convenience, and identify a trace with the tuple obtained by exchanging its endpoints.
We say that a trace $(\alpha,I,\beta)$ is \emph{positive-positive} if $\alpha,\beta\in \RDP^+(t)$, that it is \emph{negative-negative} if $\alpha,\beta\in \RDP^+(t)$, and that it is \emph{positive-negative} if one of the two endpoints is a positive profile, and the other is negative.

\paragraph{Partial solutions and states.}

A \emph{partial solution \wrt $t$} is a set $S\subseteq V(G_t)\cup\RDP^+(t)$ such that
\[
	V(G_t)\subseteq\bigcup_{\alpha,\beta\in S}S_t(\alpha,\beta).
\]
In other words, every vertex of $G_t$ is covered by an interval whose endpoints are selected vertices of $G_t$ or positive profiles representing vertices outside $G_t$.
Pairs of equal vertices are allowed, with $S_t(a,a)=\{a\}$, so every selected vertex is covered.
Pairs of equal positive profiles are also allowed, as they may represent two distinct exterior vertices.
The \emph{order} of a partial solution is $\ord(S)=|S\cap V(G_t)|$, namely the number of selected vertices already contained in $G_t$.

A \emph{state \wrt $t$} is a pair $\sfS=(D,\calR)$, where $D\subseteq X_t$ records the selected bag vertices and $\calR$ is a set of traces \wrt $t$.
We require that every bag vertex is either selected or belongs to the bag-interval of some trace:
\[
	X_t\subseteq D\cup\bigcup_{(\alpha,I,\beta)\in\calR}I.
\]
Moreover, every explicit endpoint of a trace must be selected, that is, $\{\alpha,\beta\}\cap X_t\subseteq D$ for every $(\alpha,I,\beta)\in\calR$.
Additionally, we impose the following \emph{closure conditions}, which simplifies the transitions:
\begin{enumerate}
	\item For every two distinct vertices $a,b\in D$, the trace $(a,B_t(a,b),b)$ belongs to $\calR$.
	\item For every $a\in D$ and every profile $\bfp$ occurring in $\calR$, the trace $(a,B_t(a,\bfp),\bfp)$ belongs to $\calR$.
	\item For every negative profile $\bfa$ and positive profile $\bfb$ both occurring in $\calR$, the trace $(\bfa,B_t(\bfa,\bfb),\bfb)$ belongs to $\calR$.
\end{enumerate}
The first two requirements apply to every vertex of $D$, whether or not it already occurs as a trace endpoint.
However, we do not impose an analogous requirement on pairs of profiles that are both negative or both positive.
For two negative profiles, the existence of selected representatives whose interval meets $X_t$ depends on the actual selected vertices.
For two positive profiles, recording a trace specifies a \emph{promise} concerning exterior representatives, which will be checked through the transitions.

Recording $D$ independently of the existence of a non-trivial trace simplifies the accounting of selected vertices in the transitions.

Using Observation~\ref{obs:bag-subtree-intervals-poly}, one can check whether a proposed pair $\sfS=(D,\calR)$ defines a state in polynomial time.

\begin{observation}\label{obs:number-of-states}
	The number of states \wrt a node $t$ is at most $2^{(\ell+1)^{\bigoh(w)}}$.
\end{observation}

\begin{proof}
	Each endpoint of a trace is either a bag vertex or a profile, giving at most $w+2(\ell+1)^w$ possibilities.
	Since the endpoints $\alpha,\beta$ uniquely determine the bag-interval $I=B_t(\alpha,\beta)$, there are at most $\left(w+2(\ell+1)^w\right)^2$ possible traces.
	A state consists of a subset of these traces together with a subset $D\subseteq X_t$, giving at most
	\[
		2^{w+\left(w+2(\ell+1)^w\right)^2}
		=2^{(\ell+1)^{\bigoh(w)}}
	\]
	possibilities, which could only be reduced by our constraints in the definitions of intervals and states.
\end{proof}

\paragraph{Realizability and values.}

Let $t$ be a node of the tree decomposition, and let $\sfS=(D,\calR)$ be a state \wrt $t$.
Let $S\subseteq V(G_t)\cup\RDP^+(t)$ be a partial solution \wrt $t$, and write $A=S\cap V(G_t)$ for its vertices, and $P=S\cap\RDP^+(t)$ for its profiles.
We say that $S$ \emph{realizes} $\sfS$ if the following conditions hold:
\begin{enumerate}
	\item The selected bag vertices are exactly those recorded in the state, that is, $A\cap X_t=D$.
	\item The set $P$ consists exactly of the positive profiles occurring as endpoints of traces in $\calR$.
	\item For every negative profile $\alpha$ occurring as an endpoint of a trace in $\calR$, we have $A\cap V_t(\alpha)\neq\emptyset$.
	\item For every trace $(\alpha,I,\beta)\in\calR$ with $\alpha,\beta\in\RDP^-(t)$, there exist distinct vertices $a\in A\cap V_t(\alpha)$ and $b\in A\cap V_t(\beta)$ such that $I(a,b)\cap X_t=I$.
	\item The vertices of $G_t$ must be covered by the (exact or relative) intervals, i.e.,
	\[
		V(G_t)\subseteq A
		\cup \bigcup_{\substack{a,b\in A\\a\neq b}} S_t(a,b)
		\cup \bigcup_{\substack{a\in A\\\beta\in P}} S_t(a,\beta)
		\cup \bigcup_{\substack{(\alpha,I,\beta)\in\calR\\\alpha,\beta\in\RDP^+(t)}} S_t(\alpha,\beta).
	\]
	\item If $X_t\neq\emptyset$, we impose the following \emph{completeness condition} on intervals involving selected vertices.
	For each $a\in A$, define its endpoint representation by
	\[
		\kappa_t(a)=
		\begin{cases}
			a & \text{if $a\in X_t$,}\\
			\prof_t(a) & \text{if $a\in V(G_t)\setminus X_t$,}
		\end{cases}
	\]
	where $\prof_t(a)\in\RDP^-(t)$ is the negative relative distance profile of $a$ \wrt $t$.
	For every two distinct vertices $a,b\in A$ such that $I(a,b)\cap X_t\neq\emptyset$, we require
	\[
		(\kappa_t(a),I(a,b)\cap X_t,\kappa_t(b))\in\calR.
	\]
	Moreover, for every $a\in A$ and every $\bfp\in P$, we require
	\[
		(\kappa_t(a),B_t(\kappa_t(a),\bfp),\bfp)\in\calR.
	\]
	When $X_t=\emptyset$, this condition is vacuous and $\kappa_t$ is left undefined. (This will only concern leaf and root nodes.)
\end{enumerate}

The fourth condition implies that, whenever $\alpha=\beta\in\RDP^-(t)$, the set $A$ contains at least two vertices of $V_t(\alpha)$.
It additionally requires that these vertices witness the claimed bag-interval.
The representatives witnessing different traces need not be the same.

Positive profiles represent promises concerning selected vertices outside $G_t$.
The role of the state is to describe how these promises are used.
In particular, a trace $(\alpha,I,\alpha)$ with $\alpha\in\RDP^+(t)$ records a promise involving two distinct exterior vertices of this profile, although $\alpha$ occurs only once in the set $P$.
Such promises are not required to have actual exterior witnesses at this stage.
The transition rules will preserve these promises until they can be checked against selected vertices.

For a state $\sfS$ \wrt $t$, its \emph{value} $\dd_t[\sfS]$ is the minimum order $|S\cap V(G_t)|$ of a partial solution $S$ realizing $\sfS$.
We let $\dd_t[\sfS]=+\infty$ if no such partial solution exists.
\subsection{Computation of the values}

We show how the values of states can be computed in bottom-up fashion.

\subsubsection{Leaf nodes.}

Let $t$ be a leaf node.
Then $X_t=\emptyset$ and $V(G_t)=\emptyset$.
Since $D\subseteq X_t$, necessarily $D=\emptyset$.
Moreover, traces are required to have non-empty bag-intervals, so no trace exists \wrt $t$.
Consequently, the only state for $t$ is $\sfS=(\emptyset,\emptyset)$.

Let $S=A\cup P$ be a partial solution realizing this state with $A$ its vertices, and $P$ its positive profiles.
Since $A\subseteq V(G_t)$, we have ${A=\emptyset}$.
Furthermore, realizability requires that $P$ consist exactly of the positive profiles occurring as endpoints of recorded traces, so $P=\emptyset$.
Thus, the only partial solution realizing $\sfS$ is $S=\emptyset$.
Conversely, the closure conditions on the state and all realizability conditions, including completeness and coverage, hold vacuously, and the order of this partial solution is $0$.
This proves the following lemma.

\begin{lemma}\label{lem:dp-leaf-node}
	If $t$ is a leaf node, then its only state is $(\emptyset,\emptyset)$, and $\dd_t[(\emptyset,\emptyset)]=0$.
\end{lemma}

\subsubsection{Introduce nodes.}

Let $t$ be an introduce node with child $t'$.
Then $X_t=X_{t'}\cup\{x\}$ for some vertex $x\notin V(G_{t'})$, $V(G_t)=V(G_{t'})\cup\{x\}$, and $X_{t'}$ separates $x$ from $V(G_{t'})\setminus X_{t'}$.
We first consider $X_{t'}\neq\emptyset$; the empty case is handled at the end of the recurrence proof.

\begin{figure}
	\centering
	\includegraphics[scale=1.2]{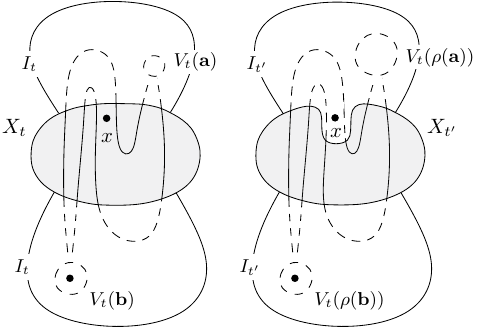}
	\caption{The projection of a trace on $X_{t'}$. The projection of the negative profile does not change its corresponding distance class, while the projection of the positive profile results in a possibly larger distance class.}
	\label{fig:DP:introduce}
\end{figure}

We first define projections of profiles and traces from $t$ to $t'$.
These operations are illustrated in Figure~\ref{fig:DP:introduce}.

\paragraph{Projecting profiles.}

For a profile $\bfp\in\RDP(t)$, let $\rho(\bfp)$ be its projection to $X_{t'}$, defined for each $u\in X_{t'}$ by
\[
	\rho(\bfp)[u]=\bfp[u]-\min_{z\in X_{t'}}\bfp[z].
\]
The sign is unchanged.
This operation removes the coordinate $x$ and ensures that the closest vertex of the bag gets value $0$ when projecting to $X_{t'}$.
In the following, we call \emph{normalization} the subtraction.
Note that projecting a positive profile produces a unique profile, although several positive profiles \wrt $t$ may have the same projection.
We further make the following observation which follows from the fact that $X_{t'}$ is a separator, hence that for a negative profile, the coordinate at $x$ is uniquely determined by the coordinates on $X_{t'}$.

\begin{observation}\label{obs:introduce:profile-projection}
	The map $\rho$ induces a bijection between the negative profiles \wrt $t$ and those \wrt $t'$.
	Moreover, for every profile $\bfp\in\RDP^-(t)$, its projection requires no normalization after restricting its coordinates, $\bfp[x]=\min_{u\in X_{t'}}(\rho(\bfp)[u]+d(u,x))$, and $V_t(\bfp)=V_{t'}(\rho(\bfp))$.
\end{observation}


\paragraph{Projecting intervals and traces.}

The projection $\pi(\alpha)$ of an endpoint $\alpha$ of a trace is defined by
\[
	\pi(\alpha)=
	\begin{cases}
		\alpha & \text{if $\alpha\in X_{t'}$,}\\
		\prof_{t'}(x) & \text{if $\alpha=x$,}\\
		\rho(\alpha) & \text{if $\alpha\in\RDP(t)$.}
	\end{cases}
\]
For a trace $\sfR=(\alpha,I,\beta)$ \wrt $t$ with $I\cap X_{t'}\neq\emptyset$, we define
\[
	\pi(\sfR)=(\pi(\alpha),I\cap X_{t'},\pi(\beta)).
\]
If $I\cap X_{t'}=\emptyset$, its projection is empty and is discarded.
For a set of traces $\calR$, let $\pi(\calR)$ denote the set of its non-empty projections.
Note that different traces may have the same projection.
When $X_{t'}=\emptyset$, we set $\pi(\calR)=\emptyset$, without defining the projection of individual endpoints.

The next two lemmas describe the projections of bag-intervals and subtree-intervals from $t$ to $t'$, and yield the corresponding statement for traces.

\begin{lemma}\label{lem:introduce:bag-projection}
	For every $\alpha,\beta\in X_t\cup\RDP(t)$ such that $B_t(\alpha,\beta)\cap X_{t'}\neq\emptyset$,
	\[
		B_{t'}(\pi(\alpha),\pi(\beta))
		=B_t(\alpha,\beta)\cap X_{t'}.
	\]
	Moreover, if at least one of $\alpha,\beta$ is a negative profile, then $B_t(\alpha,\beta)\cap X_{t'}\neq\emptyset$.
	If both are negative profiles, then for any distinct $a\in V_t(\alpha)$ and $b\in V_t(\beta)$, we have that $I(a,b)\cap X_t=B_t(\alpha,\beta)$ if and only if $I(a,b)\cap X_{t'}=B_{t'}(\pi(\alpha),\pi(\beta))$.
\end{lemma}

\begin{proof}
	Every profile $\bfp\in\RDP(t)$ satisfies $\bfp[u]\leq\bfp[v]+d(u,v)$ for $u,v\in X_t$, by the triangle inequality applied to a representative.
	Suppose first that both endpoints are profiles.
	If their bag-interval meets $X_{t'}$, the minimum defining $M_t(\alpha,\beta)$ is attained in $X_{t'}$.
	Restricting the coordinates to $X_{t'}$ and subtracting the normalization constants therefore gives
	\[
		M_{t'}(\rho(\alpha),\rho(\beta))
		=M_t(\alpha,\beta)-\min_{u\in X_{t'}}\alpha[u]-\min_{u\in X_{t'}}\beta[u].
	\]
	The minimizers on $X_{t'}$ are unchanged, proving the first assertion in this case.

	If one endpoint is a vertex of $X_{t'}$ and the other is a profile, the normalization of the profile yields, by the definition of mixed bag-interval, the desired bag-interval.
	If both endpoints belong to $X_{t'}$, the assertion follows directly by intersecting their actual interval with $X_{t'}$.
	If the endpoints are $x$ and a vertex of $X_{t'}$, it follows from Lemma~\ref{lem:bag-interval-realization} applied at $t'$.
	The pair $(x,x)$ has bag-interval $\{x\}$ and does not satisfy the hypothesis.
	It remains to consider the endpoints $x$ and a profile $\bfp$.
	Their bag-interval meets $X_{t'}$ exactly when
	\[
		\bfp[x]=\min_{u\in X_{t'}}(d(x,u)+\bfp[u]).
	\]
	Under this hypothesis, its intersection with $X_{t'}$ is the set of minimizers of $d(x,u)+\bfp[u]$ there.
	Subtracting $d(x,X_{t'})$ and $\min_{u\in X_{t'}}\bfp[u]$ shows that these are precisely the minimizers defining $B_{t'}(\prof_{t'}(x),\rho(\bfp))$.
	This proves the first assertion for all endpoint types.

	Next suppose that $\alpha$ is negative.
	If $\beta\in X_{t'}$, the bag-interval contains $\beta$.
	If $\beta=x$, Observation~\ref{obs:introduce:profile-projection} gives the preceding minimum equality and hence a non-empty intersection with $X_{t'}$.
	If $\beta$ is a profile, choose $u\in X_{t'}$ such that $\alpha[x]=\alpha[u]+d(u,x)$, using the same observation.
	The triangle inequality for $\beta$ gives
	\[
		\alpha[u]+\beta[u]\leq\alpha[u]+d(u,x)+\beta[x]=\alpha[x]+\beta[x].
	\]
	Thus the minimum of $\alpha+\beta$ on $X_t$ is attained in $X_{t'}$, proving the second assertion.

	Finally, suppose that both profiles are negative.
	Their normalization constants are zero, and the preceding assertions give $M_t(\alpha,\beta)=M_{t'}(\rho(\alpha),\rho(\beta))$.
	For any representatives $a,b$ as in the statement, we also have $d(a,X_t)=d(a,X_{t'})$ and $d(b,X_t)=d(b,X_{t'})$.
	The distance equality characterizing realization of their bag-interval in Lemma~\ref{lem:bag-interval-realization} is therefore the same at $t$ and $t'$.
	This proves the final equivalence.
\end{proof}

\begin{corollary}\label{cor:introduce:trace-projection}
	Let $\sfR=(\alpha,I,\beta)$ be a trace \wrt $t$ such that $I\cap X_{t'}\neq\emptyset$.
	Then $\pi(\sfR)=(\pi(\alpha),I\cap X_{t'},\pi(\beta))$ is a trace \wrt $t'$.
\end{corollary}

\begin{proof}
	The projected interval is non-empty and equals the bag-interval of the projected endpoints by Lemma~\ref{lem:introduce:bag-projection}.
	If both projected endpoints are bag vertices, they are unchanged parent endpoints and hence are distinct.
	Thus the projected tuple satisfies all trace conditions.
\end{proof}

\begin{lemma}\label{lem:introduce:subtree-projection}
	For every $a\in V(G_{t'})$ and every $\beta\in\{x\}\cup\RDP^+(t)$,
	\[
		S_t(a,\beta)\cap V(G_{t'})
		=S_{t'}(a,\pi(\beta)).
	\]
	For $\alpha,\beta\in\{x\}\cup\RDP^+(t)$ with $(\alpha,\beta)\neq(x,x)$,
	\[
		S_t(\alpha,\beta)\cap V(G_{t'})=
		\begin{cases}
			S_{t'}(\pi(\alpha),\pi(\beta)) & \text{if $B_t(\alpha,\beta)\cap X_{t'}\neq\emptyset$,}\\
			\emptyset & \text{if $B_t(\alpha,\beta)\cap X_{t'}=\emptyset$.}
		\end{cases}
	\]
\end{lemma}

\begin{proof}
	For every positive parent profile $\bfp$ and every $v\in V(G_{t'})$, the separator property and the profile definitions give
	\begin{align*}
		\bfp[v]&=\rho(\bfp)[v]+\min_{u\in X_{t'}}\bfp[u],\\
		d(x,v)&=\prof_{t'}(x)[v]+d(x,X_{t'}).
	\end{align*}
	Indeed, a representative of $\bfp$ lies outside both subtrees, and the difference between its distances to $X_{t'}$ and $X_t$ is $\min_{u\in X_{t'}}\bfp[u]$.
	Also, $x$ lies outside $G_{t'}$.
	Applying these identities at both $a$ and $v$ makes the additive constants cancel from the defining equality for $S_t(a,\beta)$.
	This proves the first assertion, for either type of $\beta$.

	We will also use the inequality
	\[
		\bfa[v]+\bfb[v]\geq M_{t'}(\bfa,\bfb)
	\]
	for positive child profiles $\bfa,\bfb$ and $v\in V(G_{t'})$.
	Choose $u\in X_{t'}$ attaining $\bfa[v]=\bfa[u]+d(u,v)$.
	Since $\bfb$ is represented by an exterior vertex, the triangle inequality gives $\bfb[u]\leq\bfb[v]+d(u,v)$.
	Consequently,
	\[
		M_{t'}(\bfa,\bfb)\leq\bfa[u]+\bfb[u]\leq\bfa[u]+d(u,v)+\bfb[v]=\bfa[v]+\bfb[v].
	\]

	To prove the second assertion, first suppose that $\alpha,\beta\in\RDP^+(t)$.
	The shift identities give, for every $v\in V(G_{t'})$,
	\begin{align*}
		&\alpha[v]+\beta[v]-\min_{u\in X_{t'}}(\alpha[u]+\beta[u])\\
		&\hspace{1em}=\rho(\alpha)[v]+\rho(\beta)[v]-M_{t'}(\rho(\alpha),\rho(\beta)).
	\end{align*}
	If $B_t(\alpha,\beta)$ meets $X_{t'}$, the minimum on the left equals $M_t(\alpha,\beta)$, so the equality defining the parent subtree-interval is exactly the equality defining the child subtree-interval.
	Otherwise that minimum is strictly greater than $M_t(\alpha,\beta)$, while the right-hand side is nonnegative by the preceding inequality.
	Hence no vertex of $G_{t'}$ belongs to the parent subtree-interval in this case.

	It remains, by symmetry, to consider $\alpha=x$ and $\beta\in\RDP^+(t)$.
	The same shift identities give
	\begin{align*}
		&d(x,v)+\beta[v]-\min_{u\in X_{t'}}(d(x,u)+\beta[u])\\
		&\hspace{1em}=\prof_{t'}(x)[v]+\rho(\beta)[v]-M_{t'}(\prof_{t'}(x),\rho(\beta)).
	\end{align*}
	If $B_t(x,\beta)$ meets $X_{t'}$, the minimum on the left equals $\beta[x]$, and the two subtree-interval equalities coincide.
	Otherwise that minimum is strictly greater than $\beta[x]$, by the triangle inequality and the definition of $B_t(x,\beta)$.
	Again the right-hand side is nonnegative, so the parent subtree-interval has empty intersection with $V(G_{t'})$.
\end{proof}

\paragraph{Computing the value.}

We prove the following recurrence.

\begin{lemma}\label{lem:introduce:recurrence}
	Let $t$ be an introduce node with child $t'$ and introduced vertex $x$.
	Let $\sfS=(D,\calR)$ be a state \wrt $t$, and let $\sfS'=(D\cap X_{t'},\pi(\calR))$.
	Then $\sfS'$ is a state \wrt $t'$, and
	\[
		\dd_t[\sfS]=
		\begin{cases}
			\dd_{t'}[\sfS']+1 & \text{if $x\in D$,}\\
			\dd_{t'}[\sfS'] & \text{otherwise.}
		\end{cases}
	\]
\end{lemma}

\begin{proof}
	Write $D'=D\cap X_{t'}$ and $\calR'=\pi(\calR)$, so that $\sfS'=(D',\calR')$.
	Let $P$ and $P'$ be the sets of positive profiles occurring in $\calR$ and $\calR'$, respectively.
	Suppose first that $X_{t'}\neq\emptyset$.

	We first verify that $\sfS'$ is a state.
	Every member of $\calR'$ is a trace by Corollary~\ref{cor:introduce:trace-projection}.
	Projection preserves coverage of $X_{t'}$ by Lemma~\ref{lem:introduce:bag-projection}, and every explicit endpoint remains selected in $D'$.
	It also preserves the closure conditions: selected child bag vertices lift to the same selected parent bag vertices, negative child profiles occurring in $\calR'$ lift to their unique negative parent profiles, and positive child profiles occurring in $\calR'$ lift to positive parent profiles or to $x\in D$.
	For each trace required by child closure, parent closure therefore supplies a trace on these lifted endpoints.
	Its projection is non-empty, since it has an endpoint in $X_{t'}$ or a negative endpoint.
	Thus all traces required by child closure belong to $\calR'$.

	We now prove the $\leq$ inequality, assuming that $\dd_{t'}[\sfS']<+\infty$, since otherwise this inequality is immediate.
	Let $S'=A'\cup P'$ be a partial solution of minimum order realizing $\sfS'$, where $A'=S'\cap V(G_{t'})$.
	Then $|A'|=\dd_{t'}[\sfS']$.
	Put $A=A'\cup(D\cap\{x\})$ and $S=A\cup P$.
	Then $A\cap X_t=D$.
	Every parent trace with a negative endpoint has a non-empty projection by Lemma~\ref{lem:introduce:bag-projection}.
	Since this projection belongs to $\calR'$, its negative endpoints have selected representatives in $A'$.
	Observation~\ref{obs:introduce:profile-projection} shows that these representatives have the required parent profiles.
	For a parent trace $(\alpha,I,\beta)$ with two negative endpoints, realizability at $t'$ provides distinct selected representatives $a$ and $b$ satisfying $I(a,b)\cap X_{t'}=I\cap X_{t'}$.
	By Lemma~\ref{lem:introduce:bag-projection}, these same representatives satisfy $I(a,b)\cap X_t=I$.
	Hence all requirements concerning the realization of trace endpoints hold.

	We next verify the completeness requirement in realizability, using the endpoint representations $\kappa_t$ and $\kappa_{t'}$ defined there.
	For distinct $a,b\in A'$, if $I(a,b)$ meets $X_t$, then it also meets $X_{t'}$ by the separator property.
	Completeness at $t'$ gives
	\[
		(\kappa_{t'}(a),I(a,b)\cap X_{t'},\kappa_{t'}(b))\in\calR'.
	\]
	For every $a\in A'$, we have $\kappa_{t'}(a)=\pi(\kappa_t(a))$.
	Moreover, $\pi$ is injective on $X_{t'}\cup\RDP^-(t)$, and no other endpoints project to $X_{t'}\cup\RDP^-(t')$.
	Thus $\calR'=\pi(\calR)$ supplies a parent trace with endpoints $\kappa_t(a)$ and $\kappa_t(b)$.
	Its bag-interval is $I(a,b)\cap X_t$, by the definition for two bag vertices and Lemma~\ref{lem:bag-interval-realization} for the other cases.

	The remaining required traces involve $x\in D$ or a positive profile in $P$.
	Suppose that $x\in D$ or $P\neq\emptyset$; if neither holds, completeness has already been established.
	We claim that $D'\cup P'\neq\emptyset$.
	Indeed, otherwise every trace in $\calR'$ would have two negative endpoints, and coverage of the non-empty child bag would imply $\calR'\neq\emptyset$.
	Hence some negative parent profile would occur in $\calR$.
	Parent closure pairs this profile with $x\in D$ or a profile of $P$, giving a non-empty projected trace with a positive endpoint, contrary to $P'=\emptyset$.
	Consequently, for each $a\in A'\setminus X_{t'}$, the profile $\kappa_{t'}(a)$ occurs in $\calR'$: pair $a$ with a selected vertex of $D'$ or a profile of $P'$, and apply completeness at $t'$.
	It follows that $\kappa_t(a)$ occurs in $\calR$.
	Closure of $\sfS$ now supplies $(\kappa_t(a),B_t(\kappa_t(a),\bfp),\bfp)$ for every $a\in A$ and $\bfp\in P$, and $(\kappa_t(a),B_t(\kappa_t(a),x),x)$ for every $a\in A'$ when $x\in D$.
	These are exactly the remaining traces required by completeness.

	We check coverage using the restricted coverage condition in the definition of realizability.
	Selected vertices of $A'$ remain selected, and intervals between two vertices of $A'$ remain available.
	If a vertex of $G_{t'}$ is covered using $a\in A'$ and $\bfp'\in P'$, the equality $\calR'=\pi(\calR)$ provides an endpoint $\beta\in P\cup(D\cap\{x\})$ with $\pi(\beta)=\bfp'$.
	By Lemma~\ref{lem:introduce:subtree-projection}, the interval with endpoints $a$ and $\beta$ covers the same vertices of $G_{t'}$.
	A recorded child trace with two positive endpoints is the projection of either a parent trace with two positive endpoints, or a parent trace with endpoints $x\in D$ and $\bfp\in P$.
	These are the only possibilities, since a trace cannot have both endpoints equal to the bag vertex $x$.
	Lemma~\ref{lem:introduce:subtree-projection} therefore supplies a permitted parent interval covering the same vertices.
	Thus all vertices of $G_{t'}$ remain covered.

	If $x\in D$, then $x$ is selected.
	Otherwise, the state condition supplies a trace $(\alpha,I,\beta)\in\calR$ with $x\in I$.
	The realizability conditions for its endpoints, established above, imply that this trace covers $x$ by a permitted subtree-interval.
	For two negative endpoints, use the distinct selected representatives satisfying $I(a,b)\cap X_t=I$; for two positive endpoints, use the recorded trace itself; the remaining cases follow from the interval formulas and the separator property.
	Therefore $S$ realizes $\sfS$.
	Its order is $|A'|+1$ if $x\in D$ and $|A'|$ otherwise, proving the $\leq$ inequality.

	\medskip

	We now prove the $\geq$ inequality, assuming that $\dd_t[\sfS]<+\infty$, since otherwise this inequality is immediate.
	Let $S=A\cup P$ be a partial solution of minimum order realizing $\sfS$, with $A=S\cap V(G_t)$.
	Put $A'=A\setminus\{x\}$ and $S'=A'\cup P'$.
	Then $A'\cap X_{t'}=D'$.
	Every negative endpoint in a projected trace retains its selected representatives by Observation~\ref{obs:introduce:profile-projection}.
	A child trace with two negative endpoints is the projection of a parent trace with two negative endpoints.
	The distinct selected representatives of the parent trace also realize the child bag-interval, by Lemma~\ref{lem:introduce:bag-projection}.
	Thus all requirements concerning the selected bag vertices and the realization of trace endpoints hold.

	We next verify completeness.
	For distinct $a,b\in A'$ whose interval meets $X_{t'}$, completeness at $t$ and projection give
	\[
		(\kappa_{t'}(a),I(a,b)\cap X_{t'},\kappa_{t'}(b))\in\calR'.
	\]
	For $a\in A'$ and $\bfp'\in P'$, choose $\beta\in P\cup(D\cap\{x\})$ with $\pi(\beta)=\bfp'$.
	Completeness at $t$ gives $(\kappa_t(a),B_t(\kappa_t(a),\beta),\beta)\in\calR$.
	Its bag-interval meets $X_{t'}$, since $\kappa_t(a)$ either belongs to $X_{t'}$ or is a negative profile.
	Its projection is
	\[
		(\kappa_{t'}(a),B_{t'}(\kappa_{t'}(a),\bfp'),\bfp')\in\calR',
	\]
	as required.

	It remains to verify that $S'$ covers $G_{t'}$.
	Selected vertices other than $x$ remain selected, and intervals between selected vertices different from $x$ are unchanged on $V(G_{t'})$.
	An interval involving $a\in A'$ together with $x\in D$ or a profile in $P$ is preserved by the first part of Lemma~\ref{lem:introduce:subtree-projection}.
	Completeness at $t$ records its trace, whose projection is non-empty because $\kappa_t(a)\in X_{t'}\cup\RDP^-(t)$.
	Thus its projected positive endpoint belongs to $P'$.
	An interval involving $x\in D$ and a positive profile in $P$, or a recorded pair of positive profiles, is preserved by the second part of the same lemma.
	Its parent trace belongs to $\calR$, by closure in the former case and by the restricted coverage condition in the latter.
	Whenever such an interval covers a vertex of $G_{t'}$, its projection is non-empty and belongs to $\calR'$.
	Hence $S'$ realizes $\sfS'$.
	Its order is $|A|-1$ if $x\in D$ and $|A|$ otherwise, proving the $\geq$ inequality.

	\medskip

	Finally, suppose that $X_{t'}=\emptyset$.
	Then $t'$ is a leaf of $T$ and $\sfS'=(\emptyset,\emptyset)$ is its only state of value $0$. 
	Moreover, $V(G_t)=X_t=\{x\}$, so no negative profile exists \wrt $t$.
	The coverage and closure conditions on $\sfS$ imply that $D\cup P$ realizes $\sfS$, including its completeness requirement.
	Every realization has order $|D|$, so $\dd_t[\sfS]=|D|$.
	This proves the recurrence also in this case.
\end{proof}

\subsubsection{Forget nodes.}

Let $t$ be a forget node with child $t'$.
Then $X_{t'}=X_t\cup\{x\}$ for some vertex $x\notin X_t$, and $G_t=G_{t'}$.
Thus $\intt_t=\intt_{t'}\cup\{x\}$ and $\extt_t=\extt_{t'}$.
In particular, $X_t$ separates $x$ from the exterior vertices.
We first consider $X_t\neq\emptyset$ and handle the empty case at the end of the recurrence proof.

As for the introduce node, we define projections of profiles and traces.
In this subsection, however, $\rho$ and $\pi$ denote projections from $t'$ to $t$.

\paragraph{Projecting profiles.}

For a profile $\bfp\in\RDP(t')$, define its projection to $X_t$ by
\[
	\rho(\bfp)[u]=\bfp[u]-\min_{z\in X_t}\bfp[z]
\]
for every $u\in X_t$, keeping its sign unchanged.
Negative profiles may merge under this projection, and a projected negative class may also contain $x$.
Positive profile classes, however, are preserved.

\begin{observation}\label{obs:forget:profile-projection}
	The map $\rho$ induces a bijection from $\RDP^+(t')$ to $\RDP^+(t)$.
	For every $\bfp\in\RDP^+(t')$, its projection requires no normalization after restricting its coordinates, and $\bfp[x]=\min_{u\in X_t}\allowbreak{}(\rho(\bfp)[u]+d(u,x))$.
	Moreover, $V_{t'}(\bfp)=V_t(\rho(\bfp))$.
\end{observation}


\paragraph{Projecting intervals and traces.}
The following definitions are analogous to the introduce node case, with $t$ and $t'$ exchanged.

For an endpoint $\alpha\in X_{t'}\cup\RDP(t')$, define
\[
	\pi(\alpha)=
	\begin{cases}
		\alpha & \text{if $\alpha\in X_t$,}\\
		\prof_t(x) & \text{if $\alpha=x$,}\\
		\rho(\alpha) & \text{if $\alpha\in\RDP(t')$.}
	\end{cases}
\]
Here $\prof_t(x)$ is a negative profile, since $x\in \intt_t$.
For a trace $\sfR'=(\alpha,I,\beta)$ \wrt $t'$ with $I\cap X_t\neq\emptyset$, put
\[
	\pi(\sfR')=(\pi(\alpha),I\cap X_t,\pi(\beta)).
\]
If $I\cap X_t=\emptyset$, its projection is discarded.
For a set of traces $\calR'$, let $\pi(\calR')$ be the set of its non-empty projections.
Different child traces may have the same projection.
When $X_t=\emptyset$, we set $\pi(\calR')=\emptyset$ without defining projections of individual endpoints.

\begin{lemma}\label{lem:forget:bag-projection}
	For every $\alpha,\beta\in X_{t'}\cup\RDP(t')$ such that $B_{t'}(\alpha,\beta)\cap X_t\neq\emptyset$, we have
	\[
		B_t(\pi(\alpha),\pi(\beta))=B_{t'}(\alpha,\beta)\cap X_t.
	\]
	Moreover, if at least one endpoint is a positive profile, then $B_{t'}(\alpha,\beta)\cap X_t\neq\emptyset$.
\end{lemma}

\begin{proof}
	If both endpoints are profiles and their bag-interval meets $X_t$, the minimum defining $M_{t'}(\alpha,\beta)$ is attained in $X_t$.
	Restricting the coordinates and subtracting their normalization constants preserves its minimizers on $X_t$, proving the first assertion in this case.
	If one endpoint belongs to $X_t$ and the other is a profile, the normalization constant cancels from the defining equality of the mixed bag-interval.
	If both endpoints belong to $X_t$, intersecting their actual interval with $X_t$ gives the assertion directly.
	For endpoints $x$ and a vertex of $X_t$, the assertion follows from Lemma~\ref{lem:bag-interval-realization} at $t$.
	The pair $(x,x)$ has bag-interval $\{x\}$ and does not satisfy the hypothesis.
	It remains to consider $x$ and a profile $\bfp$.
	The triangle inequality for a representative of $\bfp$ gives $\bfp[x]\leq d(x,u)+\bfp[u]$ for every $u\in X_t$.
	Their bag-interval therefore meets $X_t$ exactly when
	\[
		\bfp[x]=\min_{u\in X_t}(d(x,u)+\bfp[u]).
	\]
	Under this hypothesis, its intersection with $X_t$ consists of the minimizers on the right.
	Subtracting $d(x,X_t)$ and $\min_{u\in X_t}\bfp[u]$ shows that these are precisely the minimizers defining $B_t(\prof_t(x),\rho(\bfp))$.

	Now suppose that $\alpha$ is positive.
	If $\beta\in X_t$, the bag-interval contains $\beta$.
	If $\beta=x$, Observation~\ref{obs:forget:profile-projection} gives the preceding minimum equality.
	If $\beta$ is a profile, choose $u\in X_t$ such that $\alpha[x]=\alpha[u]+d(u,x)$, using the same observation.
	The triangle inequality for $\beta$ gives
	\[
		\alpha[u]+\beta[u]\leq\alpha[u]+d(u,x)+\beta[x]=\alpha[x]+\beta[x].
	\]
	Thus the minimum defining their bag-interval is attained in $X_t$, proving the second assertion.
\end{proof}

\begin{corollary}\label{cor:forget:trace-projection}
	Every non-empty projection of a trace \wrt $t'$ is a trace \wrt $t$.
	In particular, every trace with a positive endpoint has a non-empty projection.
\end{corollary}

\begin{proof}
	Lemma~\ref{lem:forget:bag-projection} gives the required bag-interval identity and non-emptiness assertions.
	If both projected endpoints are bag vertices, they are unchanged child endpoints and hence are distinct.
	Coincident profile endpoints remain allowed by the definition of a trace.
\end{proof}

\begin{lemma}\label{lem:forget:subtree-projection}
	For every $a\in V(G_t)$ and $\bfp\in\RDP^+(t')$, we have
	\[
		S_t(a,\rho(\bfp))=S_{t'}(a,\bfp).
	\]
	For every $\bfa,\bfb\in\RDP^+(t')$, we have
	\[
		S_t(\rho(\bfa),\rho(\bfb))=S_{t'}(\bfa,\bfb).
	\]
\end{lemma}

\begin{proof}
	By Observation~\ref{obs:forget:profile-projection}, an exterior representative has the same distance to $X_t$ and $X_{t'}$.
	Consequently, for every $\bfp\in\RDP^+(t')$ and every $v\in V(G_t)=V(G_{t'})$, the extended coordinates satisfy $\rho(\bfp)[v]=\bfp[v]$.
	This proves the first equality.
	For two positive profiles, Lemma~\ref{lem:forget:bag-projection} shows that their child bag-interval meets $X_t$.
	Since neither profile requires normalization, we obtain $M_t(\rho(\bfa),\rho(\bfb))=M_{t'}(\bfa,\bfb)$.
	The defining equalities of the two subtree-intervals are therefore identical.
\end{proof}

\paragraph{Projecting states.}

For a child state $\sfS'=(D',\calR')$, the pair $(D'\cap X_t,\pi(\calR'))$ is a parent state.
Indeed, Corollary~\ref{cor:forget:trace-projection} ensures that all its recorded tuples are traces, and restriction preserves bag coverage and selection of explicit endpoints.
To verify closure, a selected parent bag vertex lifts to the same selected child bag vertex, a negative profile occurring in $\pi(\calR')$ lifts to an occurring negative child profile or to $x\in D'$, and a positive parent profile occurring there lifts to its positive child profile.
Each trace required by parent closure is thus the projection of a trace required by child closure.
Its projection is non-empty because it has an endpoint in $X_t$ or a positive profile endpoint.
When $X_t=\emptyset$, the projected pair is simply the unique state $(\emptyset,\emptyset)$.
Note that this may only happen for $t$ the root of $T$.

Different child states may project to the same parent state.
For a state $\sfS=(D,\calR)$ \wrt $t$, let $F(\sfS)$ be the set of states $\sfS'=(D',\calR')$ \wrt $t'$ satisfying $D'\cap X_t=D$ and $\pi(\calR')=\calR$.
The choice of whether $x$ belongs to $D'$ is part of the child state.
Forgetting $x$ does not change the order of a partial solution, since $G_t=G_{t'}$ and selected vertices are counted throughout the subtree, including its bag.

\paragraph{Computing the value.}

We prove the following recurrence.

\begin{lemma}\label{lem:dp-forget-node}
	Let $t$ be a forget node with child $t'$ and forgotten vertex $x$, and let $\sfS$ be a state \wrt $t$.
	Then, either $F(\sfS)=\emptyset$ and $\dd_t[\sfS]=+\infty$, or
	\[
		\dd_t[\sfS]=\min_{\sfS'\in F(\sfS)}\dd_{t'}[\sfS'].
	\]
\end{lemma}

\begin{proof}
	Suppose first that $X_t\neq\emptyset$, and write $\sfS=(D,\calR)$.
	For every selected actual vertex $a$, its endpoint representations satisfy
	\[
		\kappa_t(a)=\pi(\kappa_{t'}(a)).
	\]

	We first prove the $\leq$ inequality.
	Let $\sfS'=(D',\calR')\in F(\sfS)$ have finite value, and let $S'=A\cup P'$ be a minimum-order partial solution realizing it, with $A\subseteq V(G_{t'})$ and $P'\subseteq\RDP^+(t')$.
	Put $P=\{\rho(\bfp):\bfp\in P'\}$ and $S=A\cup P$.
	Then $A\cap X_t=D$.
	Every child trace with a positive endpoint has a non-empty projection, so $P$ is exactly the set of positive profiles occurring in $\calR$.
	A negative parent endpoint is represented either by a selected representative of a negative child endpoint or by the selected vertex $x$.
	Thus every negative profile occurring in $\calR$ has a selected representative in $A$.

	Consider a parent trace with two negative endpoints and choose a child trace projecting to it.
	If both child endpoints are negative profiles, its distinct selected representatives realize the child bag-interval, and intersecting with $X_t$ gives the required parent bag-interval.
	Otherwise, one child endpoint is $x\in D'$ and the other is a negative profile with a selected representative $a\in \intt_{t'}$.
	The vertices $x$ and $a$ are distinct, and Lemma~\ref{lem:bag-interval-realization} shows that they realize the child bag-interval and hence its projection.
	These exhaust the possibilities, since the tuple with both child endpoints equal to $x$ is excluded from the definition of a trace.
	In particular, merging negative endpoint profiles does not remove the requirement for distinct selected representatives.

	We next verify completeness at $t$.
	If the interval of distinct $a,b\in A$ meets $X_t$, it also meets $X_{t'}$.
	Its child trace is recorded by completeness at $t'$, and its projection is $(\kappa_t(a),I(a,b)\cap X_t,\kappa_t(b))$.
	For $a\in A$ and $\bfp\in P$, let $\bfp'\in P'$ be its unique positive child profile.
	Because of the completeness conditions, the trace $(\kappa_{t'}(a),B_{t'}(\kappa_{t'}(a),\bfp'),\bfp')$ is recorded at $t'$.
	Its projection is non-empty and is precisely the mixed trace required at~$t$.

	Finally, selected vertices and intervals between actual selected vertices are unchanged.
	Lemma \ref{lem:forget:subtree-projection} preserves every mixed subtree-interval and every subtree-interval used by a recorded positive-positive child trace.
	The latter traces all have recorded parent projections.
	Thus the restricted coverage condition is preserved on all of $V(G_t)=V(G_{t'})$, including $x$.
	It follows that $S$ realizes $\sfS$ and has order $|A|=\dd_{t'}[\sfS']$.
	This proves the $\leq$ inequality; if no state in $F(\sfS)$ has finite value, that inequality is immediate.

	\medskip

	We now prove the $\geq$ inequality, assuming that $\dd_t[\sfS]<+\infty$.
	Let $S=A\cup P$ be a minimum-order partial solution realizing $\sfS$.
	Put $D'=A\cap X_{t'}$, and let
	\[
		P'=\{\bfp'\in\RDP^+(t'):\rho(\bfp')\in P\}.
	\]
	By Observation~\ref{obs:forget:profile-projection}, each profile in $P$ has exactly one preimage in $P'$.
	Construct $\calR'$ as the union of the following three families:
	\begin{itemize}
		\item For every two distinct vertices $a,b\in A$ with $I(a,b)\cap X_{t'}\neq\emptyset$, include
		\[
			(\kappa_{t'}(a),I(a,b)\cap X_{t'},\kappa_{t'}(b)).
		\]
		\item For every $a\in A$ and $\bfp'\in P'$, include
		\[
			(\kappa_{t'}(a),B_{t'}(\kappa_{t'}(a),\bfp'),\bfp').
		\]
		\item For every $(\alpha,I,\beta)\in\calR$ with two positive endpoints, include
		\[
			(\alpha',B_{t'}(\alpha',\beta'),\beta'),
		\]
		where $\alpha',\beta'\in P'$ are the unique profiles satisfying $\rho(\alpha')=\alpha$ and $\rho(\beta')=\beta$.
	\end{itemize}
	All tuples in these families are traces, by the interval definitions and Lemma~\ref{lem:bag-interval-realization}.
	Their explicit endpoints belong to $D'$, and each negative endpoint has the selected representative used in its construction.
	A trace with two negative endpoints comes from the first family and has the required distinct selected representatives.
	The first two families give completeness at $t'$ directly.

	The positive endpoints occurring in $\calR'$ are exactly $P'$.
	Indeed, every parent positive profile occurs in a parent trace.
	If that trace has two positive endpoints, its child profile occurs in the third family.
	Otherwise, its other endpoint is represented by a selected actual vertex, and the second family contains that vertex paired with the child positive profile.
	Conversely, the construction introduces no positive profile outside $P'$.

	The closure condition also holds for $(D',\calR')$.
	Traces between two distinct vertices of $D'$ are included in the first family, and traces between $D'$ and $P'$ are included in the second.
	Every occurring negative child profile has a selected representative in $A\setminus X_{t'}$.
	Pairing that representative with a vertex of $D'$ gives the required trace in the first family, and pairing it with a profile of $P'$ gives the required trace in the second.

	We check coverage using the parent realization.
	Actual selected vertices and their mutual intervals are unchanged, while Lemma~\ref{lem:forget:subtree-projection} preserves the mixed intervals and the positive-positive intervals recorded in the third family.
	Hence $A\cup P'$ satisfies the restricted coverage condition on $V(G_{t'})$.
	Whenever an interval in this coverage contains a child bag vertex, its bag trace is recorded in one of the three families, unless the vertex is already selected in $D'$.
	Thus $(D',\calR')$ satisfies bag coverage and is a state, and $S'=A\cup P'$ realizes it.

	It remains to show that $\pi(\calR')=\calR$.
	Every non-empty projection from the first or second family belongs to $\calR$ by parent completeness, and every trace in the third family projects to the parent trace used to construct it.
	Conversely, a parent trace with two positive endpoints is the projection of its trace in the third family.
	Every other parent trace has selected actual representatives for its non-positive endpoints, using the realizability conditions and Lemma~\ref{lem:bag-interval-realization}.
	If neither endpoint is positive, the representatives can be chosen distinct and their child trace belongs to the first family.
	If one endpoint is positive, the second family contains the trace of a selected representative of the other endpoint and the unique child positive profile.
	These child traces project to the specified parent trace.
	Therefore $\sfS'=(D',\calR')$ belongs to $F(\sfS)$ and has value at most $|A|=\dd_t[\sfS]$.
	This proves the $\geq$ inequality, which is immediate if $\dd_t[\sfS]=+\infty$.

	\medskip

	Finally, suppose that $X_t=\emptyset$.
    Then $t$ is the root of $T$ and $V(G_t)=V(G_{t'})=V(G)$.
	Thus there are no positive profiles at either node, and every child state projects to the unique parent state $(\emptyset,\emptyset)$.
	Every realization of a child state consequently satisfies the coverage condition using only selected actual vertices, so it also realizes this parent state with the same order.
	Conversely, let $A$ realize the parent state.
	Set $D'=A\cap\{x\}$, and record all traces $(\kappa_{t'}(a),I(a,b)\cap\{x\},\kappa_{t'}(b))$ for distinct $a,b\in A$ whose interval contains $x$.
	The selected representatives, completeness, and closure requirements hold by construction.
	If $x\notin A$, parent coverage supplies an interval between two distinct vertices of $A$ containing $x$, so the child bag is covered as well.
	Thus $A$ realizes a child state of the same order.
	Taking the minimum proves the recurrence in this case.
\end{proof}

\subsubsection{Join nodes.}

Let $t$ be a join node with children $t_1$ and $t_2$.
Then $X_t=X_{t_1}=X_{t_2}$, the sets $\intt_{t_1}$ and $\intt_{t_2}$ are disjoint, and
\[
	\intt_t=\intt_{t_1}\cup \intt_{t_2}.
\]
Moreover, $X_t$ separates $\intt_{t_1}$, $\intt_{t_2}$, and $\extt_t$ from one another.
For distinct $i,j\in\{1,2\}$, we have
\[
	\extt_{t_i}=\intt_{t_j}\cup \extt_t.
\]
We first consider $X_t\neq\emptyset$ and handle the empty case at the end of the recurrence proof.

\paragraph{Profiles and bag-intervals.}

Since the three bags coincide, the coordinates of a vertex's relative distance profile do not change at a join node.
A vertex in $\intt_{t_i}$ has the same negative profile at $t_i$ and $t$, and the opposite positive profile at $t_j$.
A vertex in $\extt_t$ has the same positive profile at all three nodes.
In particular, every negative child profile is also a negative parent profile, and every positive parent profile is a positive profile at both children.

A positive profile at $t_i$ may represent vertices in $\intt_{t_j}$, vertices in $\extt_t$, or both.
Thus its selected representatives may come from the sibling subtree or from the exterior promises recorded at $t$.
These two possibilities need not be distinguished by its coordinates.

Changing only the signs of profile endpoints leaves their bag-interval unchanged, whenever the resulting endpoints belong to the profile sets of the node under consideration.
Hence no normalization of coordinates is needed in this transition.

\paragraph{Subtree-intervals.}

The following identities describe how intervals used at the parent can cover a child subtree.

\begin{lemma}\label{lem:join:subtree-intervals}
	Let $i,j\in\{1,2\}$ be distinct.
	For every $a\in V(G_{t_i})$ and $\bfp\in\RDP^+(t)$, we have
	\[
		S_t(a,\bfp)\cap V(G_{t_i})=S_{t_i}(a,\bfp).
	\]
	For every $\bfp,\bfq\in\RDP^+(t)$, we have
	\[
		S_t(\bfp,\bfq)\cap V(G_{t_i})=S_{t_i}(\bfp,\bfq).
	\]
	Moreover, the following assertions hold.
	\begin{enumerate}
		\item For $a\in V(G_{t_i})$ and $b\in \intt_{t_j}$, put $\bfb=\prof_{t_j}(b)$.
		Then
		\[
			S_t(a,b)\cap V(G_{t_i})=S_{t_i}(a,\opp(\bfb)).
		\]
		\item For distinct $a,b\in \intt_{t_j}$ such that $I(a,b)\cap X_t\neq\emptyset$, put $\bfa=\prof_{t_j}(a)$ and $\bfb=\prof_{t_j}(b)$.
		Then
		\[
			S_t(a,b)\cap V(G_{t_i})=S_{t_i}(\opp(\bfa),\opp(\bfb)).
		\]
		\item For $a\in \intt_{t_j}$ and $\bfp\in\RDP^+(t)$, put $\bfa=\prof_{t_j}(a)$.
		Then
		\[
			S_t(a,\bfp)\cap V(G_{t_i})=S_{t_i}(\opp(\bfa),\bfp).
		\]
	\end{enumerate}
\end{lemma}

\begin{proof}
	The bags and coordinates coincide, so the extended coordinates of a positive parent profile agree at $t$ and $t_i$ on $V(G_{t_i})$.
	This proves the first two identities.
	The first numbered assertion follows directly from Lemma~\ref{lem:bag-interval-realization}, since $b$ is exterior to $G_{t_i}$.

	For the second assertion, the separator property gives, for every $v\in V(G_{t_i})$,
	\[
		d(a,v)=d(a,X_t)+\opp(\bfa)[v]
	\]
	and the analogous equality for $b$.
	Since their interval meets the bag, Lemma~\ref{lem:bag-interval-realization} gives
	\[
		d(a,b)=d(a,X_t)+d(b,X_t)+M_{t_j}(\bfa,\bfb).
	\]
	Substituting these equalities into $d(a,v)+d(v,b)=d(a,b)$ proves the claim, because reversing the signs does not change the minimum over the bag.

	For the third assertion, choose any exterior representative $b\in V_t(\bfp)$.
	The vertices $a$ and $b$ are separated by $X_t$, so their interval meets the bag.
	Both are exterior to $G_{t_i}$, and the same calculation as in the second assertion identifies their interval on $V(G_{t_i})$ with $S_{t_i}(\opp(\bfa),\bfp)$.
	Lemma~\ref{lem:bag-interval-realization} also identifies their interval on $V(G_t)$ with $S_t(a,\bfp)$, proving the assertion.
\end{proof}

The hypothesis that $I(a,b)$ meets the bag in the second assertion is essential.
Accordingly, when both endpoints of a child promise are represented by selected vertices in the sibling subtree, we will require a negative-negative sibling trace witnessing their bag-interval.
The existence of selected representatives of the two profiles alone does not ensure this property.

\paragraph{Recorded profile classes.}

For a trace set $\calR$, write $\calR^{\mathrm{in}}$ for the traces with no positive endpoint, and write $\calR^{--}$ and $\calR^{++}$ for those with two negative and two positive endpoints, respectively.
The remaining traces have exactly one positive endpoint.
By closure, their presence is determined by the selected bag set and the profiles occurring in $\calR$.

We will also use the following consequence of completeness.

\begin{lemma}\label{lem:join:recorded-profiles}
	Let $A\cup P$ realize a state $(D,\calR)$ at a node with non-empty bag, and let $N$ be the set of negative profiles occurring in $\calR$.
	If $D\cup P\neq\emptyset$, then $N$ consists exactly of the profiles of the selected interior vertices.
	Furthermore, $N=\emptyset$ if and only if no interior vertex is selected.
\end{lemma}

\begin{proof}
	Every profile in $N$ has a selected interior representative by realizability.
	Conversely, suppose that $D\cup P\neq\emptyset$ and consider a selected interior vertex $a$.
	If $D\neq\emptyset$, pair $a$ with a selected bag vertex.
	Their interval meets the bag, so completeness records the profile of $a$.
	If $P\neq\emptyset$, pairing $a$ with a profile in $P$ gives the same conclusion by mixed completeness.
	This proves the first assertion and the second assertion whenever $D\cup P\neq\emptyset$.
	If $D=P=\emptyset$, bag coverage forces a recorded trace, and all recorded endpoints are negative profiles.
	Thus $N\neq\emptyset$, and realizability supplies a selected interior representative.
	This proves the remaining case.
\end{proof}

\paragraph{Join-compatible states.}

Let $\sfS=(D,\calR)$ be a state \wrt $t$, and let $\sfS_i=(D_i,\calR_i)$ be a state \wrt $t_i$, for $i\in\{1,2\}$.
Let $N$ and $P$ be the negative and positive profiles occurring in $\calR$, respectively, and define $N_i$ and $P_i$ analogously for $\calR_i$.
We say that $(\sfS_1,\sfS_2)$ is \emph{join-compatible with $\sfS$} if the following conditions hold.
\begin{enumerate}
	\item The selected bag vertices agree:
	\[
		D_1=D_2=D.
	\]
	\item The recorded profile sets satisfy
	\[
		N=N_1\cup N_2
	\]
	and, for distinct $i,j\in\{1,2\}$,
	\[
		P_i=P\cup\{\opp(\bfa):\bfa\in N_j\}.
	\]
	\item The traces with no positive endpoint satisfy
	\[
		\calR^{\mathrm{in}}
		=\calR_1^{\mathrm{in}}\cup\calR_2^{\mathrm{in}}
		\cup\{(\bfa,B_t(\bfa,\bfb),\bfb):\bfa\in N_1,\ \bfb\in N_2\}.
	\]
	\item For distinct $i,j\in\{1,2\}$, the positive-positive traces satisfy
	\begin{align*}
		\calR_i^{++}
		={}&\calR^{++}\\
		&\cup\{(\opp(\alpha),I,\opp(\beta)):(\alpha,I,\beta)\in\calR_j^{--}\}\\
		&\cup\{(\opp(\bfa),B_{t_i}(\opp(\bfa),\bfp),\bfp):\bfa\in N_j,\ \bfp\in P\}.
	\end{align*}
\end{enumerate}
All traces in these equalities are understood up to exchanging their endpoints, as in the definition of a trace.

The three families in the last condition correspond to two parent exterior promises, two selected sibling vertices whose interval meets the bag, and one selected sibling vertex together with one parent exterior promise.
The equality records all promises supported in one of these ways.
When a child positive profile has several possible origins, a trace belongs to this union as soon as one of its pairs of origins supports it.
No single choice of origin for that profile is imposed across different traces.

In particular, the second family requires a recorded sibling trace even when its two endpoints are equal profiles.
The distinct representatives required by realizability of that sibling trace will certify the child promise.
For the third family, distinctness follows from the separation between the sibling interior and the parent exterior.

We denote by $J(\sfS)$ the set of pairs of child states join-compatible with $\sfS$.
When $X_t=\emptyset$, each node has only the state $(\emptyset,\emptyset)$, and we define $J((\emptyset,\emptyset))$ to contain the pair of these two child states.

\paragraph{Computing the value.} We prove the following recurrence.

\begin{lemma}\label{lem:dp-join-node}
	Let $t$ be a join node with children $t_1$ and $t_2$, and let $\sfS=(D,\calR)$ be a state \wrt $t$.
	Then either $J(\sfS)=\emptyset$ and $\dd_t[\sfS]=+\infty$, or
	\[
		\dd_t[\sfS]
		=\min_{(\sfS_1,\sfS_2)\in J(\sfS)}
		\bigl(\dd_{t_1}[\sfS_1]+\dd_{t_2}[\sfS_2]-|D|\bigr).
	\]
\end{lemma}

\begin{proof}
	Note that we may assume that $X_t\neq\emptyset$ as $G$ is assumed to be connected.
	We use the profile sets $N,P,N_i,P_i$ from the compatibility definition.

	We first prove the $\leq$ inequality.
	Let $(\sfS_1,\sfS_2)\in J(\sfS)$ have finite values, and choose minimum-order realizations $S_i=A_i\cup P_i$ of $\sfS_i$.
	Put $A=A_1\cup A_2$ and $S=A\cup P$.
	Since the two subtrees intersect exactly in the bag and their selected bag sets agree, we have
	\[
		A\cap X_t=D
	\]
	and
	\[
		|A|=|A_1|+|A_2|-|D|.
	\]
	The positive profiles in $S$ are exactly those occurring in $\calR$.
	Every negative parent profile has a selected representative in one of the children, since $N=N_1\cup N_2$.

	Consider a parent trace with two negative endpoints.
	By the third compatibility condition, it is either recorded with two negative endpoints in a child or is induced by a pair of profiles in $N_1\times N_2$.
	In the first case, its distinct selected representatives in that child remain valid at $t$, since the bag is unchanged.
	In the second case, choose one selected representative in each child interior.
	These vertices are distinct and separated by $X_t$, so Lemma~\ref{lem:bag-interval-realization} shows that they realize the required bag-interval.
	This also applies when the two profiles coincide.
	Thus all endpoint and distinct-representative requirements hold.

	We next check completeness.
	If two distinct selected vertices belong to the same child subtree and their interval meets the bag, child completeness records their trace in $\calR_i^{\mathrm{in}}$, and the third compatibility condition records it at $t$.
	It remains to consider $a\in A_1\cap \intt_{t_1}$ and $b\in A_2\cap \intt_{t_2}$.
	Lemma~\ref{lem:join:recorded-profiles} implies that $N_1$ and $N_2$ are both non-empty.
	The second compatibility condition then implies that both $P_1$ and $P_2$ are non-empty.
	The same lemma shows that the profiles of $a$ and $b$ belong to $N_1$ and $N_2$, respectively.
	Their trace is therefore recorded by the third compatibility condition.
	Finally, for a selected interior vertex $a\in A_i$ and a profile $\bfp\in P$, we have $\bfp\in P_i$.
	Child completeness records the negative profile of $a$, so it belongs to $N$.
	Parent closure supplies the required trace between this profile and $\bfp$.
	For $a\in D$, parent closure supplies the trace directly.
	This proves mixed completeness as well.

	To check coverage, fix a child $t_i$ and use its restricted coverage condition.
	Its selected vertices and intervals between selected vertices are available at the parent.
	For a mixed child interval with positive endpoint $\bfp\in P_i$, either $\bfp\in P$, or $\bfp=\opp(\bfa)$ for a profile $\bfa\in N_j$.
	In the first case, the same mixed interval is available at $t$.
	In the second, choose a selected sibling representative of $\bfa$ and use the first numbered assertion of Lemma~\ref{lem:join:subtree-intervals} to replace the child profile by that actual vertex.
	Now consider a recorded positive-positive child trace.
	The fourth compatibility condition places it in one of three families.
	A trace inherited from $\calR^{++}$ is a permitted parent promise.
	A trace coming from $\calR_j^{--}$ has distinct selected sibling representatives whose interval meets the bag, so the second numbered assertion of Lemma~\ref{lem:join:subtree-intervals} replaces it by their actual interval.
	A trace from the third family is replaced by the mixed interval between a selected sibling representative and its positive parent profile, using the last assertion of that lemma.
	Thus every vertex covered at either child remains covered by permitted parent intervals.
	Hence $S$ realizes $\sfS$, with the order claimed by the recurrence.
	Taking the minimum over compatible pairs proves the $\leq$ inequality; if none has finite values, this inequality is immediate.

	\medskip

	We now prove the $\geq$ inequality, assuming that $\dd_t[\sfS]<+\infty$.
	Let $S=A\cup P$ be a minimum-order realization of $\sfS$, and put $A_i=A\cap V(G_{t_i})$.
	We construct compatible child states realized by these selected vertex sets.

	Suppose first that $D\cup P\neq\emptyset$, or that both $A_1\cap \intt_{t_1}$ and $A_2\cap \intt_{t_2}$ are non-empty.
	Under this assumption, $N$ contains the profiles of all selected interior vertices.
	Indeed, this follows from Lemma~\ref{lem:join:recorded-profiles} when $D\cup P\neq\emptyset$.
	Otherwise, pair each selected interior vertex with a selected vertex in the other child interior and apply completeness, since their interval meets $X_t$.
	The converse inclusion follows from realizability.

	For each $i\in\{1,2\}$, set
	\[
		N_i=\{\prof_{t_i}(a):a\in A_i\cap \intt_{t_i}\}
	\]
	and, for $j\neq i$, set
	\[
		P_i=P\cup\{\opp(\bfa):\bfa\in N_j\}.
	\]
	To construct $\calR_i$, first record every trace
	\[
		(\alpha_{t_i}(a),I(a,b)\cap X_t,\alpha_{t_i}(b))
	\]
	for distinct $a,b\in A_i$ whose interval meets $X_t$.
	Next record every mixed trace
	\[
		(\alpha_{t_i}(a),B_{t_i}(\alpha_{t_i}(a),\bfp),\bfp)
	\]
	for $a\in A_i$ and $\bfp\in P_i$.
	Finally, add the three families on the right-hand side of the fourth compatibility condition.
	The sets $\calR_j^{--}$ used there are already determined by the first step.
	All these tuples are valid traces, by Lemma~\ref{lem:bag-interval-realization} and the invariance of bag-intervals under the relevant sign changes.

	We verify that the negative and positive profiles occurring in $\calR_i$ are exactly $N_i$ and $P_i$.
	Every occurring negative profile comes from a selected vertex of $A_i\cap \intt_{t_i}$.
	If this set is non-empty, our present assumption implies $D\cup P_i\neq\emptyset$.
	Pairing each such vertex with a selected bag vertex or a profile in $P_i$ therefore records its profile.

	Every occurring positive profile belongs to $P_i$ by construction.
	Conversely, let $\bfp\in P$ and choose a parent trace containing it.
	If the other endpoint is positive, this trace is included in $\calR_i^{++}$.
	Otherwise choose a selected representative of the other endpoint.
	If it belongs to $A_i$, the construction records its mixed trace with $\bfp$.
	If it lies in $\intt_{t_j}$, the third family in the fourth compatibility condition records its opposite profile paired with $\bfp$.
	Thus every profile in $P$ occurs in $\calR_i$.
	Now let $\bfp=\opp(\bfa)$ for $\bfa\in N_j$.
	If $A_i\neq\emptyset$, a mixed trace with any vertex of $A_i$ records $\bfp$.
	If $A_i=\emptyset$, our present assumption forces $P\neq\emptyset$, and the third family of positive-positive traces again records $\bfp$.
	This proves the claimed equalities of profile sets.

	Every explicit endpoint belongs to $D$, every negative endpoint has a selected representative, and every negative-negative trace has the distinct representatives used in the first construction step.
	Completeness holds by the first two steps.
	Closure follows as well: selected bag pairs occur in the first step, selected bag vertices paired with an occurring negative profile occur there by using one of its selected representatives, and all required pairs with a positive profile occur in the second step.

	We check coverage by restricting the parent coverage to $V(G_{t_i})$.
	A selected vertex in this subtree belongs to $A_i$.
	An interval between two selected vertices of $A_i$ remains available.
	An interval with one selected endpoint in $A_i$ and the other in $\intt_{t_j}$ becomes a mixed child interval by Lemma~\ref{lem:join:subtree-intervals}.
	If both selected endpoints lie in $\intt_{t_j}$ and their interval covers a vertex of $G_{t_i}$, that interval meets $X_t$.
	Their negative-negative sibling trace is recorded in the first construction step, and its positive counterpart is recorded at $t_i$.
	The second numbered assertion of the same lemma preserves its coverage.
	A parent mixed interval whose actual endpoint lies in $A_i$ remains a mixed child interval.
	If that endpoint lies in $\intt_{t_j}$, the last assertion of the lemma gives the positive-positive child interval recorded in the third family of the fourth compatibility condition.
	Finally, every recorded positive-positive parent interval is preserved by the same lemma and is recorded at the child.
	Thus the restricted coverage condition holds at $t_i$.
	For any unselected bag vertex covered in this way, the corresponding trace is recorded by the construction, so bag coverage also holds.
	Consequently, $\sfS_i=(D,\calR_i)$ is a state realized by $A_i\cup P_i$.

	The first, second, and fourth compatibility conditions now follow from the construction and the equalities of profile sets that have just been proved.
	For the third condition, realizability and completeness imply that $\calR^{\mathrm{in}}$ consists exactly of the traces induced by distinct selected vertices of $A$ whose interval meets the bag.
	If their endpoints belong to the same child subtree, their trace occurs in $\calR_i^{\mathrm{in}}$.
	Otherwise, the endpoints lie in different child interiors, and their profiles give a pair in $N_1\times N_2$.
	Conversely, every pair in $N_1\times N_2$ has selected representatives in different child interiors, whose interval meets the bag by separation.
	This proves the required equality for $\calR^{\mathrm{in}}$.
	Hence the constructed child states are join-compatible with $\sfS$.

	It remains to treat $D=P=\emptyset$ when at most one child interior contains selected vertices.
	Since the non-empty bag is covered at $t$, some vertices are selected, so all selected vertices lie in one child interior, say $\intt_{t_1}$.
	All parent traces then have two negative endpoints.
	Set $\sfS_1=(\emptyset,\calR)$ and let $\sfS_2=(\emptyset,\calR_2)$, where
	\[
		\calR_2=\{(\opp(\alpha),I,\opp(\beta)):(\alpha,I,\beta)\in\calR\}.
	\]
	The first state is realized by $A$, since restricting the parent coverage to $G_{t_1}$ preserves coverage and the bag is unchanged.
	The second is realized by the set $\{\opp(\bfa):\bfa\in N\}$ of positive profiles, with no selected actual vertex.
	Indeed, every vertex of $G_{t_2}$ is covered at the parent by an interval between distinct selected vertices in $\intt_{t_1}$.
	Such an interval meets the bag, its trace is recorded by completeness, and Lemma~\ref{lem:join:subtree-intervals} identifies its restriction with the corresponding recorded positive-positive interval at $t_2$.
	All remaining state and realizability requirements follow directly, since $\calR_2$ has only positive endpoints and the two states have empty selected bag sets.
	The four compatibility conditions are satisfied with $N_1=N$, $N_2=\emptyset$, $P_1=\emptyset$, and $P_2=\{\opp(\bfa):\bfa\in N\}$.
	The case where all selected vertices lie in $\intt_{t_2}$ is symmetric.

	In both cases, we have constructed compatible child realizations of orders $|A_1|$ and $|A_2|$.
	Since $A_1\cap A_2=D$, their total order minus $|D|$ equals $|A|=\dd_t[\sfS]$.
	This proves the $\geq$ inequality, which is immediate if $\dd_t[\sfS]=+\infty$.
\end{proof}

\subsubsection{Root node.}

Let $t$ be the root node of the decomposition.
Then $X_t=\emptyset$, $G_t=G$, and $\extt_t=\emptyset$.

\begin{lemma}\label{lem:dp-root-node}
	If $t$ is the root node, its only state is $(\emptyset,\emptyset)$, and $\dd_t[(\emptyset,\emptyset)]$ is the minimum cardinality of a geodetic set of $G$.
\end{lemma}

\begin{proof}
	Since $X_t=\emptyset$, the selected bag set is empty and no trace exists.
	Thus the only state is $(\emptyset,\emptyset)$.
	Moreover, there are no positive profiles at $t$, so every partial solution realizing this state is a set $A\subseteq V(G)$ of actual vertices.
	The endpoint, distinct-representative, and completeness requirements are vacuous, while restricted coverage becomes
	\[
		V(G)=A\cup\bigcup_{\substack{a,b\in A\\a\neq b}}I(a,b).
	\]
	This is precisely the condition that $A$ be a geodetic set of $G$.
	Conversely, every geodetic set of $G$ realizes $(\emptyset,\emptyset)$.
	Its order is its cardinality, proving the lemma.
\end{proof}

\subsection{Proof of Theorem~\ref{thm:md-gs-fpt}}

We first evaluate the running time of our dynamic programming algorithm given a nice tree decomposition.

\begin{theorem}\label{thm:GS-algo}
	Let $G$ be an $n$-vertex graph given with a nice tree decomposition of width $w$, length~$\ell$, and containing $N$ nodes.
	Then the minimum cardinality of a geodetic set of $G$ can be computed in time
	\[
		2^{(\ell+1)^{\bigoh(w)}}\cdot n^2 \cdot N.
	\]
\end{theorem}

\begin{proof}
    Let us first recall that we can assume that $G$ is connected, by treating each connected component of $G$ separately, without loss of generality within the desired time.
	We first compute all distances in $G$ using $n$ Breadth-First-searches in $\bigoh(nm)$ time, which is $\bigoh(wn^2)$ since $m=\bigoh(wn)$.

	For a node $t$, the signed relative distance profile of every vertex outside $X_t$ can be computed in $\bigoh(nw)$ time.
	By Observation~\ref{obs:number-of-states}, there are at most
	\[
		2^{(\ell+1)^{\bigoh(w)}}
	\]
	states at $t$, and these states can be computed within the same time.
    The set of all states can thus be computed at an extra cost of a factor $N$.
    
	When $X_t=\emptyset$, the only state is $(\emptyset,\emptyset)$.

	At a leaf, we initialize its value using Lemma~\ref{lem:dp-leaf-node}.
	At an introduce node, Lemma~\ref{lem:introduce:recurrence} gives the value from the projected child state.
	At a forget node, we project the child states and retain the minimum value for each parent state, as in Lemma~\ref{lem:dp-forget-node}.
	At a join node, we enumerate a parent state and two child states, check the compatibility conditions, and apply Lemma~\ref{lem:dp-join-node}.
	Once the profiles and bag-intervals have been computed, projections and compatibility checks involve only the stored profile, bag, and trace data.
	Their running time is polynomial in the sizes of these data.
	Enumerating triples of states at a join node and checking their compatibility only raises the state bound to a fixed power, which is absorbed into the $\bigoh(w)$ factor in the exponent.
	Consequently, the total work at each node is bounded by $2^{(\ell+1)^{\bigoh(w)}}$, hence the total time is bounded by $2^{(\ell+1)^{\bigoh(w)}}\cdot n^2\cdot N$.

	The correctness of the algorithm follows by induction on the type of nodes of the tree decomposition using 
    Lemmas~\ref{lem:dp-leaf-node}, \ref{lem:introduce:recurrence}, \ref{lem:dp-forget-node}, \ref{lem:dp-join-node}, and \ref{lem:dp-root-node}.
	Storing a minimizing transition for each finite table entry allows an optimal geodetic set to be recovered by backtracking.
\end{proof}

We now deduce Theorem~\ref{thm:md-gs-fpt}, restated below.

\restatethmmdgsfpt*

\begin{proof}
	By Theorem~\ref{thm:con-tw-fpt-approx}, we can compute a bag-connected tree decomposition of width at most $2\ctw(\ctw-1)$ in time $2^{\bigoh(\ctw^2)}|V(G)|^3$.
	Using the $\bigoh(|V(G)|)$-node decomposition supplied by that construction, Lemma~\ref{lemma:niceBagConnectedTreeDecomposition} gives a nice bag-connected tree decomposition of width
	\[
		w\leq4\ctw(\ctw-1)
	\]
	with $\bigoh(\ctw^2 |V(G)|)$ nodes, within the same overall time bound.
	Every non-empty bag induces a connected graph on at most $w+1$ vertices, so its diameter in $G$ is at most $w$.
	The length of the decomposition therefore satisfies
	\[
		\ell\leq4\ctw(\ctw-1).
	\]
	In particular, both the width and the length are $\bigoh(\ctw^2)$.

	Applying Theorem~\ref{thm:GS-algo} with these bounds yields a running time of
	\[
		2^{\ctw^{\bigoh(\ctw^2)}}\cdot |V(G)|^3.
	\]
\end{proof}

\section{Conclusion}\label{sec:conclude}

We have advanced the understanding of the algorithmic properties of connected tree decompositions. We proved the (perhaps surprising) results that computing optimal bag-connected and weak-connected tree decompositions are \W{1}-hard when parameterized by the optimal widths. On the other hand, we showed that \textsc{Weak-connected Treewidth} and \textsc{Bag-connected Treewidth} have \FPT-time approximation algorithms with ratios $\bigoh(1)$ and $\bigoh(OPT)$, respectively. This paves the way to potential algorithmic applications of weak-connected and bag-connected treewidth. Indeed, towards this end, we demonstrated that these parameters are useful by designing an \FPT algorithm for the metric-based optimization problem \GSproblem. We believe that the techniques in this paper will lead to further algorithmic developments related to connected tree decompositions and their applications. 

Note that the running time of our \FPT algorithm for \GSproblem has  $2^{(\ell+1)^{\bigoh(w)}}$ dependency in the width $w$ and the length $\ell$ of the tree decomposition, which translates to a $2^{2^{\bigoh(\ctw\log\ctw)}}$ dependency in the bag-connected treewidth $\ctw$. We remark that a result of \cite{DBLP:conf/icalp/FoucaudGK0IST24} implies that a $2^{2^{o(\ctw)}}$-time algorithm for \textsc{Geodetic Set} would lead to a $2^{o(n)}$-algorithm for 3-SAT.

Our work raises a few natural open questions. Our \W{1}-hardness reduction is very technical, and thus we ask whether a simpler proof can be obtained? Is there an \FPT-time constant factor approximation algorithm for \textsc{Bag-Connected Treewidth}? Are there \FPT algorithms for \textsc{Bag-connected Treewidth} and \textsc{Weak-connected Treewidth} when parameterized by the vertex cover number of the input graph?  (Recall that our reduction rules out \FPT algorithms \wrt feedback vertex set number and pathwidth.) We also do not know whether \textsc{Bag-connected Pathwidth} admits an \FPT-time approximation algorithm.

Regarding applications of bag-connected treewidth, we believe that the technique used here for our \FPT algorithm for \GSproblem parameterized by bag-connected treewidth, can be applied to other metric-based graph optimization problems. Typical candidates are those that are \W{1}-hard or para\NP-hard for treewidth, but admit \FPT algorithms for diameter plus treewidth. We can mention for example \textsc{$d$-Scattered Set}~\cite{DBLP:journals/dam/KatsikarelisLP22} (also known as \textsc{Distance $d$-Independent Set}), \textsc{$(k,r)$-Center}~\cite{DBLP:journals/dam/KatsikarelisLP19} (also known as \textsc{Distance $r$-Dominating Set}), or \textsc{Isometric Path Partition}~\cite{DBLP:conf/wg/ChakrabortyDFMT26}. 
{In a concurrent work ~\cite{ChakrabortyOrdyniakSiebertz2026MetricExtensions}, it was shown that the above problems can be expressed using monadic second order logic when the inputs are restricted to have bounded bag-connected treewidth, and therefore they admit \FPT algorithms when parameterized by bag-connected treewidth. However, their running time is much higher than the double exponential bound obtained here for \GSproblem. In this context, an important problem is \textsc{Metric Dimension}~\cite{DBLP:conf/icalp/FoucaudGK0IST24}, which was recently shown to be NP-hard even on graphs with bag-connected treewidth at most~3~\cite{ChakrabortyOS2026MetricDimension}.}

\paragraph*{Acknowledgements.}
We thank the organizers of the GRALMECO-GRAPHMETRIX Workshop
which took place at the beautiful camping ground of the Aydat Lake, near Clermont-Ferrand, from June 22 to June 26, 2026. Dibyayan Chakraborty received funding from the London Mathematical Society (Scheme 7, SC7-2526-02). Florent Foucaud received funding from the ANR project GRALMECO (ANR-21-CE48-0004), the French government IDEX-ISITE initiative 16-IDEX-0001 (CAP 20-25) and its International Research Center "Innovation Transportation and Production Systems", the CNRS IRL RELAX, and the CNRS IRN GRAPHMETRIX.

\paragraph*{Disclosure of generative AI usage.}
This paper was initially written solely by the authors. AI tools were then used to run preliminary checks of the correctness, to obtain the arguments of some minor lemmas, to revise, and to enhance the presentation of the manuscript. We detail this usage for each of the sections where it was used.

\begin{description}
	\item[Section \ref{sec:w1-hardness-bag-conn-tw}.]
	The authors designed and wrote the initial reduction. Discussions with AI tools helped the authors to identify a flaw in the original reduction. However, the AI tools could not propose a simple fix. Then, the authors came up with a simple fix that provides a streamlined proof of \W{1}-hardness for both \textsc{Bag-Connected Treewidth} and \textsc{Bag-connected Pathwidth}. In addition to our own proofreading, ChatGPT 6 Astra subsequently reviewed the reduction without identifying further errors.

\item[Section \ref{sec:fpt-approx}.] The authors wrote this section without AI assistance.
	
	\item[Section \ref{sec:nice-tree-decomposition}.] The authors wrote this section without AI assistance.

	\item[Section \ref{sec:gs-fpt}.] The authors solely designed and wrote a first version of the presented dynamic programming algorithm. 
    The initial presentation omitted the proofs that the projections of states on child nodes indeed defined valid states. 
    ChatGPT 6 Astra  was used to formally state and prove these technical lemmas, which required to strengthen some of our realizability conditions. 
    (This includes Lemmas~\ref{lem:introduce:bag-projection} and \ref{lem:introduce:subtree-projection} and their analogous statements for the forget and join nodes.)
    The same model was then used to propagate these formalizations to the proofs of the recurrences, whose statements dit not change. 
    (This includes the proof of Lemma~\ref{lem:introduce:recurrence} and the analogous recurrences for the forget and join nodes.)
    Finally, this model was used to proofread the whole dynamic programming scheme, run experiments on small instances. It did not identify any error.
\end{description}

\bibliographystyle{alpha}
\bibliography{references} 

\end{document}